\documentclass[11pt,a4paper]{article}
\usepackage[T1]{fontenc}
\usepackage[dvipsnames]{xcolor}
\usepackage[utf8]{inputenc}
\usepackage{authblk}
\usepackage{lmodern,amsmath,amssymb,amsthm,mathtools}
\usepackage{thmtools}
\usepackage[a4paper,margin=20mm]{geometry}
\usepackage{booktabs,enumitem,etoolbox,tabularx}
\usepackage{physics}
\usepackage{microtype}
\usepackage{bbm}
\usepackage[colorlinks=true,allcolors=blue]{hyperref}
\usepackage[capitalise,sort&compress]{cleveref}

\usepackage[
    backend=biber,
    style=phys,
    citestyle=numeric-comp,
    sorting=none,
    sortcites=true,
    articletitle=true,
    biblabel=brackets,
    pageranges=true,
    giveninits=true,
    maxbibnames=999,
    doi=true,
    isbn=false,
    url=true,
    eprint=true
]{biblatex}

\DeclareSourcemap{
    \maps[datatype=bibtex]{
        \map{
            \step[fieldset=shorthand,null]
        }
    }
}

\DeclareFieldFormat[article,inproceedings,misc]{title}{#1}
\DeclareFieldFormat[article]{volume}{\mkbibbold{#1}}
\DeclareFieldFormat[article]{journaltitle}{#1}
\DeclareFieldFormat[article]{pages}{#1}
\DeclareFieldFormat{bareyear}{#1}

\AtBeginBibliography{%
    \hypersetup{urlcolor=blue}%
    \urlstyle{rm}%
}

\DeclareFieldFormat{publicationlink}{%
    \iffieldundef{doi}
        {\iffieldundef{url}
            {#1}
            {\href{\thefield{url}}{#1}}}
        {\href{https://doi.org/\thefield{doi}}{#1}}%
}

\DeclareBibliographyDriver{article}{%
    \usebibmacro{bibindex}%
    \usebibmacro{begentry}%
    \printnames{author}%
    \setunit{\addcomma\space}%
    \printfield{title}%
    \setunit{\addcomma\space}%
    \printtext[publicationlink]{%
        \printfield{journaltitle}%
        \setunit{\addspace}%
        \printfield{volume}%
        \setunit{\addcomma\space}%
        \printfield{pages}%
        \setunit{\addspace}%
        \printtext[parens]{\printfield[bareyear]{year}}%
    }%
    \newunit\newblock
    \printfield{addendum}%
    \usebibmacro{finentry}%
}

\DeclareFieldFormat[misc]{title}{%
    \iffieldundef{eprint}
        {#1}
        {\href{https://arxiv.org/abs/\thefield{eprint}}{#1}}%
}

\DeclareBibliographyDriver{misc}{%
    \usebibmacro{bibindex}%
    \usebibmacro{begentry}%
    \printnames{author}%
    \setunit{\addcomma\space}%
    \printfield{title}%
    \setunit{\addspace}%
    \printtext[parens]{\printfield[bareyear]{year}}%
    \setunit{\addcomma\space}%
    \iffieldundef{eprint}
        {\usebibmacro{url+urldate}}
        {\usebibmacro{eprint}}%
    \newunit\newblock
    \printfield{addendum}%
    \usebibmacro{finentry}%
}

\DeclareFieldFormat{publicationtitle}{\mkbibemph{#1}}
\DeclareFieldFormat{publicationvolume}{Vol.~#1}
\DeclareFieldFormat{publicationpages}{pp.~#1}

\DeclareBibliographyDriver{inproceedings}{%
    \usebibmacro{bibindex}%
    \usebibmacro{begentry}%
    \printnames{author}%
    \setunit{\addcomma\space}%
    \printfield{title}%
    \setunit{\addcomma\space}%
    \printtext{in\space}%
    \printtext[publicationlink]{%
        \printfield[publicationtitle]{booktitle}%
    }%
    \setunit{\addcomma\space}%
    \printfield{series}%
    \setunit{\addcomma\space}%
    \printfield[publicationvolume]{volume}%
    \setunit{\addspace}%
    \printtext[parens]{%
        \printlist{publisher}%
        \setunit{\addcomma\space}%
        \printlist{location}%
        \setunit{\addcomma\space}%
        \printfield[bareyear]{year}%
    }%
    \setunit{\addspace}%
    \printfield[publicationpages]{pages}%
    \newunit\newblock
    \printfield{addendum}%
    \usebibmacro{finentry}%
}

\DeclareBibliographyDriver{book}{%
    \usebibmacro{bibindex}%
    \usebibmacro{begentry}%
    \printnames{author}%
    \setunit{\addcomma\space}%
    \printtext[publicationlink]{%
        \printfield[publicationtitle]{title}%
    }%
    \setunit{\addcomma\space}%
    \printfield{series}%
    \setunit{\addspace}%
    \printtext[parens]{%
        \printlist{publisher}%
        \setunit{\addcomma\space}%
        \printlist{location}%
        \setunit{\addcomma\space}%
        \printfield[bareyear]{year}%
    }%
    \newunit\newblock
    \printfield{addendum}%
    \usebibmacro{finentry}%
}

\DeclareBibliographyDriver{thesis}{%
    \usebibmacro{bibindex}%
    \usebibmacro{begentry}%
    \printnames{author}%
    \setunit{\addcomma\space}%
    \printtext[publicationlink]{%
        \printfield[publicationtitle]{title}%
    }%
    \setunit{\addcomma\space}%
    \printfield{type}%
    \setunit{\addspace}%
    \printtext[parens]{%
        \printlist{institution}%
        \setunit{\addcomma\space}%
        \printfield[bareyear]{year}%
    }%
    \newunit\newblock
    \printfield{addendum}%
    \usebibmacro{finentry}%
}

\makeatletter
\renewcommand\thmt@autorefsetup{%
  \@xa\def\csname\thmt@envname autorefname\@xa
  \endcsname\@xa{\thmt@thmname}%
}
\makeatother

\usepackage[font=small,labelfont=bf]{caption}
\crefname{equation}{Eq.}{Eqs.}
\creflabelformat{equation}{(#2#1#3)}
\crefformat{enumi}{#2#1#3}
\crefformat{enumii}{#2#1#3}
\crefmultiformat{enumi}{#2#1#3}{ and~#2#1#3}{, #2#1#3}{ and~#2#1#3}
\crefrangeformat{enumi}{#3#1#4--#5#2#6}
\usepackage{floatrow,subfig}
\setlist{nosep,leftmargin=*}
\numberwithin{equation}{section}
\usepackage[toc,page]{appendix}
\AtBeginEnvironment{appendices}{\crefalias{section}{appendix}\crefalias{subsection}{subappendix}}
\usepackage{tikz}
\usetikzlibrary{arrows.meta,calc}
\usepackage{quantikz}
\usetikzlibrary{calc,backgrounds,decorations.pathreplacing}

\newcommand{\overbar}[1]{\mkern 1.5mu\overline{\mkern-1.5mu#1\mkern-1.5mu}\mkern 1.5mu}

\newcommand{\ii}{\mathrm{i}}
\newcommand{\ee}{\mathrm{e}}
\newcommand{\supp}{\operatorname{supp}}

\newcommand{\cl}{\operatorname{cl}}

\newcommand{\id}{\mathrm{id}}
\newcommand{\Z}{\mathcal{Z}}
\newcommand{\F}{\mathbb{F}}
\newcommand{\cS}{\mathcal{S}}
\newcommand{\cC}{\mathcal{C}}
\newcommand{\cL}{\mathcal{L}}
\newcommand{\cD}{\mathcal{D}}
\newcommand{\cE}{\mathcal{E}}
\newcommand{\cR}{\mathcal{R}}

\newcommand{\cH}{\mathcal{H}}
\newcommand{\cV}{\mathcal{V}}
\newcommand{\cK}{\mathcal{K}}
\newcommand{\cKS}{\cK_{\mathrm{S}}}
\newcommand{\cKL}{\cK_{\mathrm{L}}}

\newcommand{\G}{\widehat{\cG}}
\newcommand{\cG}{\mathsf{G}}
\newcommand{\CS}{\overline{\cS}}
\newcommand{\one}{\mathbf{1}}
\newcommand{\HL}{\mathcal{H}_{\mathrm{L}}}
\newcommand{\HS}{\mathcal{H}_{\mathrm{S}}}
\newcommand{\HLp}{\mathcal{H}_{\mathrm{L}'}}
\newcommand{\HR}{\mathcal{H}_{\mathrm{R}}}

\newcommand{\gT}{\mathsf{T}}
\newcommand{\gC}{\mathsf{C}}
\newcommand{\gQ}{\mathsf{Q}}

\newcommand{\pbad}{\Pi_{\mathrm{bad}}}

\newcommand{\cM}{\mathcal{M}}
\newcommand{\cT}{\mathcal{T}}
\newcommand{\cN}{\mathcal{N}}
\newcommand{\R}{\mathbb{R}}

\newcommand{\psiL}{|\overbar{\psi}\rangle}
\newcommand{\EO}{\widetilde{O}}

\newcommand{\red}{\mathrm{red}}

\newcommand{\figurefile}[2]{\IfFileExists{#1}{\input{#1}}{\fbox{\parbox{0.8\linewidth}{\centering\small\rule{0pt}{2.5em}[Figure: \texttt{\detokenize{#1}}]\\begin{equation*}0.5em] #2\rule[-1.5em]{0pt}{1.5em}}}}}

\theoremstyle{plain}
\newtheorem{theorem}{Theorem}[section]
\newtheorem{lemma}[theorem]{Lemma}
\newtheorem{proposition}[theorem]{Proposition}

\theoremstyle{definition}
\declaretheorem[style=definition,sibling=theorem,name=Definition,qed=\scalebox{1.1}{$\Diamond$}]{definition}
\newtheorem{assumptions}[theorem]{Assumptions}
\theoremstyle{remark}
\newtheorem{remark}[theorem]{Remark}

\renewcommand*{\theHtheorem}{\theHsection.\arabic{theorem}}

\title{Uniform stability of self-correcting quantum memories}

\author[1]{Arthur S. Morris\thanks{\href{mailto:armo@math.ku.dk}{armo@math.ku.dk}}}
\author[2]{Daniel Malz}

\affil[1]{Department of Mathematical Sciences, University of Copenhagen, 2100 Copenhagen, Denmark}
\affil[2]{Department of Physics, University of Basel, 4056 Basel, Switzerland}

\date{\today}

\begin{document}
\maketitle

\begin{abstract}
A self-correcting quantum memory is an error-correcting code that passively protects encoded quantum information when coupled to a thermal bath. We show that three such code families, namely the 4D toric code, a class of linearly confined qLDPC codes (including expander hypergraph-product codes and asymptotically good qLDPC codes), and the 3D memory of Balasubramanian, Davydova, and Lin, retain their exponentially long memory times under all sufficiently small perturbations, even those coupling arbitrarily many qubits at arbitrary distances.
Our results apply to two types of thermal dynamics: a class of volume-quasilocal Lindblad dynamics, and the exact non-commutative Gibbs sampler of Chen, Kastoryano, and Gilyén. In both cases, the stability bounds hold uniformly down to zero temperature, with all constants independent of the system size, temperature, and perturbation strength. At equilibrium, we further show that the perturbed Gibbs state remains locally indistinguishable from every thermally encoded state, and that its logical and syndrome degrees of freedom remain approximately decoupled. These results demonstrate the robustness of passive quantum information storage beyond exactly solvable Hamiltonians, and provide further evidence that self-correcting quantum memories constitute stable finite-temperature phases of quantum matter.
\end{abstract}

\clearpage
{\footnotesize
\tableofcontents
}

\section{Introduction}\label{sec:intro}

One of the key challenges in constructing a quantum computing device is to achieve error rates low enough to be able to run long computations. Achieving such error rates will likely require quantum error correction (QEC)~\cite{Shor1995,Steane1996,Calderbank1996,G97}, an active procedure that detects and removes errors that occur during the computation~\cite{Aharonov1999,Knill1998,Kit03}. Implementing quantum error correction is a formidable engineering challenge, requiring sophisticated control of the device~\cite{Google2024,Bravyi2024}. Moreover, error correction is needed not only during computation but also during storage, as quantum information inevitably degrades through interactions with its environment~\cite{Terhal2015}. This is in stark contrast to classical memories, which are typically so stable that essentially no error correction is needed.

This observation raises the question of whether there might exist a \emph{passive} quantum memory that protects quantum information for very long times without active error correction, even when connected to an environment at finite temperature~\cite{DKLP02,Kit03,Bacon2006,Brown2016}. For such a memory to work, thermal excitations must be unlikely to combine into a logical error over long times. It has long been understood that such a self-correcting quantum memory is realised by the four-dimensional toric code. Its excitations take the form of closed loops, whose energy grows with their length, and must reach a scale comparable to the linear size of the lattice before they can induce a logical error. Logical errors are thus suppressed by an energy barrier that grows with the lattice size $L$~\cite{DKLP02,Kit03,AHHH10}. In two dimensions, by contrast, the excitations of the toric code are pointlike and can be separated arbitrarily far without any additional energy cost. More generally, two-dimensional local stabiliser and commuting-projector Hamiltonians have energy barriers bounded independently of the system size and are not self-correcting~\cite{Alicki2009,BT09,LandonCardinal2013}, and similar obstructions hold for broad classes of three-dimensional codes~\cite{Yoshida2011,BH11}. The cubic code and welded codes evade these obstructions only partially, with energy barriers that grow logarithmically and polynomially with system size, respectively~\cite{Haah2011,BH11,BH13,Michnicki2014,SCCW26}. Similarly, while several recent geometrically local constructions achieve optimal energy barriers~\cite{lin24,WB24}, they exhibit only a partial form of self-correction, and mix in polynomial time~\cite{williamson25,Gu26,baspin25}. 

In a recent breakthrough, Balasubramanian, Davydova, and Lin (BDL) resolved the long-standing problem of constructing a self-correcting quantum memory in three spatial dimensions~\cite{BDL26}. Starting from a small surface code, their construction alternates between transformations that increase the energy cost of $X$- and $Z$-type errors, and uses a randomised geometric embedding at each iteration to preserve locality in three dimensions. Note that the aforementioned obstructions apply only to particular classes of memories, and do not rule out autonomous error correction away from thermal equilibrium. Indeed, D\"unnweber, Styliaris, and Trivedi recently constructed a two-dimensional autonomous quantum memory based on local dissipative dynamics~\cite{DST26}.

Beyond geometrically local systems, self-correction can also arise in quantum low-density parity-check (qLDPC) codes through the mechanism of linear confinement, whereby the energy cost of an error grows at least linearly with its minimum weight modulo stabilisers, up to some characteristic scale~\cite{HGL25,YL25,DKLOR25}. This property is realised, for example, by expander hypergraph-product codes~\cite{Leverrier2015,Tillich_2014}, as well as by families of asymptotically good qLDPC codes~\cite{Panteleev2022,BE21a,BE21b,LZ22,DHLV22,LH22}, with the latter simultaneously achieving extensive energy barriers and encoding extensively many logical qubits. The expanding geometries underlying these constructions give rise to an exotic phase of matter known as topological quantum spin glass order~\cite{PRBK24,YNL24}, and these systems exhibit a degree of topological protection that is inaccessible to stabiliser codes in any finite Euclidean dimension.

The results discussed above concern stability under coupling to a thermal bath, but otherwise assume that the Hamiltonian of the system $H_0$ is realised exactly. In a realistic physical device, the target Hamiltonian can be realised only approximately, so that the actual Hamiltonian is $H_0+V$ for some perturbation $V$~\cite{BHM10,Bravyi2011,MZ13}. Here, we ask whether passive quantum memories remain stable under weak, otherwise arbitrary quasilocal perturbations~\cite{Pastawski2010b,Chesi2010,LandonCardinal2015,RPBK26,GKZ24}, and moreover whether this stability holds uniformly at all sufficiently low temperatures, including $T=0$. Since the perturbation $V$ may be unknown, we seek to establish stability without having to adapt the decoder to the perturbed Hamiltonian.

\subsection{Main results}\label{sec:intro-results}

\begin{figure}
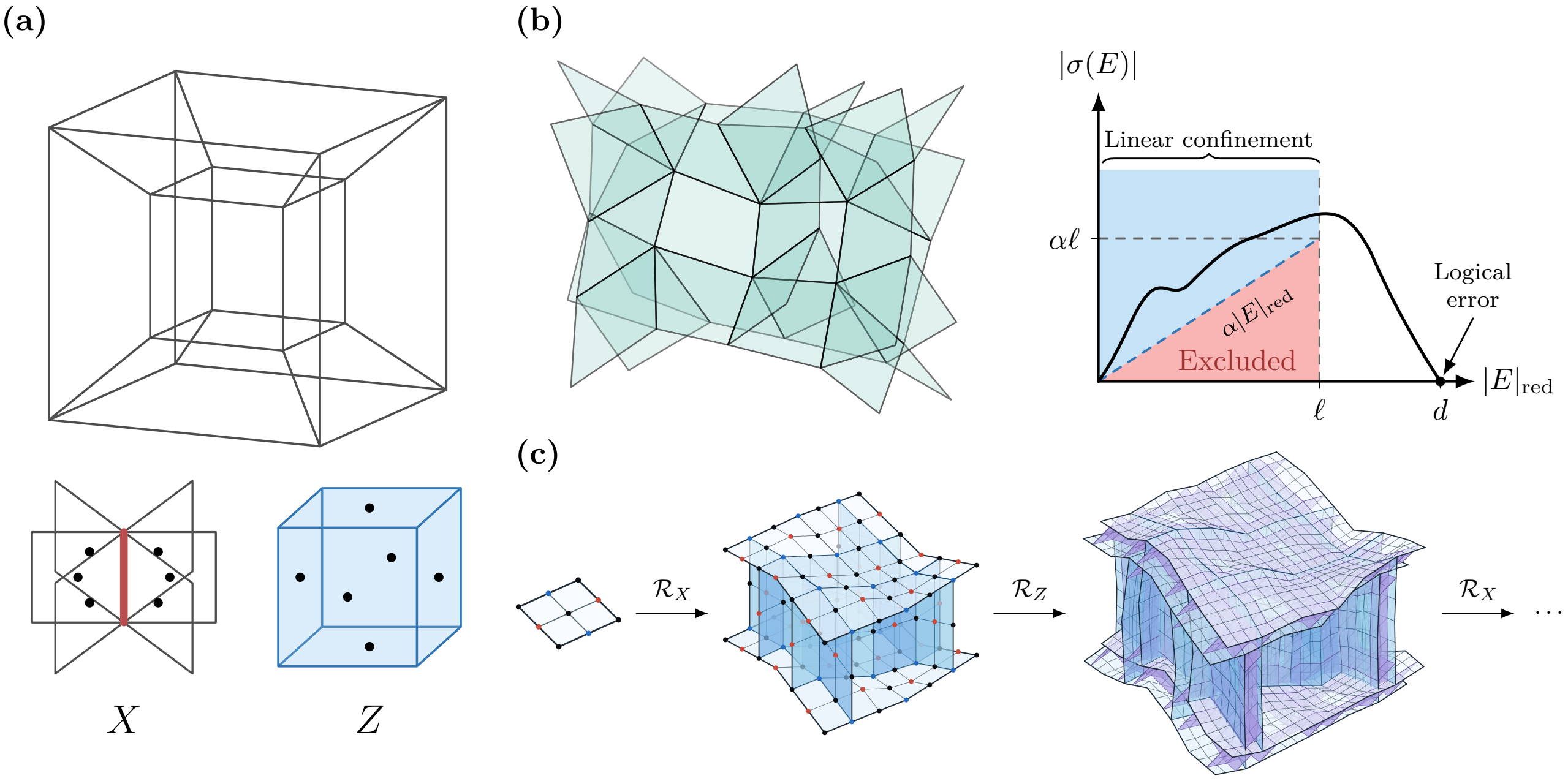

\centering
\figurefile{Figures/code-families.tikz}{Stability of self-correcting quantum memories under perturbations}
\caption{\textbf{Code families.} Our results apply to three different families of codes. \textbf{(a)} The four-dimensional toric code, whose qubits occupy plaquettes of the hypercubic lattice, and whose $X$- and $Z$-type checks are associated with edges and cubes, respectively. \textbf{(b)} qLDPC codes with linear confinement and linear check soundness, including constructions based on expanding square complexes. Linear confinement up to radius $\ell$ ensures that the energy cost of an error in the bare Hamiltonian grows at least linearly with its reduced weight $|E|_\red$ whenever $|E|_\red\leq\ell$. \textbf{(c)} A schematic illustration of the three-dimensional recursive memory of~\cite{BDL26}, obtained by alternately applying transformations $\mathcal{R}_X$ and $\mathcal{R}_Z$ to a seed code. At each iteration, the geometry is randomly perturbed to enable a geometrically local embedding of bounded density in three dimensions. The proof for the BDL code is not given here, and will be included in an updated version of the manuscript.}
\label{fig:families}
\end{figure}

Our main result is to show that two classes of self-correcting memories, namely the four-dimensional toric code and all qLDPC codes with linear confinement and linear check soundness, remain self-correcting under weak perturbations (see~\cref{fig:families}). Our results apply also to the three-dimensional self-correcting memory of~\cite{BDL26}, and we will include the proof in an updated version of this manuscript. The precise definitions of these code families are given in~\cref{sec:main}. 

\begin{figure}
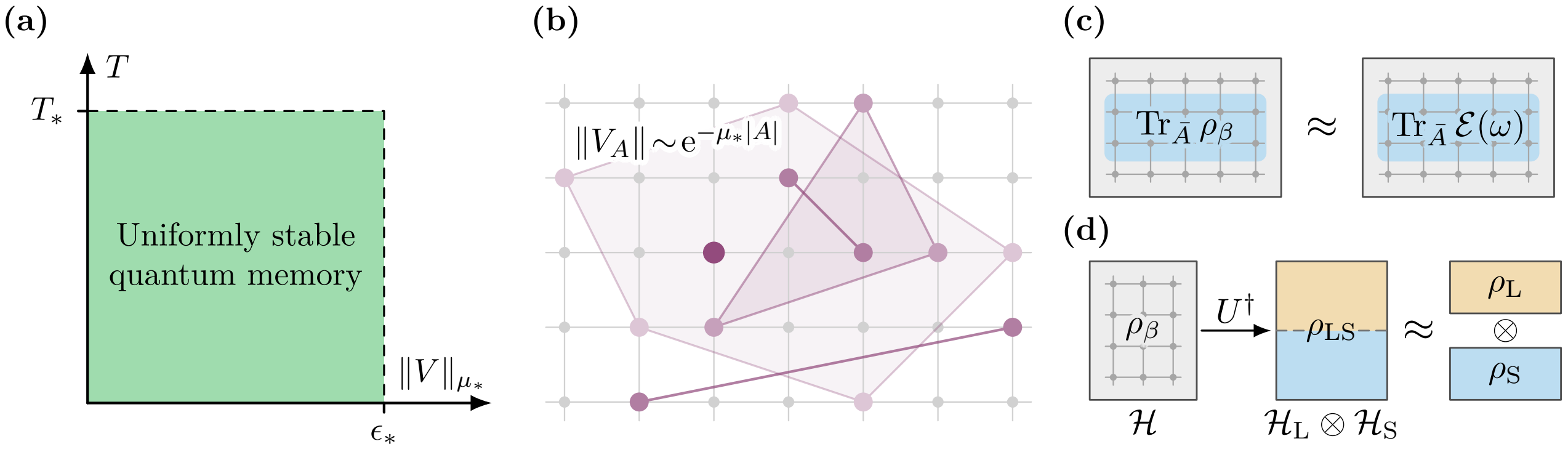

\centering
\figurefile{Figures/main-results-split.tikz}{Stability of self-correcting quantum memories under perturbations}
\caption{\textbf{Stability of self-correcting quantum memories under perturbations.} \textbf{(a)} We establish the dynamical stability of self-correcting memories with perturbed Hamiltonians $H=H_0+V$ under volume-quasilocal and CKG dynamics. The stability bounds hold uniformly throughout the shaded region, including at zero temperature, with $T_*=1/\beta_*$. \textbf{(b)} We allow arbitrary weak perturbations $V=\sum_A V_A$, whose terms may act on arbitrarily many, arbitrarily distant qubits, subject only to a bound on the exponentially weighted norm of~\cref{eq:norm}. \textbf{(c-d)} We also prove two results concerning the equilibrium structure of the codes. \textbf{(c)} Every thermally encoded logical state is locally indistinguishable from the Gibbs state, up to an error exponentially small in $R$, uniformly down to zero temperature. \textbf{(d)} In the basis defined by the decoder, the Gibbs state approximately factorises into its logical and syndrome marginals, with the same uniform error.}
\label{fig:main}
\end{figure}

\paragraph{Perturbations}\hspace{-.5em}\emph{(\cref{sec:perturbations})}\textbf{.}\hspace{.5em} We consider perturbations of the form $V=\sum_A V_A$, where each term $V_A$ acts on a set $A$ of qubits. The strength of $V$ is measured using a norm $\|V\|_\mu$ that controls the cumulative strength of the terms acting on any given qubit, weighted by $\ee^{\mu|A|}$. Thus, the terms of the perturbation may act on arbitrarily many qubits and couple arbitrarily distant qubits, provided their strengths decay sufficiently rapidly with the size of their support (see~\cref{fig:main}(b)).

\paragraph{Lindblad dynamics.} We model the coupling of the system to a thermal bath at inverse temperature $\beta$ by a Markovian master equation $\dot{\rho}=\cL(\rho)$~\cite{Lindblad1976,Gorini1976}, which has the Gibbs state $\rho_\beta\propto\ee^{-\beta(H_0+V)}$ as a stationary state. Importantly, for self-correction it is not only the stationary state of $\cL$ that matters, but also the locality of the processes it generates. Previous works on self-correcting stabiliser memories have typically considered Davies dynamics~\cite{Davies1974,AHHH10,CLBT10,BDL26}, for which local system--bath couplings give rise to local jump operators when the Hamiltonian consists of commuting terms. In the presence of a non-commuting perturbation, however, the jump operators can acquire support on the entire system, even when the system--bath couplings are strictly local. Identifying a physically motivated model of thermalisation that preserves a suitable notion of locality is therefore a subtle issue for non-commuting Hamiltonians, which was successfully addressed by Chen, Kastoryano, Gily\'en, and Brand\~ao~\cite{CKG23,CKBG25}.

Here, we consider two different classes of Lindblad dynamics:
\begin{enumerate}[label=(\roman*)]
    \item \emph{Volume-quasilocal dynamics (\cref{sec:volume-quasilocal}).}
    We first consider Lindblad generators whose terms may act on arbitrary sets of qubits, not necessarily connected or bounded, with strengths that decay exponentially in the number of qubits involved. We write $\Gamma_\lambda$ for the corresponding weighted strength of the generator with decay rate $\lambda>0$, which may be arbitrary; $\Gamma_\lambda=O(n)$ for local dynamics with bounded rates.
    
    \item \emph{CKG Gibbs sampler (\cref{sec:gibbs}).}  As a concrete example, we separately consider the quantum Gibbs sampler of Chen, Kastoryano, and Gily\'en (CKG)~\cite{CKG23}, whose locality properties do not in general suffice to invoke our result for volume-quasilocal dynamics. Our results apply to the Gaussian, Metropolis, and Glauber transition weights alike.
\end{enumerate}

\paragraph{Thermal encoding}\hspace{-.5em}\emph{(\cref{sec:memory-statement})}\textbf{.}\hspace{.5em} In order to establish that a system is a self-correcting memory, one must specify a means of encoding logical information that allows it to be reliably recovered after long periods of storage. We use the thermal encoding~\cite{AHHH10,CLBT10,BDL26}, which exploits the decomposition of the physical degrees of freedom into logical and syndrome registers defined by a choice of decoder. The thermal encoding channel $\cE$ replaces the logical marginal of the Gibbs state with the state $\omega$ to be stored, while retaining its syndrome marginal and removing any correlations between the two registers. This choice of encoding allows us to exploit the exact stationarity of the Gibbs state under the thermal dynamics to establish the approximate stationarity of the encoded states.

\begin{theorem}[Stable self-correcting memories; informal version of~\cref{thm:memory,thm:ckg}]\label{thm:intro}
Let $H_0$ be the stabiliser Hamiltonian of a code belonging to one of the following families, each characterised by a length scale $R$:
\begin{enumerate}[label=(\alph*)]
\item The four-dimensional toric code of linear size $L$, with $R=L=\Theta(n^{1/4})$.
\item qLDPC codes with linear confinement up to a radius $\ell$ and linear check soundness up to a scale $d_c$, where $\ell,d_c\geq C_R\log n$ for a constant $C_R$, with $R=\ell$.
\item The three-dimensional recursive codes of Balasubramanian, Davydova, and Lin~\cite{BDL26}, with $R=2^m=n^{\Theta(1)}$, where $m$ denotes the number of recursive iterations.
\end{enumerate}
There are positive constants $\mu_*,\beta_*,\epsilon_*,K$ and $a$, all independent of the system size $n$, the inverse temperature $\beta$, and the perturbation $V$, such that the following holds. Let $\cL$ generate dynamics that leave the Gibbs state $\rho_\beta$ of $H_0+V$ invariant. If $\|V\|_{\mu_*}\leq\epsilon_*$, then for all $\beta\in[\beta_*, \infty]$ and all $t\geq 0$, the thermal encoding channel $\cE$ satisfies
\begin{equation}\label{eq:intro-memory}
\frac{1}{2}\big\|\ee^{t\cL}\circ\cE-\cE\big\|_\diamond\leq \begin{cases}
Kt\,\Gamma_\lambda\,\ee^{-c_\lambda R} & \text{for volume-quasilocal dynamics},\\
Kt\,\ee^{-aR} & \text{for CKG dynamics},
\end{cases}
\end{equation}
where $\lambda>0$ is arbitrary, $\Gamma_\lambda$ is the corresponding generator strength, and $c_\lambda>0$ is a constant independent of $n$, $\beta$, and $V$. In particular, every logical state can be recovered with error at most $1/10$ for all times up to a memory time satisfying
\begin{equation*}
t_{\mathrm{mem}}\geq \begin{cases}
\displaystyle\frac{1}{10K\Gamma_\lambda}\ee^{c_\lambda R} & \text{for volume-quasilocal dynamics},\\[4pt]
\displaystyle\frac{1}{10K}\ee^{aR} & \text{for CKG dynamics}.
\end{cases}
\end{equation*}
\end{theorem}

We emphasise two important features of~\cref{thm:intro}. First, the decoder depends only on the bare Hamiltonian $H_0$, and hence requires no knowledge of the perturbation $V$. Secondly, in contrast to recent results on the perturbative stability of classical self-correcting memories, the critical values $\mu_*$, $\epsilon_*$, and $\beta_*$, along with the memory exponents $c_\lambda R$ and $a R$, are all independent of the temperature and perturbation strength~\cite{T26,BDLT26}. Of these parameters, only the length scale $R$ depends on the system size. Furthermore, our stability bounds hold uniformly throughout the low-temperature regime $\beta\in[\beta_*,\infty]$, including at zero temperature.

To prove~\cref{thm:intro}, we develop what we call the \emph{logical swap framework}, which generalises the approach of Chesi, Loss, Bravyi, and Terhal~\cite{CLBT10} (see also~\cite{AHHH10}) to stationary states that need not commute with the stabiliser checks of $H_0$, and Lindblad generators whose terms may have large support (\cref{sec:memory,sec:ckg}). Besides accommodating this more general setting, this formalism yields memory bounds in diamond norm, thereby accounting for the possible entanglement of the logical state with an external reference system. This framework does not rely on the specific choice of code or thermalising dynamics, and may be of independent interest in the study of self-correcting quantum memories.

\begin{figure}
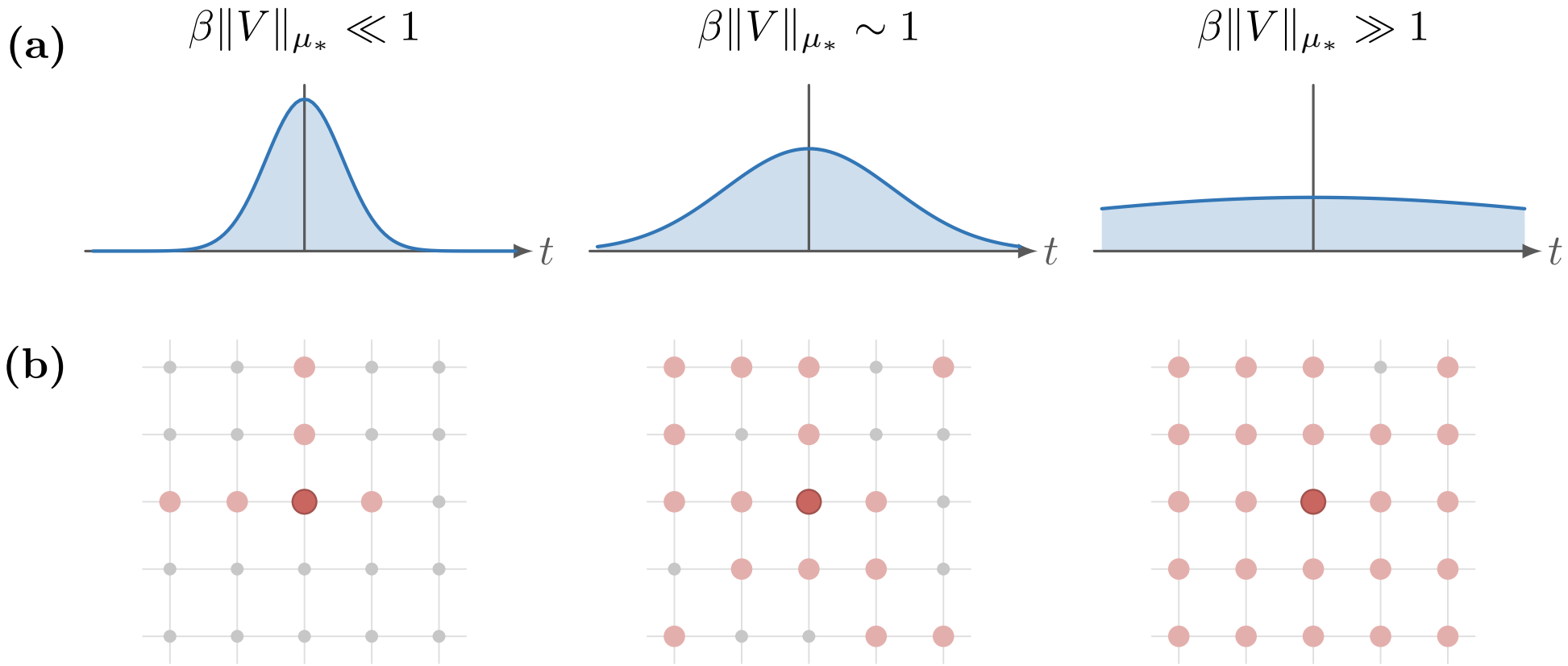

\centering
\figurefile{Figures/fig-ckg-spreading.tikz}{Temperature-dependent operator spreading in the CKG sampler}
\caption{\textbf{CKG operator spreading.} \textbf{(a)} The Gaussian time window $f_\beta(t)$ entering the CKG jump operators broadens as the temperature decreases. \textbf{(b)} Schematic illustration of the resulting operator spreading. For $\beta\|V\|_{\mu_*}\ll 1$, the evolution of a single-qubit coupling is well approximated by that under the commuting Hamiltonian $H_0$, which spreads the coupling only to qubits sharing a check with it. At lower temperatures, the perturbation can induce further spreading, and the jump operators may eventually extend over the entire system.}
\label{fig:CKG}
\end{figure}

A particularly subtle aspect of the CKG result concerns operator spreading in systems without geometric locality. Since the jump operators associated with a local coupling $O$ are constructed from weighted integrals of $O(t)$ over a characteristic time scale $t\sim\beta$ (see~\cref{fig:CKG}), their locality properties are closely tied to the spreading of operators under the Hamiltonian dynamics. On Euclidean lattices, this spreading can be controlled using Lieb--Robinson bounds, whereas on expander graphs the effective support of $O(t)$ can grow very rapidly with time~\cite{BGL19,CL21,MYLZ25}. Obtaining useful locality estimates for the generator is therefore a delicate issue, especially at low temperatures~\cite{BC26,Ber26}. Our proof circumvents this difficulty by showing that the spreading of $O(t)$ need not compromise the stability of the decoded logical information: even when $O(t)$ has extensive support, its commutator with a logical observable remains small in a thermally weighted norm~\cite{AHHH10,Huang26}.

In addition to the dynamical statement of~\cref{thm:intro}, we also prove two complementary results concerning the equilibrium structure of the perturbed systems; these hold under the hypotheses of~\cref{thm:intro}. First, we show that every thermally encoded logical state $\cE(\omega)$ is locally indistinguishable from the Gibbs state $\rho_\beta$, up to a correction that is exponentially small in the length scale $R$ (\cref{prop:indistinguishable} and~\cref{fig:main}(c)). Secondly, in the logical and syndrome coordinates defined by the decoder, the Gibbs state approximately factorises into the tensor product of its logical and syndrome marginals, again with an error exponentially small in $R$ (\cref{prop:thermal-decoupling} and~\cref{fig:main}(d)). Both results hold uniformly down to zero temperature. Moreover, the logical marginal of the Gibbs state is itself approximately maximally mixed, provided the temperature exceeds an exponentially small energy scale set by the perturbation. Thus, several characteristic properties of the unperturbed Hamiltonians survive the introduction of non-commuting perturbations, providing further evidence for the stability of the underlying phases of matter.

\subsection{Outline and proof strategy}\label{sec:strategy}

\begin{figure}
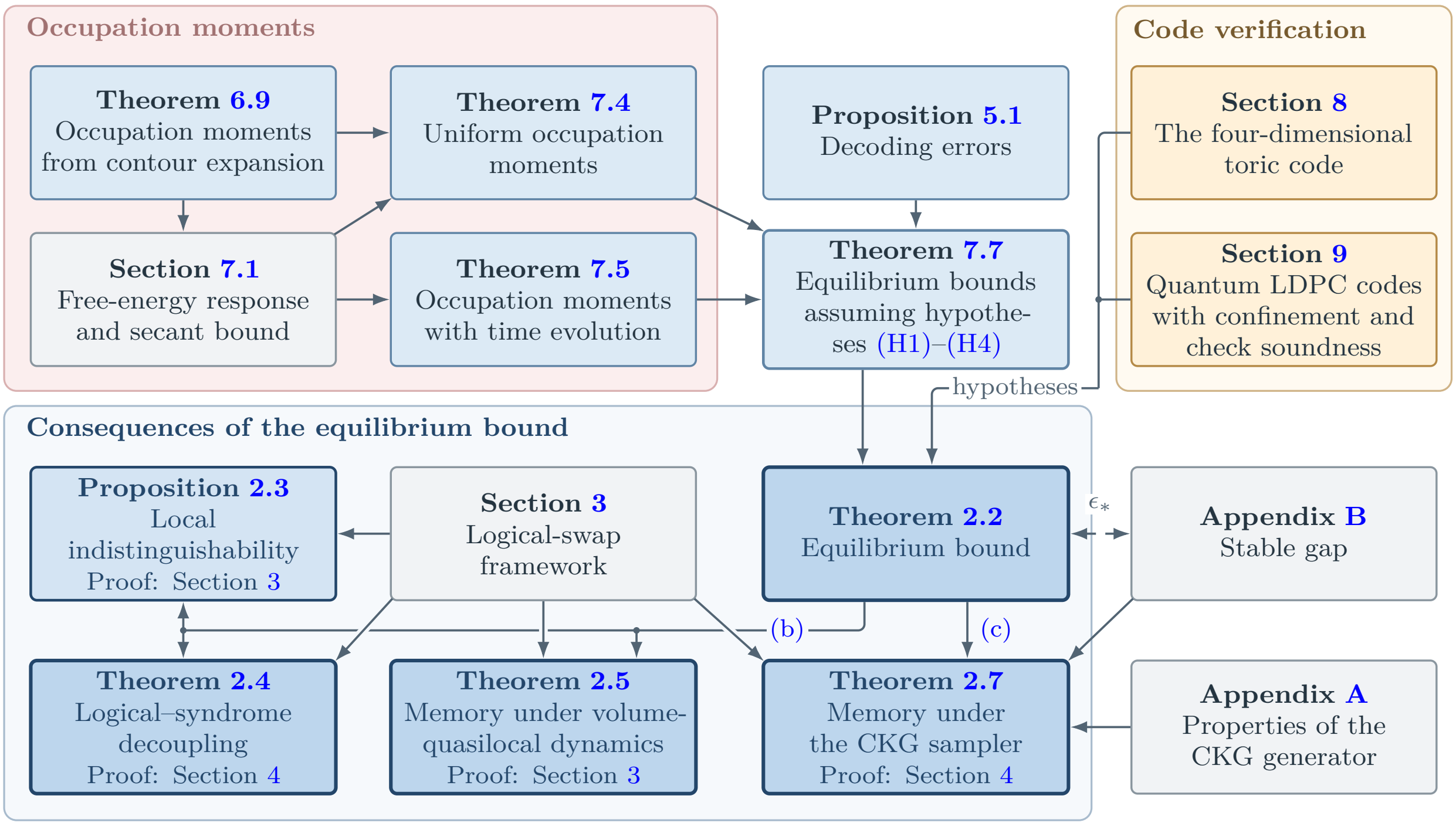

\centering
\figurefile{Figures/proof_structure.tikz}{Structure of the paper}
\caption{\textbf{Outline.} Structure of the paper and logical dependencies between the main results.}\label{fig:outline}
\end{figure}

We now give an outline of this paper, and describe the techniques and ideas underlying the proofs. The logical dependencies between our results are summarised in \cref{fig:outline}. 

We begin in~\cref{sec:setting} by introducing the setting and formally stating our main results, which all derive from a central technical statement, \cref{thm:main}. The physical mechanism underlying self-correction in the codes we consider is that local thermal fluctuations can corrupt the stored logical quantum information only in the presence of sufficiently large clusters of violated checks. We formalise this observation by distinguishing `unstable' syndromes, for which local errors can induce logical errors, from those for which such errors affect only the syndrome degrees of freedom. \cref{thm:main} states that, at low temperatures, such syndromes carry exponentially little weight in the Gibbs state, and hence also in thermally encoded logical states. This suppression provides the basis for our dynamical stability results: since the quasilocal jump operators can act non-trivially on the logical degrees of freedom only through unstable syndrome sectors, these syndromes act as a bottleneck to the introduction of logical errors. Hence local fluctuations predominantly affect the syndrome degrees of freedom without appreciably disturbing the encoded quantum information.

In~\cref{sec:memory}, we translate this equilibrium property into a dynamical stability result by exploiting the exact stationarity of the Gibbs state to establish the approximate stationarity of thermally encoded states. We achieve this by expressing the thermal encoding in terms of a logical swap operator, which exchanges the logical register of the Gibbs state with an auxiliary register containing the state to be encoded. The terms of the Lindblad generator fail to commute with the swap only insofar as they act on unstable syndrome sectors. By controlling this failure in a suitable thermal norm using the equilibrium bound of~\cref{thm:main}, we obtain the memory bound for volume-quasilocal dynamics. The result on the stability of local indistinguishability follows by using this same framework to control the logical action of an operator supported on a region $A$.

The principal difficulty in extending this argument to the CKG Gibbs sampler (\cref{sec:ckg}) is that its jump operators are constructed from time-evolved local coupling operators $O(t)$, which may spread throughout the system. Crucially, we do not need to control this operator spreading; instead, part (c) of~\cref{thm:main} allows us to show that unstable syndromes remain exponentially suppressed following a local excitation of the Gibbs state and subsequent time evolution. This estimate, together with the logical swap framework, provides a memory bound for inverse temperatures up to an exponential scale in the system size. To extend this bound uniformly down to zero temperature, we use the spectral stability theorem of~\cite{YL25} to show that thermally encoded states are predominantly supported on the low-energy band, within which the local coupling operators act approximately as scalars, and use detailed balance to bound the rate of transitions out of this band. Finally, we establish the thermal decoupling of the logical and syndrome degrees of freedom of the Gibbs state by exploiting the approximate independence of these components within the low-energy band, and using the logical swap framework to control the remaining contribution to the Gibbs state.

In the next part of the paper, \cref{sec:witness,sec:contour,sec:zeroT}, we prove~\cref{thm:main} for any code satisfying a set of hypotheses~\crefrange{H1}{H4}. We first relate the behaviour of the decoder to the distribution of violated checks by identifying a set of `bad' syndromes. These include all syndromes unstable to single-qubit errors, and are distinguished by the presence of a large connected region with a high density of violated checks. Since the bounded degree of the Tanner graph ensures that the number of such regions grows at most exponentially with their size, it suffices to establish sufficiently strong bounds on the probability of finding many violated checks within any fixed region. This reduces the problem of bounding the total weight of the unstable syndromes to controlling the exponential moments $\Tr\big(\ee^{uN_K}\rho\big)$ of the number of violated checks in an arbitrary set $K$ (\cref{sec:witness}).

We establish these moment bounds in~\cref{sec:contour} through a Dyson expansion of the Gibbs operator in the perturbation. To control the temperature dependence of the resulting bound, we discretise imaginary time, thereby obtaining an expansion in terms of connected space-time contours. The contour expansion is controlled by a Peierls argument, which balances the configurational entropy of the contours on the space-time lattice against the energetic cost of maintaining violated checks and the suppression of events by the smallness of the perturbation. Unlike in a classical contour expansion, the non-commutativity of the perturbation induces additional interactions between contours. Nevertheless, in the weak-perturbation, low-temperature regime, the gas is sufficiently dilute that these interactions are rare, allowing these quantum effects to be controlled systematically through a cluster expansion. This argument holds up to polynomially large inverse temperatures, beyond which the extent of the imaginary-time direction makes the proliferation of contours increasingly difficult to control. 

The proof of the equilibrium bound for all $\beta\in[\beta_*,\infty]$ is completed in~\cref{sec:zeroT}, where we extend the occupation moment bound beyond the range $\beta\leq n^2$ accessible to the contour expansion by relating it to the free-energy response of the system to a weakening of selected checks. The same argument provides the basis for controlling the occupation moments following a local excitation of the Gibbs state and subsequent time evolution. Finally, in~\cref{sec:toric,sec:ldpc}, we verify that the hypotheses~\crefrange{H1}{H4} hold for the four-dimensional toric code and the linearly confined qLDPC codes, respectively. Although the geometry of the excitations differs substantially between these code families, in both cases a diverging local energy barrier suppresses the thermal fluctuations capable of corrupting the encoded information.

Two appendices provide the proofs of auxiliary results used in the main text. \cref{app:ckg} establishes several useful properties of the CKG generator that we use in~\cref{sec:ckg}. In particular, we show that the diamond norm of the generator associated with a single-qubit coupling is bounded by a constant independent of the system size and temperature. Finally, in~\cref{app:gap} we adapt the spectral stability theorem of~\cite{YL25} to our setting by relating the strong support norm to the weighted norm introduced in~\cref{sec:perturbations}, and establish its applicability to the toric code, and the linearly confined qLDPC codes.

\subsection{Relation to previous work}\label{sec:previous}

\paragraph{Quantum self-correction and finite-temperature order.}
The study of the thermal stability of the four-dimensional toric code~\cite{AHHH10} led to the development of general criteria for establishing self-correction in terms of the suppression of unstable syndromes~\cite{CLBT10,BCHM13}, as well as connections between passive quantum error correction, single-shot error correction, and confinement~\cite{Bom15,QVRC21,YL25}. More recently, it was shown that equilibration within individual logical sectors of the four-dimensional toric code can be rapid despite the slow global mixing inherent to self-correction~\cite{BGL25}.

The study of expander-based qLDPC codes has further challenged conventional notions of finite-temperature order. Remarkably, certain such codes exhibit self-correction without undergoing a thermodynamic phase transition at nonzero temperature~\cite{HGL25}. The particularly strong form of entanglement displayed by these systems is further reflected in the finite-temperature no low-energy trivial states (NLTS) property of asymptotically good qLDPC codes~\cite{Eldar20,Chen_2024,Anshu_2023}. 

The broader question of how to characterise the finite-temperature phases realised by quantum error-correcting codes has been addressed through circuit-based approaches, beginning with the work of Hastings~\cite{Has11} and more recently in~\cite{MKS26,CGK26}.

\paragraph{Robustness at zero temperature.}
The stability of topologically ordered phases at zero temperature was established by Bravyi, Hastings, and Michalakis, who proved that the spectral gap of topologically ordered Hamiltonians is stable under weak local perturbations~\cite{BHM10,Bravyi2011,MZ13}. More recently, analogous stability results have been obtained for families of qLDPC codes without geometric locality~\cite{YL25,DKLOR25}. A complementary approach was pursued in~\cite{LOK25}, where the existence of error-correction thresholds for CSS codes was used to establish ordering in associated classical statistical mechanical models, providing evidence for the perturbative stability of the corresponding quantum Hamiltonians.

\paragraph{Robustness at finite temperature.}
For classical memories, robustness against weak perturbations has recently been proved for three-dimensional $\mathbb{Z}_2$ gauge theory~\cite{T26,SPKL26} and for a two-dimensional spin model~\cite{BDLT26}. Related results have established the stability of finite-temperature order in classical $\mathbb{Z}_2$ lattice gauge models in general spatial dimensions~\cite{SCW26,XCW26}.

Quantum generalisations of the classical bottleneck theorem were developed in~\cite{GKZ24,RPBK26} and used to establish slow mixing of Gibbs samplers at low temperatures. For Hamiltonians with extensive energy barriers, slow mixing was shown to persist under weak local perturbations in~\cite{RPBK26}, and extended to quasilocal perturbations in~\cite{YW25}. However, these results establish a lower bound on mixing times, rather than on the lifetime of stored coherent quantum information. Moreover, the perturbation thresholds established in these works vanish as $\beta\to\infty$, whereas ours is independent of temperature.

\paragraph{Cluster expansions.} Cluster expansions were employed by Neto\v{c}n\'{y} and Redig~\cite{Neto_n__2004} to control the exponential moments of observables in high-temperature Gibbs states. Our expansion instead builds on the discretised imaginary-time contour expansions developed by Borgs, Koteck\'y, and Ueltschi~\cite{BKU96} and Datta, Fern\'andez, and Fr\"ohlich~\cite{DFF96} for quantum perturbations of classical spin systems. These techniques, which have their origins in classical Pirogov--Sinai theory~\cite{PS75} and its early extensions to quantum systems~\cite{Pir78}, form part of a long tradition of using contour expansions to establish the existence and stability of ordered phases at nonzero temperatures~\cite{Gin69,Ken85,Bor88}.

\subsection{Independent concurrent work}\label{sec:concurrent}

While this manuscript was in preparation, five independent works on closely related questions appeared~\cite{Hay26,LMF26,YLKR26,DLV26,Luc26}. We briefly discuss their relation to the present work.

\begin{itemize}[after=\medskip]
    \item Hayden~\cite{Hay26} studies a variant of the three-dimensional code of~\cite{BDL26}, establishing self-correction at positive temperatures for the unperturbed Hamiltonian, and perturbative stability at zero temperature. The stability of the memory in the simultaneous presence of thermal fluctuations and Hamiltonian perturbations is deferred to an announced companion paper.
    \item Liu, Ma, and Fang~\cite{LMF26} establish the stability of the four- and higher-dimensional toric codes under weak finite-range perturbations, obtaining exponentially long memory times for quasilocal dynamics preserving the Gibbs state. Their results apply in particular to the CKG sampler~\cite{CKG23}, although both the exponent and the prefactor in the memory-time bound depend on the temperature, meaning this bound is not uniform down to zero temperature.
    \item Yin, Li, Khemani, and Rakovszky~\cite{YLKR26} develop a cluster expansion for perturbed stabiliser Hamiltonians, establishing several manifestations of finite-temperature phase stability, including the analyticity of the free energy, the stability of Hilbert-space bottlenecks, and, under additional locality assumptions, the equivalence of thermal phases. Their equilibrium estimates are closely related to our occupation moment bounds and imply the stability of passive memories under discrete-time quantum dynamics with strictly local Kraus operators, for inverse temperatures at most polynomial in the system size. Their work applies in particular to the four-dimensional toric code and certain four-fold hypergraph products of classical LDPC codes.
    \item De~Roeck, Lucas, and Vandenbosch~\cite{DLV26} establish the stability of thermal topological order for codes satisfying suitable soundness and metacheck conditions, including the four-dimensional toric code. In particular, they show that dressed logical operators remain approximately conserved under the unitary evolution generated by the perturbed Hamiltonian, and establish lower bounds on the circuit depth required to prepare its Gibbs state. Their dynamical result thus concerns the protection of quantum information in closed systems, complementing our results for systems coupled to a thermal bath.
    \item Lucas~\cite{Luc26} obtains an analogous conservation law under unitary dynamics for linearly confined qLDPC codes subject to weak few-body perturbations. His result applies to typical low-energy states within individual energy wells, and does not require check soundness.
\end{itemize}

While several of these works establish equilibrium properties closely related to those underlying our memory bounds, our estimates additionally control Gibbs states following a local excitation and subsequent Hamiltonian evolution. This enables us to establish exponentially long memory times for a range of code families under the CKG sampler uniformly down to zero temperature, without relying on the locality properties of its generator. Moreover, our framework accommodates perturbations with arbitrarily large and disconnected supports and applies to linearly confined qLDPC codes, including families encoding extensively many logical qubits. We furthermore establish the uniform stability of local indistinguishability and of the approximate decoupling of the logical and syndrome degrees of freedom in the Gibbs state.

\section{Setting and main results}\label{sec:setting}

\subsection{Stabiliser codes and Hamiltonians}\label{sec:stabiliser}

Let $\cH=(\mathbb{C}^2)^{\otimes n}$ be the Hilbert space of $n$ physical qubits. A QEC code of length $n$ encoding $k$ logical qubits is a subspace $\cC = \Im \mathsf{V}\leq\cH$ defined by an isometry $\mathsf{V}:\HL\to\cH$, where $\HL = (\mathbb{C}^2)^{\otimes k}$ is the logical space. A logical state $\ket{\psi}\in\HL$ is encoded into the code space $\cC$ as the state $\psiL \coloneqq \mathsf{V}\ket{\psi}$. Given a unitary operator $O$ on $\HL$, we say that a unitary $\overbar{O}$ on $\cH$ is a physical representative of the logical operator $O$ if $\overbar{O}\mathsf{V}=\mathsf{V}O$. The choice of $\overbar{O}$ is not unique, as for any unitary operator $S$ satisfying $S\mathsf{V}=\mathsf{V}$, known as a stabiliser of the code, the product $\overbar{O}S$ is another physical representative of $O$.

In the stabiliser formalism~\cite{G97}, a Pauli stabiliser code on $n$ qubits can be defined through a list of pairwise commuting Pauli operators $S_1,\dots, S_M$, known as checks, that generate a stabiliser group $\cS$ with $-I\notin\cS$. This list may be redundant, meaning that a product of several checks may equal the identity. The code space $\cC$ is defined as the common $+1$ eigenspace of the checks, or equivalently as the subspace stabilised by all elements of $\cS$. $\cC$ is called a CSS code if its stabiliser group admits a generating set in which each check is composed of either purely $X$- or purely $Z$-type operators. For a code of dimension $\dim\cC=2^k$, the stabiliser group has $n-k$ independent generators. A logical Pauli operator of $\cC$ is an element of $\mathcal{N}(\cS)\setminus \cS$, the set of Paulis that commute with but do not lie in $\cS$, where $\mathcal{N}$ denotes the normaliser within the Pauli group. We use $|E|$ to denote the weight of a Pauli operator $E$. The minimum distance $d$ of the code is the minimum weight of a non-trivial logical Pauli.

The \emph{syndrome} of a Pauli operator $E$ is the vector $\sigma(E)\in\F_2^{M}$ whose $a$-th entry is $1$ if $E$ anticommutes with $S_a$, and $0$ otherwise. The syndrome $\sigma(E)$ corresponds to the outcome obtained from measuring the checks on the state $E\ket{\psi}$, where $\ket{\psi}\in\cC$. Syndromes add as binary vectors, $\sigma(EE')=\sigma(E)+\sigma(E')$, and $|s|$ denotes the number of nonzero entries of $s$, that is, the number of violated checks. For a string $s\in\F_2^M$, we define the projector
\begin{equation}\label{eq:Ps}
    P_s=\prod_{a=1}^M \frac{I+(-1)^{s_a}S_a}{2},
\end{equation}
which projects onto the common eigenspace in which each check $S_a$ takes the value $(-1)^{s_a}$. In particular, $P_0$ is the projector onto $\cC$. We call $s$ \emph{valid} if $P_s\neq 0$, or equivalently, if $s=\sigma(E)$ for some Pauli operator $E$. For any such $E$, we have $P_s = EP_0E^\dagger$ (see~\cref{lem:valid}). The valid syndromes form a linear subspace $\cV\subseteq\F_2^M$, and we have $\sum_{s\in\cV} P_s = I$. We write $\HS$ for the syndrome Hilbert space with orthonormal basis $\{\ket{s}\,|\,s\in\cV\}$, which has dimension $\dim\HS = 2^{n-k}$. Since $\HL\otimes\HS\cong (\mathbb{C}^2)^{\otimes n}$, the logical and syndrome spaces are together isomorphic to the physical space $\cH$; however, this identification is not canonical.

We assume throughout that each check acts on at most $w$ qubits and each qubit is acted on by at most $w$ checks, where $w\ge 2$ is fixed and independent of $n$ for each code family. Families of codes with this property are known as quantum low-density parity-check (qLDPC) codes. The \emph{Tanner graph} $\gT$ of a code is the graph with vertices given by the qubits and the checks, in which a check is joined to the qubits upon which it acts. The qLDPC property ensures that every vertex of $\gT$ has degree at most $w$. In addition to the Tanner graph $\gT$, we introduce two graphs with vertex sets given by the qubits and checks, respectively. In the \emph{qubit graph} $\gQ$, two distinct qubits are adjacent if some check acts on both of them, and in the \emph{check graph} $\gC$, two distinct checks are adjacent if they act on a common qubit. Equivalently, two qubits in $\gQ$, or two checks in $\gC$, are adjacent if their distance in the Tanner graph $\gT$ is two. Both graphs have maximal degree at most $w(w-1)$.

We often identify a syndrome $s$ with the set of checks that it violates. For a set $K\subseteq [M]$ of checks, we write $N_K(s)\coloneqq |s\cap K|$ for the number of checks of $K$ that are violated in $s$. This is lifted to an operator on the Hilbert space by defining
\begin{equation}\label{eq:NU}
    N_K \coloneqq \sum_{s\in\cV} N_K(s) P_s = \sum_{a\in K}\frac{I-S_a}{2},
\end{equation}
which acts as multiplication by $N_K(s)$ on the range of $P_s$.

We define $\CS\coloneqq\{z S\,|\,S\in\cS, z\in\mathsf{U}(1)\}$ to be the stabiliser group with phases adjoined; a Pauli operator lies in $\CS$ if and only if it acts on $\cC$ as a multiple of the identity. For a Pauli operator $E$, we write $\CS E=\{SE\,|\,S\in\CS\}$ for the set of Pauli operators that are \emph{stabiliser-equivalent} to $E$.  Since $\CS$ contains all phases, $\CS E$ does not depend on the phase of $E$, and since Pauli operators commute up to a phase, $SE\,S'E'\in\CS EE'$ for all $S,S'\in\CS$. All elements of $\CS E$ have the same syndrome $\sigma(E)$.

\paragraph{Code Hamiltonians.} Each code naturally corresponds to a Hamiltonian $H_0$, given by 
\begin{equation}\label{eq:H}
    H_0=\sum_{a=1}^M (I-S_a).
\end{equation}
On the range of $P_s$, the operator $H_0$ equals $2|s|$, so its ground space is $\cC$, with energy zero. A Pauli error $E$ acting on a state $\ket{\psi}\in\cC$ generates an excitation of the Hamiltonian with energy $2|\sigma(E)|$. Here, our focus is on Hamiltonians of the form $H=H_0+V$, resulting from the addition of a small perturbation $V$ to the bare Hamiltonian~\cref{eq:H}; the range of allowed perturbations is discussed in~\cref{sec:perturbations}. The Gibbs state of $H$ at inverse temperature $\beta=1/T$ is $\rho_\beta=\ee^{-\beta H}/\Tr\ee^{-\beta H}$, and $\rho_\infty=\lim_{\beta\to\infty} \rho_\beta$ is the normalised projector onto the ground space of $H$ (we suppress the dependence of $\rho_\beta$ on $V$ in this notation).

\subsection{Decoders and unstable syndromes}\label{sec:decoders}

Given an encoded logical state $\psiL\in\cC$, the effect of a Pauli error $E$ is to produce the state $E\psiL$, and by measuring the checks of the code, one obtains the valid syndrome $s=\sigma(E)$. A \emph{decoder} is a rule that assigns to every valid syndrome $s$ a Pauli operator $C(s)$ with $\sigma(C(s))=s$ and $C(0)=I$. Acting with $C(s)$ on the corrupted state recovers the original state $\psiL$ (up to a phase) for every $\psiL\in\cC$ precisely when $C(s)^\dagger E\in\CS$. Equivalently, a decoder fails when it incorrectly diagnoses the logical class of the Pauli error $E$. Every code admits many different choices of decoder.

For each valid syndrome $s$, the correction operator $C(s)$ defines a unitary isomorphism between the code space $\cC$ and the syndrome sector $\Im P_s$. Hence, for a Pauli stabiliser code with encoding isometry $\mathsf{V}:\HL\to\cH$, a decoder provides an extension of $\mathsf{V}$ to a unitary $U:\HL\otimes\HS\to\cH$, defined by
\begin{equation}\label{eq:decoder-coordinates}
U(\ket{\psi}\otimes\ket{s}) \coloneqq C(s)\,\mathsf{V}\ket{\psi} = C(s)\psiL.
\end{equation}
The decoder thus fixes a tensor-product decomposition of the physical Hilbert space into logical and syndrome degrees of freedom, which we refer to as the \emph{decoder coordinates} of $\cH$. Relative to this decomposition, the states $\psiL\in\cC$ and $C(s)\psiL$ differ only in their syndrome degrees of freedom and encode the same logical information for every valid syndrome $s$. 

As discussed above, the physical representative $\overbar{O}$ of a logical operator $O$ is not uniquely determined by the encoding isometry $\mathsf{V}$. For a fixed choice of decoder $C(s)$, however, the unitary $U$ provides a unique physical representative that acts trivially on the syndrome degrees of freedom, namely
\begin{equation}\label{eq:embedded-op}
    \EO\coloneqq U(O\otimes I_{\mathrm{S}}) U^\dagger = \sum_{s\in\cV}C(s) \overbar{O} C(s)^\dagger P_s.
\end{equation}
The operator $\EO$, which is independent of the choice of $\overbar{O}$, is called a \emph{dressed logical operator} in~\cite{AHHH10,BCHM13,BDL26}, and an \emph{error-corrected logical operator} in~\cite{CLBT10}, the latter terminology chosen to avoid confusion with dressed operators in subsystem codes.

In a self-correcting memory, we seek a decomposition of the Hilbert space with respect to which thermal fluctuations predominantly affect the syndrome degrees of freedom while leaving the logical information unchanged. Equivalently, we seek a decoder whose associated dressed logical observables have expectation values that remain approximately constant over long times. To see how a Pauli error $E$ affects these two registers, we express it in decoder coordinates:
\begin{equation}\label{eq:L-error}
    U^\dagger E U = \sum_{s\in\cV} L_E(s)\otimes\ketbra{s+\sigma(E)}{s},
\end{equation}
where
\begin{equation}\label{eq:induced-error}
    L_E(s) \coloneqq \mathsf{V}^\dagger C(s+\sigma(E))^\dagger E C(s)\mathsf{V}
\end{equation}
is the induced logical Pauli operator associated with the restriction of $E$ to syndrome sector $s$. Thus, while $E$ shifts every syndrome by the same amount $\sigma(E)$, its action on the logical degrees of freedom can depend on both the initial syndrome and the choice of decoder. The error $E$ preserves the logical information of every state in the syndrome sector $s$ precisely when $L_E(s)$ is proportional to the identity, or equivalently when
\begin{equation}\label{eq:good}
    C(s+\sigma(E))^\dagger E C(s)\in\CS.
\end{equation}
Conversely, if this condition is violated then $E$ corrupts the information stored in sector $s$. 

\begin{definition}[Unstable syndromes]\label{def:unstable}
    For a decoder $C$, a valid syndrome $s$ is \emph{unstable} to the Pauli error $E$ if
    \begin{equation}\label{eq:PiX}
        C(s+\sigma(E))^\dagger E\,C(s)\notin\CS.
    \end{equation}
    A syndrome is unstable in a region $A$ of qubits if it is unstable to some Pauli error supported in $A$; otherwise it is stable in $A$. Similarly, a syndrome is $j$-unstable if it is unstable to some Pauli error of weight at most $j$. We denote the set of all $j$-unstable syndromes by $\mathcal{F}_j$.
\end{definition}

Following this definition, we introduce the corresponding projectors
\begin{equation}\label{eq:PiXdef}
    \Pi_A \coloneqq \sum_{s\text{ unstable in }A} P_s,\qquad\Pi_{\leq j} \coloneqq \sum_{s\in\mathcal{F}_j} P_s,
\end{equation}
with the convention that $P$ denotes projectors onto individual syndrome sectors, while $\Pi$ denotes projectors onto sets of syndrome sectors. Clearly $\Pi_A\leq\Pi_{\leq|A|}$ for every set $A$ of qubits, and $\Pi_{\leq 0}=0$. The quantities $\Tr(\Pi_A\rho)$ and $\Tr(\Pi_{\leq j}\rho)$ measure the weight of a state $\rho$ in the syndrome sectors in which the logical information is susceptible to errors supported in $A$, and errors of weight at most $j$, respectively. We note that the $1$-unstable syndromes from our definition are the unstable syndromes of~\cite{BDL26}.

\paragraph{Bad syndromes.} Whether a syndrome is unstable depends on the decoder in a complicated way. To avoid this complication, we introduce a larger and simpler set $\mathcal{B}\subseteq\cV$ of valid syndromes, called \emph{bad}; the remaining valid syndromes are called \emph{good}. The projector onto the space of bad syndromes is denoted
\begin{equation}
    \pbad \coloneqq \sum_{s\in\mathcal{B}} P_s.
\end{equation}
For each code family, we define the bad syndromes through an explicit condition on the violated checks, and construct a decoder for which every good syndrome is stable to single-qubit errors (property~\cref{H2} in~\cref{sec:witness}). Thus every $1$-unstable syndrome is bad, while a bad syndrome need not be unstable. In the terminology of~\cite{BCHM13}, this is the condition that no good syndrome be critical.

\subsection{Perturbations}\label{sec:perturbations}
We allow perturbations of the form $V=\sum_{A\subseteq[n]} V_A$, where each $V_A$ is a Hermitian operator supported on $A$, with no restriction on the size or geometry of the sets $A$. To measure the strength of $V$, we define the exponentially weighted norm
\begin{equation}\label{eq:norm}
\|V\|_\mu \coloneqq \sup_q \sum_{A\ni q} \ee^{\mu|A|}\|V_A\|,
\end{equation}
where $q\in[n]$ ranges over qubits, $\|\cdot\|$ is the operator norm, and $\mu>0$ is a fixed parameter. Local interaction norms of this form are common and have been used, for example, in~\cite{YL25,T26}. The value of $\|V\|_\mu$ depends on the choice of decomposition, and our results apply whenever there exists a decomposition for which this norm is sufficiently small. One may therefore always choose the decomposition that minimises~\cref{eq:norm}.

Since adding a scalar multiple of the identity to the Hamiltonian changes neither the Gibbs state nor the dynamics, we may assume without loss of generality that each term $V_A$ is traceless. Indeed, replacing each $V_A$ by $V_A-2^{-n}\Tr(V_A)I$ changes the perturbation norm $\|V\|_\mu$ by at most a factor of two, which can be absorbed into the smallness thresholds in~\cref{thm:main,thm:memory,thm:ckg}. This choice simplifies some of the proofs, so we assume throughout that it has been made.

An important feature of this norm is that it quantifies locality in terms of the number of qubits involved in an interaction, rather than by their spatial separation. In particular, it allows couplings between arbitrarily distant qubits, provided that the total interaction strength per qubit is small. Interactions involving arbitrarily many qubits are also allowed, provided that the strengths of these terms decay sufficiently rapidly with their weight. For perturbations comprising terms supported on at most $r$ sites, we have $\|V\|_\mu\leq \ee^{\mu r}\sup_q\sum_{A\ni q}\|V_A\|$, and the norm is equivalent to the usual measure of interaction strength per qubit. $\|V\|_\mu$ is nondecreasing in $\mu$, with larger values of $\mu$ imposing a stronger decay condition on the perturbation.

\subsection{Code families and the equilibrium bound}\label{sec:main}

Our results apply to three different families of codes, which we now describe. For each family, we fix a decoder, a corresponding set of bad syndromes, and a length scale $R(n)$, which provides the memory exponent in~\cref{thm:memory}. All of these quantities are independent of both the perturbation $V$ and the inverse temperature $\beta$.

\paragraph{The four-dimensional toric code.}
In the 4D toric code, qubits sit on the plaquettes (two-dimensional faces) of the periodic hypercubic lattice $\mathbb{Z}_L^4$. Each edge carries an $X$-type check acting on the six plaquettes that contain it, and each three-dimensional cube carries a $Z$-type check acting on the six plaquettes in its boundary. Each valid syndrome $s$ consists of a collection of loops, with violated $X$-type checks forming a set of edges of the lattice, and violated $Z$-type checks a set of edges of the dual lattice. We define a syndrome to be bad if one or both of these sets has a connected component with at least $L/ 4$ edges (see~\cref{def:toric-bad}). We use a decoder that corrects small connected components of the syndrome independently using minimum-weight fillings (\cref{def:toric-decoder}), as in~\cite{AHHH10,BCHM13}. The length scale is $R(n)=L=\Theta(n^{1/4})$, the linear size of the lattice.

\paragraph{Quantum LDPC codes with confinement and check soundness.} For a code with stabiliser group $\cS$, the reduced weight of a Pauli operator $E$ is its weight modulo stabilisers
\begin{equation}\label{eq:reduced-weight}
    |E|_\red\coloneqq\min_{S\in\cS} |ES|,
\end{equation}
where $|E|$ is the weight of $E$. Equivalently, $|E|_\red$ is the minimum weight of an operator in $\CS E$. We consider the class of qLDPC codes with the following properties. There are constants $\alpha>0$ and $a_{\mathrm{s}}\geq 1$ (without loss of generality) and parameters $\ell(n)$ and $d_c(n)$, such that
\begin{enumerate}[label=(\roman*)]
\item\label{ldpc-i} (linear confinement) $|\sigma(E)|\geq\alpha|E|_\red$ for every Pauli operator $E$ with $|E|_\red\leq\ell$;
\item\label{ldpc-ii} (linear check soundness) every element of $\cS$ of weight $m<d_c$ is a product of at most $a_{\mathrm{s}} m$ checks;
\item\label{ldpc-iii} $\ell\geq C_R \log n$ and $d_c\geq C_R \log n$, where $C_R=\max\{4,48/\alpha\}$.
\end{enumerate}
Confinement in this form was introduced in~\cite{QVRC21}, and check soundness in~\cite{YL25}. The assumptions of linear confinement and linear check soundness are satisfied by several families of qLDPC codes, including hypergraph products of suitable classical expander codes~\cite{Leverrier2015,Tillich_2014}, and essentially all known asymptotically good qLDPC codes~\cite{Panteleev2022,BE21a,BE21b,LZ22,DHLV22,LH22}. Linear check soundness for these constructions is discussed in~\cite[Appendix B.3]{YL25}. For the recent constructions of quantum locally testable codes with constant soundness~\cite{GJ26,CHLT26,BLN26}, linear confinement up to a constant fraction of the code distance follows as an automatic consequence of local testability. We expect that these codes also have linear check soundness, in which case our results would apply to these families. For the hypergraph-product expander codes, both $\ell$ and $d_c$ can be taken of order $\sqrt{n}$, while for the asymptotically good constructions both scales are of order $n$. Linear confinement implies that $d>\ell$, since any non-trivial logical Pauli operator has zero syndrome. The length scale for this class of codes is the confinement radius, $R=\ell$. The definitions of the decoder, which is based on that of~\cite{Zhao26}, and of the set of bad syndromes, are given in~\cref{sec:ldpc}.

\paragraph{The three-dimensional recursive code.} Balasubramanian, Davydova, and Lin recently constructed a family of qLDPC CSS codes that passively protect a single logical qubit, and can be given a geometrically local and bounded-density embedding into $\R^3$~\cite{BDL26}. 
The family is constructed by iteratively applying a sequence of $m$ refinement steps to a fixed initial code. After $m$ iterations, the code has $n_m = \ee^{\Theta(m)}$ physical qubits, and we fix the length scale to be $R=2^m$. The framework of our paper applies, with appropriate modifications, to this family of codes; the proof will be included in a later version of the manuscript.

\paragraph{Controlling unstable syndromes.}
The following theorem is our main technical result. It provides a bound on the weights of unstable syndromes in the perturbed Gibbs state at equilibrium. In~\cref{sec:memory-statement,sec:volume-quasilocal,sec:gibbs}, we apply this result to obtain a stretched-exponential lower bound on the memory times of these code families under certain types of Lindblad dynamics.

\begin{theorem}[Equilibrium bounds]\label{thm:main}
For each of the code families above, consider the decoder and the set of bad syndromes specified for that family, fix the length scale $R$, let $H_0$ be the bare Hamiltonian as defined in~\cref{eq:H}, and let $\rho_\beta$ be the Gibbs state of the perturbed Hamiltonian $H=H_0+V$ at inverse temperature $\beta$. There are finite positive constants $\mu_*,\beta_*,\epsilon_*,b,c$, and $C$, all independent of $n$, $\beta$ and $V$, such that the following holds. If $\|V\|_{\mu_*}\leq\epsilon_*$ and $\beta\in[\beta_*,\infty]$, then:
\begin{enumerate}[label=(\alph*)]
\item\label{thm:main-a} Bad syndromes are rare: $\Tr(\pbad\,\rho_\beta)\leq C\ee^{-cR}$.
\item\label{thm:main-b} Unstable syndromes are rare: $\Tr(\Pi_{\leq j}\,\rho_\beta)\leq C\ee^{bj-cR}$ for every integer $j\geq 0$. In particular, $\Tr(\Pi_A \,\rho_\beta)\leq C\ee^{b|A|-cR}$ for every set $A$ of qubits.
\item\label{thm:main-c} Unstable syndromes remain rare following local excitations: $\Tr\big(\Pi_{\leq j}O(t)\rho_\beta O(t)^\dagger\big)\leq C\|O\|^2\ee^{bj-cR}$ for every integer $j\geq 0$, every single-qubit operator $O$, and every $t\in\R$, where $O(t)=\ee^{\ii tH}O\ee^{-\ii tH}$. In particular, $\Tr\big(\Pi_AO(t)\rho_\beta O(t)^\dagger\big)\leq C\|O\|^2\ee^{b|A|-cR}$ for every set $A$ of qubits.
\end{enumerate}
\end{theorem}

\cref{thm:main} is proved in~\cref{sec:zeroT} for every code family that satisfies the hypotheses stated in~\cref{sec:witness,sec:contour}. These hypotheses are verified in~\cref{sec:toric} for the toric code, and in~\cref{sec:ldpc} for the confined qLDPC codes. In both cases, the constants are chosen such that $cR\geq 11\log n$ for all sufficiently large $n$. Conversely, the equilibrium bound itself constrains the length scale $R$ in terms of the code distance $d$. Since every syndrome is $d$-unstable, we have $\Pi_{\leq d}=I$, and part~\cref{thm:main-b} of~\cref{thm:main} gives
$1\leq C\ee^{bd-cR}$. Thus $cR\leq bd+\log C$, and $R=O(d)$ for any code family satisfying this bound.

To understand the meaning of~\cref{thm:main}, recall from~\cref{sec:decoders} that the logical action of a Pauli error $E$, described by the induced operator $L_E(s)$ of~\cref{eq:induced-error}, can vary across syndrome sectors. Part~\cref{thm:main-b} establishes that the Gibbs state $\rho_\beta$ has exponentially small weight in those syndrome sectors $s$ for which there exists a Pauli error $E$ of weight at most $j$ such that $L_E(s)$ is not proportional to the identity. In all remaining sectors, every Pauli error of weight at most $j$ acts trivially on the logical degrees of freedom, irrespective of its support in the code. Part~\cref{thm:main-c} shows that this exponential suppression persists for an indefinitely long time after applying a single-qubit operator to the Gibbs state. Crucially, this estimate allows us to control the effect of time-evolved local operators on the encoded information without having to control their physical spreading.

\cref{thm:main}\cref{thm:main-b} and~\cref{thm:main-c} remain useful as long as $j$ is at most a constant fraction of $R$: if $j\leq a R$ with $c'=c-ba>0$, the weight of the unstable syndrome sectors is at most $C\ee^{-c'R}$. The factor $\ee^{bj}$ arises because an error acting on $j$ qubits can change up to $wj$ entries of the syndrome.

\subsection{Thermalising dynamics and memory time}\label{sec:memory-statement}

\paragraph{Memory time.}
The defining property of a self-correcting quantum memory is the existence of an encoding of logical information that is stable under thermal noise for a time that grows rapidly with the system size. This is an intrinsically dynamical property that depends not only on the Hamiltonian of the system, but also on its coupling to the environment. We model the effect of this coupling by a Markovian evolution $\ee^{t\cL}$ generated by a Lindblad (GKLS) generator~\cite{Lindblad1976,Gorini1976}
\begin{equation}\label{eq:GKLS}
\cL(\rho)=-\ii\Big[H_0+\sum_\alpha h_\alpha,\rho\Big]+\sum_k \Big(L_k\rho L_k^\dagger-\frac{1}{2}\{L_k^\dagger L_k,\rho\}\Big),
\end{equation}
where the $h_\alpha$ are Hermitian operators describing contributions to the coherent dynamics beyond $H_0$, and the $L_k$ are jump operators describing the dissipative dynamics. Typically, $\sum_\alpha h_\alpha$ comprises the perturbation $V$ and possibly additional Hamiltonian terms induced by the coupling to the environment, such as a Lamb shift. We do not impose a particular relation between these operators and $V$, but require that the dynamics leave the Gibbs state of $H=H_0+V$ invariant, $\cL(\rho_\beta)=0$, as expected for a system thermalising in contact with a bath at inverse temperature $\beta$. Note that we require only that the Gibbs state be stationary under the dynamics, rather than that it be the unique stationary state.

Given an encoding channel $\cE:B(\HL)\to B(\cH)$ and a decoding channel $\cD:B(\cH)\to B(\HL)$, with $\cD\circ\cE=\id$, we define the \emph{memory time} as
\begin{equation}\label{eq:tmem}
    t_{\mathrm{mem}}\coloneqq \sup\left\{T\geq 0\;\middle|\;\frac{1}{2}\big\|\cD\circ\ee^{t\cL}\circ\cE-\id\big\|_\diamond\leq\frac{1}{10}\text{ for all }0\leq t\leq T\right\}.
\end{equation}
We say that a family of systems constitutes a \emph{self-correcting quantum memory} (with respect to the encoding $\cE$) if there exists a constant $\alpha>0$ and a critical temperature $\beta_*<\infty$ such that, for every inverse temperature $\beta>\beta_*$, one can find a decoding channel such that $t_{\mathrm{mem}}\geq\exp(n^\alpha)$ for all sufficiently large $n$\footnote{For linearly confined qLDPC codes with $\ell=\Theta(\log n)$, our results establish a memory time that grows at least polynomially with the system size, rather than the stretched-exponential scaling required by this definition.}. The choice of error threshold $1/10$ in~\cref{eq:tmem} is arbitrary and does not affect the asymptotic scaling of the memory time established below. Note that~\cref{eq:tmem} provides a slightly stronger definition of the memory time than that adopted in previous works~\cite{AHHH10,BCHM13,BDL26,CLBT10}, since it uses the diamond norm instead of the trace norm. This ensures that the memory also preserves entanglement between the logical register and an external reference system not subject to thermal noise.

To prove that a family of codes is a self-correcting quantum memory, it suffices to identify an encoding and a decoding for which the memory time is large. Following previous works~\cite{CLBT10,BDL26}, we exploit this freedom by using a thermal encoding. As we discuss below, this encoding allows us to use the equilibrium stability properties established in~\cref{thm:main} to bound the memory time.

We consider two classes of thermal dynamics and show that, in both cases, the code families of~\cref{sec:main} retain their self-correcting properties under arbitrary perturbations $V$ satisfying $\|V\|_{\mu_*}\leq\epsilon_*$, for suitable constants $\epsilon_*,\mu_*>0$. First, in~\cref{sec:volume-quasilocal}, we consider Lindblad operators satisfying a locality condition analogous to that imposed on the perturbation $V$. Then, in~\cref{sec:gibbs}, we consider a specific, physically motivated model of thermal dynamics, namely the Chen-Kastoryano-Gily\'en (CKG) Gibbs samplers~\cite{CKG23}, for which the locality properties of the Lindblad generators require a separate treatment from that of~\cref{sec:volume-quasilocal}.

\paragraph{The thermal encoding.} Recall from~\cref{sec:decoders} that a decoder $C(s)$ defines a unitary map $U:\HL\otimes\HS\to\cH$ that fixes a tensor product decomposition of the physical Hilbert space $\cH$ into its logical and syndrome subsystems. In these coordinates, the logical information stored in a physical state $\rho$ is described by its reduced state on the logical subsystem. The decoding channel associated with $U$ is therefore naturally defined as
\begin{equation}\label{eq:decoder-channel}
    \cD(\rho)\coloneqq\Tr_{\mathrm{S}}(U^\dagger \rho U).
\end{equation}
The error-corrected logical operators of~\cref{eq:embedded-op} arise naturally as the Heisenberg-picture counterpart of the decoding channel: since $\Tr\big(\EO \rho\big) = \Tr(O \cD(\rho))$ for every physical state $\rho$, we have $\EO=\cD^\dagger(O)$.

While $U$ uniquely determines the decoding channel, it leaves us free to choose the state of the syndrome subsystem when encoding the logical information. In fact, the encoding channels satisfying $\cD\circ\cE=\id$ are precisely those of the form
\begin{equation}\label{eq:encoder}
\cE(\omega) = U(\omega\otimes\rho_{\mathrm{S}})U^\dagger,
\end{equation}
parametrised by density operators $\rho_{\mathrm{S}}$ on $\HS$. In the present setting, we choose $\rho_{\mathrm{S}}=\Tr_{\mathrm{L}}(U^\dagger \rho_\beta U)$ to be the syndrome marginal of the Gibbs state. The rationale behind this choice of encoding, known as the \emph{thermal encoding}, is that it transfers the equilibrium stability properties of the Gibbs state to encoded logical states. Indeed, since the projectors $\Pi_A$ act exclusively on the syndrome subsystem in decoder coordinates, we have
\begin{equation}\label{eq:thermal-gibbs}
    \Tr(\Pi_A\cE(\omega))=\Tr(\Pi_A\rho_\beta)
\end{equation}
for every logical input $\omega$. This equation gives rise to the following finite-temperature analogue of the familiar local indistinguishability of ground states~\cite{Kit03,BHM10}.

\begin{restatable}[Local indistinguishability]{proposition}{indistinguishable}\label{prop:indistinguishable}
Consider one of the code families of~\cref{sec:main}, let the constants be as specified in~\cref{thm:main}, and let $\rho_\beta$ be the Gibbs state of $H_0+V$. If $\|V\|_{\mu_*}\leq \epsilon_*$ and $\beta\in[\beta_*, \infty]$, then for every thermally encoded logical state $\sigma=\cE(\omega)$ and every set $A\subseteq[n]$ of qubits,
\begin{equation}
\frac{1}{2}\big\|\Tr_{\bar{A}}\rho_\beta-\Tr_{\bar{A}}\sigma\big\|_1\leq C\ee^{b|A|-cR}.
\end{equation}
\end{restatable}

Thus, for regions comprising at most a sufficiently small fraction of
$R$ qubits, the thermally encoded states are locally indistinguishable from the Gibbs state up to exponentially small corrections, uniformly in temperature and independently of the encoded logical state. We prove~\cref{prop:indistinguishable} in~\cref{sec:swap} by showing
that any locally observable difference between these states arises
exclusively from unstable syndrome sectors.

The thermal encoding is equally useful from a dynamical perspective. As we show in~\cref{sec:memory}, the stationarity of the Gibbs state, together with the approximate separation of the logical and syndrome dynamics, allows us to establish the approximate stationarity of the encoded states under the classes of dynamics considered below. This choice of encoding thus enables us to derive a lower bound on the memory time from the equilibrium stability bound of~\cref{thm:main}, without having to control the thermalisation dynamics from an out-of-equilibrium initial state.

\paragraph{Gibbs logical--syndrome decoupling.}
A natural question to ask is whether the separation of logical and syndrome degrees of freedom that underlies the thermal encoding is already reflected in the structure of the Gibbs state itself, and if so, whether this remains stable under small perturbations.

For an unperturbed system, this separation follows from the fact that the bare Hamiltonian acts trivially on the logical degrees of freedom in decoder coordinates. Writing $H_0 = U(I_{\mathrm{L}}\otimes H_{\mathrm{S}})U^\dagger$, where $H_{\mathrm{S}} \coloneqq 2\sum_{s\in\cV}|s|\ketbra{s}$, we see that the unperturbed Gibbs state $\rho_\beta^{(0)}$ factorises exactly as~\cite{CLBT10,BDL26}
\begin{equation}
    U^\dagger \rho_\beta^{(0)} U = \frac{I_{\mathrm{L}}}{2^k}\otimes \frac{\ee^{-\beta H_{\mathrm{S}}}}{\Tr\ee^{-\beta H_{\mathrm{S}}}};
\end{equation}
equivalently, it is the image of the maximally mixed logical state under the unperturbed thermal encoding, $\rho_\beta^{(0)}=\cE^{(0)}(I_{\mathrm{L}}/2^k)$. In the presence of a perturbation, this is no longer generally true: the perturbation, which takes the form $U^\dagger V U$ in decoder coordinates, can lift the logical degeneracy and introduce couplings between the logical and syndrome registers. The following theorem shows that, despite these effects, the Gibbs state retains an approximate product structure uniformly in temperature, and that its logical marginal remains approximately maximally mixed provided the inverse temperature is not too large.

\begin{restatable}[Logical--syndrome decoupling of the Gibbs state]{theorem}{decoupling}\label{prop:thermal-decoupling}
Consider one of the code families of~\cref{sec:main}, let the constants be as specified in~\cref{thm:main}, and let $\Delta\coloneqq\sqrt{C}\,\ee^{-cR/2}$. If $\|V\|_{\mu_*}\leq\epsilon_*$ then, for every finite $\beta\geq\beta_*$,
\begin{equation}\label{eq:thermal-mixed}
    \frac{1}{2}\big\|\rho_\beta-\cE(I_{\mathrm{L}}/2^k)\big\|_1\leq \beta n\|V\|_{\mu_*}\Delta.
\end{equation}
Moreover, there is a finite positive constant $K$, independent of $n$, $\beta$ and $V$, such that
\begin{equation}\label{eq:thermal-decoupling}
    \frac{1}{2}\big\|\rho_\beta-(\cE\circ\cD)(\rho_\beta)\big\|_1 = \frac{1}{2}\|\rho_{\mathrm{LS}} - \rho_{\mathrm{L}}\otimes\rho_{\mathrm{S}}\|_1 \leq K n^2\|V\|_{\mu_*}\Delta
\end{equation}
for every $\beta\in[\beta_*,\infty]$, where $\rho_{\mathrm{LS}} \coloneqq U^\dagger\rho_\beta U$ is the Gibbs state in decoder coordinates, and $\rho_{\mathrm{S}} = \Tr_{\mathrm{L}} \rho_{\mathrm{LS}}$ and $\rho_{\mathrm{L}} =\Tr_{\mathrm{S}} \rho_{\mathrm{LS}}$ are its marginals on the syndrome and logical spaces, respectively. If $V=0$, the trace distances in~\cref{eq:thermal-mixed,eq:thermal-decoupling} vanish identically for all $\beta\in[0,\infty]$. 
\end{restatable}

We prove~\cref{prop:thermal-decoupling} in~\cref{sec:decoupling} by combining the logical swap framework of~\cref{sec:memory} with the concentration of thermally encoded states on the low-energy band established in~\cref{sec:ckg-low}. Like~\cref{prop:indistinguishable}, this is an equilibrium result independent of the choice of thermal dynamics.

While the stable separation of logical and syndrome degrees of freedom defined by the decoder holds uniformly down to zero temperature, the dependence on $\beta$ in~\cref{eq:thermal-mixed} is essential: even an arbitrarily small perturbation-induced splitting of the logical degeneracy can give rise to a logical marginal that is far from maximally mixed at sufficiently low temperatures. Indeed, if the perturbed Hamiltonian has a unique ground state, then $\rho_\infty$ is pure, whereas $\cE_\infty(I_{\mathrm{L}}/2^k)\leq 2^{-k}I$, so that $\big\|\rho_\infty-\cE_\infty(I_{\mathrm{L}}/2^k)\big\|_1 \geq 2(1-2^{-k})$. Although~\cref{eq:thermal-mixed} guarantees that the logical marginal remains approximately maximally mixed at temperatures $T\gg n\|V\|_{\mu_*}\Delta$, the temperature scale at which the perturbation begins to dominate the logical marginal can be arbitrarily smaller, and no general lower bound on this crossover temperature can be inferred from $\|V\|_{\mu_*}$ alone.

\subsection{Volume-quasilocal dynamics}\label{sec:volume-quasilocal}
The equilibrium stability bound of~\cref{thm:main} is formulated in terms of the weights of errors, irrespective of the geometry of their supports. It is therefore natural to first consider dynamics subject to a corresponding notion of locality, in which the strength of the terms entering the Lindblad generator is controlled by their support cardinality. We show that, under suitable locality assumptions on the generator, the thermal encoding introduced above gives rise to a long memory time. Beyond these locality assumptions, we require only that the Gibbs state be stationary under the dynamics.

Recall from~\cref{eq:GKLS} that a Lindblad generator $\cL$ is specified by a collection of Hamiltonian terms $h_\alpha$ and jump operators $L_k$. Let $A_\alpha\coloneqq\supp h_\alpha$, and decompose each jump operator as $L_k=\sum_A L_{k,A}$, where $L_{k,A}$ is supported on the qubits in $A$. As for the decomposition of the perturbation $V$, the supports $A_\alpha$ and $A$ need not be connected or bounded in size. For every $\lambda>0$, we measure the strength of the dynamics relative to these decompositions by
\begin{equation}\label{eq:Gamma}
    \Gamma_\lambda\coloneqq\sum_\alpha \ee^{\lambda|A_\alpha|}\|h_\alpha\|+\sum_k \bigg(\sum_A \ee^{\lambda|A|}\|L_{k,A}\|\bigg)^2.
\end{equation}
The exponential weight $\ee^{\lambda|A|}$ is of the same form as that entering the interaction norm~\cref{eq:norm}, and penalises terms according to the cardinality of their supports rather than their spatial extent. The parameter $\lambda>0$ can be chosen to optimise the lower bound on the memory time in the following theorem.

\begin{restatable}[Memory under volume-quasilocal dynamics]{theorem}{memorytime}\label{thm:memory}
Consider one of the code families of~\cref{sec:main}, and let the constants be as specified in~\cref{thm:main}. If $\|V\|_{\mu_*}\leq\epsilon_*$, $\beta\in[\beta_*,\infty]$, and the generator~\cref{eq:GKLS} satisfies $\cL(\rho_\beta)=0$, then there exists a finite positive constant $K$, independent of $n$, $\beta$, $V$, and $\cL$, such that
\begin{equation}\label{eq:memory}
    \frac{1}{2}\big\|\ee^{t\cL}\circ\cE-\cE\big\|_\diamond\leq Kt\,\Gamma_\lambda\ee^{-c_\lambda R}
\end{equation}
for all $t\geq 0$ and all $\lambda>0$, where $c_\lambda\coloneqq c\min\{1/2, \lambda/b\}$. In particular, $t_{\mathrm{mem}}\geq \ee^{c_\lambda R}/(10 K\Gamma_\lambda)$.
\end{restatable}

The proof of~\cref{thm:memory} is given in~\cref{sec:memory}, and works by generalising the result of~\cite{CLBT10} to non-commuting Hamiltonians. For any fixed $\lambda>0$, the theorem establishes a memory time of order at least $\exp(\Omega(R))$ whenever $\log\Gamma_\lambda=o(R)$. In particular, this is the case if $\Gamma_\lambda$ grows at most polynomially in $n$ and $R$ grows faster than $\log n$.

The locality condition considered here is readily satisfied by local Davies generators for unperturbed stabiliser Hamiltonians. For Hamiltonians with non-commuting terms, however, finding an appropriate model for thermalising dynamics is a more subtle issue. In particular, when $V\neq 0$ does not commute with the bare Hamiltonian, the jump operators of the Davies generator can extend over the whole system, even when the system-bath couplings are strictly local~\cite{HPP26,SA25}. Physically motivated alternatives to the Davies dynamics are provided by the Gibbs samplers of~\cite{CKG23,DLL25}, which are Lindbladians with exact detailed balance and quasilocal jump operators.

A technical caveat in applying~\cref{thm:memory} to these Lindbladians is that their jump operators have tails that decay with the distance from the coupled qubit, rather than with the number of qubits that they act on. For a geometrically local system on a lattice of dimension $D$, decay that is exponential in the distance $r$ generally yields only stretched-exponential decay in the number of qubits contained in a ball of radius $r$, while on an expander graph it is polynomial. In the former case, such estimates can yield a bound on the weaker locality measure obtained by replacing the weight $\ee^{\lambda|A|}$ by $\ee^{\lambda|A|^{1/D}}$ in~\cref{eq:Gamma}, but are in general insufficient to invoke~\cref{thm:memory}. More broadly, it is not clear whether Gibbs samplers with polynomially bounded $\Gamma_\lambda$ can be constructed for general weakly perturbed stabiliser Hamiltonians at low temperatures. In our setting, however, the commutativity of the unperturbed Hamiltonian may allow for stronger locality estimates by exploiting the smallness of the non-commuting perturbation.

This raises the question of whether the weaker locality properties of existing quantum Gibbs samplers are nevertheless sufficient to ensure dynamical stability. In the following section, we address this question for a specific, physically motivated construction of quantum Gibbs samplers, the CKG samplers~\cite{CKG23}. We show that their structure and exact detailed balance, together with the equilibrium stability bound of~\cref{thm:main}, are sufficient to establish long memory times, even without the stronger locality condition of~\cref{thm:memory}.

\subsection{Gibbs samplers}\label{sec:gibbs}

The recent construction of quantum Gibbs samplers combining quasilocality with exact KMS detailed balance for non-commuting Hamiltonians~\cite{CKG23,DLL25} represents a significant advance in the theory of quantum thermalisation. Interestingly, while these constructions were motivated primarily by the algorithmic problem of Gibbs state preparation, closely related Lindbladians have subsequently been derived from microscopic models of system--bath interactions~\cite{SA25}. Here, we consider the CKG samplers of~\cite{CKG23} and show that each of the code families of~\cref{sec:main} exhibits long memory times under these dynamics, even when subject to arbitrary small perturbations.

The construction of the CKG sampler allows for different choices of the transition weight $\gamma_\beta(\omega)$. In particular, we consider the Metropolis, Gaussian, and Glauber weights of~\cite{CKG23,CKBG25}, respectively given by
\begin{equation}\label{eq:ckg-weight-examples}
    \gamma_\beta^{\mathrm{M}}(\omega)\coloneqq\min\{1,\ee^{-\beta\omega-1/2}\},\qquad
    \gamma_\beta^{\mathrm{G}}(\omega)\coloneqq\ee^{-(\beta\omega+1)^2/2}, \quad\text{and}\quad\gamma_\beta^{\mathrm{Gl}}(\omega) \coloneqq \frac{1}{1+\ee^{\beta\omega+1/2}}.
\end{equation}
More generally, at any finite inverse temperature $\beta>0$, our results apply to any  transition weight $\gamma_\beta:\R\to[0,1]$ satisfying the shifted detailed balance condition $\gamma_\beta(-\omega-1/\beta)=\ee^{\beta\omega+1/2}\gamma_\beta(\omega)$. To extend our results to zero temperature, we additionally require that the limit $\gamma_\infty(\nu)\coloneqq \lim_{\beta\to\infty}\mathbb{E}\gamma_\beta(\nu+g/\beta)$ exists for every $\nu\in\R$, where $g$ is a standard normal random variable. In~\cref{lem:ckg-limit}, we establish that this limit exists for each of the weights in~\cref{eq:ckg-weight-examples}, and that the existence of this limit ensures the existence of the corresponding zero-temperature generator $\cL_\infty$ defined below.

\begin{definition}[CKG generator]\label{def:ckg}
Let $O$ be a Hermitian operator, let $O(t)=\ee^{\ii tH}O\ee^{-\ii tH}$ be its Heisenberg evolution under $H=H_0+V$, and let $\{\ket{i}\}$ with $H\ket{i}=E_i\ket{i}$ be an orthonormal eigenbasis of $H$. The \emph{operator Fourier transform} of $O$ at frequency $\omega\in\R$ is defined as
\begin{equation}\label{eq:ckg-fourier}
\widehat{O}(\omega)\coloneqq\int\frac{\dd t}{\sqrt{2\pi}}\, f_\beta(t)\,\ee^{-\ii\omega t}\,O(t), \quad\text{where}\quad f_\beta(t)\coloneqq\left(\frac{2}{\pi\beta^2}\right)^{1/4}\ee^{-t^2/\beta^2},
\end{equation}
where we use the convention that unspecified limits in the integral are taken to be $\pm\infty$. The \emph{jump operator} associated with $O$ is defined as $J_\omega \coloneqq \sqrt{\gamma_\beta(\omega)}\widehat{O}(\omega)$, and the corresponding contribution to the CKG generator from $O$ is
\begin{equation}\label{eq:ckg-M}
\cM_O(\rho)\coloneqq -\ii[B_O,\rho]+\int\dd\omega\, \Big(J_\omega\rho J_\omega^\dagger-\frac{1}{2}\big\{J_\omega^\dagger J_\omega,\rho\big\}\Big) = -\ii[B_O, \rho] + \cT_O(\rho) - \frac{1}{2}\{N_O, \rho\},
\end{equation}
where the \emph{decay operator} $N_O$, the \emph{coherent term} $B_O$, and the \emph{transition map} $\cT_O$ are given by
\begin{equation}\label{eq:ckg-B}
N_O\coloneqq\int\dd\omega\, J_\omega^\dagger J_\omega,\qquad\bra{i}B_O\ket{j}\coloneqq \frac{\ii}{2}\tanh\left(\frac{\beta \nu_{ij}}{4}\right)\bra{i}N_O\ket{j}, \quad\text{and}\quad\cT_O(\rho) \coloneqq \int\dd\omega\,J_\omega\rho J_\omega^\dagger,
\end{equation}
where $\nu_{ij} \coloneqq E_i - E_j$ is a \emph{Bohr frequency} of $H$. We call a Hermitian operator $O$ with $\|O\|\leq 1$ supported on a single qubit a \emph{coupling operator}. Given a collection of coupling operators $O_1,\dots,O_{N_{\mathrm{c}}}$, with $N_{\mathrm{c}}\leq 3n$, the CKG Lindblad generator is 
\begin{equation}\label{eq:ckg-L}
\cL_\beta\coloneqq -\ii[H,\cdot\,]+ \sum_{x=1}^{N_{\mathrm{c}}}\cM_{O_x}, 
\end{equation}
and at zero temperature it is defined by the limit $\cL_\infty\coloneqq\lim_{\beta\to\infty}\cL_\beta$.
\end{definition}

The jump operator $J_\omega$ induces transitions with energy changes concentrated around $\omega$, with an uncertainty of order $1/\beta$. The exact KMS detailed balance of $\cM_O$ is ensured by the choice of transition weights $\gamma_\beta(\omega)$, and the presence of the coherent term $B_O$, which compensates for the decay operator $N_O$. \cref{def:ckg} provides a well-defined Lindbladian for any admissible choice of coupling operators $O$. These operators, which we take to be independent of $H$ and $\beta$, specify the elementary updates available to the dynamics, and can be viewed as characterising the coupling of the system to its environment. We focus on single-qubit coupling operators, corresponding to an environment that interacts locally with the system.

\begin{restatable}[Memory under the CKG sampler]{theorem}{ckgmemory}\label{thm:ckg}
Consider one of the code families of~\cref{sec:main}, let the constants be as specified in~\cref{thm:main}, and let $\cL_\beta$ be the CKG generator of~\cref{def:ckg}. There are finite positive constants $K$ and $a$, independent of $n$, $\beta$, and $V$, such that the following holds for each of the transition weights from~\cref{eq:ckg-weight-examples}, and every choice of the couplings. If $\|V\|_{\mu_*}\leq\epsilon_*$, then for all $\beta\in[\beta_*,\infty]$ and all $t\geq 0$,
\begin{equation}\label{eq:ckg-memory}
\frac{1}{2}\big\|\ee^{t\cL_\beta}\circ\cE-\cE\big\|_\diamond\leq K\,t\,\ee^{-aR}.
\end{equation}
In particular, $t_{\mathrm{mem}}\geq\,\ee^{aR}/10 K$.
\end{restatable}

\cref{thm:ckg} applies uniformly down to zero temperature to the Metropolis, Gaussian, and Glauber weights of~\cref{eq:ckg-weight-examples}. Its proof, given in~\cref{sec:ckg}, uses part~\cref{thm:main-c} of~\cref{thm:main} to control the effect of a time-evolved local operator $O(t)$ on the encoded logical information. Notably, we use this bound instead of attempting to control the spreading of the operator $O(t)$, whose support may grow very rapidly with time for expander-based qLDPC codes. This argument works up to inverse temperatures $\beta=O(n)$, and at very low temperatures the proof additionally uses detailed balance and the stability of the spectral gap above the $2^k$ lowest eigenvalues of $H$~\cite{YL25}.

\section{Memory under volume-quasilocal dynamics}\label{sec:memory}

In this section we derive~\cref{thm:memory} from the equilibrium bound of~\cref{thm:main}, and develop the framework that we use in~\cref{sec:ckg} to establish stability under the CKG Gibbs sampler. Our argument extends the criterion of Chesi, Loss, Bravyi, and Terhal~\cite{CLBT10} to stationary states that need not commute with the syndrome projectors, and to Lindblad generators whose terms may have large support. These extensions allow us to treat non-commuting Hamiltonian perturbations, and jump operators with exponentially decaying tails, respectively.

The idea of the proof is to exploit the exact stationarity of the Gibbs state to establish the approximate stationarity of thermally encoded logical states. The key observation is that the thermal encoding $\cE$ replaces the logical information in the Gibbs state with the encoded state $\omega$, while leaving the syndrome marginal $\rho_{\mathrm{S}}$ unchanged (see~\cref{fig:encoding}). If the subsequent dynamics commuted with this swap operation, every thermally encoded state would itself be stationary. In general, an operator supported on a set $A$ of qubits fails to commute with the swap only on the syndrome sectors that are unstable in $A$ (\cref{lem:decoder-protected}). By~\cref{thm:main}, the Gibbs state has exponentially small weight on these unstable sectors, provided $A$ is sufficiently small. We use these facts to control the failure of the perturbation and the jump operators to commute with the swap, using a suitable thermal norm~\cite{AHHH10,Huang26} to bound the rate at which thermally encoded logical states evolve (\cref{lem:bottleneck,lem:swap-defect}). The unstable syndromes thus act as a bottleneck to the corruption of logical information, in the sense of the quantum bottleneck theorems of~\cite{RPBK26,GKZ24,Huang26}.

\subsection{The logical swap}\label{sec:swap}

Recall from~\cref{sec:decoders} that the decoder fixes a tensor-product decomposition of the physical Hilbert space $\cH$ into a logical register $\HL$ and a syndrome register $\HS$ via the unitary $U:\HL\otimes\HS\to\cH$. We write $\rho_{\mathrm{LS}}\coloneqq U^\dagger\rho_\beta U$ for the Gibbs state in decoder coordinates, and $\rho_{\mathrm{S}}\coloneqq\Tr_{\mathrm{L}}\rho_{\mathrm{LS}}$ and $\rho_{\mathrm{L}}\coloneqq\Tr_{\mathrm{S}}\rho_{\mathrm{LS}}$  for its syndrome and logical marginals, respectively. The thermal encoding introduced in~\cref{sec:memory-statement} is then $\cE(\omega)=U(\omega\otimes\rho_{\mathrm{S}})U^\dagger$.

\begin{figure}
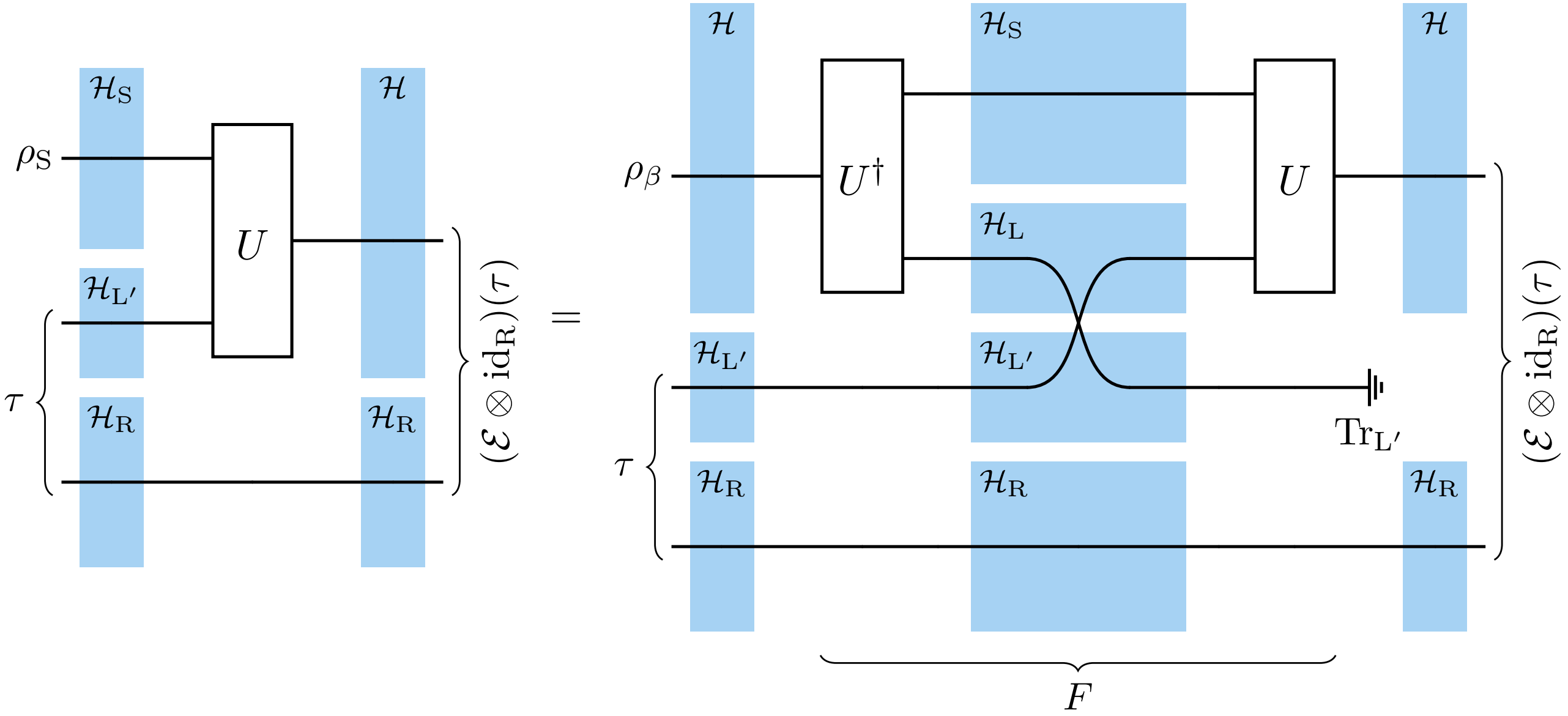

\centering
\figurefile{Figures/SWAP.tikz}{Expressing the encoding channel using a SWAP operator}
\caption{\textbf{The logical swap.} The thermal encoding $\cE$, which combines the logical state with the syndrome marginal $\rho_{\mathrm{S}}$ of the Gibbs state, can equivalently be implemented by swapping the logical component of the Gibbs state with the input state. In order to obtain a bound in the diamond norm, we extend $\cE$ by the identity on the external reference register $\HR$, and consider input states $\tau$ on $\HLp\otimes\HR$.}
\label{fig:encoding}
\end{figure}

An equivalent way to implement the thermal encoding is to begin with the Gibbs state $\rho_\beta$ and the input state $\omega$ stored in an auxiliary register $\HLp\cong\HL$. By decoding the Gibbs state, swapping its logical register with the input register, and encoding again, we obtain the desired thermally encoded state after discarding the auxiliary register. In decoder coordinates, this has the effect of exchanging the logical marginal $\rho_{\mathrm{L}}$ of the Gibbs state with $\omega$. In this way, the thermal encoding may be expressed in terms of the \emph{logical swap} unitary, defined as (see~\cref{fig:encoding})
\begin{equation}\label{eq:swap}
F\coloneqq [(U_\mathrm{LS}\otimes I_{\mathrm{L'}})\,(I_{\mathrm{S}}\otimes\mathrm{SWAP}_{\mathrm{LL'}})\,(U_\mathrm{LS}^\dagger\otimes I_{\mathrm{L'}})]\otimes I_{\mathrm{R}}.
\end{equation}
In~\cref{eq:swap} we have also introduced a reference register $\HR$ of arbitrary finite dimension, which may be entangled with the input register $\HLp$. This auxiliary space allows us to control the error of the encoding, dynamics, and decoding operations in the diamond norm, thereby accounting for the preservation of entanglement between the logical register and an external system.

Where necessary to avoid ambiguity, we use subscripts to indicate the registers on which operators act. Throughout, operators and linear maps are implicitly extended by the identity on registers on which they do not act. In particular, we refer to a density operator $\tau$ on $\HLp\otimes\HR$ as an \emph{input state}, and write $\cE(\tau)$ as shorthand for $(\cE\otimes\id_{\mathrm{R}})(\tau)$. We use $\mathrm P$ to denote the physical register $\cH$ when specifying the registers over which a trace is taken.

The following lemma makes concrete the preceding description of the thermal encoding in terms of the logical swap operator.

\begin{lemma}[Thermal encoding and the logical swap]\label{lem:encoder-swap}
    The action of the thermal encoding channel on an input state $\tau$ on $\HLp\otimes\HR$ is given by $  \cE(\tau)=\Tr_{\mathrm{L}'}\big(F\Omega_\tau F\big)$, where $\Omega_\tau\coloneqq \rho_\beta\otimes\tau$.
\end{lemma}

\begin{proof}
    In decoder coordinates, the state $\Omega$ is represented as $\tau_{\mathrm{L'R}}\otimes\rho_{\mathrm{LS}}$ so, after exchanging the registers $\mathrm{L}'$ and $\mathrm{L}$, we have that $F\Omega F = (I_{\mathrm{L'R}}\otimes U_\mathrm{LS})(\tau_{\mathrm{LR}}\otimes\rho_{\mathrm{L'S}})(I_{\mathrm{L'R}}\otimes U_\mathrm{LS})^\dagger$. Taking the trace over $\HLp$ yields
    \begin{equation*}
       \Tr_{\mathrm{L}'}(F\Omega F) = (I_{\mathrm{R}}\otimes U_\mathrm{LS})(\tau_{\mathrm{LR}}\otimes\rho_{\mathrm{S}})(I_{\mathrm{R}}\otimes U_\mathrm{LS})^\dagger = (\cE\otimes\id_{\mathrm{R}})(\tau_{\mathrm{L'R}}), 
    \end{equation*}
    where $\rho_{\mathrm{S}}$ is the syndrome marginal of the Gibbs state, and we have identified the thermal encoder $\cE$ from~\cref{eq:encoder}.
\end{proof}

An operator $X$ on $\cH$ commutes with $F$ if and only if it acts exclusively on the syndrome register. In particular, $F$ commutes with every syndrome projector $P_s$, and with the bare Hamiltonian $H_0$. Commutation with $F$ therefore provides a sufficient condition to ensure that the action of $X$ preserves the thermally encoded logical information. 

To quantify the failure of an operator $X$ to commute with the logical swap on an input state $\tau$, we introduce a thermal norm analogous to those used to study the stability of dressed logical observables in~\cite{AHHH10,Huang26}:
\begin{equation}\label{eq:delta}
\|X\|_{\mathrm{th},\tau}\coloneqq\big\|[X,F]\,\Omega_\tau^{1/2}\big\|_2.
\end{equation}
We omit the subscript $\tau$ whenever there is no ambiguity. Note that $\|\Omega^{1/2}\|_2=1$, $\|(X\otimes I_{\mathrm{L'R}})\Omega^{1/2}\|_2=\|X\rho_\beta^{1/2}\|_2$ for every operator $X$ on $\cH$, and $\|H_0\|_{\mathrm{th}}=0$.

\begin{lemma}[Operators act trivially on stable syndromes]\label{lem:decoder-protected}
Let $X$ be an operator supported on a set $A$ of qubits. Then, for every syndrome $s\in\cV$ that is stable in $A$, the operators $XP_s$ and $P_sX$ act exclusively on the syndrome register in decoder coordinates. Consequently, $[X, F]=[X, F]\Pi_A$, and for every operator $Y$ on $\cH\otimes\HLp\otimes\HR$ 
\begin{equation}\label{eq:logical-commutator-general}
    \|[X, F]Y\|_2\leq 2\|X\| \|\Pi_A Y\|_2.
\end{equation}
In particular, for every input state $\tau$,
\begin{equation}\label{eq:logical-commutator}
\|X\|_{\mathrm{th},\tau} \leq 2\|X\|\sqrt{\Tr(\Pi_A\rho_\beta)}.
\end{equation}
\end{lemma}

\begin{proof}
Since $s$ is stable in $A$, it follows by~\cref{def:unstable} that, for every Pauli operator $E$ supported in $A$, we have $C(s+\sigma(E))^\dagger E C(s)\in\CS$. Equivalently, the logical operator $L_E(s)$ induced by $E$ is proportional to the identity on $\HL$. By expanding $X$ in Pauli operators supported in $A$, it follows that $XP_s$ acts exclusively on the syndrome register in decoder coordinates. Applying the same reasoning to $X^\dagger P_s$ and taking the Hermitian conjugate shows that this also applies to $P_sX$. Since $P_s$ commutes with $F$, we have $[X, F]P_s = [XP_s, F] = 0$, and by summing over all syndromes $s$ that are stable in $A$, the preceding equation gives $[X, F](I-\Pi_A)=0$. Thus,
\begin{equation*}
    \|[X, F]Y\|_2 = \|[X, F]\Pi_A Y\|_2\leq 2\|X\| \|\Pi_A Y\|_2, 
\end{equation*}
which proves~\cref{eq:logical-commutator-general}. Taking $Y=\Omega^{1/2}$ and using $\|\Pi_A\Omega^{1/2}\|_2^2=\Tr_{\mathrm{PL'R}}(\Pi_A\Omega)=\Tr_{\mathrm{P}}(\Pi_A\rho_\beta)$  gives~\cref{eq:logical-commutator}.
\end{proof}

As a first consequence of the preceding lemma, we establish the local indistinguishability of thermally encoded states from the Gibbs state, as discussed in~\cref{sec:memory-statement}.

\indistinguishable*

\begin{proof}
Let $X_A$ be an operator supported on $A$, and let $Q_A=I-\Pi_A$ be the projector onto the syndromes that are stable in $A$. By~\cref{lem:decoder-protected}, $X_AQ_A$ and $Q_AX_A$ act exclusively on the syndrome register in decoder coordinates, and hence so does $X_A-\Pi_A X_A\Pi_A = Q_AX_A+X_AQ_A-Q_AX_AQ_A$. Thus, since $\rho_\beta$ and $\sigma=\cE(\omega)$ have the same syndrome marginal, it follows that $\Tr(X_A(\rho_\beta-\sigma))=\Tr(X_A\Pi_A(\rho_\beta-\sigma)\Pi_A)$ for every operator $X_A$ supported on $A$, which implies $\Tr_{\bar{A}}(\rho_\beta-\sigma)=\Tr_{\bar{A}}(\Pi_A(\rho_\beta-\sigma)\Pi_A)$. Moreover, since $\Pi_A$ acts exclusively on the syndrome register, we have $\Tr(\Pi_A\rho_\beta)=\Tr(\Pi_A\sigma)$ (see~\cref{eq:thermal-gibbs}), so
\begin{equation}\label{eq:indistinguishable}
    \frac{1}{2}\|\Tr_{\bar{A}}(\rho_\beta-\cE(\omega))\|_1\leq \frac{1}{2}\|\Pi_A(\rho_\beta-\sigma)\Pi_A\|_1\leq\Tr(\Pi_A\rho_\beta)\leq C\ee^{b|A|-cR},
\end{equation}
where the last inequality follows by~\cref{thm:main}. 
\end{proof}

Having established the local indistinguishability of thermally encoded states from the Gibbs state, we now turn to their dynamical stability. We will show not only that the logical information is approximately preserved, but that the entire thermally encoded state is approximately stationary. To this end, we use the logical swap representation of the thermal encoding to relate the rate of evolution of these states to the failure of the physical dynamics to commute with the swap.

\begin{lemma}[Error bound from swap defects]\label{lem:bottleneck}
Let $\cL$ be a Lindblad operator with $\cL(\rho_\beta)=0$, and suppose that $\cL=\sum_i \cN_i$ is a sum of linear maps. Then, for all $t\geq 0$,
\begin{equation}\label{eq:reduction}
\frac{1}{2}\big\|\ee^{t\cL}\circ\cE-\cE\big\|_\diamond\leq\frac{t}{2}\left\|\cL\circ\cE\right\|_\diamond \leq \frac{t}{2}\sup_{\mathrm{R}, \tau} \sum_i\big\|\cN_i(F\Omega F)-F\cN_i(\Omega)F\big\|_1,
\end{equation}
where the supremum runs over reference systems and input states. We call the summands in~\cref{eq:reduction} the \emph{swap defects} of the terms $\cN_i$. 
\end{lemma}

\begin{proof}
We can rewrite the difference of maps in~\cref{eq:reduction} as $\ee^{t\cL}\circ\cE-\cE=\big(\ee^{t\cL}-\id\big)\circ\cE=\int_0^t\dd t'\, \ee^{t'\cL}\circ\cL\circ\cE$. Since $\ee^{t\cL}$ is a channel, it has diamond norm one. Hence, by the submultiplicativity of the diamond norm, the integrand has diamond norm at most $\|\cL\circ\cE\|_\diamond$, which gives the first inequality in~\cref{eq:reduction}. By definition, $\|\cL\circ\cE\|_\diamond = \sup_{\mathrm{R}, \tau}\|((\cL\circ\cE)\otimes\id_{\mathrm{R}})(\tau)\|_1$, so it remains to find an upper bound on $\|(\cL\circ\cE)(\tau)\|_1$ in terms of the $\cN_i$. Since $\cL$ acts only on the qubits in $\cH$, it commutes with $\Tr_{\mathrm{L}'}$, and since $\cL(\rho_\beta)=0$, we have $\cL(\Omega)=\cL(\rho_\beta)\otimes \tau=0$. Therefore, from~\cref{lem:encoder-swap} we have
\begin{equation}
\cL\big(\cE(\tau)\big)=\Tr_{\mathrm{L}'}\big[\cL(F\Omega F)-F\cL(\Omega)F\big],
\end{equation}
and only the failure of $\cL$ to commute with conjugation by $F$ contributes to its trace norm. Splitting $\cL$ into its terms, and using that the partial trace does not increase the trace norm, gives~\cref{eq:reduction}.
\end{proof}

The following lemma bounds the swap defects for the summands $\cN_i$ in the Lindblad operator $\cL$.

\begin{lemma}[Bounds on swap defects]\label{lem:swap-defect}
Let $h$ be a Hermitian operator on $\cH$, let $L_k$ be a family of jump operators on $\cH$, and consider the linear map
\begin{equation*}
\cN(\rho)=-\ii[h,\rho]+\sum_k \Big(L_k\rho L_k^\dagger-\frac{1}{2}\{L_k^\dagger L_k,\rho\}\Big) = -\ii[h, \rho]+\cT(\rho) - \frac{1}{2}\{N, \rho\},
\end{equation*}
where $N\coloneqq\sum_k L_k^\dagger L_k$ and $\cT(\rho) = \sum_k L_k \rho L_k^\dagger$. Then, for every input state $\tau$ on $\HLp\otimes\HR$,
\begin{equation}\label{eq:swap-defect}
\big\|\cN(F\Omega F)-F\cN(\Omega)F\big\|_1\leq 2\|h\|_{\mathrm{th},\tau}+\|N\|_{\mathrm{th},\tau}+2\Big(\|N\| \sum_k\|L_k\|_{\mathrm{th},\tau}^2\Big)^{1/2}.
\end{equation}
\end{lemma}

\begin{proof}
For a Hermitian operator $X$ on $\cH$, let $Y_X=[X,F]\,\Omega F$. Since $[X,F]^\dagger=-[X,F]$, expanding gives
\begin{equation*}
[X,F\Omega F]-F[X,\Omega]F=Y_X-Y_X^\dagger,\qquad\{X,F\Omega F\}-F\{X,\Omega\}F=Y_X+Y_X^\dagger,
\end{equation*}
and, by H\"older's inequality, $\|Y_X\|_1\leq\|[X,F]\Omega^{1/2}\|_2\|\Omega^{1/2}F\|_2=\|X\|_{\mathrm{th},\tau}$. For $X=h$ and $X=N$, this gives the first two terms in~\cref{eq:swap-defect}. For the transition map $\cT$, let $A_k = L_k F\Omega^{1/2}$ and $B_k=FL_k\Omega^{1/2}$, so that $A_k-B_k=[L_k,F]\Omega^{1/2}$ has Hilbert-Schmidt norm $\|L_k\|_{\mathrm{th}}$, and
\begin{equation*}
L_k F\Omega FL_k^\dagger-FL_k\Omega L_k^\dagger F=A_k A_k^\dagger-B_k B_k^\dagger=(A_k-B_k)A_k^\dagger+B_k(A_k-B_k)^\dagger.
\end{equation*}
By H\"older's inequality and the Cauchy-Schwarz inequality, we have
\begin{align*}
    \Big\|\sum_k (L_k F\Omega FL_k^\dagger-FL_k\Omega L_k^\dagger F)\Big\|_1 \leq \Big(\sum_k \|L_k\|_{\mathrm{th}}^2\Big)^{1/2}\bigg(\Big(\sum_k \|A_k\|_2^2\Big)^{1/2}+\Big(\sum_k \|B_k\|_2^2\Big)^{1/2}\bigg)
\end{align*}
Finally, $\sum_k\|A_k\|_2^2=\Tr(FNF\Omega)\leq\|N\|$ and $\sum_k\|B_k\|_2^2=\Tr(N\Omega)\leq\|N\|$, which proves~\cref{eq:swap-defect}.
\end{proof}

If the discrete jump operators $L_k$ are replaced by a continuous family of operators $J_\omega$, where $\omega\in\R$, the same proof applies with the sums replaced by integrals, provided the operator $N = \int\dd\omega\, J_\omega^\dagger J_\omega$ is well-defined and bounded. We will use~\cref{lem:swap-defect} in this generalised form in~\cref{sec:ckg} to control the frequency-dependent jump operators of the CKG Lindblad generator.

\subsection{Proof of \texorpdfstring{\cref{thm:memory}}{the memory theorem}}

The preceding lemmas reduce the problem of bounding the memory time to that of controlling the thermal norms of the Hamiltonian, transition, and decay operators. In particular, \cref{lem:decoder-protected} shows that these norms are themselves controlled directly by the weights $\Tr(\Pi_A\rho_\beta)$ that are constrained by the equilibrium bound of~\cref{thm:main}. Hence, by combining these estimates, we can prove the exponential lower bound on the memory time for volume-quasilocal dynamics.

\memorytime*

\begin{proof}
Suppose that $\|V\|_{\mu_*}\leq\epsilon_*$ and $\beta\in[\beta_*,\infty]$. Then by~\cref{thm:main}, there is a constant $C>0$ independent of $n$, $\beta$, and $V$, such that $\Tr(\Pi_A \,\rho_\beta)\leq C\ee^{b|A|-cR}$ for every set $A$ of qubits. We assume without loss of generality that $C\geq 1$.

To accommodate generators whose terms decay at an arbitrary exponential rate $\lambda>0$, use the trivial bound $\Tr(\Pi_A\rho_\beta)\leq1$ and apply the inequality $\min\{1,y\}\leq y^a$ that holds for every $y\geq 0$ and $0\leq a\leq 1$: with $\zeta=\min\{1,2\lambda/b\}$, we obtain
\begin{align}\label{eq:unstable-weight}
    \sqrt{\Tr(\Pi_A\rho_\beta)}\leq\min\big\{1,C\ee^{b|A|-cR}\big\}^{1/2} \leq C^{\zeta/2}\ee^{\zeta b|A|/2-\zeta cR/2} \leq\sqrt C\,\ee^{\lambda|A|-c_\lambda R},
\end{align}
where $c_\lambda=c\zeta/2$, and we used $C\geq 1$ in the inequality $C^{\zeta/2}\leq C^{1/2}$. Writing $\eta=\sqrt C\,\ee^{-c_\lambda R}$, it follows from~\cref{lem:decoder-protected} that every operator $X_A$ supported in $A$ satisfies $\|X_A\|_{\mathrm{th},\tau}\leq 2\eta\,\ee^{\lambda|A|}\|X_A\|$ for any input state $\tau$.

We now bound the swap defects of the terms of the Lindblad generator~\cref{eq:GKLS} using~\cref{lem:swap-defect}. For the Hamiltonian part, $\|H_0\|_{\mathrm{th}}=0$ and the subadditivity of $\|\cdot\|_{\mathrm{th}}$ give
\begin{equation*}
    2\Big\|H_0+\sum_\alpha h_\alpha\Big\|_{\mathrm{th}}\leq4\eta\sum_\alpha\ee^{\lambda|A_\alpha|}\|h_\alpha\|.
\end{equation*}
For the dissipative part, write $L_k=\sum_A L_{k,A}$ and set $M_k\coloneqq\sum_A\ee^{\lambda|A|}\|L_{k,A}\|$. We then have $\|L_k\|\leq M_k$ and $\|L_k\|_{\mathrm{th}}\leq2\eta M_k$. Since $L_{k,A}^\dagger L_{k,A'}$ is supported on $A\cup A'$, whose cardinality is at most $|A|+|A'|$, we also have
\begin{align*}
    \|L_k^\dagger L_k\|_{\mathrm{th}}  \leq\sum_{A,A'} \|L_{k,A}^\dagger L_{k,A'}\|_{\mathrm{th}}   \leq 2\eta\sum_{A,A'}\ee^{\lambda(|A|+|A'|)}\|L_{k,A}\| \|L_{k,A'}\| = 2\eta M_k^2.
\end{align*}
By~\cref{lem:swap-defect}, the swap defect of the dissipator $\cN_k(\rho)\coloneqq L_k\rho L_k^\dagger-\frac{1}{2}\{L_k^\dagger L_k, \rho\}$ associated with $L_k$ is thus at most $\|L_k^\dagger L_k\|_{\mathrm{th}}+2\|L_k\|\|L_k\|_{\mathrm{th}}\leq6\eta M_k^2$. Combining the bounds on the Hamiltonian and dissipative parts using~\cref{eq:reduction}, we obtain $\|\cL(\cE(\tau))\|_1\leq6\eta\,\Gamma_\lambda$, where $\Gamma_\lambda$ is the strength of the generator defined in~\cref{eq:Gamma}. Since this estimate holds for all input states, \cref{eq:reduction} gives
\begin{equation*}
    \frac{1}{2}\big\|\ee^{t\cL}\circ\cE-\cE\big\|_\diamond\leq3\sqrt C\,t\,\Gamma_\lambda\ee^{-c_\lambda R}.
\end{equation*}
Taking $K=3\sqrt C$ establishes both~\cref{eq:memory} and the claimed lower bound on the memory time.
\end{proof}

\section{Memory under the CKG sampler}\label{sec:ckg}

In this section we use the framework developed in~\cref{sec:memory} to prove~\cref{thm:ckg}. Along the way, we establish several structural properties of the low-energy band and the Gibbs state that depend only on the equilibrium properties of the system, and use these to prove the uniform logical--syndrome decoupling bound of~\cref{prop:thermal-decoupling}.

The main difficulty in proving~\cref{thm:ckg} is that the jump operators of the CKG sampler are weighted averages of Heisenberg-evolved couplings over times of order $\beta$, and the supports of these operators need not remain small at large times. In particular, on expander graphs, whose diameter is logarithmic in the system size, even a conventional light-cone estimate can allow an initially local operator to spread throughout the system on a time scale much shorter than the memory time. Rather than controlling this spreading, we use part~\cref{thm:main-c} of~\cref{thm:main} to control the action of the time-evolved operators on the encoded logical states.

The resulting bounds deteriorate as $\beta$ increases, since the couplings are averaged over increasingly long times. To obtain a bound on the memory time that holds uniformly down to zero temperature, we therefore use separate arguments at moderate and low temperatures. At moderate temperatures, we show that the jump operators approximately commute with the logical swap, despite their potentially large supports. At low temperatures, we instead exploit that the encoded states lie close to the low-energy subspace spanned by the $2^k$ lowest eigenstates of $H$. Within this subspace, the couplings act approximately as scalars, while transitions out of it are suppressed by detailed balance.

\subsection{Ingredients}

\paragraph{Equilibrium input.} 
For either of the code families in~\cref{sec:main}, let $R$ be the corresponding length scale and let $\beta_*,\mu_*,\epsilon_*,b,c,$ and $C$ be the constants of~\cref{thm:main}. The construction of these constants in~\cref{sec:zeroT} ensures that $\beta_*\geq 1$, $\mu_*\geq\max\{b/2,\log 2+w^2\}$, $\epsilon_*\leq 1$, and $C\geq 1$. Throughout this section, we assume that $\|V\|_{\mu_*}\leq \epsilon_*$ and $\beta\geq \beta_*$, so that~\cref{thm:main} applies. In particular, for every set $A$ of qubits and every single-qubit operator $O$, part~\cref{thm:main-c} of~\cref{thm:main} gives
\begin{equation}\label{eq:ckg-eq}
\big\|\Pi_AO(t)\rho_\beta^{1/2}\big\|_2=\sqrt{\Tr\big(\Pi_A O(t)\rho_\beta O(t)^\dagger\big)}\leq \|O\|\,\Delta\,\ee^{\mu_*|A|},
\end{equation}
for every $\beta\in[\beta_*,\infty]$ and every $t\in\R$, where $\Delta\coloneqq\sqrt{C}\,\ee^{-cR/2}$, $O(t)=\ee^{\ii tH}O\ee^{-\ii tH}$, and we used that $b\leq 2\mu_*$.

To prove uniform stability down to zero temperature, we divide the temperature range $[\beta_*,\infty]$ into two regimes, with moderate temperatures corresponding to $\beta\leq\beta_{\mathrm{c}}$, and low temperatures to $\beta\geq\beta_{\mathrm{c}}$, where the crossover temperature is defined as $\beta_{\mathrm{c}}\coloneqq n+cR$. As discussed below~\cref{thm:main}, since $R=O(d)$, where $d\leq n$ is the code distance, we have $\beta_{\mathrm{c}}=\Theta(n)$. Moreover, our choice of constants ensures that $cR\geq11\log n$ for all sufficiently large $n$, and hence $\Delta\leq\sqrt{C}\,n^{-11/2}$ in this range. Consequently, for all sufficiently large $n$,
\begin{equation}\label{eq:ckg-large-consequences}
n\geq\max\{n_{\mathrm{G}},\ee^{\mu_*},8\},\qquad \beta_{\mathrm{c}}\geq\beta_*,\qquad 4n\beta_{\mathrm{c}}\Delta\leq 1,\qquad n\Delta\leq 1/100,
\end{equation}
where $n_{\mathrm{G}}$ is defined in~\cref{prop:ckg-gap} below. Until~\cref{sec:ckg-proof}, we assume that $n$ is sufficiently large for these conditions and $cR\geq 11\log n$ to hold, except in~\cref{lem:ckg-band,lem:ckg-structure}, where we state explicitly the weaker hypotheses needed to establish the structural properties of the low-energy band.

\paragraph{Logical commutators.}
We make use of the logical swap framework from~\cref{sec:memory} to control the effect of physical operators on encoded logical states. Recall that for an input state $\tau$ on $\HLp\otimes\HR$, the thermal norm is defined as $\|X\|_{\mathrm{th},\tau}=\|[X,F]\Omega^{1/2}\|_2$, where $F$ is the logical swap operator and $\Omega=\tau\otimes\rho_\beta$. 

Combining~\cref{lem:decoder-protected,eq:ckg-eq}, we obtain $\|[X,F]O(t)\Omega^{1/2}\|_2 \leq 2\|X\|\|O\|\Delta\ee^{\mu_*|A|}$ for every operator $X$ supported on $A$ and every single-qubit operator $O$. In particular, taking $O=I$ gives $\|X\|_{\mathrm{th},\tau}\leq2\|X\|\Delta\ee^{\mu_*|A|}$, and since $\ee^{\mu_*}\leq n$ we have
\begin{equation}\label{eq:ckg-commutators}
    \|O\|_{\mathrm{th},\tau}\leq2n\|O\|\Delta
\end{equation}
for every single-qubit operator $O$. Moreover, as $[H_0,F]=0$, summing over the terms of $V$ gives
\begin{equation}\label{eq:ckg-commutator-inserted}
    \|[H,F]O(t)\Omega^{1/2}\|_2 \leq 2\|O\|\Delta\sum_A\ee^{\mu_*|A|}\|V_A\| \leq 2n\|O\|\|V\|_{\mu_*}\Delta.
\end{equation}
In particular, taking $O=I$ gives
\begin{equation}\label{eq:ckg-delta-H}
    \|H\|_{\mathrm{th},\tau} \leq 2n\|V\|_{\mu_*}\Delta.
\end{equation}
The bounds~\cref{eq:ckg-commutator-inserted,eq:ckg-delta-H} are uniform in $\tau$, $\beta$, and $t$, and do not require the large-system assumptions of~\cref{eq:ckg-large-consequences}.

The last bound already suffices to control the Hamiltonian contribution to the CKG generator in both temperature regimes. Indeed, since $[H,\rho_\beta]=0$, the Hamiltonian evolution alone leaves the Gibbs state invariant. Applying~\cref{lem:bottleneck} to its generator $-\ii[H,\cdot\,]$, and bounding the corresponding swap defect by~\cref{lem:swap-defect}, we obtain
\begin{equation}\label{eq:ckg-H-rate}
    \big\|[H,\cdot\,]\circ\cE\big\|_\diamond\leq 2\sup_{\mathrm{R},\tau}\|H\|_{\mathrm{th},\tau}\leq 4n\|V\|_{\mu_*}\Delta.
\end{equation}
It therefore remains to control the action of the bath on the thermally encoded states. 

In what follows, we retain the dependence on $\|V\|_{\mu_*}$ when establishing structural properties of the perturbed Hamiltonian and its Gibbs state, and use $\|V\|_{\mu_*}\leq1$ when deriving uniform bounds on the action of the bath.

\paragraph{The CKG generator.} Recall from~\cref{def:ckg} that the CKG Lindblad generator is given by $\cL_\beta = -\ii[H, \cdot]+\cL_\beta^{\mathrm{B}}$, where $\cL_\beta^{\mathrm{B}}\coloneqq\sum_{x=1}^{N_{\mathrm{c}}}\cM_{O_x}$ is the bath part of the generator, and the couplings $O_1,\dots,O_{N_{\mathrm{c}}}$ in~\cref{eq:ckg-L} are Hermitian single-qubit operators satisfying $\|O_x\|\leq 1$, with $N_{\mathrm{c}}\leq3n$. For each coupling $O$, the corresponding contribution to the bath generator is $\cM_O(\rho)=-\ii[B_O,\rho]+\cT_O(\rho)-\frac{1}{2}\{N_O,\rho\}$, where the coherent term $B_O$, transition map $\cT_O$, and decay operator $N_O$ are each quadratic in the jump operators $J_\omega =\gamma_\beta(\omega)^{1/2}\widehat{O}(\omega)$, and are defined in~\cref{eq:ckg-B}.

In our analysis of the CKG dynamics, we assume that the transition weights $\gamma_\beta:\R\to[0,1]$ satisfy the following shifted form of the detailed balance condition,
\begin{equation}\label{eq:ckg-weight}
\gamma_\beta(-\omega-1/\beta)=\ee^{\beta\omega+1/2}\gamma_\beta(\omega),
\end{equation}
for all $\beta>0$ and $\omega\in\R$. To extend the memory bound to zero temperature, we additionally require that the limit
\begin{equation}\label{eq:ckg-weight-limit}
\gamma_\infty(\nu)\coloneqq\lim_{\beta\to\infty}\mathbb{E}\,\gamma_\beta(\nu+g/\beta)
\end{equation}
exists for every $\nu\in\R$, where $g$ is a standard normal random variable. The following proposition collects the properties of the CKG generator that hold under these assumptions, and that we use in the proof.

\begin{restatable}[Properties of the CKG generator]{proposition}{ckgproperties}\label{prop:ckg-properties}
Let $H$ and $O$ be Hermitian operators on a finite-dimensional Hilbert space, and let $\beta>0$. Suppose that the transition weights $\gamma_\beta:\R\to[0,1]$  satisfy the shifted detailed balance condition~\cref{eq:ckg-weight}. Then the following hold.
\begin{enumerate}[label=(\roman*)]
\item\label{ckg-prop-stationary} \emph{Stationarity.} The map $\cM_O$ is a Lindblad generator and $\cM_O(\rho_\beta)=0$. In particular, $\cL_\beta(\rho_\beta)=0$.
\item\label{ckg-prop-jumps} \emph{Jump operators.} $N_O\leq\|O\|^2 I$, and $\cT_O(I)=\int\dd\omega\, J_\omega J_\omega^\dagger\leq\|O\|^2 I$.
\item\label{ckg-prop-balance} \emph{Pointwise detailed balance.} For every $\omega\in\R$, $J_\omega\rho_\beta^{1/2}=\rho_\beta^{1/2}J_{-\omega-1/\beta}^\dagger$.
\item\label{ckg-prop-centre} \emph{Shift invariance.} For every $c\in\R$, the map is invariant under a shift by $c$, that is $\cM_{O-cI}=\cM_O$.
\item\label{ckg-prop-coherent} \emph{Uniform bounds.} The generator satisfies $\|\cM_O\|_\diamond\leq 3\|O\|^2$.
Moreover, write $N_O(t)=\ee^{\ii tH}N_O\ee^{-\ii tH}$ and let $\mathcal{J}$ be a linear map from operators to a normed space satisfying $\|\mathcal{J}(X)\|\leq\|X\|$. If, for some $\delta\geq 0$, $\|\mathcal{J}(N_O(t))\|\leq \delta(1+|t|/\beta)$ for all $t\in\R$,
then $\|\mathcal{J}(B_O)\|\leq \|O\|\sqrt{\delta}$.
\item\label{ckg-prop-limit} \emph{Zero-temperature limit.} If the transition weights also have finite limits as in~\cref{eq:ckg-weight-limit}, then, for any fixed finite collection of Hermitian coupling operators, $\cL_\beta$ converges in diamond norm to a Lindblad $\cL_\infty$. Moreover, for every $t\geq 0$, we have $\lim_{\beta\to\infty}\|\ee^{t\cL_\beta}-\ee^{t\cL_\infty}\|_\diamond=0$. In particular, the transition weights $\gamma_\beta^{\mathrm{M}}$, $\gamma_\beta^{\mathrm{G}}$, and $\gamma_\beta^{\mathrm{Gl}}$ of~\cref{eq:ckg-weight-examples} satisfy~\cref{eq:ckg-weight-limit}.
\end{enumerate}
\end{restatable}

Parts~\crefrange{ckg-prop-stationary}{ckg-prop-centre} of~\cref{prop:ckg-properties} are standard properties of the CKG construction~\cite{CKG23} or elementary consequences thereof. In~\cref{app:ckg}, we give a self-contained proof of these properties and establish the uniform bounds and zero-temperature limit of parts~\cref{ckg-prop-coherent} and~\cref{ckg-prop-limit}.

\paragraph{Spectral stability.}
For the low-temperature argument, we use the following consequence of the spectral-stability theorem of Yin and Lucas~\cite{YL25}, which we state in terms of the norm~\cref{eq:norm}.

\begin{restatable}[Stable gap]{proposition}{ckggap}\label{prop:ckg-gap}
Consider the four-dimensional toric code or a family of qLDPC codes satisfying the assumptions of~\cref{sec:main}. There are constants $\epsilon_{\mathrm{G}}>0$ and $n_{\mathrm{G}}$ such that the following holds for every $\mu\geq\log 2+w^2$, every code of the family with $n\geq n_{\mathrm{G}}$, and every perturbation $V$ with $\|V\|_\mu\leq\epsilon_{\mathrm{G}}$: the eigenvalues $E_1\leq E_2\leq\cdots$ of $H_0+V$, counted with multiplicity, satisfy $E_{2^k+1}-E_{2^k}\geq 1$.
\end{restatable}

The proof of~\cref{prop:ckg-gap} is given in~\cref{app:gap}. Note that the gap of the unperturbed code Hamiltonians is at least 2 and their $2^k$ code states are exactly degenerate. By our choice of the perturbation thresholds (see~\cref{rem:insertion-thresholds}), $\epsilon_*\leq\epsilon_{\mathrm{G}}$ and $\mu_*\geq\log 2+w^2$, so the gap bound applies whenever $\|V\|_{\mu_*}\leq\epsilon_*$ and $n\geq n_{\mathrm{G}}$.

\subsection{Moderate temperatures}\label{sec:ckg-moderate}

Throughout this subsection, we consider moderate temperatures, with $\beta\in[\beta_*,\beta_{\mathrm{c}}]$, fix an arbitrary input state $\tau$, and write $\delta\coloneqq4n\beta\Delta$. By~\cref{lem:swap-defect}, controlling the action of the bath on the encoded states reduces to bounding the thermal norms of the jump operators, the decay operator, and the coherent term. In particular, the bound on the coherent correction $B_O$ provided by~\cref{prop:ckg-properties}\cref{ckg-prop-coherent} requires control of the decay operator at arbitrary real times. To this end, we first show that a time-evolved coupling $O(t)$ commutes with the logical swap up to an error, measured in the thermal norm, that grows at most linearly in $|t|$. A related strategy was recently used by Huang~\cite[Lemma~6]{Huang26} to establish slow mixing of the CKG Gibbs sampler for the quantum Curie--Weiss model.

\begin{lemma}[Thermal norm of time-evolved couplings]\label{lem:ckg-realtime}
For every operator $O$ acting on a single qubit and every $t\in\R$,
\begin{equation}\label{eq:ckg-realtime}
    \big\|O(t)\big\|_{\mathrm{th}}\leq 2n\big(1+2|t|\|V\|_{\mu_*}\big)\,\|O\|\,\Delta.
\end{equation}
\end{lemma}

\begin{proof}
By writing $O(t) = \ee^{\ii tH}O\ee^{-\ii tH}$ and using standard commutator identities, we find $[O(t), F] = \ee^{\ii t H}[O, F]\ee^{-\ii tH}+O(t)(F-F(t))-(F-F(t))O(t)$. The first term captures the failure of the coupling itself to commute with the logical swap, while the other two arise from the non-commutativity of the Hamiltonian evolution with the swap. After multiplying from the right by $\Omega^{1/2}$, which commutes with $H$, \cref{eq:ckg-commutators} gives $\|\ee^{\ii t H}[O, F]\ee^{-\ii tH}\Omega^{1/2}\|_2=\|O\|_{\mathrm{th}}\leq 2n\|O\|\Delta$ for the first term. Using $F(t)-F=\ii\int_0^t\dd t'\, \ee^{\ii t'H}[H,F]\ee^{-\ii t'H}$, we find for the second term that  
\begin{align*}
\left\|O(t)\int_0^t\dd t'\,\ee^{\ii Ht'}[H,F]\ee^{-\ii Ht'}\Omega^{1/2}\right\|_2 \leq \int_0^t\dd t'\,\big\|O(t-t')[H,F]\Omega^{1/2}\big\|_2 \leq |t|\|O\|\big\|[H,F]\Omega^{1/2}\big\|_2,
\end{align*}
while the third term gives
\begin{align*}
\left\|\int_0^t\dd t'\,\ee^{\ii Ht'}[H,F]\ee^{-\ii Ht'}O(t)\Omega^{1/2}\right\|_2 \leq \int_0^t\dd t'\,\big\|[H,F]O(t-t')\Omega^{1/2}\big\|_2 \leq |t|\sup_{t'\in\R}\big\|[H,F]O(t')\Omega^{1/2}\big\|_2.
\end{align*}
By~\cref{eq:ckg-commutator-inserted,eq:ckg-delta-H}, both terms are at most $2n|t|\|O\|\|V\|_{\mu_*}\Delta$. Adding these contributions gives~\cref{eq:ckg-realtime}.
\end{proof}

The preceding lemma and Parseval's theorem show that the jump operators approximately commute with the logical swap in the thermal norm. Since this norm is not submultiplicative, extending this conclusion to the decay operator requires an additional argument based on pointwise detailed balance.

\begin{lemma}[Jump operators and the logical swap]\label{lem:ckg-swap-jumps} Let $O$ be a coupling operator and let $\delta = 4n\beta\Delta$. For every time $t\in\R$,
\begin{equation}\label{eq:ckg-swap-jumps}
\int\dd\omega\, \big\|J_\omega(t)\big\|_{\mathrm{th}}^2\leq \delta^2\left(1+\frac{|t|}{\beta}\right)^2,\qquad\int\dd\omega\, \big\|J_\omega(t)^\dagger\big\|_{\mathrm{th}}^2\leq \delta^2\left(1+\frac{|t|}{\beta}\right)^2,
\end{equation}
and $\|N_O(t)\|_{\mathrm{th}}\leq 2\delta\,(1+|t|/\beta)$.
\end{lemma}

\begin{proof}
By the definition of the operator Fourier transform, the time-evolved jump operators are given by $J_\omega(t)=(\gamma_\beta(\omega)/2\pi)^{1/2}\int\dd t'\, f_\beta(t')\,\ee^{-\ii\omega t'}O(t'+t)$. Since $\gamma_\beta\leq 1$, $\|O\|\leq1$, and $\|V\|_{\mu_*}\leq1$, Parseval's theorem for the operator-valued function $t'\mapsto f_\beta(t')[O(t'+t),F]\Omega^{1/2}$ and~\cref{lem:ckg-realtime} give
\begin{equation*}
\int\dd\omega\, \big\|J_\omega(t)\big\|_{\mathrm{th}}^2\leq\int\dd t'\, f_\beta(t')^2\,\big\|O(t'+t)\big\|_{\mathrm{th}}^2\leq(2n\Delta)^2\int\dd t'\, f_\beta(t')^2\big(1+2|t'+t|\big)^2.
\end{equation*}
Since $f_\beta^2$ is the normal density with variance $\beta^2/4$, we can bound the integral directly as
\begin{equation*}
    \int\dd t'\, f_\beta(t')^2\big(1+2|t'+t|\big)^2 \leq \int\dd t'\, f_\beta(t')^2\big(1+2|t'|+2|t|\big)^2 \leq 4(\beta+|t|)^2,
\end{equation*}
where in the second inequality we computed the moments and used $\beta\geq 1$. The second bound in~\cref{eq:ckg-swap-jumps} follows in the same way, since $J_\omega^\dagger=\gamma_\beta(\omega)^{1/2}\widehat{O}(-\omega)$.

For the bound on $N_O(t)$, we use the following form of the Cauchy-Schwarz inequality for square-integrable families of operators $X_\omega$ and $Y_\omega$:
\begin{equation}\label{eq:ckg-cs}
\left\|\int\dd\omega\, X_\omega Y_\omega\right\|_2\leq\left\|\int\dd\omega\, X_\omega X_\omega^\dagger\right\|^{1/2}\left(\int\dd\omega\, \|Y_\omega\|_2^2\right)^{1/2}.
\end{equation}
Indeed, writing $Z=\int\dd\omega\,X_\omega Y_\omega$, we have
\begin{align*}
\|Z\|_2^2 ={}& \int\dd\omega\,\Tr\big((X_\omega^\dagger Z)^\dagger Y_\omega\big) \leq\left(\int\dd\omega\,\|X_\omega^\dagger Z\|_2^2\right)^{\frac{1}{2}}\left(\int\dd\omega\,\|Y_\omega\|_2^2\right)^{\frac{1}{2}}\\
={}& \left(\Tr\left(Z^\dagger\left(\int\dd\omega\,X_\omega X_\omega^\dagger\right)Z\right)\right)^{\frac{1}{2}}\left(\int\dd\omega\,\|Y_\omega\|_2^2\right)^{\frac{1}{2}} \leq\|Z\|_2\left\|\int\dd\omega\,X_\omega X_\omega^\dagger\right\|^{\frac{1}{2}}\left(\int\dd\omega\,\|Y_\omega\|_2^2\right)^{\frac{1}{2}}.
\end{align*}
Dividing by $\|Z\|_2$ (the case $Z=0$ being trivial) gives~\cref{eq:ckg-cs}. Moreover, applying~\cref{eq:ckg-cs} to $X_\omega^\dagger$ and $Y_\omega^\dagger$ gives the counterpart $\|\int\dd\omega\,Y_\omega X_\omega\|_2\leq\|\int\dd\omega\,X_\omega^\dagger X_\omega\|^{1/2}(\int\dd\omega\,\|Y_\omega\|_2^2)^{1/2}$.
Next, we write
\begin{equation*}
[N_O(t),F]\,\Omega^{1/2}=\int\dd\omega\, J_\omega(t)^\dagger\,[J_\omega(t),F]\,\Omega^{1/2}+\int\dd\omega\, [J_\omega(t)^\dagger,F]\,J_\omega(t)\,\Omega^{1/2}.
\end{equation*}
Since $\int\dd\omega\, J_\omega(t)^\dagger J_\omega(t)=N_O(t)\leq I$ by~\cref{prop:ckg-properties}\cref{ckg-prop-jumps}, \cref{eq:ckg-cs} bounds the first integral by $\big(\int\dd\omega\, \big\|J_\omega(t)\big\|_{\mathrm{th}}^2\big)^{1/2}\leq\delta\,(1+|t|/\beta)$. For the second integral, pointwise detailed balance (\cref{prop:ckg-properties}\cref{ckg-prop-balance}) gives $J_\omega(t)\Omega^{1/2}=\Omega^{1/2}J_{-\omega-1/\beta}(t)^\dagger$, so the adjoint counterpart of ~\cref{eq:ckg-cs} gives
\begin{equation*}
    \left\|\int\dd\omega\, [J_\omega(t)^\dagger,F]\,J_\omega(t)\Omega^{1/2}\right\|_2 \leq \left\|\int\dd\omega\, J_{-\omega-1/\beta}(t) J_{-\omega-1/\beta}(t)^\dagger \right\|^{1/2}\left(\int\dd\omega\, \big\|J_\omega(t)^\dagger\big\|_{\mathrm{th}}^2\right)^{1/2}.
\end{equation*}
Changing variables to $\nu=-\omega-1/\beta$ and using $\int\dd\nu\,J_\nu(t)J_\nu(t)^\dagger\leq I$ by~\cref{prop:ckg-properties}\cref{ckg-prop-jumps}, we find that this term is also bounded by $\delta\,(1+|t|/\beta)$. Adding the two contributions gives the claimed bound on $\|N_O(t)\|_{\mathrm{th}}$.
\end{proof}

\begin{proposition}[Moderate temperatures]\label{prop:ckg-moderate}
Let $\beta\in[\beta_*,\beta_{\mathrm{c}}]$. Then $\delta\leq 1$, and
\begin{equation}\label{eq:ckg-moderate}
    \|\cL_\beta^{\mathrm{B}}\circ\cE\|_\diamond\leq 24 n\sqrt{\delta}\leq 48 n^{3/2}(\beta_{\mathrm{c}}\Delta)^{1/2}.
\end{equation}
\end{proposition}

\begin{proof}
By~\cref{prop:ckg-properties}\cref{ckg-prop-stationary}, the bath generator leaves the Gibbs state invariant, so~\cref{lem:bottleneck} applies and it suffices to bound the swap defect associated with each coupling $O$. The continuous form of~\cref{lem:swap-defect} gives
\begin{equation*}
    \big\|\cM_O(F\Omega F)-F\cM_O(\Omega)F\big\|_1\leq 2\|B_O\|_{\mathrm{th}}+\|N_O\|_{\mathrm{th}}+2\left(\|N_O\|\int\dd\omega\,\|J_\omega\|_{\mathrm{th}}^2\right)^{1/2}.
\end{equation*}
Using $\|N_O\|\leq1$ and the estimates of~\cref{lem:ckg-swap-jumps} at $t=0$, the last two terms are bounded by $4\delta$. To bound the coherent contribution, we exploit the control of the thermal norm of $N_O(t)$ at arbitrary real times. The linear map $\mathcal{J}(X)=\frac{1}{2}[X,F]\Omega^{1/2}$ satisfies $\|\mathcal{J}(X)\|_2\leq\|X\|$, and by~\cref{lem:ckg-swap-jumps}, $\|\mathcal{J}(N_O(t))\|_2=\frac{1}{2}\|N_O(t)\|_{\mathrm{th}}\leq\delta\,(1+|t|/\beta)$ for all $t\in\R$. We can thus apply~\cref{prop:ckg-properties}\cref{ckg-prop-coherent} to obtain $\|B_O\|_{\mathrm{th}}=2\|\mathcal{J}(B_O)\|_2\leq 2\sqrt{\delta}$.

Combining the coherent and dissipative contributions gives a swap defect of at most $4\sqrt{\delta}+4\delta\leq 8\sqrt{\delta}$ for each coupling, where we used that $\delta=4n\beta\Delta\leq4n\beta_{\mathrm{c}}\Delta\leq1$ by~\cref{eq:ckg-large-consequences}. Since this estimate is uniform in the input state $\tau$, summing over the $N_{\mathrm{c}}\leq3n$ couplings yields~\cref{eq:ckg-moderate}.
\end{proof}

The bound of~\cref{prop:ckg-moderate} deteriorates as $\beta$ increases, reflecting the increasingly long times over which the couplings are averaged in the construction of the jump operators. In the following subsection, we overcome this limitation by exploiting the stability of the spectral gap at low temperatures.

\subsection{Low temperatures}\label{sec:ckg-low}

To obtain a bound that does not deteriorate as $\beta$ increases, we adopt a different approach in the low-temperature regime $\beta\geq\beta_{\mathrm{c}}$. We first show that thermally encoded states are supported on the low-energy band, up to an exponentially small correction (\cref{lem:ckg-band}). We then characterise the structure of the band in decoder coordinates (\cref{lem:ckg-structure}) and show that local couplings act approximately as scalars within this band. Together with the suppression of transitions out of the band by detailed balance, this allows us to establish an exponentially small bound on the action of the bath generator on states supported on the band (\cref{lem:ckg-band-rate}).

\begin{figure}
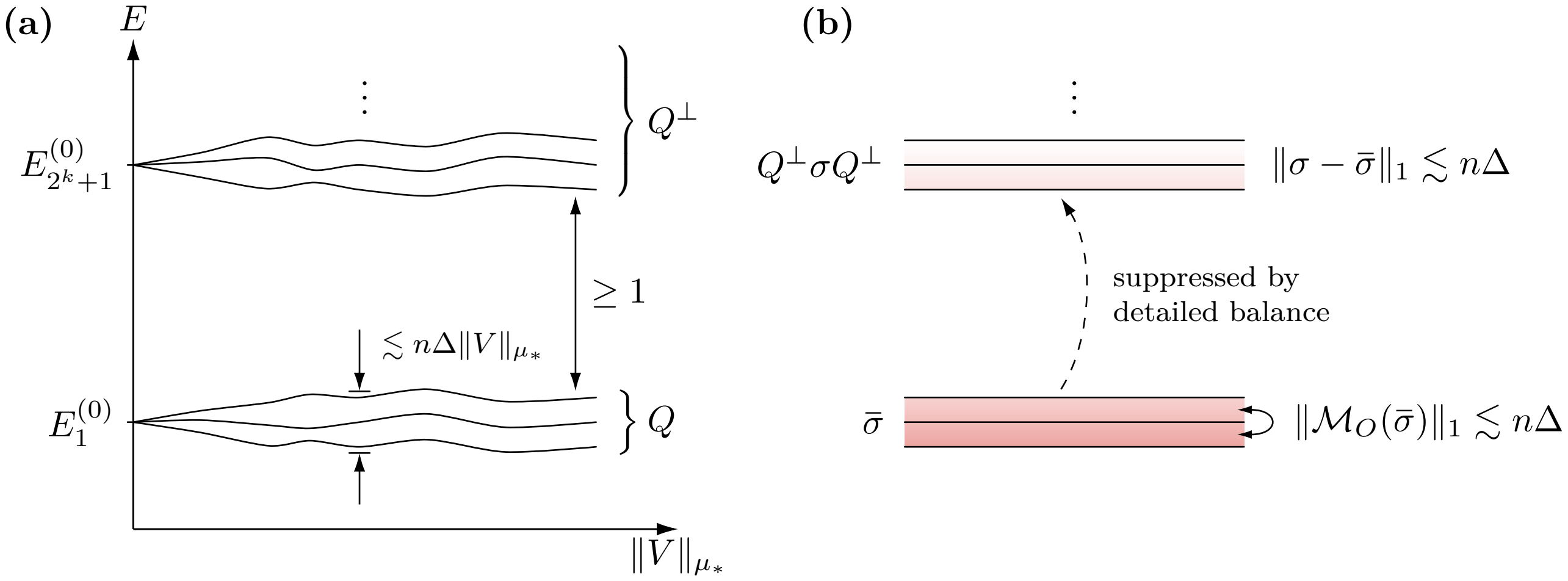

\centering
\figurefile{Figures/stability.tikz}{The action of the CKG generator at low temperatures}
\caption{\textbf{Spectral stability.} The low-energy band has exponentially small width and is separated from the rest of the spectrum by a stable gap. At low temperatures, thermally encoded states are concentrated on this band, within which local couplings act approximately as scalars. We use these effects in tandem to control the action of the CKG Lindblad generator on the encoded logical states for $\beta\geq\beta_{\mathrm{c}}$.}\label{fig:stability}
\end{figure}

\paragraph{Structure of the low-energy band.} The following structural properties of the perturbed Hamiltonian and its Gibbs state rely only on the equilibrium estimates of~\cref{thm:main}, the decoder, and the stability of the spectral gap. In particular, they are independent of the choice of thermal dynamics. Since we will also use these properties to establish the decoupling bound of~\cref{prop:thermal-decoupling}, we formulate the following two lemmas without the standing large-system assumptions of~\cref{eq:ckg-large-consequences}.

Let $E_1\leq E_2\leq\cdots\leq E_{2^n}$ be the eigenvalues of $H=H_0+V$, counted with multiplicity, and suppose that $E_{2^k+1}-E_{2^k}\geq1$. This condition is guaranteed by~\cref{prop:ckg-gap} under the standing large-system assumptions of~\cref{eq:ckg-large-consequences}, but the following arguments require only the gap itself. Let $Q$ be the spectral projector onto the subspace spanned by the first $2^k$ eigenvectors of $H$, and let $Q^\perp=I-Q$. For $V=0$, this band is the ground-state subspace of $H_0$; in general, the perturbation can lift the degeneracy, but the width of the band is exponentially small (see~\cref{lem:ckg-structure,fig:stability} and~\cite{YL25}). Whenever the gap above the band is at least one, every eigenstate supported on $Q^\perp$ has energy at least $E_1+1$, so
\begin{equation}\label{eq:ckg-gap-inequality}
Q^\perp\leq(H-E_1)^2.
\end{equation}
Moreover, whenever the gap above the band is at least one, $Q^\perp$ projects onto at most $2^n$ eigenvectors of $H$, with eigenvalues at least $E_1+1$, and the partition function is at least $\ee^{-\beta E_1}$. Hence $\Tr_{\mathrm{P}}(Q^\perp\rho_\beta)\leq 2^n\ee^{-\beta}$ for every finite $\beta\geq\beta_*$. In particular, for $\beta\geq\beta_{\mathrm{c}}$,
\begin{equation}\label{eq:ckg-band-tail}
\Tr_{\mathrm{P}}(Q^\perp\rho_\beta)\leq 2^n\ee^{-\beta}\leq 2^n\ee^{-n-cR}\leq\ee^{-cR}\leq\Delta^2,
\end{equation}
where we used $\beta_{\mathrm{c}}=n+cR$ and $C\geq 1$. At zero temperature, the Gibbs state $\rho_\infty$ is proportional to the projector onto the ground state subspace, so the left-hand side of~\cref{eq:ckg-band-tail} vanishes. We next show that this concentration on the low-energy band is preserved by the thermal encoding, up to an exponentially small correction.

\begin{lemma}[Concentration on the low-energy band]\label{lem:ckg-band}
Suppose that $E_{2^k+1}-E_{2^k}\geq 1$, and let $Q$ be the spectral projector onto the low-energy band spanned by the first $2^k$ eigenvectors of $H$. For every $\beta\in[\beta_*,\infty]$ and every input state $\tau$ on $\HLp\otimes\HR$, we have
\begin{equation}\label{eq:ckg-band-commutator}
    \Tr_{\mathrm{P}}(Q^\perp\rho_\beta)\leq 2^n\ee^{-\beta}\quad\text{and}\quad  \|Q\|_{\mathrm{th}}\leq\|H\|_{\mathrm{th}} .
\end{equation}
Moreover, for $\beta\geq\beta_{\mathrm{c}}$, the thermally encoded state $\sigma_{\mathrm{PR}}\coloneqq\cE(\tau)$ satisfies
\begin{equation}\label{eq:ckg-band-distance}
    \|\sigma-\overbar{\sigma}\|_1\leq 6n\Delta,
\end{equation}
where $\overbar{\sigma}\coloneqq Q\sigma Q$, and at zero temperature we additionally have $\Tr_{\mathrm{PR}}(Q^\perp\sigma)\leq 4n^2\|V\|_{\mu_*}^2\Delta^2$.
\end{lemma}

\begin{proof}
The bound on $\Tr_{\mathrm{P}}(Q^\perp\rho_\beta)$ was established in~\cref{eq:ckg-band-tail} above using only the gap above the band, so we turn to the second part of~\cref{eq:ckg-band-commutator}. 

Since the spectral projector $Q$ need not be local, \cref{eq:ckg-commutators} does not give a useful bound on its thermal norm. Instead, we use the gap above the band to relate it to the thermal norm of $H$. For an operator $X$ on $\cH\otimes\HLp\otimes\HR$, write $X_{ij}\coloneqq(\bra{i}\otimes I_{\mathrm{L'R}})X(\ket{j}\otimes I_{\mathrm{L'R}})$ for its operator-valued matrix elements in the eigenbasis of $H$. Since the gap above the low-energy band is at least one, the diagonal elements $q_i\coloneqq\bra{i}Q\ket{i}$ of the projector satisfy $|q_i-q_j|\leq|E_i-E_j|$, hence
\begin{equation*}
    \|[Q,X]\|_2^2=\sum_{i,j}|q_i-q_j|^2\|X_{ij}\|_2^2\leq\sum_{i,j}|E_i-E_j|^2\|X_{ij}\|_2^2=\|[H,X]\|_2^2.
\end{equation*}
Applying this to $X=F\Omega^{1/2}$ and using that $\Omega^{1/2}$ commutes with both $H$ and $Q$, we find $\|Q\|_{\mathrm{th}}\leq\|H\|_{\mathrm{th}}\leq 2n\|V\|_{\mu_*}\Delta$, where the last inequality follows from~\cref{eq:ckg-delta-H}. This proves~\cref{eq:ckg-band-commutator}.

Now, writing $\sigma-\overbar{\sigma}=Q^\perp\sigma+Q\sigma Q^\perp$ and using H\"older's inequality, we have
\begin{equation*}
    \|\sigma-\overbar{\sigma}\|_1\leq 2\big\|Q^\perp\sigma\big\|_1 \leq 2\big\|Q^\perp\sigma^{1/2}\big\|_2 \|\sigma^{1/2}\|_2 = 2\big(\Tr_{\mathrm{PR}}(Q^\perp\sigma)\big)^{1/2}.
\end{equation*}
By~\cref{lem:encoder-swap}, the thermally encoded state can be expressed as $\sigma = \Tr_{\mathrm{L}'}(F\Omega F)$, so
\begin{equation}\label{eq:Q-overlap}
\big(\Tr_{\mathrm{PR}}(Q^\perp\sigma)\big)^{1/2}
=\big\|Q^\perp F\Omega^{1/2}\big\|_2
\leq\big\|FQ^\perp\Omega^{1/2}\big\|_2+\big\|[Q,F]\Omega^{1/2}\big\|_2
= \big(\Tr_{\mathrm{P}}(Q^\perp\rho_\beta)\big)^{1/2}+\big\|Q\|_{\mathrm{th}},
\end{equation}
where we used $Q^\perp F\Omega^{1/2}=FQ^\perp\Omega^{1/2}-[Q,F]\Omega^{1/2}$ and $\Tr\big(Q^\perp \Omega\big) = \Tr\big(Q^\perp\rho_\beta\big)$. The first term, which for $\beta\in[\beta_{\mathrm{c}},\infty]$ is at most $\Delta$ by~\cref{eq:ckg-band-tail}, accounts for the weight of the Gibbs state outside the band, while the second accounts for the failure of the logical swap to preserve the band. Substituting the bound on $\|Q\|_{\mathrm{th}}$ into~\cref{eq:Q-overlap} and using $\|V\|_{\mu_*}\leq1$, we obtain $\big(\Tr_{\mathrm{PR}}(Q^\perp\sigma)\big)^{1/2}\leq 3n\Delta$, which proves~\cref{eq:ckg-band-distance}. At zero temperature, $Q^\perp\rho_\infty=0$, so~\cref{eq:Q-overlap} instead gives $\Tr_{\mathrm{PR}}(Q^\perp\sigma)\leq 4n^2\|V\|_{\mu_*}^2\Delta^2$.
\end{proof}

We now exploit the concentration of encoded states at zero temperature to characterise the band in decoder coordinates. The resulting estimates are independent of temperature. Write $\rho_{\mathrm{S},\infty}\coloneqq\Tr_{\mathrm{L}}(U^\dagger\rho_\infty U)$ for the zero-temperature syndrome marginal and $\cE_\infty$ for the corresponding thermal encoder.

\begin{lemma}[Structure of the low-energy band]\label{lem:ckg-structure}
Suppose that $E_{2^k+1}-E_{2^k}\geq 1$ and $n\|V\|_{\mu_*}\Delta\leq 1/8$, and let $Q$ be as in~\cref{lem:ckg-band}. Let $p$ be the largest eigenvalue of $\rho_{\mathrm{S},\infty}$, let $\ket{\chi}$ be a corresponding unit eigenvector, let $W:\HL\to\cH$ be the isometry defined by $W\ket{\psi}=U(\ket{\psi}\otimes\ket{\chi})$, and let $Q_\chi=WW^\dagger$. Then $\|\cE_\infty-W(\cdot)W^\dagger\|_\diamond = 2(1-p)$ and
\begin{equation}\label{eq:ckg-structure}
p\geq 1-4n^2\|V\|_{\mu_*}^2\Delta^2,\qquad\|Q-Q_\chi\|\leq 3n\|V\|_{\mu_*}\Delta,\qquad E_{2^k}-E_1\leq 3n\|V\|_{\mu_*}\Delta.
\end{equation}
For every Hermitian operator $X$ supported on a set $A$ of qubits, $\bar{x}\coloneqq\Tr_{\mathrm{P}}(X\rho_\infty)$ satisfies
\begin{equation}\label{eq:ckg-scalar}
\|QXQ-\bar{x}Q\|\leq\big(10n\|V\|_{\mu_*}\Delta+2\Delta^2\ee^{2\mu_*|A|}\big)\|X\|.
\end{equation}
In particular, under the assumptions of~\cref{eq:ckg-large-consequences}, $\|QXQ-\bar{x}Q\|\leq 12n\Delta\|X\|$ if $X$ acts on a single qubit.
\end{lemma}

\begin{proof}
By the definition of the thermal encoding, $\cE_\infty(I_{\mathrm{L}}/2^k)\leq(p/2^k)I$. Since $\Tr Q=2^k$, it follows from~\cref{lem:ckg-band} that
\begin{equation}\label{eq:thermal-syndrome-purity}
    1-p\leq\Tr_{\mathrm{P}}\big(Q^\perp\cE_\infty(I_{\mathrm{L}}/2^k)\big)\leq4n^2\|V\|_{\mu_*}^2\Delta^2.
\end{equation}
Moreover, by unitary invariance and multiplicativity of the trace norm, for every operator $Y$ on $\HLp\otimes\HR$ we have $\big\|\big((\cE_\infty-W(\cdot)W^\dagger)\otimes\id_{\mathrm{R}}\big)(Y)\big\|_1=\|Y\|_1\big\|\rho_{\mathrm{S},\infty}-\ket{\chi}\bra{\chi}\big\|_1$. Taking the supremum over $Y$ with $\|Y\|_1=1$, and using the spectral decomposition of $\rho_{\mathrm{S},\infty}$ gives
\begin{equation}\label{eq:E-diamond}
    \|\cE_\infty-W(\cdot)W^\dagger\|_\diamond=\|\rho_{\mathrm{S},\infty}-\ket{\chi}\bra{\chi}\|_1=2(1-p),
\end{equation}
which, together with~\cref{eq:thermal-syndrome-purity}, establishes the claims concerning the zero-temperature syndrome marginal and encoder.

Now let $\omega$ be an arbitrary logical state, write $\Omega_\infty=\omega\otimes\rho_\infty$, and put $G\coloneqq H-E_1$. Since $\rho_{\mathrm{S},\infty}\geq p\ketbra{\chi}$, we have $\cE_\infty(\omega)\geq pW\omega W^\dagger$. Moreover, since $\rho_\infty$ is supported on the ground space of $H$, we have $G\Omega_\infty^{1/2}=0$, so $[H, F]\Omega_\infty^{1/2} = GF\Omega_\infty^{1/2}$. Hence, using~\cref{lem:encoder-swap} to express the thermal encoding in terms of the logical swap, we have
\begin{equation*}
    p\Tr_{\mathrm{P}}\big(G^2W\omega W^\dagger\big) \leq\Tr_{\mathrm{P}}\big(G^2\cE_\infty(\omega)\big) = \Tr_{\mathrm{PL'}}\big(G^2F\Omega_\infty F\big)=\big\|[H,F]\Omega_\infty^{1/2}\big\|_2^2\leq4n^2\|V\|_{\mu_*}^2\Delta^2,
\end{equation*}
where in the final inequality we used~\cref{eq:ckg-delta-H} to bound the thermal norm of $H$. Taking the supremum over logical states $\omega$, and using that $W^\dagger G^2W$ is positive then gives $\|GQ_\chi\|^2 = \sup_\omega \Tr\big(G^2 W\omega W^\dagger\big) \leq (3n\|V\|_{\mu_*}\Delta)^2$, where we used the conservative bound $p\geq1-4n^2\|V\|_{\mu_*}^2\Delta^2\geq3/4$. By~\cref{eq:ckg-gap-inequality} and the fact that $Q$ and $Q_\chi$ are orthogonal projections of equal rank~\cite[Lemma~2.14]{CGW25}, we obtain \begin{equation*}
    \|Q-Q_\chi\|=\|Q^\perp Q_\chi\|\leq\|GQ_\chi\|\leq3n\|V\|_{\mu_*}\Delta.
\end{equation*}
Since $Q_\chi$ has rank $2^k$, its range contains a unit vector $\ket{\phi}$ orthogonal to the first $2^k-1$ eigenvectors of $H$. Hence
\begin{equation*}
    E_{2^k}-E_1\leq\|G\ket{\phi}\|\leq\|GQ_\chi\|\leq3n\|V\|_{\mu_*}\Delta,
\end{equation*}
completing the proof of~\cref{eq:ckg-structure}.

It remains to establish~\cref{eq:ckg-scalar}, which controls the compression of local operators to the band. Since $X$ is supported on the region $A$, it follows from~\cref{prop:indistinguishable} that, for every logical state $\omega$,
\begin{equation*}
    \big|\Tr_{\mathrm{P}}\big(X\cE_\infty(\omega)\big)-\bar{x}\big| \leq \|X\|\big\|\Tr_{\bar{A}}(\cE_\infty(\omega)-\rho_\infty)\big\|_1 \leq 2C\ee^{b|A|-cR}\|X\| \leq 2\Delta^2\ee^{2\mu_*|A|}\|X\|,
\end{equation*}
where we used $b\leq 2\mu_*$. Together with the diamond-norm estimate of~\cref{eq:E-diamond}, this gives
\begin{equation*}
    \|Q_\chi XQ_\chi-\bar{x}Q_\chi\| =\sup_\omega\big|\Tr\big(XW\omega W^\dagger\big)-\bar{x}\big| \leq\big(2(1-p)+2\Delta^2\ee^{2\mu_*|A|}\big)\|X\|.
\end{equation*}
Since $|\bar{x}|\leq\|X\|$ and $Q$ and $Q_\chi$ are orthogonal projections, we have
\begin{align*}
    \|QXQ-\bar{x}Q\| \leq{}& \|Q_\chi XQ_\chi-\bar{x}Q_\chi\|+3\|Q-Q_\chi\|\|X\|\\
    \leq{}& \big(8n^2\|V\|_{\mu_*}^2\Delta^2+9n\|V\|_{\mu_*}\Delta + 2\Delta^2\ee^{2\mu_*|A|}\big)\|X\|\\
     \leq{}& \big(10n\|V\|_{\mu_*}\Delta+2\Delta^2\ee^{2\mu_*|A|}\big)\|X\|,
\end{align*}
where we used $n\|V\|_{\mu_*}\Delta\leq1/8$. For a single qubit, the assumptions of~\cref{eq:ckg-large-consequences} give $\ee^{\mu_*}\leq n$ and $n\Delta\leq1$, so using $\|V\|_{\mu_*}\leq1$ gives the claimed bound.
\end{proof}

\cref{lem:ckg-structure} shows that the syndrome marginal $\rho_{\mathrm{S},\infty}$ is exponentially close to a pure state and characterises the structure of the low-energy band in decoder coordinates: up to an error of order $n\|V\|_{\mu_*}\Delta$, its pure states have the form $U(\ket{\psi}\otimes\ket{\chi})$, with arbitrary logical state $\ket{\psi}$ and a fixed syndrome state $\ket{\chi}$. In particular, local operators act approximately as scalars within the band. Together with the gap above the band, this property will allow us to control the action of the bath at low temperatures.

While we rely on the spectral stability theorem of~\cite{YL25} for the existence of the gap above the low-energy band, the remaining properties are obtained directly from our equilibrium bounds. These estimates also yield an exponential bound on the width of the band, whose decay for the confined qLDPC codes is governed by the confinement radius $\ell$, rather than the scale $d_{\mathrm{s}}=\min\{d,d_c\}$ appearing in~\cite{YL25}.

\paragraph{Action of the bath.} We now use the structural properties of the band established above, namely that couplings act approximately as scalars within the low-energy band, together with the suppression of transitions out of this band, to control the action of the CKG generator on thermally encoded states.

\begin{lemma}[Bath generator on the low-energy band]\label{lem:ckg-band-rate}
Let $\beta\in[\beta_{\mathrm{c}},\infty)$ and let $O$ be a Hermitian single-qubit coupling with $\|O\|\leq1$. Then
\begin{equation}\label{eq:ckg-band-rate}
\|\cM_O(\overbar{\sigma})\|_1\leq 56\,n\Delta\,\Tr\overbar{\sigma}
\end{equation}
for every positive operator $\overbar{\sigma}$ on $\cH\otimes\HR$ satisfying $Q\overbar{\sigma}Q=\overbar{\sigma}$.
\end{lemma}

\begin{proof}
Let $X\coloneqq O-\Tr_{\mathrm{P}}(O\rho_\infty)I$. Then $\|X\|\leq2$, $\|QXQ\|\leq12n\Delta$ by~\cref{lem:ckg-structure}, and $\cM_O=\cM_X$ by~\cref{prop:ckg-properties}\cref{ckg-prop-centre}. Let $J_\omega$, $N_X$ and $B_X$ denote the jump operators, the decay operator, and the coherent term associated with $X$, respectively, and put $D\coloneqq\frac{1}{2}N_X+\ii B_X$. By the definitions of these operators (\cref{eq:ckg-M,eq:ckg-B}),
\begin{equation}\label{eq:ckg-low-drift}
    \cM_X(\overbar{\sigma})=\cT_X(\overbar{\sigma})-D\overbar{\sigma}-\overbar{\sigma}D^\dagger,\qquad \bra{i}D\ket{j}=\frac{\bra{i}N_X\ket{j}}{1+\ee^{\beta\nu_{ij}/2}},
\end{equation}
where $\nu_{ij}=E_i-E_j$. Since the gap above the low-energy band is at least $1$, we have $\nu_{ij}\geq 1$ for $i>2^k\geq j$. Thus~\cref{eq:ckg-low-drift} and pointwise detailed balance (\cref{prop:ckg-properties}\cref{ckg-prop-balance}) give
\begin{equation*}
    |\bra{i}D\ket{j}|\leq\ee^{-\beta/2}|\bra{i}N_X\ket{j}|,\qquad |\bra{i}J_\omega\ket{j}|\leq\ee^{-\beta/2}|\bra{j}J_{-\omega-1/\beta}\ket{i}|.
\end{equation*}
Squaring and summing the first inequality over $i>2^k\geq j$, we find
\begin{equation*}
    \|Q^\perp DQ\|_2^2=\sum_{i>2^k,\,j\leq2^k}|\bra{i}D\ket{j}|^2\leq\ee^{-\beta}\sum_{i,j}|\bra{i}N_X\ket{j}|^2=\ee^{-\beta}\Tr N_X^2,
\end{equation*}
and similarly
\begin{equation*}
    \int\dd\omega\,\big\|Q^\perp J_\omega Q\big\|_2^2 = \int\dd\omega\,\sum_{i>2^k,\, j\leq 2^k} |\bra{i}J_\omega\ket{j}|^2 \leq \ee^{-\beta}\int\dd\omega\,\sum_{ij}|\bra{i}J_\omega\ket{j}|^2 = \ee^{-\beta}\Tr N_X,
\end{equation*}
where in the inequality we changed variables $\omega\mapsto-\omega-1/\beta$ and dropped the restrictions on the indices $i, j$. Since $N_X\leq4I$ by~\cref{prop:ckg-properties}\cref{ckg-prop-jumps}, and $2^n\ee^{-\beta}\leq\Delta^2$ for $\beta\geq\beta_{\mathrm{c}}$ by~\cref{eq:ckg-band-tail}, these estimates give $\big\|Q^\perp DQ\big\|_2^2 \leq \ee^{-\beta}\|N_X\|^2 \Tr I \leq  16\Delta^2$ and $\int\dd\omega\,\big\|Q^\perp J_\omega Q\big\|_2^2\leq \ee^{-\beta}\Tr N_X\leq 4\Delta^2$.

Next, we control the compression of the decay operator to the band. Since $[Q,H]=0$, we have $QX(t)Q=\ee^{\ii tH}QXQ\ee^{-\ii tH}$, so the operators $QJ_\omega Q$ are the jump operators associated with $QXQ$. Inserting $I=Q+Q^\perp$ into the definition of $N_X$ gives
\begin{equation*}
QN_XQ = \int\dd\omega\, QJ_\omega^\dagger(Q+Q^\perp)J_\omega Q = N_{QXQ}+\int\dd\omega\,Q J_\omega^\dagger Q^\perp J_\omega Q.
\end{equation*}
The first term accounts for transitions within the low-energy band, and the second for transitions from this band to its complement. As shown above, the integral is positive with trace at most $4\Delta^2$, and $N_{QXQ}\leq\|QXQ\|^2I$ by~\cref{prop:ckg-properties}\cref{ckg-prop-jumps}. Hence $\|QN_XQ\|\leq 144n^2\Delta^2+4\Delta^2\leq150n^2\Delta^2$.

Since $[Q,H]=0$, we have $\|QN_X(t)Q\|=\|QN_XQ\|$ for all $t$. Applying~\cref{prop:ckg-properties}\cref{ckg-prop-coherent} with $\mathcal{J}(Y)=QYQ$ and $\delta=\|QN_XQ\|$ therefore gives $\|QB_XQ\|\leq\|X\|\|QN_XQ\|^{1/2}\leq2\sqrt{150}\,n\Delta\leq25n\Delta$. Hence
\begin{equation*}
    \|DQ\|\leq\|Q^\perp DQ\|_2+\tfrac{1}{2}\|QN_XQ\|+\|QB_XQ\|\leq4\Delta+75n^2\Delta^2+25n\Delta\leq27n\Delta,
\end{equation*}
where we used $n\geq8$ and $n\Delta\leq1/100$. These operator norm bounds persist after tensoring with the identity on the reference register. 

Finally, since $\cT_X$ is completely positive and $\cT_X^\dagger(I)=N_X$, we have $\|\cT_X(\overbar{\sigma})\|_1=\Tr(N_X\overbar{\sigma})\leq\|QN_XQ\|\Tr\overbar{\sigma}$, so~\cref{eq:ckg-low-drift} yields
\begin{equation*}
    \|\cM_O(\overbar{\sigma})\|_1\leq\big(\|QN_XQ\|+2\|DQ\|\big)\Tr\overbar{\sigma}\leq(150n^2\Delta^2+54n\Delta)\Tr\overbar{\sigma}\leq56n\Delta\Tr\overbar{\sigma}.\qedhere
\end{equation*}
\end{proof}

\begin{proposition}[Low temperatures]\label{prop:ckg-low}
Let $\beta\in[\beta_{\mathrm{c}},\infty)$. Then
\begin{equation}\label{eq:ckg-low}
\|\cL_\beta^{\mathrm{B}}\circ\cE\|_\diamond\leq 222\,n^2\Delta.
\end{equation}
\end{proposition}

\begin{proof}
Let $\tau$ be an arbitrary input state on $\HLp\otimes\HR$, let $\sigma\coloneqq\cE(\tau)$, and let $\overbar{\sigma}\coloneqq Q\sigma Q$. By~\cref{lem:ckg-band-rate}, $\|\cM_O(\overbar{\sigma})\|_1\leq56n\Delta$ for each coupling $O$, since $\Tr\overbar{\sigma}\leq1$, while $\|\cM_O\|_\diamond\leq3$ by~\cref{prop:ckg-properties}\cref{ckg-prop-coherent}, and $\|\sigma-\overbar{\sigma}\|_1\leq6n\Delta$ by~\cref{lem:ckg-band}. Together, these estimates give
\begin{equation*}
    \|\cM_O(\sigma)\|_1\leq\|\cM_O(\overbar{\sigma})\|_1+\|\cM_O\|_\diamond\|\sigma-\overbar{\sigma}\|_1\leq56n\Delta+18n\Delta=74n\Delta.
\end{equation*}
Summing over the $N_{\mathrm{c}}\leq3n$ couplings and taking the supremum over the input state yields the claimed diamond-norm bound.
\end{proof}

Unlike the moderate-temperature estimate of~\cref{prop:ckg-moderate}, the bound of~\cref{prop:ckg-low} is independent of $\beta$, but applies only for inverse temperatures $\beta\geq\beta_{\mathrm{c}}=O(n)$. We show in the next section that combining the two estimates gives a memory bound that is uniform down to zero temperature.

\subsection{Proof of \texorpdfstring{\cref{thm:ckg}}{the memory bound for the CKG sampler}}\label{sec:ckg-proof}

\ckgmemory*

\begin{proof}
Suppose first that $n$ is sufficiently large for the conditions in~\cref{eq:ckg-large-consequences} and $cR\geq11\log n$ to hold. Then the unitary evolution bound~\cref{eq:ckg-H-rate} holds for all $\beta\in[\beta_*, \infty)$, while the moderate- and low-temperature bounds, \cref{prop:ckg-moderate,prop:ckg-low}, hold in the ranges $\beta\in[\beta_*, \beta_{\mathrm{c}}]$ and $\beta\in[\beta_{\mathrm{c}}, \infty)$, respectively. Since $\beta_{\mathrm{c}}=O(n)$ and $\Delta\leq 1$, this gives $\|\cL_\beta\circ\cE\|_\diamond=O(n^2\Delta^{1/2})$, uniformly for all finite $\beta\geq\beta_*$. The lower bound on $R$ then gives
\begin{equation*}
    n^2\Delta^{1/2}=C^{1/4}n^2\ee^{-cR/4}\leq C^{1/4}\ee^{2cR/11-cR/4}=C^{1/4}\ee^{-aR},
\end{equation*}
where $a\coloneqq3c/44$. Since $\cL_\beta(\rho_\beta)=0$ by~\cref{prop:ckg-properties}\cref{ckg-prop-stationary}, applying~\cref{eq:reduction} gives
\begin{equation*}
    \frac{1}{2}\big\|\ee^{t\cL_\beta}\circ\cE-\cE\big\|_\diamond\leq Kt\ee^{-aR}
\end{equation*}
for some constant $K$ independent of $n$, $\beta$, $V$, the couplings, and the transition weights.

For the remaining codes (those for which~\cref{eq:ckg-large-consequences} do not hold), $n$ and hence $R$ are bounded, so a uniform bound on the norm of the generator itself suffices. Writing $M\leq wn$ for the number of checks, we have $H-MI=-\sum_aS_a+V$ and $\|V\|\leq n\|V\|_{\mu_*}\leq n$. Since a scalar shift of the Hamiltonian leaves the commutator unchanged, we obtain $\|[H,\cdot]\|_\diamond\leq2\|H-MI\|\leq2(w+1)n$. Moreover, the bath generator has diamond norm at most $3N_{\mathrm{c}}\leq9n$ by~\cref{prop:ckg-properties}\cref{ckg-prop-coherent}. Thus $\|\cL_\beta\|_\diamond\leq(2w+11)n$, uniformly at finite inverse temperatures. Since $\cE$ is a channel,~\cref{eq:reduction} bounds the logical error by $\frac{1}{2}(2w+11)nt$. As $n$ and $R$ are bounded in this case, increasing $K$ if necessary extends the exponentially small error bound to these codes as well.

It remains to extend the bound to zero temperature. For fixed $t$,~\cref{prop:ckg-properties}\cref{ckg-prop-limit} gives $\ee^{t\cL_\beta}\to\ee^{t\cL_\infty}$ in diamond norm. Writing $\cE_\beta$ and $\rho_{\mathrm{S},\beta}$ for the thermal encoder and syndrome marginal at inverse temperature $\beta$, respectively, we have that $(\cE_\beta-\cE_\infty)(X)=U\big(X\otimes(\rho_{\mathrm{S},\beta}-\rho_{\mathrm{S},\infty})\big)U^\dagger$, so that $\|\cE_\beta-\cE_\infty\|_\diamond\leq\|\rho_\beta-\rho_\infty\|_1\to 0$. Since $\cE_\beta$, $\cE_\infty$, $\ee^{t\cL_\beta}$, and $\ee^{t\cL_\infty}$ are all channels, submultiplicativity of the diamond norm gives
\begin{equation*}
    \big\|\ee^{t\cL_\beta}\circ\cE_\beta-\ee^{t\cL_\infty}\circ\cE_\infty\big\|_\diamond\leq\|\cE_\beta-\cE_\infty\|_\diamond+\|\ee^{t\cL_\beta}-\ee^{t\cL_\infty}\|_\diamond\longrightarrow0.
\end{equation*}
By continuity of the diamond norm, the logical error at $\beta=\infty$ is the limit of its values at finite $\beta$, so the bound holds at zero temperature as well.

Hence~\cref{eq:ckg-memory} holds with $K$ as above, and the logical error is at most $1/10$ for all $t\leq\ee^{aR}/10K$. We conclude that $t_{\mathrm{mem}}\geq\ee^{aR}/10K$, uniformly in $\beta\in[\beta_*,\infty]$.
\end{proof}

\subsection{Logical--syndrome decoupling}\label{sec:decoupling}

Having established the memory bound for the CKG sampler, we now use the logical swap framework and the structural properties of the low-energy band established above to prove~\cref{prop:thermal-decoupling}. We stress that this result characterises an equilibrium property of the system, and is independent of the choice of thermal dynamics.

\decoupling*

\begin{proof}
Let $\beta\geq\beta_*$, write $\vartheta\coloneqq I_{\mathrm{L}}/2^k$ for the maximally mixed state on $\HL$ or $\HLp$, and take the input state $\tau=\vartheta$ with a trivial reference register, so that $\Omega=\vartheta\otimes\rho_\beta$. 

Let $P$ be an orthogonal projector that commutes with $H$, let $Y\coloneqq U^\dagger P\rho_\beta PU$, and let $r\coloneqq\Tr Y$. We first show that
\begin{equation}\label{eq:decoupling-projected}
    \|Y-\vartheta\otimes\Tr_{\mathrm{L}}Y\|_1\leq\sqrt{r}\,\big(\beta\|H\|_{\mathrm{th}}+2\|P\|_{\mathrm{th}}\big).
\end{equation}
To prove this claim, observe that the proof of~\cref{lem:encoder-swap} uses only that $F$ exchanges the registers $\mathrm{L}$ and $\mathrm{L}'$ in decoder coordinates. It therefore applies with $\rho_\beta$ replaced by $P\rho_\beta P$, and gives $U^\dagger\Tr_{\mathrm{L}'}(FP\Omega PF)U=\vartheta\otimes\Tr_{\mathrm{L}}Y$. Since also $U^\dagger\Tr_{\mathrm{L}'}(P\Omega P)U=Y$ and $F^2=I$, contractivity under the partial trace gives
\begin{equation*}
    \|Y-\vartheta\otimes\Tr_{\mathrm{L}}Y\|_1 =\|\Tr_{\mathrm{L}'}(P\Omega P-FP\Omega PF)\|_1\leq \big \|[F,P\Omega P]\big\|_1 \leq 2\big\|[F,P]\Omega P\big\|_1+\big\|P[F,\Omega]P\big\|_1,
\end{equation*}
where we expanded $[F,P\Omega P]=P[F,\Omega]P+[F,P]\Omega P+P\Omega[F,P]$. For the first term, H\"older's inequality gives $\|[F,P]\Omega P\|_1\leq\|[F,P]\Omega^{1/2}\|_2\|\Omega^{1/2}P\|_2=\sqrt{r}\,\|P\|_{\mathrm{th}}$. To deal with the second term, let $g(s) = \Omega^s F\Omega^{1-s}$ for $s\in[0, 1]$, so that $g'(s) = \Omega^s[\log\Omega, F]\Omega^{1-s}=-\beta\Omega^s[H, F]\Omega^{1-s}$, where we used that $\Omega$ is proportional to $\ee^{-\beta H}$. Then 
\begin{equation*}
    P[F,\Omega]P = P(g(0)-g(1))P =\beta\int_0^1\dd s\,P\Omega^s[H,F]\Omega^{1-s}P.
\end{equation*}
For $0<s<1/2$, H\"older's inequality, together with $[P,\Omega]=0$ and $\Tr(P\Omega)=r$, gives
\begin{equation*}
    \|P\Omega^s[H,F]\Omega^{1-s}P\|_1\leq \|P\Omega^s\|_{1/s}\|[H, F]\Omega^{1/2}\|_2\|\Omega^{1/2-s}P\|_{1/(1/2-s)} = r^s\|H\|_{\mathrm{th}} r^{1/2-s} = \sqrt{r}\|H\|_{\mathrm{th}},
\end{equation*}
and the same bound holds for $1/2<s<1$ by taking adjoints. Thus $\|P[F,\Omega]P\|_1\leq \beta\sqrt{r}\|H\|_{\mathrm{th}}$, which proves~\cref{eq:decoupling-projected}.

\emph{Approximate maximal mixedness.} For $P=I$, we have $Y=\rho_{\mathrm{LS}}$, $r=1$, and $\|I\|_{\mathrm{th}}=0$. Since $\cE(\vartheta)=U(\vartheta\otimes\rho_{\mathrm{S}})U^\dagger$, contractivity under the partial trace and~\cref{eq:decoupling-projected} give
\begin{equation}\label{eq:decoupling-logical}
    \|\rho_{\mathrm{L}}-\vartheta\|_1\leq\|\rho_{\mathrm{LS}}-\vartheta\otimes\rho_{\mathrm{S}}\|_1=\big\|\rho_\beta-\cE(\vartheta)\big\|_1\leq\beta\|H\|_{\mathrm{th}}\leq 2\beta n\|V\|_{\mu_*}\Delta,
\end{equation}
which proves~\cref{eq:thermal-mixed}.

\emph{Existence of a gap.} We now turn to~\cref{eq:thermal-decoupling}. To obtain a bound that does not grow with $\beta$, we split $\rho_\beta$ along the low-energy band, and use the structural properties established in~\cref{lem:ckg-band,lem:ckg-structure}. The application of these lemmas requires that the gap above the low-energy band is at least $1$. While~\cref{prop:ckg-gap} ensures the existence of this gap for all codes with $n\geq n_{\mathrm{G}}$, where $n_{\mathrm{G}}$ is the fixed constant appearing in~\cref{prop:ckg-gap}, for codes with $n<n_{\mathrm{G}}$ we can instead use the smallness of the perturbation, as we now show. First, since $R\leq n$, there is a fixed constant $\Delta_0\coloneqq\sqrt{C}\,\ee^{-cn_{\mathrm{G}}/2}$ such that $\Delta\geq\Delta_0$ whenever $n<n_{\mathrm{G}}$. Since the left hand side of~\cref{eq:thermal-decoupling} is at most one, and defining $K\coloneqq\max\{24,2/\Delta_0\}$, we may assume that $Kn^2\|V\|_{\mu_*}\Delta<1$, as the inequality is otherwise trivially satisfied. This assumption ensures that $n\|V\|_{\mu_*}\Delta\leq 1/{K n}\leq 1/8$, as required in~\cref{lem:ckg-structure}, and we have that for $n<n_{\mathrm{G}}$,
\begin{equation*}
    \|V\|\leq n\|V\|_{\mu_*}<\frac{1}{K\Delta_0}\leq\frac{1}{2}.
\end{equation*}
Let $E_i^{(0)}$ denote the ordered eigenvalues of $H_0$, counted with multiplicity. By Weyl's inequality, $|E_i-E_i^{(0)}|\leq\|V\|$ for every $i$. Hence for $n<n_{\mathrm{G}}$,
\begin{equation*}
    E_{2^k+1}-E_{2^k}\geq E_{2^k+1}^{(0)}-E_{2^k}^{(0)}-2\|V\|\geq 2-2\|V\|\geq1,
\end{equation*}
where we used that the unperturbed gap is at least two. Together with~\cref{prop:ckg-gap}, this establishes the required gap for all system sizes.

\emph{Approximate decoupling.} Let $Q$ be the spectral projector onto the low-energy band, let $Q^\perp=I-Q$, and let $\ket{\chi}$ and $Q_\chi$ be as in~\cref{lem:ckg-structure}. Applying~\cref{lem:ckg-band,lem:ckg-structure}, we obtain
\begin{equation}\label{eq:decoupling-band}
    \|Q\|_{\mathrm{th}}\leq\|H\|_{\mathrm{th}},\qquad\|Q-Q_\chi\|\leq 3n\|V\|_{\mu_*}\Delta,\qquad\text{and}\qquad q\coloneqq\Tr_{\mathrm{P}}(Q^\perp\rho_\beta)\leq 2^n\ee^{-\beta}.
\end{equation}
Since $[Q,\rho_\beta]=0$, we can decompose $\rho_{\mathrm{LS}}=\rho^+ +\rho^-$, where $\rho^+\coloneqq U^\dagger Q\rho_\beta QU$ and $\rho^-\coloneqq U^\dagger Q^\perp\rho_\beta Q^\perp U$, so that $\Tr\rho^+=1-q$ and $\Tr\rho^-=q$. Denoting the unnormalised marginals of these operators using the subscripts $\mathrm{L}$ and $\mathrm{S}$, we show that $\rho_{\mathrm{LS}}$ is close to $\rho_{\mathrm{L}}\otimes\sigma_{\mathrm{S}}$, where $\sigma_{\mathrm{S}}\coloneqq(1-q)\chi+\rho_{\mathrm{S}}^-$ and $\chi\coloneqq\ketbra{\chi}$.

Inside the band, the syndrome register is approximately in the state $\chi$. Indeed, writing $P_\chi\coloneqq U^\dagger Q_\chi U=I_{\mathrm{L}}\otimes\chi$ and $Q\rho_\beta Q-Q_\chi Q\rho_\beta QQ_\chi=(Q-Q_\chi)Q\rho_\beta Q+Q_\chi Q\rho_\beta Q(Q-Q_\chi)$, H\"older's inequality and~\cref{eq:decoupling-band} give $\|\rho^+-P_\chi\rho^+P_\chi\|_1\leq 2\|Q-Q_\chi\|\Tr\rho^+\leq 6n\|V\|_{\mu_*}\Delta$. Since $\chi$ has rank $1$, we have $P_\chi\rho^+P_\chi=\Tr_{\mathrm{S}}(P_\chi\rho^+P_\chi)\otimes\chi$, so with $ D^+\coloneqq\rho^+-\rho_{\mathrm{L}}^+\otimes\chi$, contractivity under the partial trace gives
\begin{equation*}
    \|D^+\|_1\leq \|\rho^+-P_\chi\rho^+ P_\chi\|_1+\|\Tr_{\mathrm{S}}(P_\chi\rho^+P_\chi-\rho^+)\otimes\chi\|_1 \leq 2\|\rho^+-P_\chi\rho^+P_\chi\|_1\leq 12n\|V\|_{\mu_*}\Delta,
\end{equation*}

Outside the band, the logical register is approximately in the state $\rho_{\mathrm{L}}$. Applying~\cref{eq:decoupling-projected} with $P=Q^\perp$, for which $Y=\rho^-$, $r=q$ and $\|Q^\perp\|_{\mathrm{th}}=\|Q\|_{\mathrm{th}}\leq\|H\|_{\mathrm{th}}$, together with~\cref{eq:decoupling-logical}, we obtain
\begin{equation*}
    \|D^-\|_1\leq\|\rho^--\vartheta\otimes\rho_{\mathrm{S}}^-\|_1+q\|\vartheta-\rho_{\mathrm{L}}\|_1\leq 2n\|V\|_{\mu_*}\Delta\big((\beta+2)\sqrt{q}+\beta q\big)\leq 4(n+2)n\|V\|_{\mu_*}\Delta,
\end{equation*}
where $D^-\coloneqq\rho^--\rho_{\mathrm{L}}\otimes\rho_{\mathrm{S}}^-$. In the last step, which is trivial if $q=0$, we used that $\beta\leq n\log 2-\log q$ by~\cref{eq:decoupling-band}, so that $\beta q\leq(\beta+2)\sqrt{q}\leq(n\log 2+2-\log q)\sqrt{q}\leq n+2$ by $q\leq 1$ and $1+\log x\leq x$ with $x=1/\sqrt{q}$.

Finally, since $\rho_{\mathrm{L}}^++\rho_{\mathrm{L}}^-=\rho_{\mathrm{L}}$, $\Tr\rho_{\mathrm{S}}^-=q$ and $\Tr\rho_{\mathrm{L}}^+=1-q$, we have
\begin{equation*}
    \rho_{\mathrm{LS}}-\rho_{\mathrm{L}}\otimes\sigma_{\mathrm{S}}=D^++D^--(\Tr_{\mathrm{S}}D^-)\otimes\chi,\qquad\rho_{\mathrm{S}}-\sigma_{\mathrm{S}}=\Tr_{\mathrm{L}}D^+.
\end{equation*}
Using $(\cE\circ\cD)(\rho_\beta)=U(\rho_{\mathrm{L}}\otimes\rho_{\mathrm{S}})U^\dagger$, the triangle inequality, multiplicativity of the trace norm and contractivity under the partial trace, we conclude that
\begin{align*}
    \big\|\rho_\beta-(\cE\circ\cD)(\rho_\beta)\big\|_1={}&\|\rho_{\mathrm{LS}}-\rho_{\mathrm{L}}\otimes\rho_{\mathrm{S}}\|_1\leq\|\rho_{\mathrm{LS}}-\rho_{\mathrm{L}}\otimes\sigma_{\mathrm{S}}\|_1+\|\sigma_{\mathrm{S}}-\rho_{\mathrm{S}}\|_1\\
    \leq{}&2\|D^+\|_1+2\|D^-\|_1\leq(8n+40)\,n\|V\|_{\mu_*}\Delta\leq 48n^2\|V\|_{\mu_*}\Delta.
\end{align*}
Since $K\geq 24$, this proves~\cref{eq:thermal-decoupling} for every finite $\beta\geq\beta_*$. For each fixed code and perturbation, $\rho_\beta$ and its marginals converge to their zero-temperature values in trace norm as $\beta\to\infty$, so the bound extends to $\beta=\infty$. If $V=0$, the exact factorisation of the unperturbed Gibbs state in decoder coordinates (\cref{sec:memory-statement}) gives $\rho_{\mathrm{LS}}=\vartheta\otimes\rho_{\mathrm{S}}$, so both distances vanish for all $\beta\in[0,\infty]$.
\end{proof}

\section{Equilibrium bound from occupation moments}\label{sec:witness}

In this section we reduce~\cref{thm:main} to bounds on the exponential moments of the number $N_K$ of violated checks in a set $K$ of checks. This reduction relies upon two properties~\cref{H1,H2}, defined below, of the decoder and its bad syndromes. The precise definitions of the decoder and the bad syndromes depend on the code; these are given in~\cref{sec:toric} for the toric code, and in~\cref{sec:ldpc} for the linearly confined qLDPC codes. There we also prove that, under these definitions, the conditions~\cref{H1,H2} hold for both families of codes.

Recall from~\cref{sec:stabiliser} that two checks are adjacent in the check graph $\gC$ if they act on a common qubit. A set of checks is \emph{connected} if it induces a connected subgraph of $\gC$. The following two conditions relate the distribution of violated checks in a syndrome to the behaviour of the decoder:
\begin{enumerate}[label=(H\arabic*),leftmargin=3em]
\item\label{H1} \emph{Connected witnesses.} There are constants $r>0$ and $0<\eta\leq 1$, independent of the system size, such that every bad syndrome $s_{\mathrm{b}}$ admits a set $Y$ of checks, connected in $\gC$, that satisfies
\begin{equation}\label{eq:witness}
|Y|\geq rR\qquad\text{and}\qquad N_Y(s_{\mathrm{b}})\geq\eta|Y|.
\end{equation}
\item\label{H2} \emph{1-unstable syndromes are bad.} Let $s$ be a valid syndrome. If there exists a single-qubit Pauli operator $p$ such that $C\big(s+\sigma(p)\big)^{\dagger}p\,C(s)\notin\CS$, then $s$ is a bad syndrome.
\end{enumerate}

Property~\cref{H1} says that every bad syndrome contains a large connected set of checks, which we call a \emph{witness}, of which at least a fixed fraction are violated. Property~\cref{H2} says that a single-qubit error does not change the decoded logical state when the syndrome is good.

\begin{proposition}[Decoding errors]\label{prop:decoding-errors}
Consider a family of qLDPC stabiliser codes equipped with a decoder and a set of bad syndromes satisfying property~\cref{H1} (with constants $r,\eta$), in which both the number of checks involving a qubit and the check weights are uniformly bounded by $w$. Let
\begin{equation}\label{eq:witness-constants}
u_*\coloneqq\frac{2+4\log w}{\eta},\qquad b\coloneqq wu_*,\qquad\text{and}\qquad c\coloneqq r-\frac{1}{C_R}.
\end{equation}
Suppose that $R\geq C_R\log n$ with $C_Rr>1$, and that $\rho$ is a positive operator satisfying
\begin{equation}\label{eq:decoding-moments}
    \Tr\big(\ee^{u_*N_K} \rho\big)\leq 2\ee^{|K|}
\end{equation}
for every set $K$ of checks. Then
\begin{equation}\label{eq:pbad4}
\Tr(\pbad\,\rho)\leq 4\ee^{-cR}.
\end{equation}
If, in addition, property~\cref{H2} holds, then for every integer $j\geq 0$,
\begin{equation}\label{eq:decoding-bound}
\Tr(\Pi_{\leq j} \rho)\leq 4\ee^{bj-cR}.
\end{equation}
\end{proposition}

This proposition reduces parts~\cref{thm:main-a,thm:main-b} of~\cref{thm:main} to bounding the exponential moments of the number of violated checks: it remains to show that~\cref{eq:decoding-moments} holds for the Gibbs state and, up to a constant prefactor, for the Gibbs state with a time-evolved local excitation. For the Gibbs state, the estimate is
\begin{equation}\label{eq:target-moments}
\Tr\big(\ee^{u_*N_K} \rho_\beta\big)\leq 2\ee^{|K|}
\end{equation}
for every set $K$ of checks uniformly at sufficiently low temperatures. In~\cref{sec:contour} we prove~\cref{eq:target-moments} using a contour expansion, for all sufficiently low temperatures with $\beta\leq n^2$ and under suitable hypotheses on the code and the perturbation; the precise statement is given in~\cref{thm:moments}. \cref{sec:zeroT} extends the bound to all larger inverse temperatures, including $\beta=\infty$, and establishes the corresponding bound for $O(t)\rho_\beta O(t)^\dagger$, which completes the proof of \cref{thm:main}\cref{thm:main-c}.

The proof of~\cref{prop:decoding-errors} has two parts. We first show that every $j$-unstable syndrome is close to a bad syndrome, so has a large connected set of checks containing many violated checks (\cref{lem:bad-nearby}). Second, we bound the weight of syndromes for which a fixed set of checks is so heavily violated, and count the possible sets (\cref{lem:counting}). 

\begin{lemma}[Unstable syndromes lie near bad syndromes]\label{lem:bad-nearby}
Assume that properties~\cref{H1,H2} hold. Then, for every $j$-unstable syndrome $s\in\mathcal{F}_j$, there is a bad syndrome $s_{\mathrm{b}}\in\mathcal{B}$ such that $|s+s_{\mathrm{b}}|\leq wj$. Hence, for every such $s$ there is a set $Y$ of checks, connected in $\gC$, that satisfies
\begin{equation}\label{eq:decoding-witness}
|Y|\geq rR\qquad\text{and}\qquad N_Y(s)\geq\eta|Y|-wj.
\end{equation}
\end{lemma}

\begin{proof}
Let $E$ be the lowest-weight Pauli operator that is decoded incorrectly on $s$, so that $1\leq|E|\leq j$ by assumption. Now let $E'$ be a Pauli operator obtained by replacing one of the Paulis in $E$ by the identity. Then the syndrome $s_{\mathrm{b}}=s+\sigma(E')$ is $1$-unstable and thus bad. Since at most $w$ checks can be flipped per Pauli, $E'$ can flip at most $w|E'|\leq w(j-1)<wj$ checks and thus $|s+s_{\mathrm{b}}|=|\sigma(E')|<wj$.

The final statement follows by allowing $s$ to inherit the witness $Y$ for $s_{\mathrm{b}}$ provided by property~\cref{H1}: changing one syndrome bit changes $N_Y(s_{\mathrm{b}})$ by at most one, so $N_Y(s)\geq N_Y(s_{\mathrm{b}})-|s+s_{\mathrm{b}}|\geq\eta|Y|-wj$.
\end{proof}

The following lemma is a standard result that we have adapted to the present case for clarity.

\begin{lemma}[Counting connected sets]\label{lem:counting}
For every $m\geq 1$, the number of connected sets of $m$ checks in $\gC$ is at most $nw^{4m}$.
\end{lemma}

\begin{proof}
There are $n$ qubits and at most $nw$ checks, so it suffices to show that, for each check $S\in\gC$, there are at most $w^{4(m-1)}$ connected sets of $m$ checks containing $S$. Given such a set $Y$, choose a spanning tree of the subgraph induced on $Y$, and traverse it depth first, starting and ending at $S$. Every edge of the tree is traversed exactly twice, so this gives a walk of length $2(m-1)$ in $\gC$ that starts at $S$ and visits exactly the vertices of $Y$. Distinct sets $Y$ therefore give distinct walks. Since every vertex of $\gC$ has degree at most $w(w-1)\leq w^2$, there are at most $(w^2)^{2(m-1)}$ such walks starting at $S$. Hence the total number of sets is at most $nw\,w^{4(m-1)}\leq nw^{4m}$.
\end{proof}

The counting argument below is closely related to the $\alpha$-percolation bound of~\cite[Theorem~17]{FGL18}, with the local stochastic noise assumption replaced by bounds on the exponential moments of check occupations.

\begin{proof}[Proof of~\cref{prop:decoding-errors}]
Assume that~\cref{H1,H2} hold, and fix $u_*,b,c$ as in~\cref{eq:witness-constants}, an integer $j\geq 0$, and a positive operator $\rho$ satisfying~\cref{eq:decoding-moments}. By property~\cref{H1}, for every bad syndrome $s_{\mathrm{b}}\in\mathcal{B}$ there is a connected set $Y$ of checks with $|Y|\geq rR$ and $N_Y(s_{\mathrm{b}})\geq\eta|Y|$. By~\cref{lem:bad-nearby}, under the additional assumption~\cref{H2}, every $j$-unstable syndrome $s\in\mathcal{F}_j$ similarly has a connected set $Y$ of $m\geq rR$ checks that satisfies $N_Y(s)\geq\eta m-wj$. These facts can be treated simultaneously by defining $\mathcal{W}_0 \coloneqq \mathcal{B}$ and $\mathcal{W}_j\coloneqq \mathcal{F}_j$ for $j\geq 1$.

Let $Y$ be any fixed set of $m$ checks, and let $x=\eta m-wj$. Since every $\Tr(P_s\rho)$ is nonnegative, it follows that 
\begin{equation*}
\sum_{\substack{s\in\cV\,:\, N_Y(s)\geq x}} \Tr(P_s\rho) \leq \sum_{s\in\cV}\ee^{u_* (N_Y(s)-x)}\Tr(P_s\rho) = \ee^{-u_*x}\Tr\big(\ee^{u_*N_Y}\rho\big)\leq 2\ee^{bj-(u_*\eta-1)m},
\end{equation*}
where we first removed the restriction on $s$ and used that the projectors onto valid syndromes partition the space, $\sum_{s\in\cV} P_s= I$ (see~\cref{sec:stabiliser}), and then applied~\cref{eq:decoding-moments}.

Taking the union bound over connected sets of checks and using~\cref{lem:counting}, we obtain
\begin{align*}
\sum_{s\in\mathcal{W}_j}\Tr(P_s\rho) \leq{}& \sum_{m\geq rR}\sum_{\substack{Y\text{ connected}\\|Y|=m}} \sum_{s\in\cV:N_Y(s)\geq \eta m-wj} \Tr(P_s\rho)\\
\leq{}& \sum_{m\geq rR} nw^{4m}\, 2\ee^{bj-(u_*\eta-1)m}=2n\ee^{bj}\sum_{m\geq rR}\ee^{-m} \leq 4n\ee^{bj-rR},
\end{align*}
where we used that $u_*\eta-1-4\log w=1$ and that the geometric series is at most $(1-\ee^{-1})^{-1}<2$. Finally, $R\geq C_R\log n$ gives $n\leq\ee^{R/C_R}$, so $n\ee^{-rR}\leq\ee^{-cR}$. Using $\Tr(\pbad\rho)=\sum_{s\in\mathcal{W}_0}\Tr(P_s\rho)$, and $\Tr(\Pi_{\leq j}\rho)=\sum_{s\in\mathcal{W}_j}\Tr(P_s\rho)$ for $j\geq 1$ proves~\cref{eq:pbad4,eq:decoding-bound}.
\end{proof}

\section{Pauli contour expansion}\label{sec:contour}
In this section we prove the moment bound~\cref{eq:target-moments} at sufficiently low temperatures, for inverse temperatures up to $n^2$. The result is summarised in~\cref{thm:moments}, which applies to any stabiliser code satisfying the hypotheses \cref{H3,H4} stated in~\cref{sec:hypotheses}. These hypotheses are verified for the two code families in~\cref{sec:ldpc,sec:toric}.

By expressing the moments from~\cref{thm:main} as ratios of weighted partition functions $\Z_f$, defined in~\cref{sec:dyson}, we use the Dyson series of $\ee^{-\beta H}$ in the perturbation $V$ to obtain a representation of these partition functions as statistical mechanical models of interacting space-time contours. Imaginary-time contour expansions of this kind go back to~\cite{Gin69,Ken85,Bor88} and were developed systematically in~\cite{BKU96,DFF96} to establish the stability of classical phases of matter under small quantum perturbations.

The main complication in our setting is that the contributions of distinct contours do not generally factorise. Unlike in the classical case, where the bare Hamiltonian is diagonal in the basis of product states, here $H_0$ is instead diagonal in the syndrome basis. Moreover, relations among the checks impose global constraints on the allowed syndromes, which may couple spatially separated contours,  while Pauli commutation phases introduce further interactions between contours. Dealing with these interactions is the main technical task of this section. We show that the interactions of sufficiently small contours can be controlled locally, and use bounds on ratios of partition functions to establish the required moment estimate.

\subsection{Syndrome sectors}\label{sec:syndromes}

We begin with some elementary facts about stabiliser codes that will be used throughout this section. Recall from~\cref{sec:stabiliser} that, for a code with $M$ checks, a string $s\in\F_2^M$ is a valid syndrome if $s=\sigma(E)$ for some Pauli operator $E$, or equivalently if $P_s\neq 0$, as we verify below. If the $M$ checks are independent then every string is valid, but in general, relations among the checks restrict the valid syndromes to a linear subspace $\cV\leq\F_2^M$. We write $\cV^\perp=\{r\in\F_2^M\,|\,r\cdot s=0 \text{ for all }s\in\cV\}$ for its orthogonal complement.

For $r,s\in\F_2^M$, define
\begin{equation}
S[r]\coloneqq \prod_{a=1}^M S_a^{r_a},\qquad\text{and}\qquad
\qquad
\chi_s(r)\coloneqq(-1)^{r\cdot s}.
\end{equation}
For a stabiliser $S\in\cS$, a string $r$ is a \emph{binary representation} of $S$ if $S[r]=S$. For each $S\in\cS$, we fix a binary representation $r(S)$ of minimal Hamming weight. For fixed $s$, the function $\chi_s$ is a character of the additive group $\F_2^M$. When $s\in\cV$, $\chi_s(r)$ is independent of the binary representative $r$ of $S$; equivalently, $\chi_s$ is trivial on $\cV^\perp$ and hence defines a character of $\F_2^M/\cV^\perp$.  For every Pauli operator $E$, we have $ES[r]=\chi_{\sigma(E)}(r)S[r]E$, and since $S_a$ acts as $(-1)^{s_a}$ on the range of $P_s$,
\begin{equation}\label{eq:Tu}
S[r]P_s=\chi_s(r)P_s.
\end{equation}
A vector $r$ satisfying $S[r]=I$ is called a \emph{relation} among the checks, or a \emph{metacheck}~\cite{Cam19}. The following lemma collects some standard facts about stabiliser syndromes and character orthogonality, identifying the relations among the checks with $\cV^\perp$ and expressing the indicator of valid syndromes as a Fourier sum over this space.

\begin{lemma}[Relations and Fourier projection]\label{lem:valid}
The set of relations $\{r\in\F_2^M:S[r]=I\}$ is equal to $\cV^\perp$. A string $s\in\F_2^M$ is a valid syndrome if and only if $P_s\neq 0$. Moreover,
\begin{equation}\label{eq:fourier}
\one_\cV(s)
=\frac{1}{|\cV^\perp|}
\sum_{r\in\cV^\perp} \chi_s(r).
\end{equation}
\end{lemma}

\begin{proof}
If $S[r]=I$, then the commutation relation above gives $\chi_{\sigma(E)}(r)=1$ for every Pauli operator $E$. Hence $r\cdot\sigma(E)=0$ for every $E$, so $r\in\cV^\perp$. Conversely, if $r\in\cV^\perp$, then $S[r]$ commutes with every Pauli operator and is therefore a multiple of the identity. Since $S[r]\in\cS$ and $-I\notin\cS$, it follows that $S[r]=I$.

If $s=\sigma(E)$, then $E$ maps the range of $P_0$ onto that of $P_s$, so $P_s=EP_0E^\dagger\neq 0$. Conversely, if $s\notin\cV$, then $r\cdot s=1$ for some $r\in\cV^\perp$, since $(\cV^\perp)^\perp=\cV$. As $S[r]=I$, \cref{eq:Tu} gives $P_s=-P_s$, hence $P_s=0$. Finally, \cref{eq:fourier} follows from the orthogonality of the characters of $\F_2^M/\cV$.
\end{proof}

\begin{lemma}[Traces over syndrome sectors]\label{lem:sector-trace}
Let $s\in\F_2^M$, let $W$ be a Pauli operator, and define $\langle W\rangle_s \coloneqq 2^{-k}\Tr(W P_s)$.
If $W=\omega S$ is proportional to a stabiliser $S\in\cS$, where $\omega\in\{\pm 1,\pm\ii\}$ is a phase, then for every binary representation $r$ of $S$
\begin{equation}\label{eq:sector-trace}
\langle W\rangle_s=\one_\cV(s)\,\omega\,\chi_s(r).
\end{equation}
On the other hand, if $W\notin\CS$ then $\langle W\rangle_s=0$.
\end{lemma}

\begin{proof}
Expanding the product~\cref{eq:Ps} gives $P_s=2^{-M}\sum_{r\in\F_2^M} \chi_s(r)S[r]$. If $W\notin\CS$, then no operator $S[r]W$ is proportional to the identity, so each is a non-trivial Pauli operator up to a phase and has trace zero, implying $\Tr(P_s W)=0$. If $W=\omega S[r]$, then~\cref{eq:Tu} gives $P_s W=\omega\chi_s(r)P_s$, and $\Tr(P_s)=2^k\one_\cV(s)$ by~\cref{lem:valid}.
\end{proof}

\subsection{Imaginary-time expansion}\label{sec:dyson}
Recall that~\cref{prop:decoding-errors} reduces the proof of~\cref{thm:main} to bounding the exponential moments of~\cref{eq:target-moments}. Here we treat the more general bound $\Tr\big(\ee^{uN_K} \rho_\beta\big)\leq 2\ee^{|K|}$ for every set $K$ of checks and arbitrary fixed $u>0$. We express these moments as ratios of \emph{weighted partition functions}, defined for $f:\F_2^M\to\mathbb{C}$ as
\begin{equation}\label{eq:WeightedPartition}
    \Z_f\coloneqq\frac{1}{2^k}\Tr\Big[\ee^{-\beta H} \sum_s f(s)P_s\Big],
\end{equation}
where $k$ is the number of logical qubits. For the functions $f(s)=\chi_s(r)\ee^{uN_K(s)}$, with a string $r\in\F_2^M$, which we call a \emph{source}, and a set $K$ of checks, it follows from~\cref{eq:Tu} that $\sum_s f(s)P_s=S[r]\ee^{uN_K}$, and we write
\begin{equation}\label{eq:Zhat}
\Z(r,K)\coloneqq\frac{1}{2^k}\Tr\left(S[r]\ee^{uN_K} \ee^{-\beta H}\right).
\end{equation}
In particular, $\Z(0, \varnothing)=\Z_1$, and
\begin{equation}\label{eq:moment-ratio}
\Tr\big(\ee^{uN_K} \rho_\beta\big)=\frac{\Z(0,K)}{\Z(0, \varnothing)}.
\end{equation}
The remainder of this section develops an imaginary-time contour expansion for these partition functions, and uses it to bound the ratio in~\cref{eq:moment-ratio} at low temperatures.

\paragraph{Dyson series.}
We now turn to the exponential $\ee^{-\beta H}$ of the perturbed Hamiltonian that appears in $\Z_f$. With $\Delta_N \coloneqq \{(\tau_1, \ldots, \tau_N)\,|\,0<\tau_1<\dots<\tau_N<\beta\}$, the Dyson expansion of the imaginary-time evolution operator $U_{\mathrm{I}}(\tau) \coloneqq \ee^{\tau H_0} \ee^{-\tau H}$ at $\tau=\beta$ gives
\begin{equation}\label{eq:dyson-series}
\ee^{-\beta H}=\sum_{N=0}^\infty (-1)^N\int_{\Delta_N}\dd^N \tau\, \ee^{-\beta H_0} V(\tau_N)\cdots V(\tau_1),
\end{equation}
where $\mathcal{O}(\tau)=\ee^{\tau H_0} \mathcal{O}\ee^{-\tau H_0}$ denotes the imaginary-time evolution of an operator $\mathcal{O}$ in the interaction picture. The series in~\cref{eq:dyson-series} converges absolutely in operator norm for every finite system and finite $\beta$ \cite[Theorem 2.7]{RH12}.

Next, we expand the perturbation in Pauli operators. Let $V=\sum_A V_A$ be a decomposition into terms $V_A$ supported on the qubits in $A\subseteq[n]$; as mentioned in~\cref{sec:perturbations}, we may assume without loss of generality that each term is traceless. Writing $V_A=\sum_E v_{A,E}E$, where $v_{A,E}=2^{-n}\Tr(EV_A)$ is real, we obtain
\begin{equation}\label{eq:pauli-expansion}
V = \sum_{(A,E)} v_{A,E} E,
\end{equation}
where the sum runs over pairs $(A,E)$ with $\supp E\subseteq A$ and $E\ne I$.

To use this decomposition in the Dyson expansion, note that since the bare Hamiltonian $H_0=\sum_s 2|s|P_s$ and $EP_sE=P_{s+\sigma(E)}$, we have that
\begin{equation}
    E(\tau)P_s = \ee^{2\tau(|s+\sigma(E)|-|s|)} E P_s .
\end{equation}
Hence, for a time-ordered product of interaction-picture Pauli operators $E_i(\tau_i)$
\begin{align}\label{eq:History}
    2^{-k}\Tr[\ee^{-\beta H_0} E_N(\tau_N)\cdots E_1(\tau_1) P_s] = \langle E_N\cdots E_1\rangle_s \exp\left(-2\int_0^\beta\dd\tau\, |s(\tau)|\right)
\end{align}
where the syndrome at time $\tau\in(\tau_l,\tau_{l+1})$ is
\begin{equation}\label{eq:trajectory}
s(\tau)=s_0+\sum_{i\leq l} \sigma(E_i).
\end{equation}
By~\cref{lem:sector-trace}, the right-hand side of
\cref{eq:History} is nonzero only when $\sigma(E_N\cdots E_1)=0$.

After inserting the expansion \cref{eq:dyson-series} into \cref{eq:WeightedPartition} and expanding using \cref{eq:pauli-expansion,eq:History}, we can interpret the computation of $\Z_f$ as an expectation value taken over \emph{periodic histories}. A \emph{history}, $h$, consists of an \emph{initial syndrome} $s_0\in\F_2^M$ and a finite sequence of \emph{events} $(A_i,E_i,\tau_i)$, $i=1,\dots,N$, with pairs $(A_i,E_i)$ as in~\cref{eq:pauli-expansion} and times $0=\tau_0<\tau_1<\dots<\tau_N<\tau_{N+1}=\beta$. Its \emph{word} is the time-ordered product $W=E_N\cdots E_1$, while its time-dependent syndrome $s(\tau)$ is given by~\cref{eq:trajectory}. A history is \emph{periodic} if $\sigma(W)=0$, that is, if the syndrome returns to $s_0$ at time $\beta$. We define a signed measure on the space of periodic histories as
\begin{equation}\label{eq:history-measure}
\dd\lambda\coloneqq\prod_{i=1}^N \left(-v_{A_i,E_i}\right)\exp\left(-2\int_0^\beta\dd\tau\, |s(\tau)|\right)\,\dd{\tau_1}\cdots\dd{\tau_N},
\end{equation}
in which the discrete data are summed and the times are integrated. We write $\nu\coloneqq|\lambda|$ for the total variation of $\lambda$. While the sum appearing in~\cref{eq:WeightedPartition} features only valid syndromes (since $P_s=0$ for invalid $s$), it will be helpful later on to permit arbitrary initial syndromes. For this reason we allow $s_0$ to be any binary vector, rather than restricting it to be valid. 

The exponential in~\cref{eq:history-measure} is the Boltzmann factor of the violated checks. It penalises histories which have syndromes $s(\tau)$ with a large extent over space-time, while the smallness of the perturbation coefficients suppresses histories with many events. Together, these effects will provide the bounds on contour weights needed to establish the exponential moment estimate.

This discussion is summarised with the following lemma. 

\begin{figure}
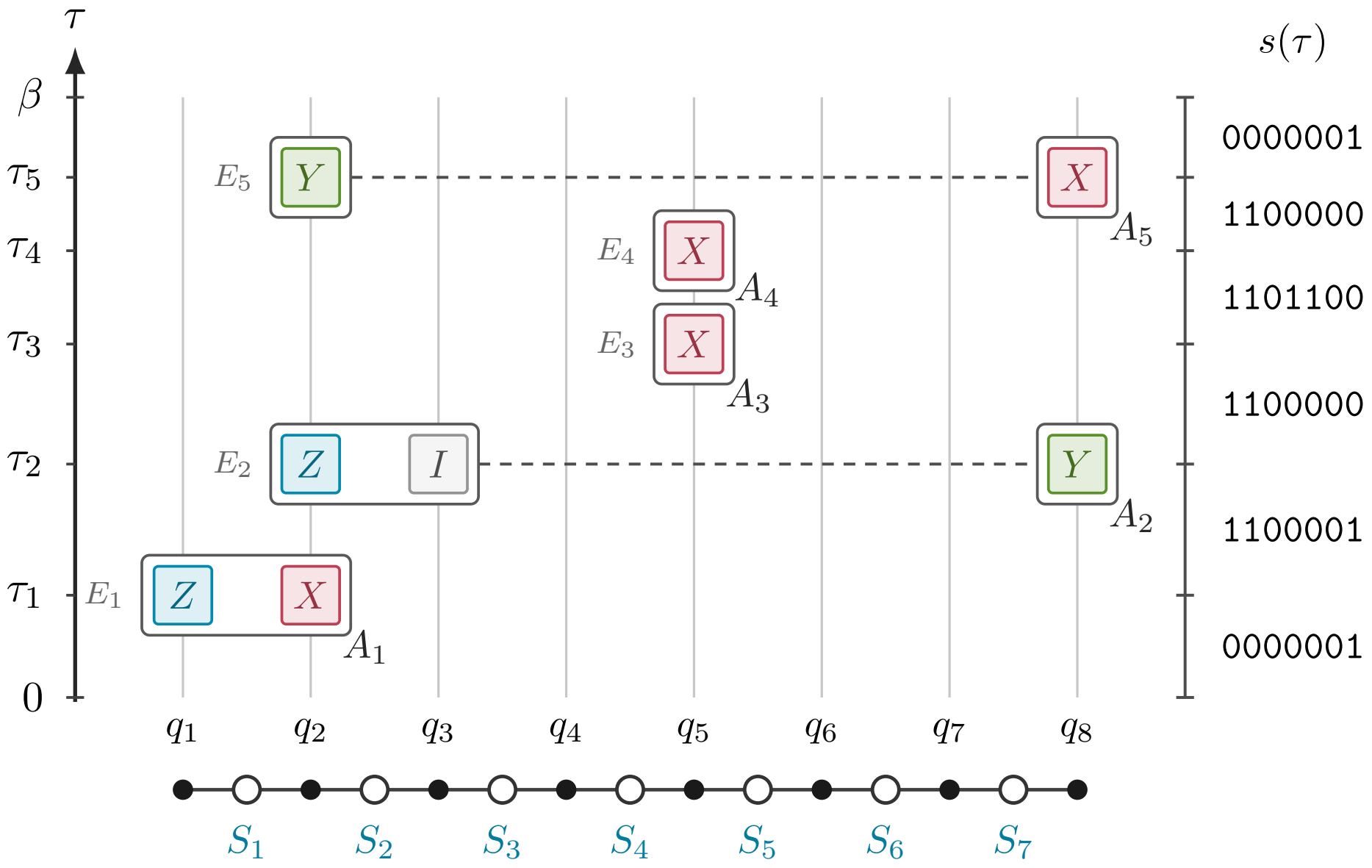

\centering
\figurefile{Figures/repetition_event_history_two_contours.tikz}{A periodic history}
\caption{\textbf{Histories from the Dyson expansion.} An example of a periodic history for a repetition code with open boundary conditions. Events at imaginary times $\tau_i$ occur at locations $A_i$, which need not be spatially connected. Each event has an associated Pauli operator $E_i$, supported on $A_i$, which updates the syndrome $s(\tau)$ by toggling the checks with which it anticommutes. The word of the history is the time-ordered product $W=E_5\cdots E_1$. Only periodic histories, for which $\sigma(W)=0$, contribute to the expansion.}\label{fig:history}
\end{figure}

\begin{lemma}[Imaginary-time expansion]\label{lem:dyson}
For every function $f:\F_2^M\to\mathbb{C}$,
\begin{equation}\label{eq:dyson}
\Z_f =\int\dd\lambda\, f(s_0)\,\langle W\rangle_{s_0},
\end{equation}
where the integral runs over periodic histories with valid initial syndromes and converges absolutely. 
\end{lemma}

\begin{proof}
    The expansion is developed above. To prove absolute convergence, it is sufficient to check that $\dd\lambda$ has finite total variation, since the integrand is uniformly bounded. The exponential in~\cref{eq:history-measure} is at most 1, so the absolute measure of a history containing $N$ events is at most $\prod_{i=1}^N |v_{A_i, E_i}|\,\dd^N \tau$. Hence
\begin{align}
\begin{split}
    \int\dd|\lambda| \leq{}& \sum_{N\geq 0} \sum_{s_0\in\F_2^M} \sum_{\substack{(A_1, E_1)\cdots (A_N, E_N) \\ \sigma(E_N\cdots E_1) = 0}} \int_{\Delta_N}\dd^N \tau\, \prod_{i=1}^N |v_{A_i, E_i}|\\
    \leq{}& 2^M\sum_{N\geq 0} \frac{\beta^N}{N!}\left(\sum_{(A, E)} |v_{A, E}|\right)^N = 2^M \exp(\beta \sum_{A, E} |v_{A, E}|)<\infty,
\end{split}
\end{align}
where in the second line we evaluated the time integral $\int_{\Delta_N}\dd^N \tau=\beta^N/N!$, and dropped the restriction $\sigma(E_N\cdots E_1)=0$ as this can only increase the value of the integral.
\end{proof}

In the classical setting of~\cite{BKU96,DFF96}, the integral over histories automatically factorises into a product of contributions from independent connected components. For quantum stabiliser codes, however, $H_0$ is not diagonal in the standard product basis, meaning the trace factor $\langle W\rangle_{s_0}$ can depend jointly on events belonging to distinct components, and preventing this factorisation. A further complication, familiar from the sign problem in quantum Monte Carlo, is that the contributions of individual histories need not be positive, precluding a direct probabilistic interpretation of the expansion. The rest of this section shows that, despite these obstacles, the expansion nevertheless behaves like a dilute gas of independent excitations, and can be systematically controlled.

\subsection{Space-time cells and contours}\label{sec:contours}
The time integrals in the Dyson expansion lead to factors scaling as $\sim\beta^N$ when there are $N$ events. This explicit temperature dependence prevents us from obtaining bounds that are uniform in $\beta$, even for small perturbation strengths. Following~\cite{BKU96}, we discretise imaginary time into slabs of a fixed size $\bar{\tau}$, which is bounded independently of $\beta$. 
The temperature dependence of the integrals then enters primarily through the number of slabs, rather than the weights associated with individual slabs. Meanwhile, the parameter $\beta_0$ determines a lower bound on the slab thickness and sets the upper temperature threshold.

\paragraph{Discretisation of space-time.} 
Let $\gT$ be the Tanner graph of $H_0$ as defined in~\cref{sec:stabiliser}. We partition the vertices of $\gT$ into \emph{cells}, denoted $z$, each containing at most $q_*$ vertices and inducing a connected subgraph of $\gT$. The set of cells is denoted $\widehat{\Lambda}$. We fix a graph $\G$ on $\widehat{\Lambda}$, called the \emph{cell graph}, with maximal degree at most $\widehat{D}$, such that cells containing adjacent Tanner-graph vertices are either equal, or adjacent in $\G$. Consequently, if two qubits or checks are at distance $r$ in the Tanner graph, then their cells are at distance at most $r$ in the cell graph. For any bounded-degree Tanner graph, one may take each qubit and check as a separate cell, with the Tanner graph itself as the cell graph. We allow more general choices in order to be able to exploit the geometric structure of particular code families.

Fix $\beta_0\geq 1$, to be chosen large, and let $\beta\geq\beta_0$. We divide $[0,\beta)$ into $N_\tau\coloneqq\lfloor\beta/\beta_0\rfloor$ \emph{slabs} of equal length $\bar{\tau}\coloneqq\beta/N_\tau\in[\beta_0,2\beta_0)$, numbered $0,\dots,N_\tau-1$. A \emph{space-time cell} is a pair $(z,j)$ of a cell $z$ and a slab $j$, and the \emph{space-time graph} $\cG\coloneqq \G\times\mathbb{Z}_{N_\tau}$ is defined to have vertex set $\Lambda\coloneqq \widehat{\Lambda}\times\{0, \ldots, N_\tau-1\}$. Two space-time cells are joined in $\cG$ if they are adjacent cells in the same slab, or the same cell in consecutive slabs, where slabs $N_\tau-1$ and $0$ count as consecutive. The maximal degree of $\cG$ is at most $D\coloneqq\widehat{D}+2$. Throughout, we disregard histories with events at slab boundaries, which form a set of measure zero.

\paragraph{Active vertices and contours.}
We associate to each history a set of active vertices in the space-time graph $\cG$, recording where perturbation events occur or checks are violated. For a set $A\subseteq[n]$ of qubits, its \emph{footprint} $\bar{A}$ is the set of cells containing a qubit of $A$ or a check acting on a qubit of $A$. In particular, $\bar{A}$ contains the cell of every check that can be flipped by a Pauli operator supported on $A$.

\begin{definition}[Active vertices in the space-time graph]\label{def:ActiveVertices}
Let $h$ be a history with time-dependent syndrome $s(\tau)$.
A space-time cell $(z,j)\in\Lambda$ is \emph{active} under $h$ if at least one of the following holds:
\begin{enumerate}[label=(\roman*)]
    \item\label{active-i} An event $(A,E,\tau)$ of $h$ occurs in slab $j$ with $z\in\bar{A}$.
    \item\label{active-ii} A check in $z$ is violated in the $j$th slab.
\end{enumerate}
An event $(A,E,\tau)$ occurring in slab $j$ \emph{occupies} the hyperedge $\bar{A}\times\{j\}$. We regard two active vertices as connected if they are joined by an edge of $\cG$ or belong to a common occupied hyperedge.
\end{definition}

The occupied hyperedges are needed because the footprint of a single event may be disconnected in the cell graph. Such an event nevertheless has a single coefficient and time variable in the Dyson expansion, and its action may change checks in several disconnected regions. Connecting all cells in its footprint ensures that the event belongs entirely to one contour, allowing the history measure to factorise over contours; see~\cref{sec:factorization}.

Under~\cref{def:ActiveVertices}, each connected component of a periodic history $h$ defines a history in its own right, obtained by retaining the events of $h$ and the corresponding part of its initial syndrome. As shown in~\cref{lem:factorization-auto}, the resulting history is itself periodic.

\begin{figure}
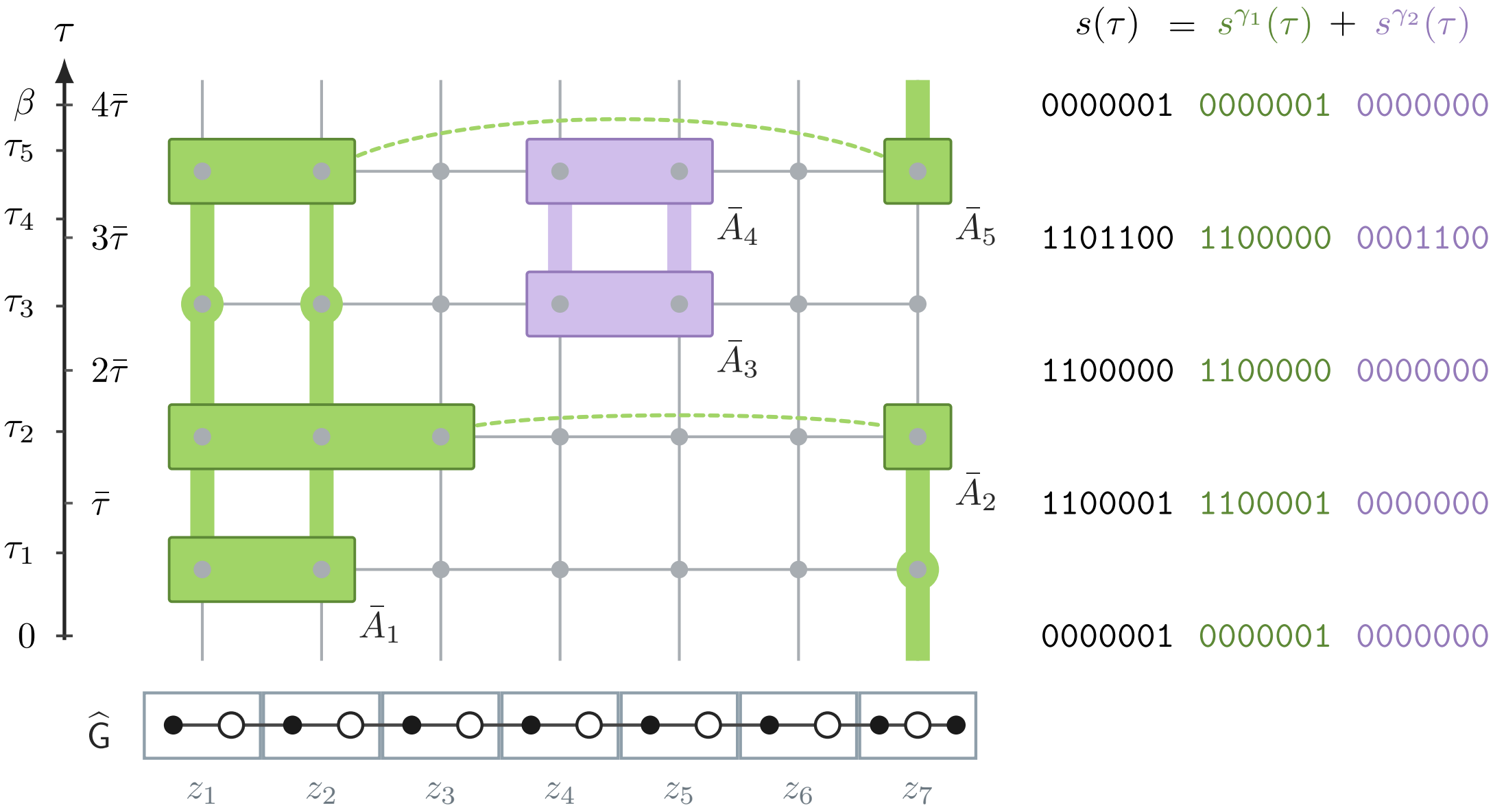

\centering
\figurefile{Figures/discretised_event_history_two_contours}{Space-time cells and the contours of a history.}
\caption{\textbf{Discretisation of space-time.} The space-time cells and contours of the history shown in~\cref{fig:history}. The net change in the syndrome across each slab is the binary sum of the syndromes of the events in that slab. The columns on the right show the syndrome at each slab boundary, and its decomposition into the contributions of the two contours.}\label{fig:cells}
\end{figure}

\begin{definition}[Contours]
Let $h$ be a periodic history with initial syndrome $s_0$, and let $C\subseteq \Lambda$ be a connected component of its active set. The \emph{contour} $\gamma$ associated with $C$ is the history consisting of:
\begin{enumerate}[label=(\roman*)]
\item the events of $h$ whose occupied hyperedges lie in $C$, with their original labels and times;
\item the initial syndrome $s_0^\gamma$, given by the restriction of $s_0$ to the checks contained in cells $z$ with $(z,0)\in C$.
\end{enumerate}
We call $\gamma$ the \emph{restriction} of $h$ to $C$, and write $\supp\gamma=C$. Its syndrome and Pauli word are denoted $s^\gamma(\tau)$ and $W_\gamma$, respectively, and the \emph{mass} of $\gamma$ is $m_\gamma\coloneqq |\supp\gamma|$. The \emph{spatial projection} and \emph{slab projection} of $\gamma$ are respectively defined as
\begin{equation}
    \widehat{\gamma}\coloneqq\{z\,|\,(z,j)\in\supp\gamma\text{ for some }j\}\quad\text{and}\quad J_\gamma\coloneqq \{j\,|\,(z,j)\in\supp\gamma\text{ for some }z\},
\end{equation}
and we say that $\gamma$ \emph{winds} if $J_\gamma$ contains every slab.
\end{definition}

We record two immediate consequences of these definitions. First, every qubit acted on by an event of $\gamma$ belongs to a cell of $\widehat{\gamma}$, and the initial syndrome $s_0^\gamma$ is supported on at most $q_*m_\gamma$ checks. Secondly, $J_\gamma$ is a connected interval of slabs, since edges of $\cG$ connect only equal or consecutive slabs and occupied hyperedges lie within individual slabs. In particular, a winding contour satisfies $m_\gamma\geq N_\tau$.

We say that two contours are \emph{compatible} if their supports are disjoint and no edge of $\cG$ joins them. Under this definition, two contours obtained as restrictions of the same history are either compatible or identical. The \emph{composition} of a family of histories is the history obtained by summing their initial syndromes and merging their events in chronological order.

\subsection{Factorisation over contours}\label{sec:factorization}

Let $\cK$ denote the set of contours arising from periodic histories with valid initial syndrome, equipped with the measure $\lambda$ defined in~\cref{eq:history-measure}. We now show that a periodic history can be decomposed into its connected components, so that the integral over all histories can thus be expressed as an integral over the contours in $\cK$.

\begin{lemma}[Factorisation of histories]\label{lem:factorization-auto}
For every periodic history $h$ and each of its contours $\gamma$, the restriction of $h$ to $\gamma$ is a periodic history whose active set is $\supp\gamma$. Conversely, the composition of any pairwise compatible contours $\gamma_1,\dots,\gamma_j\in\cK$ is a periodic history whose contours are exactly $\gamma_1,\dots,\gamma_j$.
\end{lemma}

\begin{proof}
Let $\gamma$ be a contour of a periodic history $h$, and let $a$ be a check in cell $z$. Every event that flips $a$ has $z$ in its footprint, so all such events in a slab $j$ belong to the contour containing $(z,j)$. Define, for $\tau$ in slab $j$,
\begin{equation*}
    \tilde{s}_a^\gamma(\tau)=
\begin{cases}
s_a(\tau), & (z,j)\in\supp\gamma,\\
0, & (z,j)\notin\supp\gamma,
\end{cases}
\end{equation*}
where $s(\tau)$ is the syndrome of $h$. Within each slab, $\tilde{s}_a^\gamma(\tau)$ changes exactly at the events of $\gamma$ that flip $a$. Moreover, if $a$ remains violated across the boundary between two consecutive slabs, the corresponding space-time cells are both active and adjacent, so they belong to the same contour. Thus $\tilde{s}_a^\gamma$ has no additional jumps at slab boundaries. The same argument applies across the periodic boundary between the last and first slabs. Since $\tilde{s}_a^\gamma(0)= (s_0^\gamma)_a$, it follows that $\tilde{s}_a^\gamma=s_a^\gamma$. In particular, $\gamma$ is periodic, and its active set is exactly $\supp\gamma$.

Conversely, let $\gamma_1,\dots,\gamma_j\in\cK$ be pairwise compatible. Their composition is periodic, and its syndrome is the sum of their syndromes. Since the supports of the contours are disjoint, these syndromes have disjoint supports at almost every time. Hence the active set of the composition is the union of the supports of the $\gamma_i$. Each support is connected, and compatibility ensures that no edge joins distinct supports. Since every occupied hyperedge lies within one support, the contours of the composition are exactly $\gamma_1,\dots,\gamma_j$.
\end{proof}

The following proposition expresses the weighted partition function $\Z_f$ as a sum over unordered families of pairwise compatible contours.

\begin{proposition}[Contour factorisation of partition functions]\label{prop:factorization}
For every function $f:\F_2^M\to\mathbb{C}$,
\begin{equation}\label{eq:factorization}
\Z_f=\sum_{j\geq 0} \frac{1}{j!}\int_{\cK^j}\dd\lambda(\gamma_1)\cdots\dd\lambda(\gamma_j)\, \one\left[\gamma_1,\dots,\gamma_j\text{ pairwise compatible}\right]\one_\cV(s_0) f(s_0)\,\langle W\rangle_{s_0},
\end{equation}
where $s_0=\sum_i s_0^{\gamma_i}$ is the total initial syndrome, and $W=W(\gamma_1, \ldots, \gamma_j)$ is the chronologically ordered product of the events of all $\gamma_i$. The $j=0$ term corresponds to the empty contour family, with $s_0=0$ and $W=I$, and contributes $f(0)$. The right-hand side converges absolutely. 
\end{proposition}

\begin{proof}
Starting from \cref{eq:dyson}, it follows by \cref{lem:factorization-auto} that decomposition into contours gives a bijection between periodic histories with valid initial syndrome, and unordered families of pairwise compatible contours whose total initial syndrome is valid.

Let $h$ be the composition of compatible contours $\gamma_1,\dots,\gamma_j$. At every fixed imaginary time, the syndrome of a history is the sum of the syndromes of its contours, which are supported on disjoint sets of checks, so $|s^h(\tau)|=\sum_i |s^{\gamma_i}(\tau)|$. Hence the Boltzmann factors in~\cref{eq:history-measure} multiply, as do the products of event coefficients. If the contours $\gamma_1, \ldots, \gamma_j$ have event counts $N_1,\ldots,N_j$, the product $\prod_i\Delta_{N_i}(\beta)$ may be mapped onto $\Delta_N(\beta)$, where $N=\sum_i N_i$, by a permutation of the time variables, and this transformation has unit Jacobian. Summing the corresponding integrals therefore reproduces the time integral over the superposed histories, so the history measure $\lambda$ factorises. The factor $1/j!$ accounts for the ordering of the contours. Finally, absolute convergence follows from \cref{lem:dyson}.
\end{proof}

The trace factor $\langle W\rangle_{s_0}$ in~\cref{eq:factorization} does not factorise over the contours, for two reasons. First, events of different contours may anticommute, and the logical class of $W$ depends on all contours together. Secondly, $\langle W\rangle_{s_0}$ vanishes unless the total initial syndrome $s_0$ is valid (\cref{lem:sector-trace}), whereas the individual syndromes $s_0^{\gamma_i}$ need not be valid. The first point is addressed in~\cref{sec:phases}; the validity constraint is resolved in~\cref{sec:moment-proof} using the Fourier formula~\cref{eq:fourier}.

\begin{figure}
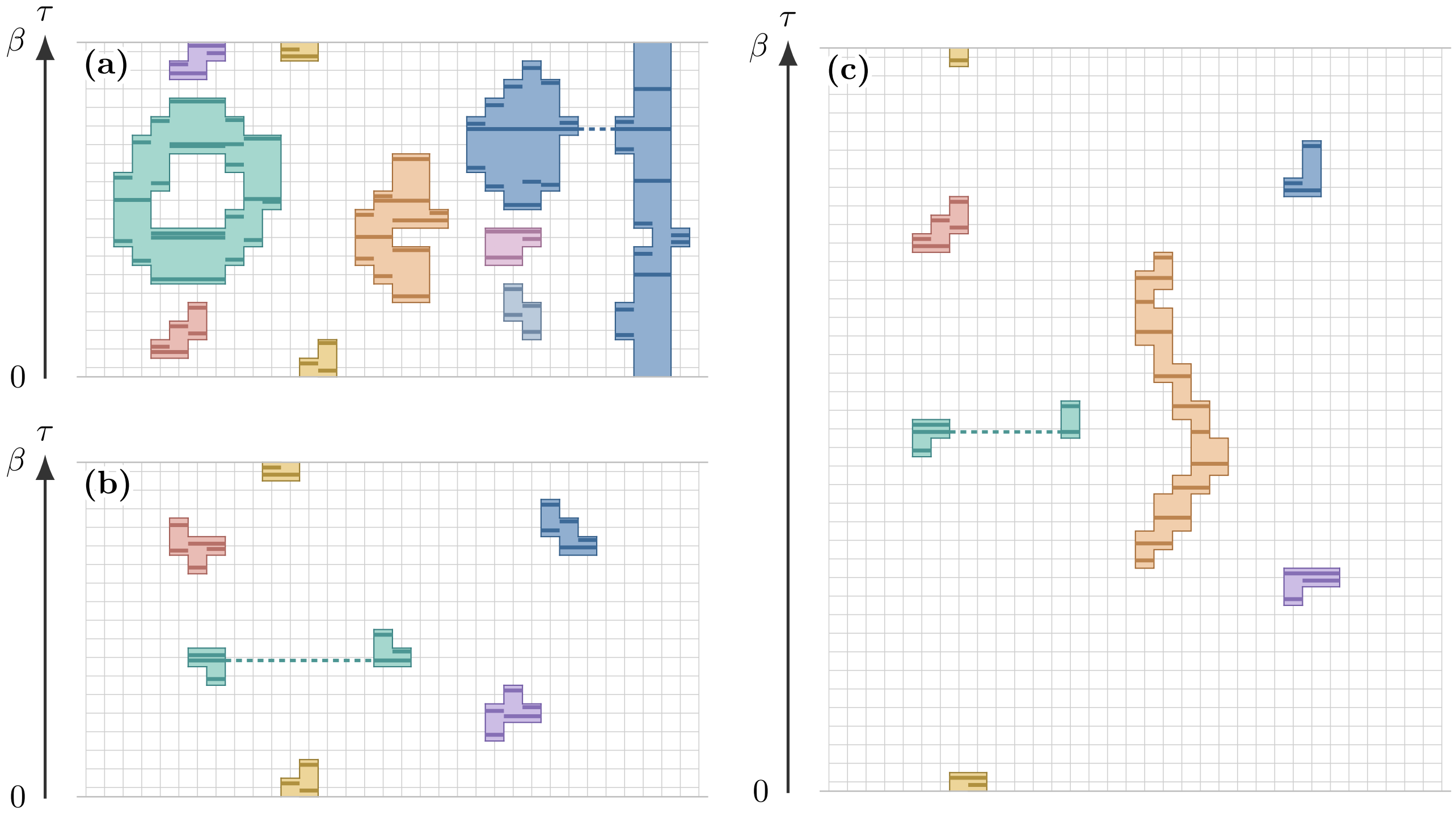

\centering
\figurefile{Figures/contour_gases-v3.tikz}{Decomposition of a periodic history into contour.}
\caption{\textbf{The contour expansion.} A periodic history $h$, specified by an initial syndrome and a sequence of space-time events, can be decomposed into a collection of connected contours. \textbf{(a)} Histories containing large contours are exponentially suppressed by a Boltzmann weight arising from violated checks, and by the smallness of the perturbation. \textbf{(b)} For sufficiently low temperatures, the expansion behaves like a dilute gas of small contours, which interact only with nearby contours. \textbf{(c)} As the extent of the imaginary-time axis increases with $\beta$, the number of possible locations large contours provides an entropic contribution that ultimately overwhelms the energetic suppression, making the total weight of these contours increasingly difficult to control at low temperatures.}\label{fig:compatible}
\end{figure}

\subsection{Hypotheses and the moment bound}\label{sec:hypotheses}

As shown in~\cref{sec:factorization}, every periodic history decomposes into a collection of pairwise compatible contours (see~\cref{fig:compatible}). In this way, the weighted partition function $\Z_f$ describes a gas of contours, whose interactions are governed by their compatibility constraints and the trace factor $\langle W\rangle_{s_0}$. In order to control this expansion, we require a means of systematically isolating the typical background fluctuations from rare and disruptive contours. To separate these two classes, we define a threshold
\begin{equation}\label{eq:mstar}
m_* \coloneqq \log\big((1+w)n^3\big),
\end{equation}
and call a contour $\gamma$ \emph{small} if $m_\gamma<m_*$ and \emph{large} otherwise. We denote the sets of small and large contours by $\cKS$ and $\cKL$, respectively, and equip both with the measure $\dd\lambda$. Under the hypotheses stated below, we treat small contours individually by exploiting the locality of their Pauli phases, while controlling large contours collectively through their total weight.

The threshold~\cref{eq:mstar} has been chosen to satisfy two competing requirements. On the one hand, to control the Pauli phases of small contours, we need their words to admit short decompositions into checks. The word of a contour $\gamma$ has zero syndrome and acts on at most $q_*m_\gamma$ qubits. The condition $q_*m_*<d$ thus ensures that the word of every small contour is a stabiliser up to a phase, while the additional condition $q_*m_*<d_c$ ensures, by check soundness, that this stabiliser is a product of at most $f(q_*m_\gamma)$ checks. Both of these conditions are imposed in~\cref{H3} below.

On the other hand, the threshold must be sufficiently large to suppress the contribution of large contours. As the temperature decreases, the number of slabs along the imaginary-time axis increases, and with it the number of possible locations of large contours. This entropic gain can be offset by the exponential suppression of contour weights with their mass, for which it suffices to take $m_*\geq\log|\Lambda|$ (see~\cref{lem:Theta-bound}). Since there are at most $wn$ checks and $N_\tau\leq\beta$, we have $|\Lambda|=|\widehat{\Lambda}|N_\tau\leq(1+w)n^3$ whenever $\beta\leq n^2$, so this requirement is satisfied by the choice in~\cref{eq:mstar}. Somewhat counterintuitively, and in contrast to conventional Peierls arguments, decreasing the temperature thus makes the suppression of large contours more difficult to establish.

The preceding discussion illustrates how structural properties of the code enter into the control of the contour expansion. Since such control provides the key equilibrium estimate needed to establish self-correction, it cannot be expected to hold for arbitrary code families. The following hypotheses capture the relevant structural properties of the code families introduced in~\cref{sec:main}, and are sufficient to prove~\cref{thm:moments}. We verify these hypotheses for the four-dimensional toric code in~\cref{sec:toric}, and for the linearly confined qLDPC codes in~\cref{sec:ldpc}.

\begin{assumptions}
Consider a family of codes, each equipped with cells and a cell graph as in~\cref{sec:contours}, with $q_*$ and $\widehat{D}$ independent of $n$, and fix the threshold $m_*$ as in~\cref{eq:mstar}. We assume that the following properties hold for all sufficiently large $n$, every $\beta_0\geq 1$, every $\beta\in[\beta_0,n^2]$, and every perturbation $V$, with constants independent of $n$, $\beta_0$, $\beta$, and $V$.
\begin{enumerate}[label=(H\arabic*),leftmargin=2.8em]
\setcounter{enumi}{2}
\item\label{H3} \emph{Check soundness.} There are nondecreasing functions $f$ and $p$, with $p(m)\geq 1$ and $2f(q_*m)\leq p(m)$ for integers $m\geq 1$, such that every element of $\cS$ of weight $m<d_c$ is a product of at most $f(m)$ checks, and every ball of radius $p(m)$ in the cell graph contains at most $\ee^{c_bm}$ cells for some $c_b\geq 0$ and every integer $m\geq 1$. Moreover, $q_*m_*<\min\{d,d_c\}$.
\item\label{H4} \emph{Additional control of contours.} One of the following holds:
\begin{enumerate}[label=(\roman*),ref=(H4)(\roman*)]
\item\label{H4i} \emph{Linear check soundness.} $f(m)\leq a_{\mathrm{s}}m$ for all $m$;
\item\label{H4ii} \emph{Local representability of syndromes.} For every small contour $\gamma\in\cK$, there is a Pauli operator $E_\gamma$ with syndrome $s_0^\gamma$ that acts only on qubits in cells within distance $p(m_\gamma)$ of $\widehat{\gamma}$.
\end{enumerate}
\end{enumerate}
\end{assumptions}

Hypothesis~\cref{H3} holds for both code families, whereas they satisfy different alternatives of~\cref{H4}. The qLDPC family has linear check soundness by assumption, and hence satisfies~\cref{H4i}. For the four-dimensional toric code, the check soundness function is superlinear: the stabiliser supported on the surface of a three-dimensional cube of side length $a<L/2$ consists of $6a^2$ plaquettes, but requires at least $a^3$ checks in any decomposition.  We do not know how to extend the argument based on~\cref{H4i} to superlinear check soundness. Instead, we exploit the existence of local corrections for small syndromes of the toric code, as expressed by~\cref{H4ii}.

Together, hypotheses~\cref{H3,H4} allow us to control the interactions between small contours when they are sufficiently well separated. In the dilute regime, these interactions are rare, allowing the failure of the trace factor to factorise to be controlled using a cluster expansion. By additionally bounding the contribution of large contours, we establish the desired bound on the occupation moments for polynomially large inverse temperatures.

\begin{theorem}[Occupation moments]\label{thm:moments}
Assume~\cref{H3,H4}. For every $u>0$ there are constants $\beta_0\geq 1$, $\mu_0>0$, and $\epsilon_0>0$, and a positive integer $n_0$, all independent of $n$, $\beta$, and $V$, with the following property. If $n\geq n_0$, $\beta\in[\beta_0,n^2]$ and $\|V\|_{\mu_0}\leq\epsilon_0$, then
\begin{equation}\label{eq:moments}
\Tr\big(\ee^{uN_K}\rho_\beta\big)\leq 2\ee^{|K|}
\end{equation}
for every set $K$ of checks.
\end{theorem}

The thresholds $\beta_0$, $\mu_0$ and $\epsilon_0$ are independent of the system size, the temperature and the perturbation, so that~\cref{eq:moments} holds uniformly over the ball $\|V\|_{\mu_0}\leq\epsilon_0$. \cref{sec:zeroT} exploits this uniformity to extend~\cref{thm:moments} to all lower temperatures, including $\beta=\infty$, at the cost of more restrictive conditions on the perturbation.

The proof of~\cref{thm:moments} occupies the rest of this section and has three parts. We first bound the total weight of contours of a given mass, thereby establishing the smallness of the contribution of large contours (\cref{sec:weights}). Secondly, we show that small contours interact only through local Pauli commutation phases (\cref{sec:phases}), and use Ueltschi's cluster expansion to control their contribution to the partition function (\cref{sec:cluster}). Finally, we control the contribution of the large contours, taking into account their interactions with the small contours (\cref{sec:moment-proof}). Together, these estimates yield~\cref{thm:moments}.

\subsection{Weights of contours}\label{sec:weights}

In this section we prove a basic estimate on the weights of all contours passing through a fixed space-time vertex, and then use it to show that the total weight of all large contours is bounded at sufficiently low temperatures. 

\paragraph{Weights of footprints.}

We begin by establishing an auxiliary estimate that allows us to control the contribution of perturbation events to the contour weights. 

Although the cell graph has bounded degree, a cell may belong to arbitrarily many possible event footprints, which need not be connected. Therefore, in order to control the total contribution of the occupied hyperedges to the contour expansion, it is necessary to bound the total weight of the footprints containing a cell. For a set $Y\subset\widehat{\Lambda}$ of cells, define
\begin{equation}\label{eq:WY}
w_Y\coloneqq \sum_{(A, E):\,\bar{A}=Y}|v_{A,E}|.
\end{equation}
The following lemma bounds these weights in terms of the perturbation norm~\cref{eq:norm}.

\begin{lemma}[Footprint weights]\label{lem:footprint-weight}
Let $K_1\coloneqq (1+w)q_*$, where $w$ is the maximal degree of the Tanner graph. For every $a\geq 0$ and $\mu\geq\log 4+(1+w)a$,
\begin{equation}\label{eq:footprint-weight}
\sup_z \sum_{Y\ni z} w_Y \ee^{a|Y|}\leq K_1\|V\|_\mu.
\end{equation}
\end{lemma}

\begin{proof}
Since $|v_{A,E}|\leq\|V_A\|$ and there are at most $4^{|A|}$ Pauli operators supported on $A$, we have $\sum_E |v_{A,E}|\leq 4^{|A|}\|V_A\|$ for every $A$. Moreover, since each qubit is acted on by at most $w$ checks, $|\bar{A}|\leq(1+w)|A|$. Hence
\begin{equation*}
\sum_{Y\ni z}w_Y\ee^{a|Y|}
\leq\sum_{A:\,z\in\bar{A}}
\ee^{(\log 4+(1+w)a)|A|}\|V_A\|
\leq\sum_{A:\,z\in\bar{A}}\ee^{\mu|A|}\|V_A\|.
\end{equation*}
If $z\in\bar{A}$, then $A$ contains either a qubit in $z$ or a qubit acted on by a check in $z$. There are at most $(1+w)q_*=K_1$ such qubits. Summing over the perturbation terms containing each of them gives the claimed bound.
\end{proof}

\paragraph{Weights of contours through a vertex.} The smallness of the footprint weights, together with the energy cost of violated checks, allows us to establish the following bound on the weights of contours passing through a fixed vertex.

\begin{lemma}[Weights of contours through a vertex]\label{lem:rooted-contours}
Let $\vartheta\coloneqq 2^{q_*}\ee^{-2\beta_0}$, $z_0\coloneqq 2^{D+1}\ee$, and $\varrho\coloneqq\vartheta z_0$. Suppose that $\beta_0\geq 1$, $\mu\geq\log 4+2\beta_0(1+w)$, and $\|V\|_\mu\leq 1/(4\beta_0K_1)$. Then, for every vertex $v\in\Lambda$ and every integer $m\geq 1$,
\begin{equation}\label{eq:rooted}
\nu\left(\{\gamma\in\cK\,|\,v\in\supp\gamma,\ m_\gamma=m\}\right)\leq\varrho^m.
\end{equation}
\end{lemma}

Since $\vartheta\to 0$ as $\beta_0\to\infty$, we can make $\varrho$ as small as needed by choosing $\beta_0$ large. In this way, for sufficiently small temperatures the weight of all contours passing through a vertex decreases exponentially with their masses, allowing the contributions of large contours to be systematically controlled.

In order to prove~\cref{lem:rooted-contours}, we first bound the weight of a contour with a specific set of cells and hyperedges, and then count the number of such configurations. This is a Peierls argument, in which the energetic suppression arising from the contour weights competes with the entropy of the possible configurations. There are two sources of suppression. First, each cell of $\supp\gamma$ not covered by a hyperedge contains a check violated throughout the corresponding slab, giving a Boltzmann penalty at most $\ee^{-2\beta_0}$. Secondly, for sufficiently small perturbations, the events with footprint $Y$ contribute a weight of order $2\beta_0 w_Y$. Thus cells without events are suppressed by their energy cost, while cells covered by events are controlled by the smallness of the perturbation. The following lemma makes this precise.

\begin{lemma}[Weight of a contour with given support]\label{lem:activity}
For a contour $\gamma$, let $\mathcal{F}(\gamma)$ denote the set of occupied hyperedges in $\gamma$. Fix a set of space-time cells $C\subseteq\Lambda$ and a set $\mathcal{F}$ of hyperedges of the form $Y\times\{j\}$, where $Y\subseteq\widehat{\Lambda}$ and $j\in\{0, \ldots, N_\tau-1\}$. The $\nu$-measure of the contours in $\cK$ with support $C$ and set of occupied hyperedges $\mathcal{F}$ satisfies
\begin{equation}\label{eq:activity}
\nu\left(\{\gamma\in\cK\,|\,\supp\gamma = C, \mathcal{F}(\gamma)=\mathcal{F}\}\right)\leq \vartheta^{|C|} \prod_{Y\times\{j\}\in\mathcal{F}} a_Y,
\end{equation}
where $\vartheta=2^{q_*}\ee^{-2\beta_0}$, and $a_Y\coloneqq \big(\ee^{2\beta_0 w_Y}-1\big)\ee^{2\beta_0|Y|}$ with $w_Y$ the weight of $Y$, as defined in \cref{eq:WY}.
\end{lemma}

\begin{proof}
\emph{Energy.} Let $\gamma$ be any contour with $\supp\gamma=C$ and $\mathcal{F}(\gamma)=\mathcal{F}$, and let $U \coloneqq \bigcup_{e\in\mathcal{F}} e\subseteq C$ be the set of space-time cells covered by the hyperedges in $\mathcal{F}$. Since no events of $\gamma$ occur in $C\setminus U$, a space-time cell $(z, j)\in C\setminus U$ is active in $j$ only because $s^\gamma_a(\tau)\neq 0$ for some check $a\in z$ (see~\cref{def:ActiveVertices}\cref{active-ii}). This holds throughout the slab $j$, so contributes a factor $\ee^{-2\bar{\tau}}\leq\ee^{-2\beta_0}$ to the Boltzmann factor in $\dd\lambda$. Different cells contain different checks, so the Boltzmann factor is at most
\begin{equation}\label{eq:activity-energy}
\ee^{-2\beta_0(|C|-|U|)}\leq\ee^{-2\beta_0 |C|} \prod_{Y\times\{j\}\in\mathcal{F}} \ee^{2\beta_0|Y|}.
\end{equation}

\emph{Events.} For each hyperedge $Y\times\{j\}\in\mathcal{F}$, the events in slab $j$ with footprint $Y$ form a nonempty sequence. Summing over all such sequences gives 
\begin{align}
\begin{split}
    \sum_{N\geq 1} \sum_{\substack{(A_i, E_i)_{i=1}^N\\ \bar{A}_i = Y}}\int_{\Delta_N^{(j)}}\dd^N\tau\, \prod_{i=1}^N|v_{A_i, E_i}| = \sum_{N\geq 1}\frac{\bar{\tau}^N}{N!} \left(\sum_{(A, E):\bar{A}=Y}|v_{A, E}|\right)^N\leq\ee^{2\beta_0 w_Y}-1,
\end{split}
\end{align}
where we have defined the shifted time simplex $\Delta_N^{(j)}\coloneqq \{j\bar{\tau}<\tau_1<\cdots<\tau_N<(j+1)\bar{\tau}\}$ with volume $\int_{\Delta_N^{(j)}}\dd^N\tau = \bar{\tau}^N/N!$ for all $j$, and used that the Boltzmann factor is at most $1$. The products of these integrals over the different hyperedges reproduce the integral over all ordered event times, so $\prod_{Y\times\{j\}\in\mathcal{F}}(\ee^{2\beta_0 w_Y}-1)$ is an upper bound for the contribution to the $\nu$-weight from all events.

\emph{Initial syndrome.} The initial syndrome $s_0^\gamma$ is supported on the checks of at most $|C|$ cells, so there are at most $2^{q_* |C|}$ choices. Together with the events, this determines the syndrome at all times.

Finally, multiplying the three bounds together gives $(2^{q_*}\ee^{-2\beta_0})^{|C|}\prod a_Y$.
\end{proof}

Next we show that the hyperedge weights at a vertex $v$ have a finite sum for all $v\in\Lambda$. By the inequality $\ee^y-1\leq y\ee^y$ and~\cref{lem:footprint-weight} with $a=0$, which gives $w_Y\leq K_1\|V\|_\mu$, we have $a_Y\leq 2\beta_0 \ee^{2\beta_0 K_1\|V\|_\mu} w_Y \ee^{2\beta_0|Y|}$. Applying~\cref{lem:footprint-weight} again, with $a=2\beta_0$, we obtain
\begin{equation}\label{eq:hyperedge-sum}
\sup_{v\in\Lambda} \sum_{Y\times\{j\}\ni v} a_Y\leq 2\beta_0 K_1\|V\|_\mu\ee^{2\beta_0 K_1\|V\|_\mu}\leq 1,
\end{equation}
provided $\mu\geq\log 4+2\beta_0(1+w)$ and $\|V\|_\mu\leq 1/(4\beta_0K_1)$, since $\frac{1}{2}\ee^{1/2}<1$. With this bound, we can now complete the proof of~\cref{lem:rooted-contours}.

\begin{proof}[Proof of~\cref{lem:rooted-contours}.] For a fixed vertex $v\in\Lambda$, call a pair $(C, \mathcal{F})$ $v$\emph{-admissible} if $v\in C$, every hyperedge $Y\times\{j\}\in\mathcal{F}$ is a subset of $C$, and $C$ is connected via graph edges in $\cG$ and hyperedges in $\mathcal{F}$. By~\cref{lem:activity}, it suffices to show that
\begin{equation}\label{eq:admis}
\sum_{\substack{C\ni v,\, |C|=m}}\ \sum_{\mathcal{F}}\prod_{Y\times\{j\}\in\mathcal{F}}a_Y\leq z_0^m,
\end{equation}
where the inner sum runs over sets of hyperedges such that $(C, \mathcal{F})$ is $v$-admissible.

We prove this by a percolation argument. Let $\cH$ be the set of all hyperedges of the form $H=Y\times\{j\}$ for some $Y\subseteq \widehat{\Lambda}$ and $j\in\{0, \ldots, N_\tau-1\}$, and define $a_H = a_Y$ in this case. First, we independently declare each vertex of $\Lambda$ to be open with probability $1/2$, and each hyperedge $H\in\cH$ open with probability $a_H/(1+a_H)$. We then define a new graph on the set of open vertices by connecting two open vertices if they are connected through edges of $\cG$, or if they are connected by open hyperedges whose vertices are all open.

For a $v$-admissible pair $(C,\mathcal{F})$, let $E_{C,\mathcal{F}}$ be the event that every vertex of $C$ is open, every vertex of its external graph boundary,   $\partial_\cG C\coloneqq\{x\notin C:\exists y\in C,\ x\sim_\cG y\}$ is closed, and the open hyperedges meeting $C$ are exactly those in $\mathcal{F}$. When this event occurs, the open component containing $v$ is exactly $C$, and the set $\mathcal{F}$ is recovered as the set of open hyperedges meeting $C$; thus the events $E_{C,\mathcal{F}}$ are pairwise disjoint. By independence,
\begin{align*}
\mathbb{P}(E_{C,\mathcal{F}}) ={}& 2^{-|C|-|\partial_\cG C|}\prod_{\substack{H\in\mathcal{H}:H\cap C\neq \varnothing\\ H\notin\mathcal{F}}}\frac{1}{1+a_H}\prod_{\substack{H\in\mathcal{H}:H\cap C\neq \varnothing\\ H\in\mathcal{F}}}\frac{a_H}{1+a_H}\\
={}& 2^{-|C|-|\partial_\cG C|} \prod_{H\in\mathcal{F}} a_H \prod_{H\in\mathcal{H}:H\cap C\neq\varnothing}(1+a_H)^{-1}.
\end{align*}
Since $|\partial_\cG C|\leq D|C|$ and, by~\cref{eq:hyperedge-sum},
\begin{equation*}
\sum_{H\in \mathcal{H}:\,H\cap C\ne\varnothing}\log(1+a_H)\leq\sum_{x\in C}\sum_{H\ni x}a_H\leq|C|,
\end{equation*}
we obtain
\begin{equation*}
\mathbb{P}(E_{C,\mathcal{F}})\geq z_0^{-|C|}\prod_{Y\times\{j\}\in\mathcal{F}}a_Y.
\end{equation*}
Summing over the disjoint events with $|C|=m$ gives~\cref{eq:admis}. 
\end{proof}

\paragraph{Controlling the large contours.}

An immediate consequence of~\cref{lem:rooted-contours} is that the total weight of all large contours is small. For later purposes, it will be helpful to measure this using a weighted norm defined for any family of contours. 

\begin{definition}[Weighted contour norm]\label{def:contour-norm}
For a set $\mathcal{Y}\subseteq\cK$ and a function $g$ on $\mathcal{Y}$, we define
\begin{equation*}
\|g\|_{\mathcal{Y}}\coloneqq \int_{\mathcal{Y}}\dd\nu(\gamma)\, |g(\gamma)|\ee^{m_\gamma}.\qedhere
\end{equation*}
\end{definition}

The factor of $\ee^{m_\gamma}$ in~\cref{def:contour-norm} accounts for the dressing of contours by their interactions.

\begin{lemma}[Large contour weights]\label{lem:Theta-bound}
Let $\varrho$ be as in~\cref{lem:rooted-contours}, and assume that the conditions of this lemma are satisfied. If $\beta_0$ is sufficiently large that $\varrho\leq\ee^{-3}$, then for all $\beta\in[\beta_0, n^2]$ we have $\Theta_0\coloneqq \|1\|_{\cKL}<1/4$.
\end{lemma}

\begin{proof}
Let $m_*$ be the critical contour mass defined in~\cref{eq:mstar}. Recall from~\cref{sec:hypotheses} that, since there are at most $wn$ checks and $N_\tau\leq\beta$, we have $\log|\Lambda|=\log\big(|\widehat{\Lambda}|N_\tau\big)\leq \log ((1+w)n^3)=m_*$ whenever $\beta\leq n^2$. Moreover, by the choice of $\beta_0$, we have $\ee\varrho\leq\ee^{-2}$ for $\beta\geq\beta_0$, so by~\cref{lem:rooted-contours} it follows that
\begin{equation*}
\Theta_0 \leq \sum_{\substack{m\geq m_*\\v\in\Lambda}}\ee^m\nu\left(\{\gamma\in\cK\,|\,v\in\supp\gamma,\ m_\gamma=m\}\right) \leq|\Lambda|\sum_{m\geq m_*}(\ee\varrho)^m\leq\frac{|\Lambda|\ee^{-2m_*}}{1-\ee^{-2}}\leq\frac{\ee^{-2}}{1-\ee^{-2}}<\frac{1}{4},
\end{equation*}
where in the penultimate inequality we used $m_*\geq\log|\Lambda|$.
\end{proof}

Thus, for sufficiently low temperatures and weak perturbations, large contours are rare. In the following subsections, we turn to the interactions between contours, first controlling the gas of small contours and then accounting for the contribution of large contours.

\subsection{Pauli phases}\label{sec:phases}

In the factorisation~\cref{eq:factorization}, the trace factor $\langle W\rangle_{s_0}$ couples distinct contours in two ways: events belonging to different contours may anticommute, and the initial syndrome of one contour may violate checks appearing in the stabiliser representation of another, thereby affecting its phase. In this subsection we show that these interactions can be controlled for small contours.

We proceed in three steps. We first show that, by~\cref{H3}, the word of a small contour $\gamma$ can be expressed as the product of a set of checks supported near $\gamma$  (\cref{lem:small}). This allows the trace factor for small contours to be expressed as a product of individual contour phases and signs associated with pairs of contours, which we call \emph{pair phases} (\cref{lem:phases}). Finally, we exploit the locality of the stabiliser representations and the invariance of the phases under imaginary-time translations to establish conditions under which the pair phases are trivial (\cref{lem:locality}). When all pair phases are trivial, the only remaining interactions between contours are their compatibility constraints and the global syndrome validity constraint.

\paragraph{Local representations of small contours.} 
By~\cref{H3}, the word $W_\gamma$ of a small contour $\gamma$ is proportional to a stabiliser $S_\gamma$ that moreover can be expressed as a product of few checks. Recall from~\cref{sec:syndromes} that $r(S)$ denotes a fixed binary representation of $S$ of minimal Hamming weight. The following lemma shows that $r_\gamma\coloneqq r(S_\gamma)$ is automatically local, in the sense that all its checks lie close to $\gamma$. A related argument in~\cite[Appendix B.4]{YL25} obtains a stronger bound on the localisation radius by iteratively applying the soundness function. Here, we instead derive a direct bound in terms of the weight of the representation.

\begin{lemma}[Local representations of small contours]\label{lem:small}
Assume~\cref{H3}, and let $\gamma\in\cK$ be small. Then its word satisfies $W_\gamma=\omega_\gamma S_\gamma$ with a phase $\omega_\gamma$ and $S_\gamma\in\cS$. Moreover, the fixed minimal representation $r_\gamma = r(S_\gamma)$ has at most $f(q_*m_\gamma)$ checks, all of which lie in cells within a distance $p(m_\gamma)$ of $\widehat{\gamma}$.
\end{lemma}

\begin{proof}
The word $W_\gamma$ acts only on qubits in cells of $\widehat{\gamma}$, so $|W_\gamma|\leq q_*|\widehat{\gamma}|\leq q_*m_\gamma<q_*m_*<\min\{d,d_c\}$. Moreover, $\sigma(W_\gamma)=0$, and as $|W_\gamma|<d$ it cannot be a non-trivial logical operator, so it must be proportional to a stabiliser. Since $|W_\gamma|<d_c$, it follows by check soundness that this stabiliser must be a product of few checks, in the sense that $|r_\gamma|\leq f(q_*m_\gamma)$.

It remains to show that every check in $r_\gamma$ must be close to $\widehat{\gamma}$ in the check graph $\gC$. Let $r_1,\dots,r_l$ be the connected components of the subgraph of $\gC$ induced by the checks in $r_\gamma$. The products $S[r_i]$ have pairwise disjoint supports, and $S_\gamma=\prod_i S[r_i]$, so $\supp S[r_i]\subseteq\supp S_\gamma$. Moreover, $S[r_i]\neq I$ by the minimality of $r_\gamma$, and $S[r_i]\neq-I$ since $-I\notin\cS$. Thus, each component $r_i$ contains a check that acts on a qubit of $\supp S_\gamma$. Every other check in $r_i$ is a distance at most $|r_i|-1$ from this check in $\gC$, hence a distance at most $2|r_i|-1\leq 2|r_\gamma|-1$ from $\supp S_\gamma$ in the Tanner graph. Since $\supp S_\gamma$ is contained in the qubits of $\widehat{\gamma}$, every check in $r_\gamma$ therefore lies within cell distance $2|r_\gamma|\leq 2f(q_*m_\gamma)\leq p(m_\gamma)$ of $\widehat{\gamma}$.
\end{proof}

\paragraph{Phases.} Next, we express the trace factor in terms of a set of intrinsic and mutual phases of contours. Let $\gamma\in\cK$ be a contour, and suppose that its word lies in $\CS$ so that $W_\gamma=\omega_\gamma S_\gamma$ for some $\omega_\gamma\in\{\pm 1, \pm\ii\}$. We define the \emph{phase} of $\gamma$ to be
\begin{equation}\label{eq:phase}
\varphi(\gamma)\coloneqq\omega_\gamma\,\chi_{s_0^\gamma}(r_\gamma)\in\{\pm 1,\pm\ii\}, 
\end{equation}
where $r_\gamma = r(S_\gamma)$ as above. By~\cref{lem:sector-trace}, this is the trace factor $\langle W_\gamma\rangle_{s_0^\gamma}$ of the contour by itself whenever $s_0^\gamma$ is valid. For two compatible contours $\gamma, \gamma'\in\cK$ with words in $\CS$, the chronological word $W(\gamma, \gamma')$ of their composition differs from $W_\gamma W_{\gamma'}$ by a sign $e(\gamma, \gamma')=\pm 1$, the product of the commutation signs of the letters that have to be exchanged. We also define the \emph{pair phase} of $\gamma$ and $\gamma'$ to be 
\begin{equation}\label{eq:pair-phase}
    b(\gamma, \gamma') \coloneqq e(\gamma, \gamma')\chi_{s_0^\gamma}(r_{\gamma'})\chi_{s_0^{\gamma'}}(r_\gamma)\in\{\pm 1\}.
\end{equation}
This definition collects the two ways in which the contours affect each other, namely the sign $e$ from reordering their events, and the sign of the stabiliser of each contour on the initial syndrome of the other. Since stabilisers commute, both $e(\gamma, \gamma')$ and $b(\gamma, \gamma')$ are symmetric. 

More generally, if $\Gamma$ is a family of pairwise compatible contours in $\cK$, we define its phase and pair phase with a contour $\gamma$ by treating $\Gamma$ as a single history by composition, with word $W_\Gamma=\omega_\Gamma S_\Gamma$ and initial syndrome $s_0^\Gamma$. We also allow $\Gamma$ to be empty, in which case we set $W_\varnothing = I$ and $r_\varnothing=r(I) = 0$, so that $\varphi(\varnothing)=1$ and $b(\varnothing, \gamma)=1$ for any contour $\gamma$. In~\cref{sec:moment-proof}, we will take $\Gamma$ to be the family of large contours of a history.

\begin{lemma}[Phases of compatible contours]\label{lem:phases}
Let $\Gamma$ be a family of pairwise compatible contours in $\cK$, possibly empty, and let $\gamma_1,\dots,\gamma_j\in\cK$ be small contours such that $\Gamma$ and the $\gamma_i$ are pairwise compatible. Let $s_0$ be the initial syndrome and $W$ the chronological word of their composition. Then
\begin{equation}\label{eq:phase-factorization}
\langle W\rangle_{s_0}=\one[W_\Gamma\in\CS]\,\one_\cV(s_0)\,\varphi(\Gamma)\prod_i \varphi(\gamma_i)\,b(\Gamma,\gamma_i)\prod_{i<i'} b(\gamma_i,\gamma_{i'}).
\end{equation}
\end{lemma}

\begin{proof}
If $W_\Gamma\notin\CS$, then $W$ is $\pm W_\Gamma$ times a product of words in $\CS$, so $W\notin\CS$ and $\langle W\rangle_{s_0}=0$ by~\cref{lem:sector-trace}. Now take $W_\Gamma\in\CS$, and write $\gamma_0\coloneqq \Gamma$ for convenience. Bringing the chronological word $W$ into the block form $W_{\gamma_0}\cdots W_{\gamma_j}$ requires exchanging events of different members of $\{\gamma_0,\dots,\gamma_j\}$. The relative order of the events of two members is the same as in their composition alone, so the exchanges between them contribute the corresponding sign $e$. Hence $W = \prod_{i<i'}e(\gamma_i, \gamma_{i'})\, \prod_i\omega_i \,S_{\gamma_0}\cdots S_{\gamma_j}$, so by~\cref{lem:sector-trace} it follows that $\langle W\rangle_{s_0} = \one_\cV(s_0)\prod_{i<i'}e(\gamma_i, \gamma_{i'})\, \prod_i\omega_i\chi_{s_0}(r)$, where $r=\sum_i r_{\gamma_i}$ represents $S_{\gamma_0}\cdots S_{\gamma_j}$. Since $\chi$ is multiplicative in both arguments, we have that $\chi_{s_0}(r)=\prod_{i,i'} \chi_{s_0^{\gamma_i}}(r_{\gamma_i'})$. The diagonal factors with $i=i'$ combine with the phases $\omega$ into $\varphi(\gamma_i)$, while the off-diagonal ones combine with the signs $e$ to give the pair phases. Finally, rewriting $\gamma_0$ as $\Gamma$ recovers~\cref{eq:phase-factorization}.
\end{proof}

Although imaginary time is topologically a circle and has no preferred origin, our current arguments depend on the syndrome at the time $\tau=0$, which specifies a fixed reference point. Given a contour $\gamma$ with syndrome $s(\tau)$, we can obtain a new contour $\gamma_c$ by shifting the origin of imaginary time to $\tau = c$ (provided $\gamma$ has no event at $c$). The syndrome of $\gamma_c$ is then $s(\tau+c)$, and its events are shifted by $-c$ modulo $\beta$ relative to those of $\gamma$. The following lemma shows that the intrinsic and pair phases of contours are invariant under this change.

\begin{lemma}[Imaginary-time translation invariance]\label{lem:cut}
Let $\gamma$ and $\gamma'$ be compatible contours whose words lie in $\CS$, and let $c$ be a time at which neither has an event. Then $W_{\gamma_c}$ is proportional to $S_\gamma$, the phase $\varphi(\gamma_c)=\varphi(\gamma)$, and $b(\gamma_c, \gamma'_c)=b(\gamma, \gamma')$.
\end{lemma}

\begin{proof}
For $h\in\{\gamma,\gamma'\}$, let $U_h$ and $V_h$ be the chronological products of its events before and after $c$, so that $W_h=V_hU_h$, and let $a_h=\sigma(U_h)$ be the syndrome of $U_h$. The translated history $h_c$ has initial syndrome $s_0^{h_c} = s_0^{h} + a_h$ and word $W_{h_c}=U_h V_h = U_hW_hU_h^\dagger$. The commutation sign of $U_h$ with $S_h=S[r_h]$ is $\chi_{a_h}(r_h)$, so $W_{h_c}=\chi_{a_h}(r_h)\,\omega_h S_h = \chi_{a_h}(r_h) W_h$, and the phase of $h_c$ is
\begin{equation}\label{eq:cut-invariance}
\varphi(h_c)=\chi_{a_h}(r_h)\,\omega_h\,\chi_{s_0^h+a_h}(r_h)=\omega_h\,\chi_{s_0^h}(r_h)=\varphi(h).
\end{equation} 
Taking $h=\gamma$ shows that the individual phases of the contours are preserved under this translation.

We now show that the pair phases are also invariant. Let $\Gamma=\gamma\cup\gamma'$ be the composition of the contours, and write $a=a_\gamma$, $a'=a_{\gamma'}$, with $a_h$ as above. Let $U_\Gamma$ be the chronological product of all events of $\Gamma$ before $c$, which consists of precisely the events appearing in $U_\gamma$ and $U_{\gamma'}$, possibly interleaved. By commuting the events to chronological order, we find $U_\Gamma = \pm U_\gamma U_{\gamma'}$, which implies that $a_\Gamma\coloneqq \sigma(U_\Gamma)=a+a'$.  By the definition of $e$, we have $W_\Gamma=e(\gamma,\gamma')W_\gamma W_{\gamma'}$, which is proportional to $S_\gamma S_{\gamma'}$. Moreover, by the argument above, the word of the translated contour is thus $W_{\Gamma_c} = U_\Gamma W_\Gamma U_\Gamma^\dagger$. As the syndrome of a Pauli operator, $a_\Gamma$ is valid, so for any stabiliser $S\in\cS$, the character $\chi_{a_\Gamma}(r)$ is independent of the choice of binary representative $r$ of $S$. In particular, since $r_\gamma+r_{\gamma'}$ is a binary representative of $S_\gamma S_{\gamma'}$, commuting $U_\Gamma$ past $W_\Gamma$ yields
\begin{equation}\label{eq:W1}
    W_{\Gamma_c} = \chi_{a_\Gamma}(r_\gamma+r_{\gamma'})W_\Gamma = e(\gamma,\gamma')\chi_a(r_\gamma)\chi_a(r_{\gamma'})\chi_{a'}(r_\gamma)\chi_{a'}(r_{\gamma'}) W_\gamma W_{\gamma'},
\end{equation}
where we used the multiplicativity of $\chi$ in each argument. On the other hand, applying the definition of $e$ to the translated contours, and using $W_{h_c} = \chi_{a_h}(r_h)W_h$ as shown above, gives
\begin{align}\label{eq:W2}
    W_{\Gamma_c} = e(\gamma_c,\gamma_c') W_{\gamma_c}W_{\gamma_c'} = e(\gamma_c, \gamma_c')[\chi_a(r_\gamma)W_\gamma][\chi_{a'}(r_{\gamma'})W_{\gamma'}].
\end{align}
Comparing~\cref{eq:W1,eq:W2}, we find $e(\gamma_c, \gamma_c')=e(\gamma,\gamma')\chi_a(r_{\gamma'})\chi_{a'}(r_\gamma)$, so from the definition of the pair phase (\cref{eq:pair-phase}) we find
\begin{equation*}
    b(\gamma_c, \gamma_c') = e(\gamma_c, \gamma_c')\chi_{s_0^{\gamma_c}}(r_{\gamma_c'})\chi_{s_0^{\gamma_c'}}(r_{\gamma_c})=e(\gamma,\gamma')\chi_a(r_{\gamma'})\chi_{a'}(r_\gamma) \chi_{s_0^\gamma+a}(r_{\gamma'})\chi_{s_0^{\gamma'}+a'}(r_\gamma) = b(\gamma, \gamma').
\end{equation*}
Finally, we comment that exactly the same argument applies when either or both contours are replaced by families whose words lie in $\CS$.
\end{proof}

\begin{figure}
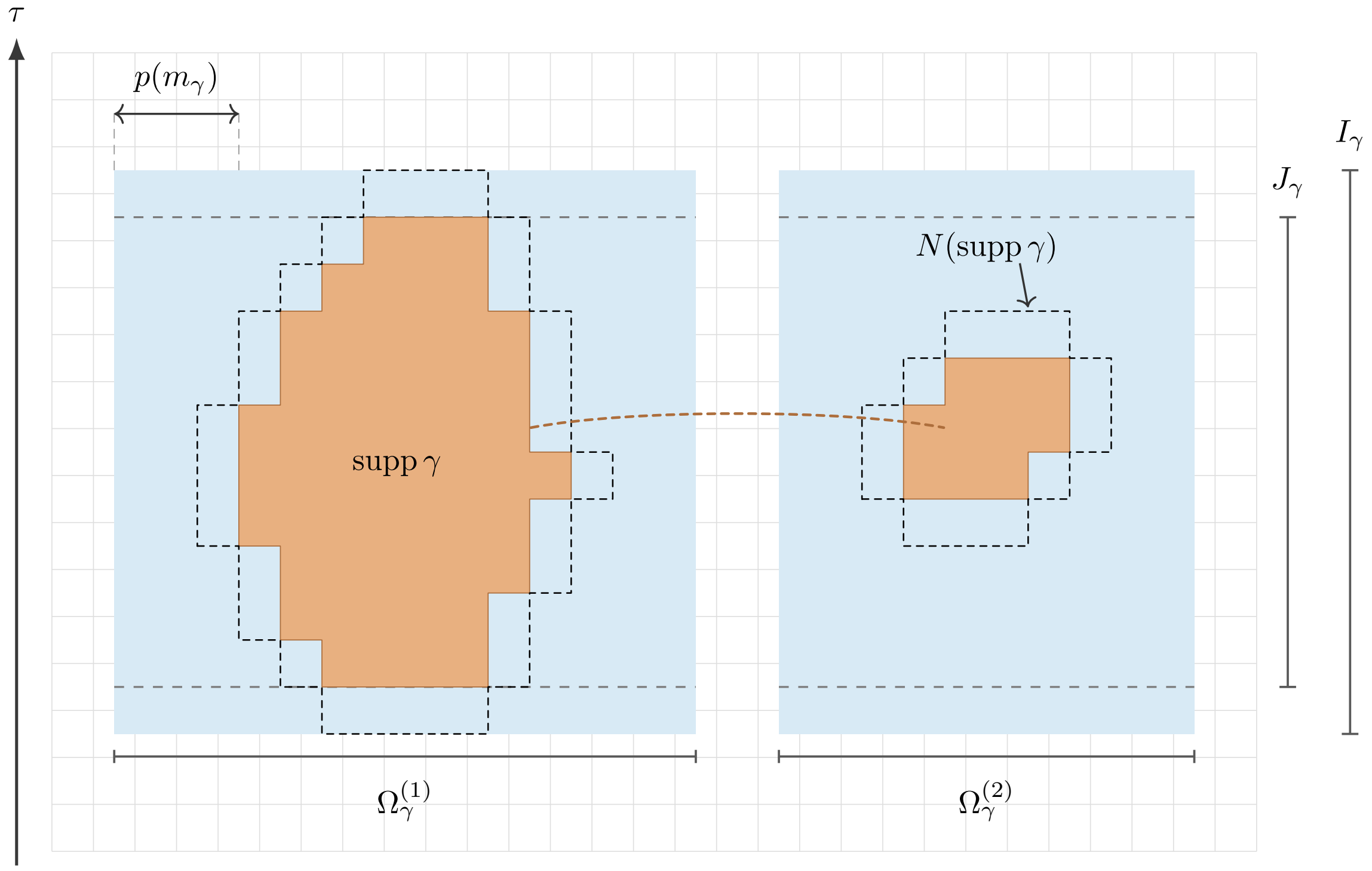

\centering
\figurefile{Figures/locality_combined_figure.tikz}{Spatial localisation and graph neighbourhood of a small contour.}
\caption{\textbf{The range of a small contour.} For a small contour $\gamma$ that does not wind, the interaction phases between $\gamma$ and another contour $\gamma'$ can be non-trivial only when $\gamma'$ intersects the region $D_\gamma$. Winding contours may give rise to additional interactions through their initial syndromes. At sufficiently low temperatures and for sufficiently weak perturbations, the gas of contours is dilute so the contribution of such interactions is small.}\label{fig:locality}
\end{figure}

\paragraph{Locality of phases.}

Having discussed the properties of the intrinsic and pair phases of contours, we now investigate how these features may be exploited in order to control the interactions of small contours. To do so, we will establish the existence of an `exclusion zone' around a small contour, outside of which its interactions with other contours are simple, and in many cases absent altogether. In the dilute regime, the total weight of contours intersecting this region is small, allowing us to control the effect of the pair phases on the partition function.

For a small contour $\gamma$, let $\Omega_\gamma$ be the set of cells within distance $p(m_\gamma)$ of $\widehat{\gamma}$. By~\cref{lem:small}, $\Omega_\gamma$ contains the cells of the checks in $r_\gamma$. Let $I_\gamma$ consist of all slabs if $0\in J_\gamma$, and otherwise of $J_\gamma$ and its adjacent slabs (if $|J_\gamma|=N_\tau-1$ then there is only one such slab). We define the \emph{range} of $\gamma$ by
\begin{equation}\label{eq:Dgamma}
D_\gamma\coloneqq\Omega_\gamma\times I_\gamma.
\end{equation}
Since $p(m_\gamma)\geq 1$ and $I_\gamma$ contains $J_\gamma$ and its adjacent slabs, $D_\gamma$ contains the set $N(\supp\gamma)$ consisting of $\supp\gamma$ and all its neighbours in $\cG$. In particular, any contour $\gamma'\in\cK$ whose support is disjoint from $D_\gamma$ is compatible with $\gamma$. The enlargement of $I_\gamma$ when $0\in J_\gamma$ accounts for the dependence of the constituent factors of the pair phase on the choice of origin of imaginary time.

While~\cref{lem:cut} establishes the translation invariance of the pair phase $b(\Gamma,\gamma)$, its constituent factors need not be separately invariant. For later purposes, it will be important to control the factor $e(\Gamma,\gamma)\chi_{s_0^\Gamma}(r_\gamma)$. The following lemma shows that this factor is trivial whenever $\supp\Gamma$ is disjoint from $D_\gamma$, thereby isolating the only possible residual interaction.

\begin{figure}
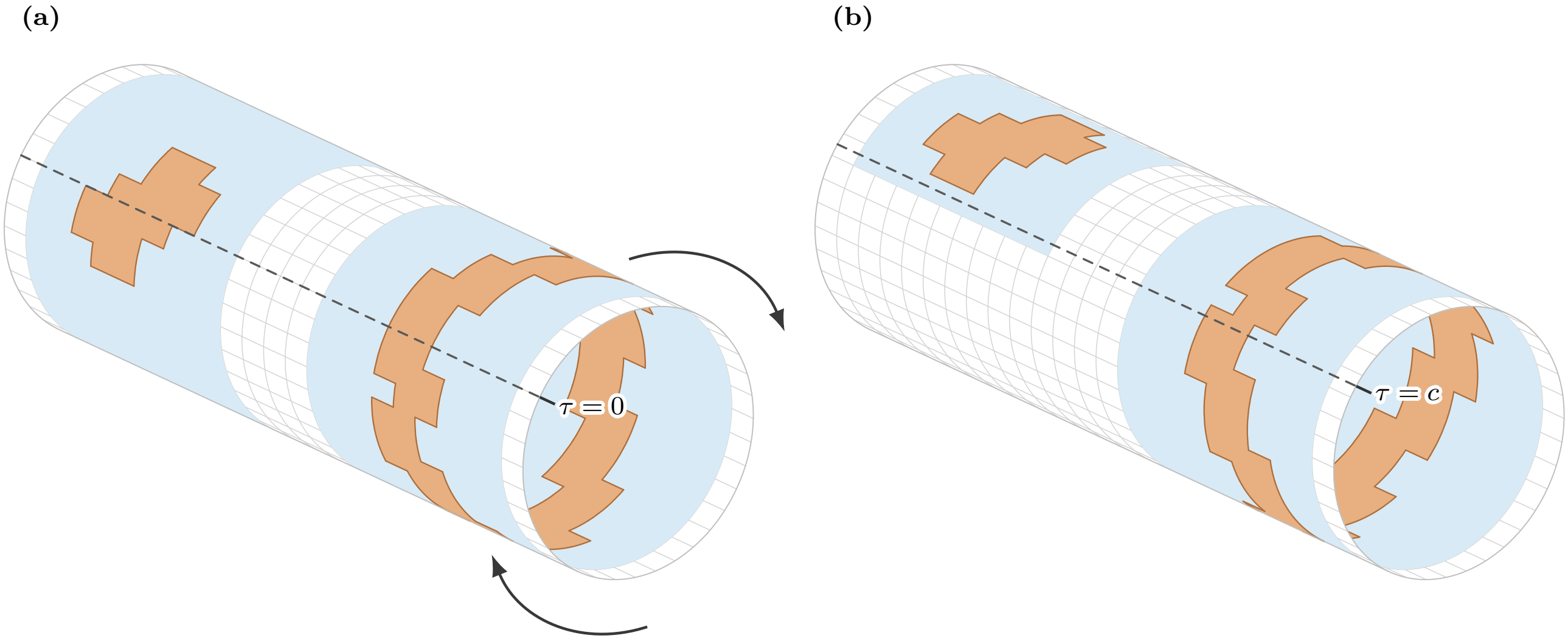

\centering
\figurefile{Figures/imaginary_time_translation.tikz}{Translational invariance of imaginary time.}
\caption{\textbf{Imaginary-time translation.} For a non-winding contour, shifting the origin of imaginary time to an unoccupied slice eliminates the residual interaction arising from its initial syndrome. For winding contours, no such slice is guaranteed to exist, and a separate means of controlling these interactions is required.}\label{fig:translation}
\end{figure}

For a non-winding contour $\gamma$, there exists a time $c$ at which its syndrome $s^\gamma(c)$ vanishes. By shifting the origin of imaginary time to $c$, we can therefore eliminate the residual interaction arising from the initial syndrome of $\gamma$. Since the full pair phase is invariant under such translations by~\cref{lem:cut}, this allows us to establish its triviality for sufficiently separated contours (see~\cref{fig:translation}).

\begin{lemma}[Locality of phases]\label{lem:locality}
Assume \cref{H3}. Let $\gamma\in\cKS$ be small, and let $\Gamma$ be a family of pairwise compatible contours in $\cK$ with $W_\Gamma\in\CS$. If $\supp\Gamma\cap D_\gamma=\varnothing$, so that $\gamma$ is compatible with every member of $\Gamma$, then
\begin{equation}\label{eq:full-pair-phase}
e(\Gamma,\gamma)\,\chi_{s_0^\Gamma}(r_\gamma)=1,\qquad\text{and}\qquad b(\Gamma,\gamma)=\chi_{s_0^\gamma}(r_\Gamma).
\end{equation}
In particular, $b(\Gamma,\gamma)=1$ if $\gamma$ does not wind, or if $s_0^\gamma=\sigma(E_\gamma)$ for a Pauli operator $E_\gamma$ acting only on qubits in cells of $\Omega_\gamma$.
\end{lemma}

\begin{proof}
By~\cref{lem:small}, $W_\gamma\in\CS$, so the pair phase $b(\gamma, \Gamma)$ is well-defined. We first show that it is equal to $1$ when $\gamma$ does not wind. In this case $J_\gamma$ is a proper cyclic interval of slabs. Let $j_c$ be the slab immediately preceding $J_\gamma$, and choose a time $c$ in this slab at which $\Gamma$ does not have an event. Since $j_c\notin J_\gamma$, no cell is active under $\gamma$ in this slab, so $s^\gamma(c)=0$. Moreover, $j_c\in I_\gamma$, and $\supp\Gamma$ avoids $D_\gamma$. Thus no check in a cell of $\Omega_\gamma$ is violated in $s^\Gamma(c)$. Since all checks in $r_\gamma$ belong to $\Omega_\gamma$, we have
\begin{equation*}
\chi_{s^\gamma(c)}(r_\Gamma)=\chi_{s^\Gamma(c)}(r_\gamma)=1.
\end{equation*}

After moving the origin of imaginary time to $c$, all events of $\gamma$ occur in the consecutive slabs of $J_\gamma$. To bring the merged chronological word $W(\gamma_c,\Gamma_c)$ into the block form $W_{\Gamma_c}W_{\gamma_c}$, each event of $\gamma$ need only be exchanged with earlier events of $\Gamma$. These occur either in the remainder of slab $j_c$ or in slabs of $J_\gamma$, all of which belong to $I_\gamma$. Since $\supp\Gamma$ avoids $D_\gamma=\Omega_\gamma\times I_\gamma$, these events act on qubits outside $\Omega_\gamma$, whereas all events of $\gamma$ act on qubits in cells of $\widehat{\gamma}\subseteq\Omega_\gamma$. All the required exchanges therefore commute, so $e(\Gamma_c,\gamma_c)=1$, and
\begin{equation*}
b(\Gamma,\gamma)=b(\Gamma_c,\gamma_c)=e(\Gamma_c,\gamma_c)\,\chi_{s^\Gamma(c)}(r_\gamma)\,\chi_{s^\gamma(c)}(r_\Gamma)=1,
\end{equation*}
where we used that a shift of origin does not change the pair phase by~\cref{lem:cut}.

We next prove the first identity in~\cref{eq:full-pair-phase} for any small contour $\gamma$; the second then follows directly from the definition of $b(\Gamma,\gamma)$. If $0\notin J_\gamma$, then $s_0^\gamma=0$, $\gamma$ does not wind, and the result follows from the argument above, so suppose instead that $0\in J_\gamma$. By definition, $I_\gamma$ then contains all slabs, so $\supp\Gamma$ avoids $\Omega_\gamma$ throughout imaginary time. Every event of $\Gamma$ therefore acts on qubits outside $\Omega_\gamma$ and commutes with every event of $\gamma$, giving $e(\Gamma,\gamma)=1$. Furthermore, no cell of $\Omega_\gamma$ is active under $\Gamma$ in slab~$0$, so the initial syndrome $s_0^\Gamma$ consequently vanishes on all checks in $r_\gamma$, and $\chi_{s_0^\Gamma}(r_\gamma)=1$. Hence
\begin{equation*}
e(\Gamma,\gamma)\,\chi_{s_0^\Gamma}(r_\gamma)=1
\end{equation*}
in this case as well.

It remains to show that $b(\Gamma,\gamma)=1$ for any winding $\gamma$ for which $s_0^\gamma=\sigma(E_\gamma)$, with $E_\gamma$ supported on qubits in cells of $\Omega_\gamma$. Since $\gamma$ winds, $I_\gamma$ contains all slabs. As above, it follows that every event of $\Gamma$ acts outside $\Omega_\gamma$ and therefore commutes with $E_\gamma$. Thus $E_\gamma$ commutes with $W_\Gamma$ and hence with $S_\Gamma=S[r_\Gamma]$. By the definition of the syndrome character,
\begin{equation*}
\chi_{s_0^\gamma}(r_\Gamma)=\chi_{\sigma(E_\gamma)}(r_\Gamma)=1.
\end{equation*}
The second identity in~\cref{eq:full-pair-phase} then gives $b(\Gamma,\gamma)=1$, completing the proof.
\end{proof}

The separation of $\Gamma$ from $D_\gamma$ rules out interactions arising from the reordering of events and from violations of the checks in $r_\gamma$ by the initial syndrome of $\Gamma$. It does not, however, preclude the representation $r_\Gamma$ from containing checks violated by $s_0^\gamma$, even when $S_\Gamma$ itself acts trivially within $\Omega_\gamma$. This residual interaction is the reason for imposing one of the two alternatives in~\cref{H4}:
\begin{itemize}[after=\medskip]
    \item Under alternative~\cref{H4ii}, the initial syndrome of every small contour can be represented by a Pauli operator acting only on qubits in cells of $\Omega_\gamma$, so the residual phase $\chi_{s_0^\gamma}(r_\Gamma)$ in~\cref{eq:full-pair-phase} is trivial. 
    \item Under alternative~\cref{H4i}, we instead control this phase using the linear bound on $|r_\Gamma|$ when $\Gamma$ is a small contour (\cref{lem:kp}), while for a family of large contours it can be absorbed into a shift of the source (\cref{lem:external}).
\end{itemize}

Whereas~\cref{lem:rooted-contours} bounds the weight of contours whose supports contain a given vertex, the control of pair phases requires a corresponding bound for contours whose \textit{ranges} contain that vertex. The following lemma shows that enlarging the supports in this way incurs at most an exponential cost in the contour mass.

\begin{lemma}[Weight of small contours near a point]\label{lem:inverse-incidence}
Assume \cref{H3} and the hypotheses of~\cref{lem:rooted-contours}, and let $p_D(m)\coloneqq 4m\ee^{c_b m}$. For every $v\in\Lambda$ and $m\geq 1$,
\begin{equation}\label{eq:inverse-incidence}
\nu\left(\{\gamma\in\cKS\,|\,v\in D_\gamma,\ m_\gamma=m\}\right)\leq p_D(m)\varrho^m.
\end{equation}
\end{lemma}

\begin{proof}
Let $B_{\mathrm{c}}(z,r)$ denote the ball of radius $r$ about $z$ in the cell graph $\G$, and let $B_\tau(j,r)$ denote the ball of radius $r$ about $j$ in the cyclic graph of slabs. For $v=(z,j)\in\Lambda$, define
\begin{equation*}
C_m(v)=B_{\mathrm{c}}(z,p(m))\times\big(B_\tau(j,m)\cup B_\tau(0,m-1)\big).
\end{equation*}
We claim that every contour $\gamma\in\cKS$ of mass $m$ with $v\in D_\gamma$ satisfies $\supp\gamma\cap C_m(v)\neq\varnothing$. Indeed, since $z\in\Omega_\gamma$, there is a vertex $(z',j')\in\supp\gamma$ with $z'\in B_{\mathrm{c}}(z,p(m))$. If $0\in J_\gamma$, then $J_\gamma$ is a connected cyclic interval containing slab~$0$ and at most $m$ slabs, so $j'\in B_\tau(0,m-1)$. Otherwise, since $j\in I_\gamma$ and $I_\gamma$ consists of $J_\gamma$ and its adjacent slabs, we have $j'\in B_\tau(j,m)$. In either case, $(z',j')\in C_m(v)$, which proves the claim. 

By the claim and~\cref{lem:rooted-contours},
\begin{align*}
\nu\left(\{\gamma\in\cKS\,|\,v\in D_\gamma,\ m_\gamma=m\}\right)\leq \sum_{w\in C_m(v)}\nu\left(\{\gamma\in\cKS\,|\,w\in\supp\gamma,\ m_\gamma=m\}\right)\leq |C_m(v)|\varrho^m.
\end{align*}
By~\cref{H3}, the spatial ball contains at most $\ee^{c_bm}$ cells, while the two temporal balls contain at most $2m+1$ and $2m-1$ slabs, respectively. Hence $|C_m(v)|\leq 4m\ee^{c_bm}=p_D(m)$, which proves the claimed bound.
\end{proof}

\subsection{The dilute gas of small contours}\label{sec:cluster}

In this section we develop a response theory for the interacting gas of small contours in the dilute regime. In~\cref{sec:moment-proof} we will apply this theory in two ways. Firstly, to control the modifications to the background generated by the large contours, and secondly to study the response of the gas to the insertion of the observable $\exp(u N_K)$ at time $\tau=0$. Together, these will allow us to bound the exponential moments that we require for~\cref{thm:moments}.

\paragraph{Choice of constants.} 

Before proceeding, we fix a choice of constants that ensure the gas is sufficiently dilute and the large contours are suppressed. Let $u>0$ be the moment parameter of~\cref{thm:moments}, and define $x\coloneqq \ee^{1+q_*u}\varrho$. We choose $\beta_0\geq 1$ sufficiently large that
    \begin{equation}\label{eq:rho-small}
\sum_{m\geq 1}\left[p_D(m)+a_{\mathrm{s}}q_*\right]x^m\leq\frac{1}{2},
\end{equation}
where we set $a_{\mathrm{s}}=0$ under alternative~\cref{H4ii}. Such a choice is possible since $p_D(m)$ grows at most exponentially in $m$ by~\cref{H3}, while $\varrho$ becomes arbitrarily small as $\beta_0\to\infty$. Since $p_D(1)\geq 4$, this condition implies $x\leq 1/8$, and hence $\varrho<\ee^{-3}$, as required in~\cref{lem:Theta-bound}. We also fix the parameters
\begin{equation*}
\mu_0\coloneqq \log 4+2\beta_0(1+w),\qquad\text{and}\qquad \epsilon_0\coloneqq \frac{1}{4\beta_0K_1},
\end{equation*}
which ensure that the conditions of~\cref{lem:footprint-weight,lem:rooted-contours} are met. Throughout the remainder of this section, we assume~\cref{H3,H4} and use these choices of constants.

\paragraph{Small-contour partition functions.} 

To describe the interactions between small contours $\gamma,\gamma'\in\cKS$, we define a symmetric function $\zeta$ as
\begin{equation}\label{eq:zeta}
    \zeta(\gamma,\gamma') \coloneqq \begin{cases}
        b(\gamma',\gamma) & \text{if }\gamma, \gamma'\text{ are compatible,}\\
        0 & \text{otherwise.}
    \end{cases}
\end{equation}
For a source $r\in\F_2^M$ and a bounded function $\xi$ on $\cKS$, we then define
\begin{equation}\label{eq:Zsm} 
Z_r[\xi]\coloneqq\sum_{j\geq 0}\frac{1}{j!}\int_{\cKS^j}\dd\lambda(\gamma_1)\cdots\dd\lambda(\gamma_j)\, \prod_i\big[\xi(\gamma_i)\varphi(\gamma_i)\chi_{s_0^{\gamma_i}}(r)\big]\prod_{i<i'}\zeta(\gamma_i,\gamma_{i'}),
\end{equation}
and write $Z_r\coloneqq Z_r[1]$. By~\cref{lem:dyson}, the total measure $\nu(\cKS)$ is finite, so this series converges absolutely for bounded $\xi$. $Z_r[\xi]$ is a generating functional for the gas of small contours, and by varying the function $\xi$ we can probe the response of this system to external interactions. 

Note that, since the initial syndromes of individual contours need not be valid, $Z_r$ may depend on all of $r$, not only on its class modulo $\cV^\perp$. The global syndrome validity constraint can be reinstated using the Fourier representation~\cref{eq:fourier}. For each fixed source $r$, this leaves a gas of contours whose interactions are entirely described by $\zeta$.

In the following, we will bound the change in $Z_r[\xi]$ under variations of $\xi$. To understand this, suppose for a moment that the contours did not interact, so that $\zeta(\gamma', \gamma)$ were all identically $1$ for all pairs of small contours. In this case, the connected generating functional would be $\log Z_r[\xi] = \int_{\cKS}\dd\lambda(\gamma)\,\xi(\gamma)\varphi(\gamma)\chi_{s_0^\gamma}(r)$, so that the absolute value of its response under a change in $\xi$ would satisfy
\begin{equation}\label{eq:free-comparison}
    |\log Z_r[\xi_2]-\log Z_r[\xi_1]| \leq \int_{\cKS}\dd\nu(\gamma)|\xi_2(\gamma)-\xi_1(\gamma)|\qquad \text{(Non-interacting contours only)}
\end{equation}
We now use a rigorous cluster expansion to show that, up to an exponential factor, this bound holds also in the presence of interactions.

\paragraph{Cluster expansion.} We use the following form of Ueltschi's cluster expansion for complex measures~\cite[Theorem~1 and Eq.~(4)]{U04}. Throughout this subsection, $\mu$ denotes a measure.

\begin{proposition}[Ueltschi's cluster expansion]\label{prop:ueltschi}
Let $\mathsf{X}$ be a measure space with a complex measure $\mu$ of finite total variation, and let $\zeta$ be a symmetric measurable function on $\mathsf{X}^2$ with $|\zeta|\leq 1$. Define
\begin{equation}\label{eq:ueltschi-Z} 
Z\coloneqq \sum_{j\geq 0}\frac{1}{j!}\int_{\mathsf{X}^j}\dd\mu(x_1)\cdots\dd\mu(x_j)\, \prod_{i<i'}\zeta(x_i,x_{i'}).
\end{equation}
Suppose there is a measurable function $a:\mathsf{X}\to[0,\infty)$ such that $\int\dd|\mu|\, \ee^a<\infty$ and
\begin{equation}\label{eq:kp} 
\int_{\mathsf{X}}\dd|\mu|(y)\, |\zeta(x,y)-1|\ee^{a(y)}\leq a(x) \qquad\text{for all }x\in\mathsf{X}.
\end{equation}
Then $Z\neq 0$, and $\log Z$ is given by the absolutely convergent cluster series
\begin{equation}\label{eq:ueltschi-log} 
\log Z=\sum_{j\geq 1}\frac{1}{j!}\int_{\mathsf{X}^j}\dd\mu(x_1)\cdots\dd\mu(x_j)\, \phi(x_1,\dots,x_j),
\end{equation}
where
\begin{equation}
    \phi(x_1, \ldots, x_j)\coloneqq \begin{cases}
        1 & \text{if }j=1, \\ \sum_{G\in\mathcal{C}_j}\prod_{(i, i')\in G}(\zeta(x_i, x_{i'})-1) & \text{if }j\geq 2,
    \end{cases}
\end{equation}
with $\mathcal{C}_j$ the set of connected graphs on the vertices $\{1,\dots,j\}$. Moreover,
\begin{equation}\label{eq:rooted-cluster} 
1+\sum_{j\geq 2}\frac{1}{(j-1)!}\int_{\mathsf{X}^{j-1}}\dd|\mu|(x_2)\cdots\dd|\mu|(x_j)\, |\phi(x_1,\dots,x_j)| \leq\ee^{a(x_1)}\end{equation}
for every $x_1\in\mathsf{X}$.
\end{proposition}

We will apply this proposition to the space $\mathsf{X}\coloneqq\cKS$ of small contours with the positive measure $\dd\mu(\gamma)\coloneqq\ee^{q_*um_\gamma}\dd\nu(\gamma)$. The interaction function of~\cref{eq:zeta} clearly satisfies $|\zeta|\leq 1$, while the mass $m_\gamma$ of a contour provides the measurable function $a$. Under these choices, the Koteck\'{y}-Preiss condition~\cref{eq:kp} says that the interacting gas is sufficiently dilute that the cumulative influence of other contours on a fixed contour can be controlled in terms of its own mass~\cite{KP86}. The following lemma certifies that the conditions of~\cref{prop:ueltschi} are satisfied in this case.

\begin{lemma}[Koteck\'{y}-Preiss condition]\label{lem:kp}
For every small contour $\gamma\in\cKS$,
\begin{equation}\label{eq:kp-contours}
\int_{\cKS}\dd\mu(\gamma')\, |\zeta(\gamma,\gamma')-1|\,\ee^{m_{\gamma'}}\leq m_\gamma,
\end{equation}
and moreover $\int\dd\mu$ and $\int\dd\mu\, \ee^{m_\gamma}$ are both finite.
\end{lemma}

\begin{proof}
To see that $\int\dd\mu$ and $\int\dd\mu\, \ee^{m_\gamma}$ are finite, it suffices to note that $m_\gamma\leq m_*$ for every $\gamma\in\cKS$ by the definition of a small contour: 
\begin{equation}
    \int_{\cKS}\dd\mu(\gamma)\, \ee^{m_\gamma} \leq \ee^{m_*}\int_{\cKS}\dd\mu(\gamma) \leq \ee^{(1+q_*u)m_*}\int_\cK\dd\nu(\gamma)<\infty,
\end{equation}
where we used that $\nu(\cK)$ is finite by~\cref{lem:dyson}.

We now prove~\cref{eq:kp-contours}. If $\supp\gamma\cap D_{\gamma'}\neq\varnothing$, the contours may or may not be compatible, and the bound $|\zeta(\gamma,\gamma')-1|\leq 2$ applies either way. If instead $\supp\gamma\cap D_{\gamma'}=\varnothing$, then by~\cref{lem:locality} the contours are certainly compatible and $\zeta(\gamma,\gamma')=\chi_{s_0^{\gamma'}}(r_\gamma)$. This case requires two separate treatments depending on which alternative of~\cref{H4} is chosen.

\emph{Alternative~\cref{H4i}.} The character $\chi_{s_0^{\gamma'}}(r_\gamma)$ can differ from one only if $s_0^{\gamma'}$ is nonzero at some check $a\in r_\gamma$. Writing $z_a$ for the cell containing check $a$, this implies that $(z_a,0)\in\supp\gamma'$, hence
\begin{equation*}
|\zeta(\gamma,\gamma')-1|\leq 2\cdot\one[\supp\gamma\cap D_{\gamma'}\neq\varnothing]+2\sum_{a\in r_\gamma}\one[(z_a,0)\in\supp\gamma'].
\end{equation*}
By~\cref{lem:inverse-incidence}, the integral of the first indicator against $\ee^{m_{\gamma'}}\dd\mu(\gamma')=\ee^{(1+q_*u)m_{\gamma'}}\dd\nu(\gamma')$ is 
\begin{equation*}
\int_{\cKS}\dd\mu(\gamma')\, \one[\supp\gamma\cap D_{\gamma'}\neq\varnothing]\ee^{m_{\gamma'}}
\leq \sum_{v\in\supp\gamma}\int_{\cKS}\dd\mu(\gamma')\, \one[v\in D_{\gamma'}]\ee^{m_{\gamma'}}\leq m_\gamma\sum_{m\geq 1}p_D(m)x^m.
\end{equation*}
where we used the definition $x=\ee^{1+q_*u}\varrho$. For the sum of indicators in the second term, \cref{lem:small,H4i} give $|r_\gamma|\leq a_{\mathrm{s}}q_*m_\gamma$, so~\cref{lem:rooted-contours} bounds its integral by
\begin{align*}
\sum_{a\in r_\gamma}\int_{\cKS}\dd\mu(\gamma')\, \one[(z_a,0)\in\supp\gamma']\ee^{m_{\gamma'}}\leq |r_\gamma|\sum_{m\geq 1}x^m \leq a_{\mathrm{s}}q_*m_\gamma\sum_{m\geq 1}x^m,
\end{align*}
Combining these bounds with the factor of two in each term gives $2m_\gamma\sum_{m\geq 1}[p_D(m)+a_{\mathrm{s}}q_*]x^m\leq m_\gamma$ by~\cref{eq:rho-small}.

\emph{Alternative~\cref{H4ii}.} \cref{lem:locality} gives $\zeta(\gamma,\gamma')=1$ whenever $\supp\gamma\cap D_{\gamma'}=\varnothing$, irrespective of whether $\gamma'$ winds, so $|\zeta(\gamma,\gamma')-1|\leq 2\cdot\one[\supp\gamma\cap D_{\gamma'}\neq\varnothing]$. As above, \cref{lem:inverse-incidence} bounds the integral by $2m_\gamma\sum_{m\geq 1}p_D(m)x^m\leq m_\gamma$, where the last inequality follows from~\cref{eq:rho-small}.
\end{proof}

We now use the cluster expansion to establish two useful properties of the small partition functions. First, we determine the analogue of~\cref{eq:free-comparison} for interacting contours.

\begin{lemma}[Comparison of small-contour partition functions]\label{lem:comparison}
Let $r\in\F_2^M$ and let $\xi_1,\xi_2$ be functions on $\cKS$ satisfying $|\xi_i(\gamma)|\leq\ee^{q_*um_\gamma}$. Then $Z_r[\xi_1]$ and $Z_r[\xi_2]$ are nonzero, and
\begin{equation}\label{eq:comparison} 
|\log Z_r[\xi_2]-\log Z_r[\xi_1]| \leq \|\xi_2-\xi_1\|_{\cKS},
\end{equation}
where $\|\cdot\|_{\mathcal{Y}}$ is the weighted norm of~\cref{def:contour-norm}. In particular, $|Z_r[\xi_2]|\leq | Z_r[\xi_1]|\ee^{\|\xi_2-\xi_1\|_{\cKS}}$.
\end{lemma}

\begin{proof}
For $a=1,2$, define the complex measures $\dd\mu_a(\gamma)=\xi_a(\gamma)\varphi(\gamma)\chi_{s_0^\gamma}(r)\,\dd\lambda(\gamma)$ so that 
\begin{equation}
    Z_r[\xi_a] = \sum_{j\geq 0}\frac{1}{j!}\int_{\cKS^j}\dd\mu_a(\gamma_1)\cdots\dd\mu_a(\gamma_j)\, \prod_{i<i'}\zeta(\gamma_i, \gamma_{i'}). 
\end{equation}
Since $|\mu_a|\leq\mu$,~\cref{prop:ueltschi} applies, proving that $Z_r[\xi_a]\neq 0$ and giving the cluster series~\cref{eq:ueltschi-log} for both logarithms. Using
\begin{equation}\label{eq:telescoping} 
\left|\prod_{k=1}^j\xi_2(\gamma_k)-\prod_{k=1}^j\xi_1(\gamma_k)\right| \leq\sum_{k=1}^j|\xi_2(\gamma_k)-\xi_1(\gamma_k)|\prod_{l\neq k}\ee^{q_*um_{\gamma_l}},
\end{equation}
and the cluster series in~\cref{prop:ueltschi}, we compute
\begin{align*}
    &|\log Z_r[\xi_2]-\log Z_r[\xi_1]| \leq \sum_{j\geq 1}\frac{1}{j!}\sum_{k=1}^j\int_{\cKS^j}\dd\mu(\gamma_1)\cdots\dd\nu(\gamma_k)\cdots\dd\mu(\gamma_j) |\phi(\gamma_1, \ldots, \gamma_j)|\,|\xi_2(\gamma_k)-\xi_1(\gamma_k)|\\
    &\qquad = \sum_{j\geq 1}\frac{1}{(j-1)!}\int_{\cKS^j}\dd\nu(\gamma_1)\dd\mu(\gamma_2)\cdots\dd\mu(\gamma_j)\, |\phi(\gamma_1, \ldots, \gamma_j)|\,|\xi_2(\gamma_1)-\xi_1(\gamma_1)|\\
    &\qquad = \int_{\cKS}\dd\nu(\gamma_1)\, |\xi_2(\gamma_1)-\xi_1(\gamma_1)|\left[1+\sum_{j\geq 2}\frac{1}{(j-1)!}\int_{\cKS^{j-1}}\dd\mu(\gamma_2)\cdots\dd\mu(\gamma_j)\, | \phi(\gamma_1, \ldots, \gamma_j)| \right].
\end{align*}
Termwise subtraction in the first line is justified by absolute convergence, while in the second line we used the symmetry of $\phi$ to rearrange each of the $j$ terms in the sum to depend on $\xi_a(\gamma_1)$. Using $\phi(\gamma_1)=1$ and applying~\cref{eq:rooted-cluster} to the term in brackets gives~\cref{eq:comparison}:
\begin{equation*}
|\log Z_r[\xi_2]-\log Z_r[\xi_1]|\leq \int_{\cKS}\dd\nu(\gamma)\, \ee^{m_\gamma}|\xi_2(\gamma)-\xi_1(\gamma)| = \|\xi_2-\xi_1\|_{\cKS}.\qedhere
\end{equation*}
\end{proof}

The following lemma shows that the partition function $Z_r=Z_r[1]$ of the dilute gas can be smoothly connected to that of the empty gas $Z_r[0]$ without encountering a singularity.

\begin{lemma}[Positivity of small-contour partition functions]\label{lem:positivity}
$Z_r>0$ for every source $r\in\F_2^M$.
\end{lemma}

\begin{proof}
Let $\cR$ reverse imaginary time, sending each event $(A_i,E_i,\tau_i)$ to $(A_i,E_i,\beta-\tau_i)$ and leaving the initial syndrome unchanged. For each periodic history, the reflected syndrome at time $\tau$ equals the original syndrome at time $\beta-\tau$, so $\cR$ preserves $\lambda$. It acts on space-time cells by $(z,j)\mapsto(z,N_\tau-1-j)$, an automorphism of the space-time graph that also preserves occupied hyperedges. Thus summing over time-reversed small contours is equivalent to summing over the original small contours, with the same measure $\dd\lambda$, which implies that $Z_r[z]$ is invariant under this transformation for every real $z\in[0,1]$.

We now inspect the effect of time reversal on individual small contours $\gamma\in\cKS$. The reflected word of $\gamma$ is $W_{\cR\gamma}=W_\gamma^\dagger$, so $\omega_{\cR\gamma}=\overline{\omega_\gamma}$, while $S_\gamma$, $r_\gamma$ and $s_0^\gamma$ are unchanged. Hence $\varphi(\cR\gamma)=\overline{\varphi(\gamma)}$ and $\chi_{s_0^{\cR\gamma}}(r) = \chi_{s_0^\gamma}(r)$. Evaluating the chronological word of two compatible small contours $\gamma$ and $\gamma'$ gives $W(\cR\gamma, \cR\gamma')=W(\gamma, \gamma')^\dagger = e(\gamma, \gamma')W_\gamma^\dagger W_{\gamma'}^\dagger$ by reversing the word, and $W(\cR\gamma, \cR\gamma')=e(\cR\gamma, \cR\gamma')W_{\cR\gamma}W_{\cR\gamma'}$ by the definition of $e$, so $e(\cR\gamma, \cR\gamma')=e(\gamma, \gamma')$ and therefore $b(\cR\gamma, \cR\gamma')=b(\gamma, \gamma')$. Consequently, time reversal maps the integrand of $Z_r[z]$ to its complex conjugate. By the previous paragraph, $Z_r[z]$ is invariant under $\cR$, so $Z_r[z]$ is real.

Now, since $|z|\leq 1\leq \ee^{q_* u m_\gamma}$ for all $\gamma\in\cKS$, it follows by~\cref{lem:comparison} that $Z_r[z]\neq 0$, and moreover it is continuous in $z$ by the absolute convergence of~\cref{eq:Zsm}. Since $Z_r[0]=1$ (only the empty contour family contributes in this case), it follows that $Z_r=Z_r[1]>0$.
\end{proof}

\subsection{Large contours and proof of \texorpdfstring{\cref{thm:moments}}{the moment bound}}\label{sec:moment-proof}

We now complete the proof of~\cref{thm:moments} by treating the large contours as a collection of fixed defects embedded in the gas of small contours. We use the response theory developed in~\cref{sec:cluster} to simultaneously account for the modification of the small-contour amplitudes due to the presence of these defects, and for the insertion of the factor $\ee^{u N_K}$ at $\tau=0$. 

For a function $\Phi$ of finite pairwise compatible families $\Gamma$ in $\cKL$, we write\footnote{Here and throughout this section, we use `p.c.' as an abbreviation for `pairwise compatible'.}
\begin{equation}\label{eq:family-integral} 
\int\dd\lambda(\Gamma)\, \Phi(\Gamma) \coloneqq \sum_{j\geq 0}\frac{1}{j!}\int_{\cKL^j}\dd\lambda(\gamma_1)\cdots\dd\lambda(\gamma_j)\, \one[\gamma_1,\dots,\gamma_j\text{ p.c.}]\,\Phi(\{\gamma_1,\dots,\gamma_j\}),
\end{equation}
and similarly with $\nu$. Let $m_\Gamma\coloneqq\sum_{\gamma\in\Gamma}m_\gamma$, and let $s_0^\Gamma$ and $W_\Gamma$ be the initial syndrome and chronological word of the composition. For $W_\Gamma\in\CS$, we define the large contour analogue of the interaction functions of~\cref{eq:zeta} as
\begin{equation}\label{eq:xi-Gamma} 
\Xi_\Gamma(\gamma)\coloneqq\begin{cases} b(\Gamma,\gamma)&\gamma\text{ is compatible with every member of }\Gamma,\\ 0&\text{otherwise}. \end{cases}
\end{equation}
Thus, the interactions of the small contours with a fixed family of large contours enter their partition function through the additional factor $\Xi_\Gamma$. We will see that the large contours create a background phase that can be absorbed into the source in the small-contour partition functions, leaving only a local disturbance to the contour amplitudes.

In the following, we use $\chi_r$ to denote a function on contours defined as $\chi_r(\gamma) \coloneqq \chi_r(s_0^\gamma)=\chi_{s_0^\gamma}(r)$. Similarly, for every contour $\gamma\in\cK$ and every set $K$ of checks, we write $N_K(\gamma)\coloneqq N_K(s_0^\gamma)$. Then $0\leq N_K(\gamma)\leq q_*m_\gamma$.

We first express the full partition function as a sum over families of large contours, with each family weighted by both its own amplitude and the partition function of the small contours in its presence. The average over sources ensures that only contour families with a valid total initial syndrome contribute (see~\cref{eq:fourier}).

\begin{lemma}[Expansion over large contour families]\label{lem:external-expansion}
For every source $r$ and every set $K$ of checks,
\begin{equation}\label{eq:external-expansion} \Z(r,K)=\frac{1}{|\cV^\perp|}\sum_{r'\in r+\cV^\perp}\int\dd\lambda(\Gamma)\, \one[W_\Gamma\in\CS] \,\varphi(\Gamma)\chi_{s_0^\Gamma}(r')\ee^{uN_K(s_0^\Gamma)} Z_{r'}\big[\ee^{uN_K}\Xi_\Gamma\big].\end{equation}
\end{lemma}

\begin{proof}
Note firstly that the function $f(s)=\chi_s(r)\ee^{uN_K(s)}$ is multiplicative for any two syndromes with disjoint support, that is, $f(s+s') = f(s)f(s')$ whenever $\supp s\cap\supp s'=\varnothing$. Since the initial syndromes of pairwise compatible contours $\gamma_1, \ldots, \gamma_j$ have disjoint supports, it follows that 
\begin{equation}\label{eq:syndrome-factorisation}
    f(s_0) = \prod_{i=1}^j f(s_0^{\gamma_i}).
\end{equation}
Using the factorisation from~\cref{prop:factorization}, we split each family into its large members $\Gamma$ and small members $\gamma_1,\dots,\gamma_j$. When evaluated on a contour $\gamma$, we use the shorthand $f(\gamma)\coloneqq f(s_0^\gamma)$. Since $\langle W\rangle_{s_0}$ vanishes for invalid $s_0$, we may insert the factor $\one_\cV(s_0)$ in~\cref{eq:factorization}. Expanding it with the Fourier formula~\cref{eq:fourier}, and using the expression for $\langle W\rangle_{s_0}$ given in~\cref{lem:phases}, whose own factor $\one_\cV(s_0)$ is then redundant, we can evaluate $\Z_f$ for any function $f$ obeying~\cref{eq:syndrome-factorisation} as follows:
\begin{align*}
    \Z_f ={}& \sum_{j\geq 0}\frac{1}{j!}\int_{\cK^j}\dd\lambda(\gamma_1)\cdots\dd\lambda(\gamma_j)\, \one[\gamma_1, \ldots, \gamma_j \text{ p.c.}]\,\one_\cV(s_0)f(s_0)\langle W\rangle_{s_0}\\
    ={}& \frac{1}{|\cV^\perp|}\sum_{v\in\cV^\perp}\sum_{j\geq 0}\frac{1}{j!}\int_{[\cKL\cup\cKS]^j}\dd\lambda(\gamma_1)\cdots\dd\lambda(\gamma_j)\, \one[\gamma_1, \ldots, \gamma_j \text{ p.c.}]\,\chi_{s_0}(v) f(s_0)\langle W\rangle_{s_0}\\
    ={}& \frac{1}{|\cV^\perp|}\sum_{v\in\cV^\perp}\sum_{j\geq 0}\sum_{k=0}^j\frac{1}{k!(j-k)!}\int_{\cKL^k\times\cKS^{j-k}}\one[\gamma_1, \ldots, \gamma_j \text{ p.c.}]\,\langle W\rangle_{s_0}\prod_{i=1}^j\left[\chi_{s_0^{\gamma_i}}(v) f(s_0^{\gamma_i})\,\dd\lambda(\gamma_i)\right]\\
    ={}& \frac{1}{|\cV^\perp|}\sum_{v\in\cV^\perp}\int\one[W_\Gamma\in\CS]\varphi(\Gamma)\chi_{s_0^\Gamma}(v)f(s_0^\Gamma)\sum_{l\geq 0}\frac{1}{l!}\int_{\cKS^l} \one[\Gamma, \gamma_1, \ldots, \gamma_l \text{ p.c.}] \\
    &\phantom{\frac{1}{|\cV^\perp|}\sum_{v\in\cV^\perp}\int}\times\prod_{i=1}^l\left[b(\Gamma, \gamma_i)\varphi(\gamma_i)\chi_{s_0^{\gamma_i}}(v) f(s_0^{\gamma_i})\prod_{i'>i}b(\gamma_i, \gamma_{i'})\,\dd\lambda(\gamma_i)\right]\,\dd\lambda(\Gamma)\\
    ={}& \frac{1}{|\cV^\perp|}\sum_{v\in\cV^\perp}\int\dd\lambda(\Gamma)\, \one[W_\Gamma\in\CS]\varphi(\Gamma)\chi_{s_0^\Gamma}(v)f(s_0^\Gamma) Z_v[\Xi_\Gamma f]
\end{align*}
In the fourth equality we re-indexed the sum in terms of $l=j-k$, and in the final line we used~\cref{eq:Zsm} for the small partition function. The rearrangement of sums and integrals is justified by absolute convergence, as established in~\cref{prop:factorization}.

Finally, inserting $f(s)=\chi_s(r)\ee^{uN_K(s)}$ into this equation has the effect of shifting the vector $v\in\cV^\perp$ to $v+r$; absorbing this shift into a change of variables in the sum yields~\cref{eq:external-expansion}.
\end{proof}

To evaluate the occupation moment, we insert the operator $\ee^{uN_K}$ at the imaginary-time slice $\tau=0$. Since this factor differs from unity only for contours whose initial syndromes violate a check in $K$, the associated cost is proportional to $|K|$, rather than to the space-time volume.

\begin{lemma}[Cost of occupation moment]\label{lem:moment-cost}
For every set $K$ of checks,
\begin{equation}
\|\ee^{uN_K}-1\|_\cK\leq |K|.
\end{equation}
\end{lemma}

\begin{proof}
Since $N_K(\gamma)\leq q_*m_\gamma$, we have $0\leq\ee^{uN_K(\gamma)}-1\leq\ee^{q_*um_\gamma}-1$. If $N_K(\gamma)>0$, then $s_0^\gamma$ violates a check $a\in K$, and the cell $z_a\in\G$ containing $a$ satisfies $(z_a,0)\in\supp\gamma$. Hence, by~\cref{lem:rooted-contours} we find
\begin{align*}
    \int_\cK\dd\nu(\gamma)\, \left(\ee^{u N_K(\gamma)}-1\right) \ee^{m_\gamma} \leq{}& \sum_{a\in K} \int_{(z_a, 0)\in\supp\gamma}\dd\nu(\gamma)\, \left(\ee^{uN_K(\gamma)}-1\right)\ee^{m_\gamma}\\
    \leq{}& |K| \sum_{m\geq 1}\left(\ee^{u q_*m}-1\right)(\varrho\ee)^{m}\leq |K|\frac{x}{1-x}\leq |K|,
\end{align*}
where we used $x\leq 1/2$ in the final inequality.
\end{proof}

In the absence of the factor $\ee^{uN_K}$, the effect of a family $\Gamma$ of large contours on a well-separated small contour $\gamma$ reduces to the residual phase $\chi_{s_0^\gamma}(r_\Gamma)$. This phase can be absorbed into a shift of the source from $r$ to $r+r_\Gamma$. The remaining interactions arise only from small contours whose ranges intersect $\supp\Gamma$, so we expect their contribution to be controlled by the total mass $m_\Gamma$ of the large contours. The following lemma shows that accounting for the combined cost of these interactions and the insertion of $\ee^{uN_K}$ incurs an additional factor of at most $\ee^{m_\Gamma}$.

\begin{lemma}[Effect of large-contour families]\label{lem:external}
Let $\Gamma$ be a pairwise compatible family in $\cKL$ with $W_\Gamma\in\CS$. Then $|\Xi_\Gamma|\leq 1$ and for every set $K$ of checks
\begin{equation}\label{eq:external}
\|\ee^{u N_K}(\Xi_\Gamma-\chi_{r_\Gamma})\|_{\cKS} \leq m_\Gamma. 
\end{equation}
Consequently, for every $r\in\F_2^M$,
\begin{equation}\label{eq:external-consequence}
\big|Z_r\big[\ee^{uN_K}\Xi_\Gamma\big]\big|\leq Z_{r+r_\Gamma}\exp(m_\Gamma+\|\ee^{uN_K}-1\|_{\cKS}).
\end{equation}
\end{lemma}

\begin{proof}
By~\cref{lem:locality}, $\Xi_\Gamma(\gamma)=\chi_{s_0^\gamma}(r_\Gamma)$ unless $\supp\Gamma\cap D_\gamma\neq\varnothing$, and when this intersection is nonempty we have $|\Xi_\Gamma(\gamma)-\chi_{s_0^\gamma}(r_\Gamma)|\leq 2$. Hence, from~\cref{lem:inverse-incidence} we find
\begin{align*}
    \|\ee^{u N_K}(\Xi_\Gamma-\chi_{r_\Gamma})\|_{\cKS} \leq{}& \int_{\cKS}\dd\nu(\gamma)\, \one[\supp\Gamma\cap D_\gamma\neq \varnothing]\,\ee^{(1+q_*u)m_\gamma}|\Xi_\Gamma(\gamma)-\chi_{s_0^\gamma}(r_\Gamma)| \\
    \leq{}& 2\sum_{v\in\supp\Gamma} \sum_{m\geq 1}^{m_*-1}\ee^{(1+q_*u)m}\int_{\cKS, v\in D_\gamma, m_\gamma=m}\dd\nu(\gamma)\\
    \leq{}& 2m_\Gamma\sum_{m\geq 1} p_D(m) x^m\leq m_\Gamma
\end{align*}
where in the final inequality we used the smallness condition of~\cref{eq:rho-small}. Now, since $|\chi_{s_0^\gamma}(r_\Gamma)|=1$ and $\ee^{uN_K(\gamma)}\geq 1$,
\begin{equation*}
|\ee^{uN_K(\gamma)}\Xi_\Gamma(\gamma)-\chi_{s_0^\gamma}(r_\Gamma)|\leq(\ee^{uN_K(\gamma)}-1)+\ee^{uN_K(\gamma)}|\Xi_\Gamma(\gamma)-\chi_{s_0^\gamma}(r_\Gamma)|.
\end{equation*}
Thus~\cref{lem:moment-cost,eq:external} imply $\|\ee^{uN_K}\Xi_\Gamma-\chi_{r_\Gamma}\|_{\cKS}\leq\|\ee^{uN_K}-1\|_{\cKS}+m_\Gamma$. Both $\chi_{r_\Gamma}$ and $\ee^{uN_K}\Xi_\Gamma$ are real and of modulus at most $\ee^{q_*um_\gamma}$, so they satisfy the required bound in~\cref{lem:comparison}. Hence 
\begin{equation}
    \big|Z_r\big[\ee^{uN_K}\Xi_\Gamma\big]\big|\leq |Z_r[\chi_{r_\Gamma}]|\exp(\|\ee^{uN_K}\Xi_\Gamma-\chi_{r_\Gamma}\|_{\cKS}),
\end{equation}
and using $Z_r[\chi_{r_\Gamma}]=Z_{r+r_\Gamma}>0$ by~\cref{lem:positivity} proves~\cref{eq:external-consequence}.
\end{proof}

The contribution to~\cref{eq:external-expansion} from histories containing only small contours is obtained by taking $\Gamma=\varnothing$. We denote this contribution by
\begin{equation}\label{eq:Zbar}
\overline{Z}(r,K)\coloneqq\frac{1}{|\cV^\perp|}\sum_{r'\in r+\cV^\perp}Z_{r'}[\ee^{uN_K}].
\end{equation}
The average over sources ensures that the total initial syndrome of the small contours is valid. Our remaining task is to control the error incurred by neglecting histories containing large contours. Note that $\overline{Z}(r,\varnothing)>0$ by~\cref{lem:positivity}.

\begin{lemma}[Small and large partition functions]\label{lem:small-large}
For all $r\in\F_2^M$ and all sets $K$ of checks, 
\begin{equation}
    |\Z(r, K)-\overline{Z}(r, K)|\leq \overline{Z}_{\max} \left(\ee^{\Theta_0+|K|}-\ee^{\|\ee^{u N_K}-1\|_{\cKS}}\right)
\end{equation}
where $\overline{Z}_{\max}\coloneqq \max_r\overline{Z}(r, \varnothing)$ and $\Theta_0 = \|1\|_{\cKL}$ is the weight of all large contours as in~\cref{lem:Theta-bound}.
\end{lemma}

\begin{proof}
First, by~\cref{eq:external-consequence}, positivity of $Z_{r'+r_\Gamma}$ and~\cref{eq:Zbar}, we have
\begin{align}\label{eq:Zbar-1}
\frac{1}{|\cV^\perp|}\sum_{r'\in r+\cV^\perp}|Z_{r'}[\ee^{uN_K}\Xi_\Gamma]| \leq\ee^{m_\Gamma+\|\ee^{uN_K}-1\|_{\cKS}}\overline{Z}(r+r_\Gamma, \varnothing) \leq\ee^{m_\Gamma+\|\ee^{uN_K}-1\|_{\cKS}}\overline{Z}_{\max}.
\end{align}
In particular, this applies when $\Gamma=\varnothing$, giving
\begin{equation}\label{eq:Zbar-2}
    \big|\overline{Z}(r, K)\big| \leq \ee^{\|\ee^{uN_K}-1\|_{\cKS}} \overline{Z}_{\max}.
\end{equation}

For a compatible family of large contours, the initial syndromes have disjoint supports, so $\ee^{uN_K(s_0^\Gamma)}=\prod_{\gamma\in\Gamma}\ee^{uN_K(\gamma)}$. Using this factorisation in the expansion of~\cref{lem:external-expansion} gives
\begin{align*}
    \Z(r, K) ={}& \frac{1}{|\cV^\perp|} \sum_{r'\in r+\cV^\perp}\int\dd\lambda(\Gamma)\, \one[W_\Gamma\in\CS]\,\varphi(\Gamma)\chi_{s_0^\Gamma}(r') \ee^{uN_K(s_0^\Gamma)} Z_{r'}\big[\ee^{u N_K}\Xi_\Gamma\big]\\
    ={}& \frac{1}{|\cV^\perp|} \sum_{r'\in r+\cV^\perp}\bigg(Z_{r'}\big[\ee^{u N_K}\big] +\sum_{j\geq 1}\frac{1}{j!}\int_{\cKL^j}\one[\gamma_1, \ldots, \gamma_j\text{ p.c.}]\one[W_\Gamma\in\CS]\,\varphi(\Gamma)\chi_{s_0^\Gamma}(r')\\
    &\phantom{\frac{1}{|\cV^\perp|} \sum_{r'\in r+\cV^\perp}\bigg(Z_{r'}\big[\ee^{u N_K}\big] +\sum_{j\geq 1}\frac{1}{j!}\int_{\cKL^j}}\times Z_{r'}\big[\ee^{u N_K}\Xi_\Gamma]\prod_i\big(\ee^{u N_K(\gamma_i)}\,\dd\lambda(\gamma_i)\big)\bigg).
\end{align*}
Recognising the first term as $\overline{Z}(r, K)$ from~\cref{eq:Zbar}, dropping the compatibility constraints, and using $|\varphi(\Gamma)\chi_{s_0^\Gamma}(r')|=1$ along with~\cref{eq:Zbar-1}, we find
\begin{align*}
    \big|\Z(r, K)-\overline{Z}(r, K)\big| \leq{}& \ee^{\|\ee^{uN_K}-1\|_{\cKS}} \overline{Z}_{\max}\sum_{j\geq 1}\frac{1}{j!} \left(\int_{\cKL}\dd\nu(\gamma)\, \ee^{u N_K(\gamma)+m_\gamma}\right)^j\\
    ={}& \ee^{\|\ee^{uN_K}-1\|_{\cKS}} \overline{Z}_{\max}\left(\ee^{\Theta_0+\|\ee^{u N_K}-1\|_{\cKL}}-1\right).
\end{align*}
Combining $\|\ee^{u N_K}-1\|_{\cKS}+\|\ee^{u N_K}-1\|_{\cKL}=\|\ee^{u N_K}-1\|_\cK$ and using~\cref{lem:moment-cost} proves the result. 
\end{proof}

Having shown that the contribution of large contours is small relative to $\overline{Z}_{\max}$, it remains to bound this quantity in terms of the physical partition function $\Z(0,\varnothing)$. We do so by exploiting the positivity of the Gibbs operator and the fact that introducing a source amounts to inserting a Hermitian unitary in the trace, thereby completing the proof of the occupation moment bound.

\begin{proof}[Proof of~\cref{thm:moments}] Choose $\beta_0$, $\mu_0$ and $\epsilon_0$ as in~\cref{sec:cluster}, and take $n_0$ sufficiently large that~\cref{H3,H4} hold for $n\geq n_0$. For $\|V\|_{\mu_0}\leq\epsilon_0$, the preceding estimates apply after subtracting the scalar parts of the perturbation terms, which leaves the ratio~\cref{eq:moment-ratio} unchanged.

Since $S[r]$ is a Hermitian unitary and $\ee^{-\beta H}$ is positive,
\begin{equation}
    |\Z(r, \varnothing)|\leq 2^{-k}\Tr(|S[r]|\ee^{-\beta H}) = 2^{-k}\Tr\big(\ee^{-\beta H}\big) = \Z(0, \varnothing).
\end{equation}
We now apply~\cref{lem:small-large} twice. First,
\begin{equation*}
    \overline{Z}(r, \varnothing) \leq |\Z(r, \varnothing)|+\overline{Z}_{\max}(\ee^{\Theta_0}-1)\leq \Z(0, \varnothing) + \overline{Z}_{\max}(\ee^{\Theta_0}-1);
\end{equation*}
taking the maximum over $r$ then yields $(2-\ee^{\Theta_0})\overline{Z}_{\max} \leq\Z(0, \varnothing)$. Since $\Theta_0<1/4$, the largest of the averaged small-contour partition functions is therefore comparable to the full physical partition function. Secondly, from~\cref{eq:Zbar-2} we have
\begin{equation*}
    |\Z(r, K)|\leq |\overline{Z}(r, K)|+\overline{Z}_{\max}\left(\ee^{\Theta_0+|K|}-\ee^{\|\ee^{u N_K}-1\|_{\cKS}}\right)\leq \overline{Z}_{\max}\ee^{\Theta_0+|K|}.
\end{equation*}
Therefore, by~\cref{eq:moment-ratio},
\begin{equation*}
\Tr\big(\ee^{uN_K}\rho_\beta\big) = \frac{\Z(0, K)}{\Z(0, \varnothing)} \leq\frac{\ee^{\Theta_0}}{2-\ee^{\Theta_0}}\ee^{|K|} \leq 2\ee^{|K|},
\end{equation*}
where we used that $\Theta_0<1/4$ by~\cref{lem:Theta-bound}.
\end{proof}

\section{Uniformity down to zero temperature}\label{sec:zeroT}

\cref{thm:moments} bounds the occupation moments only for $\beta\leq n^2$. In this section we extend this bound to all larger inverse temperatures, including $\beta=\infty$, and establish a corresponding bound for Gibbs states evolved in real time following a local excitation, thereby completing the proof of~\cref{thm:main}.

\paragraph{Chemical potential for checks.} For a set $K$ of checks and $\lambda\geq 0$, the Hamiltonian
\begin{equation}\label{eq:weakened-hamiltonian}
H(\lambda)\coloneqq H-\lambda N_K = H_0+V_K,
\end{equation}
where $V_K\coloneqq V-\lambda N_K$, lowers the energy penalty of each violation of a check in $K$ by $\lambda$. In this way, $\lambda$ may be viewed as a chemical potential that biases the system towards excitations in $K$. We write $E(\lambda)$ for the ground-state energy of $H(\lambda)$ and, at finite inverse temperature $\beta=1/T$, denote its partition function by $Z_\beta(\lambda)\coloneqq \Tr\ee^{-\beta H(\lambda)}$, its free energy by $F_\beta(\lambda)\coloneqq -\beta^{-1}\log Z_\beta(\lambda)$, and its Gibbs state by $\rho_\beta(\lambda)$. At zero temperature we set $F_\infty(\lambda)\coloneqq E(\lambda)$ and let $\rho_\infty(\lambda)$ be the normalised ground-space projector. In particular, $\rho_\beta(0)=\rho_\beta$. By the Gibbs variational principle, using $\rho_\beta(\lambda)$ as a trial state for the free energy of $H(\lambda')$ gives
\begin{equation}\label{eq:tangent}
F_\beta(\lambda')\leq F_\beta(\lambda)-(\lambda'-\lambda)\Tr\big(N_K\rho_\beta(\lambda)\big).
\end{equation}
Consequently, $F_\beta$ is concave and the free-energy response $\Delta F_\beta(\lambda)\coloneqq F_\beta(0)-F_\beta(\lambda)$ is convex. At finite $\beta$, the derivative of $\Delta F_\beta(\lambda)$ is the mean occupation $\Tr(N_K\rho_\beta(\lambda))$ of $K$. The temperature dependence of $\Delta F_\beta(\lambda)$ is governed by the entropy difference between the two Gibbs states $\rho_\beta(0)$ and $\rho_\beta(\lambda)$. Indeed, from the thermodynamic identity $\partial_\beta F_\beta(\lambda)=\beta^{-2}S(\rho_\beta(\lambda))$ it follows that
\begin{equation}\label{eq:zeroT-free-energy-shift}
    \big|\Delta F_\beta(\lambda)-\Delta F_{\beta'}(\lambda)\big| = \left|\int_{1/T'}^{1/T}\dd x\, \frac{S(\rho_x(0))-S(\rho_x(\lambda))}{x^2}\right|\leq |T-T'|\,n\log 2, 
\end{equation}
where we used that $0\leq S(\rho)\leq n\log 2$.

\begin{figure}
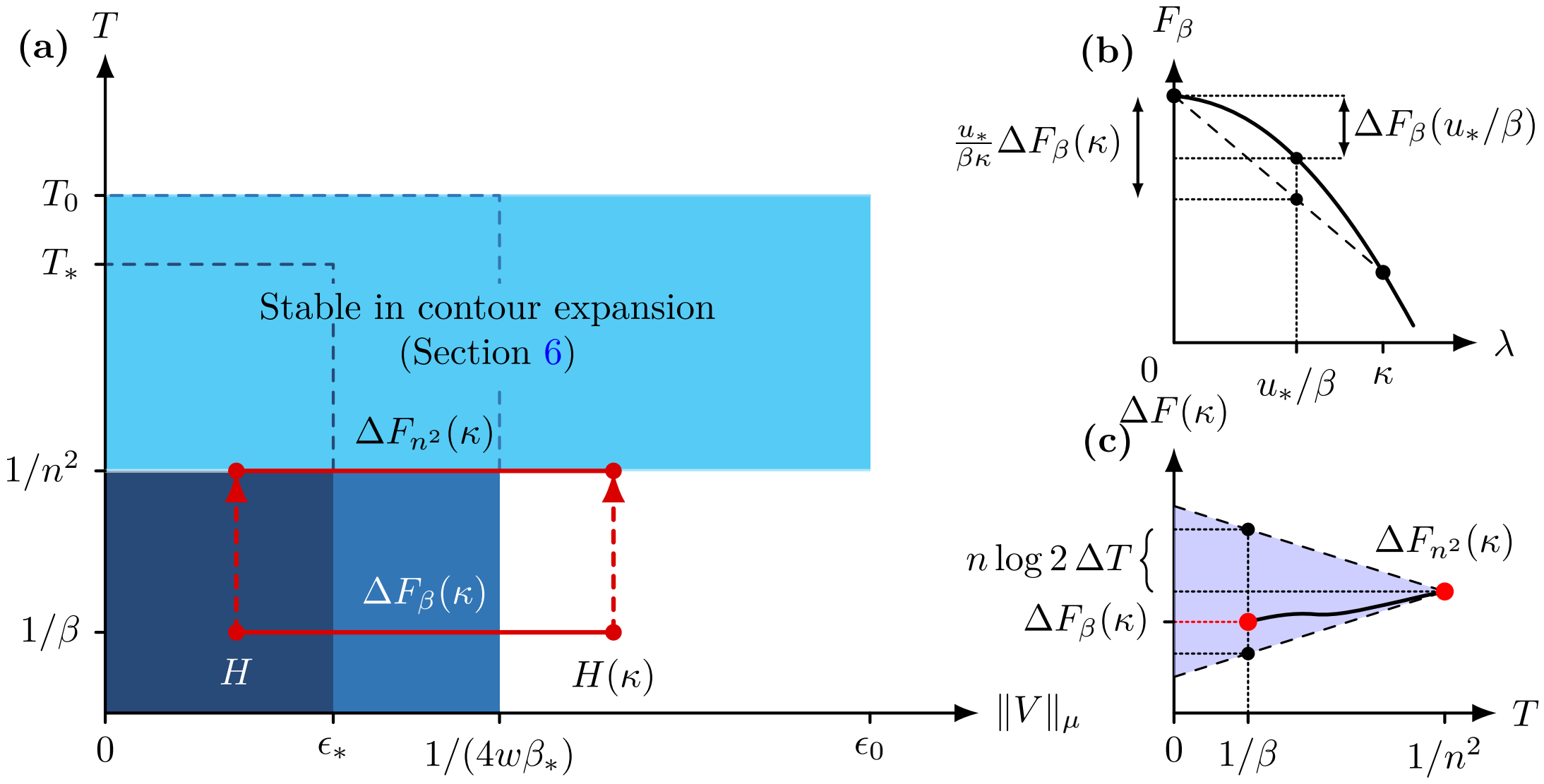

\centering
\figurefile{Figures/free_energy_secant_v4.tikz}{Extension of the occupation moment to $T=0$}
\caption{\textbf{Extension to $T=0$.} \textbf{(a)} The region of stability established by the contour expansion (light blue) can be extended down to $T=0$ (medium blue) by relating the occupation moment $\langle\ee^{u_*N_K}\rangle_\beta$ to the free-energy difference $\Delta F_\beta(\kappa)$, at the cost of reducing the perturbation threshold from $\epsilon_0$ to $1/(4w\beta_*)$. The more restrictive threshold $\epsilon_*$ (dark blue) also allows us to control the occupation moments of time-evolved local excitations for $T\leq T_*$. The regions are schematic and not to scale: the thresholds $\epsilon_0$ and $1/(4w\beta_*)$ refer to the norm $\|V\|_{\mu_0}$, whereas $\epsilon_*$ refers to $\|V\|_{\mu_*}$. The extension to zero temperature is achieved by \textbf{(b)} exploiting the convexity of $\Delta F_\beta$ as a function of the chemical potential and \textbf{(c)} controlling the variation of $\Delta F_\beta(\kappa)$ with temperature using the entropy bound~\cref{eq:zeroT-free-energy-shift}, where $\Delta T=1/n^2-1/\beta$.}\label{fig:secant}
\end{figure}

To see how these properties can be used to bound the occupation moments, suppose first that $H$ and $N_K$ commute. In this case, the quantity $\log\langle \ee^{u_* N_K}\rangle_\beta=\log\Tr\big(\ee^{u_*N_K}\rho_\beta\big)$ is equal to the dimensionless free energy difference $\beta\Delta F_\beta(u_*/\beta)$ obtained by introducing a chemical potential $\lambda=u_*/\beta$ in~\cref{eq:weakened-hamiltonian}. By convexity, this quantity is bounded above by $\beta_*\Delta F_\beta(\kappa)$, where $\beta_*=u_*/\kappa$, for any fixed $\kappa>0$ and $\beta\geq\beta_*$ (see~\cref{fig:secant}(b)). By~\cref{eq:zeroT-free-energy-shift}, $\Delta F_\beta(\kappa)$ differs from $\Delta F_{n^2}(\kappa)$ by at most $|1/n^2-1/\beta|\,n\log 2\leq(\log 2)/n$, uniformly for $\beta\geq n^2$ (see~\cref{fig:secant}(c)). For sufficiently small $V$ and $\kappa$, the weakened perturbation $V_K$ lies within the region controlled by the contour expansion of~\cref{thm:moments} (see~\cref{fig:secant}(a)). The contour expansion then bounds the mean occupation in the weakened Gibbs state at $\beta=n^2$, which, by convexity, controls the free-energy difference $\Delta F_{n^2}(\kappa)$. In this way, the occupation moment at arbitrarily low temperatures can be controlled by the free-energy response in a regime accessible to the contour expansion. The main task in the following subsection is to extend this argument to the non-commuting case, where the relation between the occupation moment and the free-energy response is no longer exact.

Throughout this section we assume~\cref{H3,H4}, fix $u_*\geq 1$ (as in~\cref{eq:witness-constants} when applying the witness bound), and let $\beta_0$, $\mu_0$, $\epsilon_0$ and $n_0$ be the constants provided by~\cref{thm:moments} with moment parameter $2u_*$, which are independent of the system size, the temperature, and the perturbation.

\subsection{A secant bound}\label{sec:secant}

We first choose the chemical potential $\kappa$ so that the weakened Hamiltonian remains within the regime of applicability of~\cref{thm:moments}. By the qLDPC property, each term in the decomposition $N_K=\sum_{a\in K}(I-S_a)/2$ acts on at most $w$ qubits, and each qubit occurs in at most $w$ terms. Hence $\|N_K\|_\mu\leq w\ee^{\mu w}$ and, for $\lambda\geq0$, the weakened perturbation satisfies $\|V-\lambda N_K\|_\mu\leq\|V\|_\mu+\lambda w\ee^{\mu w}$. When applying~\cref{thm:moments} to the weakened Hamiltonian, we may discard the scalar term $-\lambda|K|I/2$, thereby obtaining a perturbation with traceless terms satisfying the same norm bound without changing the Gibbs state. Since $\|V\|_\mu$ is nondecreasing in $\mu$, we may increase $\mu_0$ and decrease $\epsilon_0$ without affecting the validity of~\cref{thm:moments}. We therefore assume that $\mu_0\geq\max\{\beta_0,wu_*/2\}$ and $\epsilon_0\leq1$, and set
\begin{equation}\label{eq:secant-parameters}
    \kappa\coloneqq\frac{\epsilon_0\ee^{-\mu_0w}}{2w},\qquad\beta_*\coloneqq\frac{u_*}{\kappa},\qquad n_1\coloneqq\max\{n_0,\lceil2\beta_*\rceil\}.
\end{equation}
The choice of $\kappa$ ensures that $\|V-\kappa N_K\|_{\mu_0}\leq\epsilon_0$ whenever $\|V\|_{\mu_0}\leq\epsilon_0/2$, while $\beta_*$ is chosen to match the chemical potential to the desired moment parameter through the relation $\kappa\beta_*=u_*$. Moreover, the choice of $n_1$ ensures both that the contour expansion applies, and that the finite-size correction in the free-energy estimate below is sufficiently small. These constants depend only on $u_*$, $w$ and the constants of~\cref{thm:moments}. Since $u_*\geq1$ and $\epsilon_0\leq1$, we have
\begin{equation*}
    \beta_*\geq2w\ee^{\mu_0w}>\mu_0\geq\beta_0\geq1, \qquad\text{and}\qquad \frac{1}{4w\beta_*}=\frac{\epsilon_0\ee^{-\mu_0w}}{8u_*w^2}\leq\frac{\epsilon_0}{2}.
\end{equation*}
Moreover, for $n\geq n_1$, we have $\beta_*/n\leq1/2$ and $n^2\geq\beta_0$.

\begin{lemma}[Free-energy response]\label{lem:response}
Let $n\geq n_1$ and suppose that $\|V\|_{\mu_0}\leq 1/(4w\beta_*)$. Then, for every set $K$ of checks and every $\beta\in[\beta_0,\infty]$,
\begin{equation}\label{eq:response}
\beta_*\,\Delta F_\beta(\kappa)\leq\log 2+\frac{1}{2}|K|.
\end{equation}
\end{lemma}

\begin{proof}
Let $\beta'=\min\{\beta,n^2\}$. From~\cref{eq:tangent} with $\lambda=\kappa$ and $\lambda'=0$ we have $\Delta F_{\beta'}(\kappa)\leq\kappa\Tr(N_K\rho_{\beta'}(\kappa))$. Since $\beta_0\leq\beta'\leq n^2$ and $\|V_K\|_{\mu_0}\leq\epsilon_0$, \cref{thm:moments}, applied with moment parameter $2u_*$ to the perturbation $V_K$, gives $\Tr\big(\ee^{2u_*N_K}\rho_{\beta'}(\kappa)\big)\leq 2\ee^{|K|}$. Jensen's inequality, applied to the distribution of $N_K$ in the state $\rho_{\beta'}(\kappa)$, gives
\begin{equation*}
2u_*\Tr(N_K\rho_{\beta'}(\kappa))\leq\log\Tr\big(\ee^{2u_*N_K}\rho_{\beta'}(\kappa)\big)\leq\log 2+|K|.
\end{equation*}
Hence $\beta_*\Delta F_{\beta'}(\kappa)\leq(\log 2+|K|)/2$, since $\beta_*=u_*/\kappa$. Taking $T=1/\beta$ and $T'=1/\beta'$ in~\cref{eq:zeroT-free-energy-shift} gives
\begin{equation*}
\Delta F_\beta(\kappa)\leq\Delta F_{\beta'}(\kappa)+\left(\frac{1}{\beta'}-\frac{1}{\beta}\right)n\log 2\leq\Delta F_{\beta'}(\kappa)+\frac{\log 2}{n},
\end{equation*}
which also holds for $\beta=\infty$ by continuity of the free energy at zero temperature. Multiplying by $\beta_*$ and using $\beta_*/n\leq \beta_*/n_1\leq 1/2$ then gives~\cref{eq:response}.
\end{proof}

By definition, $H=H(\kappa)+\kappa N_K$, so that, relative to the weakened Hamiltonian, each violation of a check in $K$ costs an additional energy $\kappa$. If $N_K$ and $H$ commuted, then, since $u_*=\kappa\beta_*$, we would have
\begin{equation}\label{eq:propagator-commuting}
    \ee^{u_*N_K/2}\ee^{-\beta_*H/2}=\ee^{-\beta_*H(\kappa)/2}.
\end{equation}
In general, however, $N_K$ and $H$ do not commute. The following lemma shows that, nevertheless, \cref{eq:propagator-commuting} holds as an inequality in an appropriate Schatten norm, up to a factor exponential in $|K|$, provided the perturbation is sufficiently small.

\begin{lemma}[Weighted propagator]\label{lem:weighted-propagator}
Suppose that $\|V\|_{\mu_0}\leq 1/(4w\beta_*)$, and let $K$ be a set of checks. Then, for every $\beta\in[\beta_*,\infty]$,
\begin{equation}\label{eq:propagator-schatten}
\big\|\ee^{u_*N_K/2}\,\ee^{-\beta_* H/2}\big\|_{2\beta/\beta_*}\leq\ee^{|K|/4-\beta_* F_\beta(\kappa)/2}.
\end{equation}
\end{lemma}

\begin{proof}
Suppose first that $\beta<\infty$. For $0\leq \tau\leq\beta_*/2$, let $P(\tau)=\ee^{\tau\kappa  N_K}\ee^{-\tau H}$ and $B(\tau)=\ee^{\tau\kappa N_K}H\ee^{-\tau\kappa N_K}-H$, so that $P(0)=I$ and $P(\beta_*/2)=\ee^{u_*N_K/2}\ee^{-\beta_* H/2}$. Since $\ee^{\tau\kappa  N_K}H=(H+B(\tau))\ee^{\kappa \tau N_K}$, it follows that
\begin{equation*}
P'(\tau)=\kappa N_KP(\tau)-\ee^{\tau \kappa N_K}H\ee^{-\tau H}=-\big(H(\kappa)+B(\tau)\big)P(\tau).
\end{equation*}
Variation of parameters about $H(\kappa)$ then gives
\begin{equation}\label{eq:P-variation}
P(\tau)=\ee^{-\tau H(\kappa)}-\int_0^\tau\dd \tau'\, \ee^{-(\tau-\tau')H(\kappa)}B(\tau')P(\tau').
\end{equation}
Applying H\"older's inequality with exponents $\beta/(\tau-\tau')$, $\infty$, and $\beta/\tau'$ to the integrand, we have 
\begin{equation}\label{eq:P-norm}
    \|\ee^{-(\tau-\tau')H(\kappa)}B(\tau')P(\tau')\|_{\beta/\tau}\leq \ee^{-(\tau-\tau') F_\beta(\kappa)} \|B(\tau')\| \|P(\tau')\|_{\beta/\tau'}
\end{equation}
where we used $\big\|\ee^{-hH(\kappa)}\big\|_{\beta/h}=Z_\beta(\kappa)^{h/\beta} = \ee^{-h F_\beta(\kappa)}$, for $0\leq h\leq\beta$. 

We now show that $\|B(\tau)\|\leq d_K\coloneqq 2w\|V\|_{\mu_0}|K|$ for all $0\leq \tau\leq \beta_*/2$. Since $H_0$ commutes with $N_K$, we have $B(\tau)=\sum_A(\ee^{\tau\kappa N_K}V_A\ee^{-\tau\kappa N_K}-V_A)$. For a fixed region $A$, let $K_A$ be the set of checks of $K$ that act on a qubit of $A$. The checks of $K\setminus K_A$ commute with $V_A$ and with all other checks, so $\ee^{\tau\kappa N_K}V_A\ee^{-\tau\kappa  N_K}=\ee^{\tau\kappa N_{K_A}}V_A\ee^{-\tau\kappa N_{K_A}}$. If $K_A=\varnothing$, the corresponding term does not contribute to $B(\tau)$. Otherwise, since $0\leq N_{K_A}\leq|K_A|\leq w|A|$, its contribution has norm at most $(\ee^{\tau\kappa w|A|}+1)\|V_A\|\leq 2\ee^{\mu_0|A|}\|V_A\|$, where we used $\|\ee^{-\tau\kappa  N_{K_A}}\|\leq 1$ and, since $\kappa = u_*/\beta_*$, $0\leq \tau\kappa w\leq u_*w/2\leq\mu_0$. The sets $A$ with $K_A\neq\varnothing$ are those that meet $T_K\coloneqq \bigcup_{a\in K}\supp S_a$, a set of at most $w|K|$ qubits. Hence
\begin{equation}\label{eq:check-conjugation-defect}
\sup_{0\leq \tau\leq \beta_*/2}\|B(\tau)\|\leq 2\sum_{A:\,A\cap T_K\neq\varnothing}\ee^{\mu_0|A|}\|V_A\|\leq 2\sum_{q\in T_K}\sum_{A\ni q}\ee^{\mu_0|A|}\|V_A\|\leq 2w\|V\|_{\mu_0}|K| = d_K,
\end{equation}
and by the hypothesis $\|V\|_{\mu_0}\leq 1/(4w\beta_*)$, we have $\beta_* d_K = 2\beta_* w\|V\|_{\mu_0}|K|\leq|K|/2$.

Returning to~\cref{eq:P-variation}, let $\psi(\tau)=\ee^{\tau F_\beta(\kappa)}\|P(\tau)\|_{\beta/\tau}$, so that $\psi(0)=1$. Then from~\cref{eq:P-norm,eq:check-conjugation-defect}, we have, for $0\leq \tau\leq\beta_*/2$,
\begin{equation*}
\psi(\tau)\leq 1+d_K\int_0^\tau\dd \tau'\,\psi(\tau')
\end{equation*}
and Gr\"onwall's inequality gives $\psi(\beta_*/2)\leq \ee^{\beta_* d_K/2}$. Since $P(\beta_*/2)=\ee^{u_*N_K/2}\ee^{-\beta_* H/2}$ and $\beta_* d_K\leq|K|/2$, this proves~\cref{eq:propagator-schatten} for all finite $\beta\geq\beta_*$. Finally, the bound extends to $\beta=\infty$ since $F_\beta(\kappa)\to E(\kappa)=F_\infty(\kappa)$ as $\beta\to\infty$.
\end{proof}

Combined with H\"older's inequality,~\cref{lem:weighted-propagator} yields a bound on the occupation moment in terms of the slope of the chord joining the points $\lambda=0$ and $\lambda = \kappa$ on the convex free-energy curve $\Delta F_\beta$, which we call the secant bound (see~\cref{fig:secant}(b)).

\begin{lemma}[Secant bound]\label{lem:secant}
Let $K$ be a set of checks and suppose that $\|V\|_{\mu_0}\leq 1/(4w\beta_*)$. Then, for every $\beta\in[\beta_*,\infty]$,
\begin{equation}\label{eq:secant-bound}
\log\Tr\big(\ee^{u_*N_K}\rho_\beta\big)\leq\beta_*\,\Delta F_\beta(\kappa)+\frac{1}{2}|K|.
\end{equation}
\end{lemma}

\begin{proof}
For finite $\beta\geq\beta_*$, H\"older's inequality with exponents $2\beta/\beta_*$ and $2\beta/(\beta-\beta_*)$ gives
\begin{equation}\label{eq:secant1}
    \sqrt{\Tr\big(\ee^{u_*N_K}\rho_\beta\big)} = \big\|\ee^{u_*N_K/2}\rho_\beta^{1/2}\big\|_2 \leq \big\|\ee^{u_*N_K/2}\ee^{-\beta_* H/2}\big\|_{2\beta/\beta_*}\big\|\ee^{\beta_* H/2}\rho_\beta^{1/2}\big\|_{2\beta/(\beta-\beta_*)},
\end{equation}
where $2\beta/(\beta-\beta_*)=\infty$ if $\beta=\beta_*$. The first factor is at most $\ee^{|K|/4-\beta_* F_\beta(\kappa)/2}$ by~\cref{lem:weighted-propagator}, while the second is equal to
\begin{equation*}
Z_\beta(0)^{-1/2}\big\|\ee^{-(\beta-\beta_*)H/2}\big\|_{2\beta/(\beta-\beta_*)} = Z_\beta(0)^{-1/2}\big(\Tr\ee^{-\beta H}\big)^{(\beta-\beta_*)/(2\beta)}=Z_\beta(0)^{-\beta_*/(2\beta)}=\ee^{\beta_* F_\beta(0)/2}.
\end{equation*}
Substituting these into~\cref{eq:secant1} gives~\cref{eq:secant-bound} for $\beta\in[\beta_*, \infty)$. Finally, as $\beta\to\infty$, the Gibbs state $\rho_\beta$ converges in trace norm to $\rho_\infty$ and $F_\beta(\lambda)\to E(\lambda)=F_\infty(\lambda)$. Hence~\cref{eq:secant-bound} extends to $\beta=\infty$ by continuity.
\end{proof}

\begin{theorem}[Uniform occupation moments]\label{thm:uniform-occupation-moments}
Assume~\cref{H3,H4}, and let $\beta_0$, $\mu_0$, $\beta_*$ and $n_1$ be as in~\cref{sec:secant}. If $n\geq n_1$ and $\|V\|_{\mu_0}\leq 1/(4w\beta_*)$, then, for every set $K$ of checks and all $\beta\in[\beta_0, \infty]$,
\begin{equation}\label{eq:uniform-thermal-moments}
\Tr\big(\ee^{u_*N_K}\rho_\beta\big)\leq 2\ee^{|K|}.
\end{equation}
\end{theorem}

\begin{proof}
Suppose first that $\beta_0\leq\beta\leq n^2$. Since $\|V\|_{\mu_0}\leq 1/(4w\beta_*) \leq\epsilon_0/2$ and $n\geq n_1\geq n_0$, we can apply~\cref{thm:moments} with moment parameter $2u_*$ to obtain $\Tr\big(\ee^{2u_* N_K}\rho_\beta\big)\leq 2\ee^{|K|}$. Moreover, as $N_K\geq 0$, we have $\ee^{u_*N_K}\leq\ee^{2u_*N_K}$, which gives~\cref{eq:uniform-thermal-moments} throughout this temperature range.

Now suppose instead that $\beta>n^2$. Since $n\geq n_1$, it follows by the choice of $n_1$ given in~\cref{eq:secant-parameters} that $\beta>n^2\geq n_1 n\geq 2\beta_*n\geq\beta_*$, so~\cref{lem:secant,lem:response} apply. Together they give
\begin{equation*}
\log\Tr\big(\ee^{u_*N_K}\rho_\beta\big)\leq\beta_*\,\Delta F_\beta(\kappa)+\frac{1}{2}|K|\leq\log 2+|K|,
\end{equation*}
which proves~\cref{eq:uniform-thermal-moments}, for $\beta> n^2$, including at $\beta=\infty$.
\end{proof}

\subsection{Stability under local excitations}\label{sec:insertions}

We now extend the occupation moment bound of~\cref{thm:uniform-occupation-moments} to Gibbs states evolved in real time following a local excitation, as required for part~\cref{thm:main-c} of~\cref{thm:main}.

\begin{theorem}[Occupation moments of time-evolved local excitations]\label{thm:inserted-moments}
Assume~\cref{H3,H4}, let $\beta_*$ and $n_1$ be as in~\cref{sec:secant}, and let $\mu_*\coloneqq w^2+w\beta_*$ and $\epsilon_*\coloneqq 1/2w^2\beta_*$. If $n\geq n_1$ and $\|V\|_{\mu_*}\leq\epsilon_*$, then
\begin{equation}\label{eq:inserted-moments}
    \Tr\big(\ee^{u_*N_K}O(t)\rho_\beta O(t)^\dagger\big)\leq 2\|O\|^2\ee^{2\mu_*+|K|}
\end{equation}
for every $\beta\in[\beta_*,\infty]$, every set $K$ of checks, every operator $O$ acting on a single qubit, and every $t\in\R$.
\end{theorem}

As before, the case where $N_K$ and $H$ commute provides a useful reference point for understanding this bound. In this case, both $\ee^{u_*N_K}$ and $\rho_\beta$ commute with the real-time evolution, so that $\Tr\big(\ee^{u_*N_K}O(t)\rho_\beta O(t)^\dagger\big)=\Tr\big(O^\dagger\ee^{u_*N_K}O\rho_\beta\big)$ is independent of $t$. Moreover, splitting off the at most $w$ checks in $K$ that act on the support of $O$ gives $O^\dagger\ee^{u_*N_K}O\leq\|O\|^2\ee^{u_*w}\ee^{u_*N_K}$. The desired moment bound thus follows directly from~\cref{thm:uniform-occupation-moments}.

The crucial feature of this argument is that the real-time evolution drops out of the occupation moment before we invoke the locality of $O$. As a result, the bound is insensitive to the spreading of $O(t)$, whose support can grow to encompass the entire system. When $N_K$ and $H$ do not commute, however, this simplification is no longer available, and a direct application of the preceding estimate to $O(t)$ would incur a cost exponential in the size of its support. Our aim is therefore to recover a bound that depends only on the initial locality of the excitation, irrespective of its subsequent evolution. 

To obtain such a bound, we return to the Schatten-norm estimate of~\cref{lem:weighted-propagator}. Following the proof of the secant bound, the presence of $O(t)$ introduces an additional factor $\ee^{\beta_*H/2}O(t)\ee^{-\beta_*H/2}$ in the H\"older estimate, which has operator norm $\|\ee^{\beta_*H/2}O\ee^{-\beta_*H/2}\|$. It therefore suffices to control the imaginary-time evolution of the original local operator $O$, for which we use the interaction picture with respect to $H_0$. 

For an operator $Y$ and a time $\tau\in\R$, let $\mathcal{I}_\tau(Y)\coloneqq\ee^{\tau H_0}Y\ee^{-\tau H_0}$ denote the imaginary-time evolution under the bare Hamiltonian. For a set $A$ of qubits, let $A^+$ consist of the qubits of $A$ and those that share a check with one of them. By the qLDPC property and the symmetry of this neighbourhood relation, for any $A,B\subseteq[n]$ we have
\begin{equation}\label{eq:A-plus}
    |A^+|\leq w^2|A|,\qquad\text{and}\qquad A^+\cap B\neq\varnothing\iff A\cap B^+\neq\varnothing.
\end{equation}
Since the checks commute, the evolution of an operator $Y$ acting on $A$ reduces to conjugation by the factors $\ee^{-\tau S_a}$ associated with checks that act on $A$. There are at most $w|A|$ such checks, each supported on $A^+$, and each conjugation can increase the norm by at most a factor $\ee^{2|\tau|}$. Consequently, $\mathcal{I}_\tau(Y)$ acts on $A^+$ and satisfies
\begin{equation}\label{eq:H0-conjugation}
    \|\mathcal{I}_\tau(Y)\|\leq\ee^{2w|\tau||A|}\|Y\|.
\end{equation}
Bounds on imaginary-time evolution are standard in quantum statistical mechanics. Here, we exploit the commutativity of $H_0$ and the smallness of $V$ to obtain such a bound at the fixed imaginary time $\beta_*/2$.

\begin{lemma}[Imaginary-time conjugation of a single-qubit operator]\label{lem:imaginary-conjugation}
Suppose that $\|V\|_{\mu_*}\leq\epsilon_*$. Then, for every operator $O$ acting on a single qubit,
\begin{equation}\label{eq:imaginary-conjugation}
    \big\|\ee^{\beta_* H/2}O\,\ee^{-\beta_* H/2}\big\|\leq \ee^{\mu_*}\|O\|.
\end{equation}
\end{lemma}

\begin{proof}
To describe the imaginary-time evolution in the interaction picture, let $U_\tau\coloneqq\ee^{\tau H}\ee^{-\tau H_0}$ and define the linear map $\Phi_\tau(Y)\coloneqq U_\tau YU_\tau^{-1}$ for $0\leq\tau\leq\beta_*/2$. Then $\Phi_0(Y)=Y$ and $\Phi_{\beta_*/2}(\mathcal{I}_{\beta_*/2}(O))=\ee^{\beta_*H/2}O\ee^{-\beta_*H/2}$, and since $\partial_\tau U_\tau = U_\tau\mathcal{I}_\tau(V)$, we have
\begin{equation}\label{eq:interaction-derivative}
    \frac{\dd}{\dd\tau}\Phi_\tau(Y)=\Phi_\tau\big([\mathcal{I}_\tau(V),Y]\big)=\sum_A\Phi_\tau\big([W_A(\tau),Y]\big) = \sum_{A\,:\,A^+\cap B\neq\varnothing} \Phi_\tau\big([W_A(\tau),Y]\big)
\end{equation}
where $W_A(\tau)\coloneqq \mathcal{I}_\tau(V_A)$, $B\coloneqq\supp Y$, and we used that $[W_A(\tau), Y]=0$ if $A^+\cap B=\varnothing$. 

The sum over overlapping perturbation terms in~\cref{eq:interaction-derivative} produces a factor proportional to $|B|$, suggesting that the norm of $\Phi_\tau(Y)$ may grow exponentially in $\tau|B|$. We therefore factor out this anticipated growth and write
\begin{equation}\label{eq:Phi-bootstrap}
    \|\Phi_\tau(Y)\| \leq \Gamma \ee^{2\tau|B|/\beta_*}\|Y\|,
\end{equation}
where $\Gamma$ is the smallest constant for which this inequality holds for all operators $Y$ and all $\tau\in[0,\beta_*/2]$. Note that $\Gamma$ is finite for each fixed system, since $\|\Phi_\tau(Y)\|\leq\ee^{\beta_*(\|H\|+\|H_0\|)}\|Y\|$ uniformly in $\tau$. We now use a bootstrap argument to show that, in fact, $\Gamma\leq 1$.

By~\cref{eq:H0-conjugation}, the operator $W_A(\tau)$ acts on $A^+$ and has norm at most $\ee^{w\beta_*|A|}\|V_A\|$. Moreover, the support of $[W_A(\tau), Y]$ is contained in $A^+\cup B$, so by~\cref{eq:Phi-bootstrap} we have
\begin{equation*}
    \|\Phi_\tau([W_A(\tau), Y])\| \leq \Gamma \ee^{2\tau|A^+\cup B|/\beta_*}\|[W_A(\tau), Y]\| \leq 2\Gamma\ee^{2\tau|B|/\beta_*}\|Y\|\ee^{\mu_*|A|}\|V_A\|,
\end{equation*}
where we used $2\tau|A^+\cup B|/\beta_*\leq 2\tau|B|/\beta_*+w^2|A|$ and $\mu_* = w^2+w\beta_*$. Hence, by~\cref{eq:interaction-derivative} we have 
\begin{equation*}
    \left\|\frac{\dd}{\dd\tau}\Phi_\tau(Y)\right\| \leq 2\Gamma \ee^{2\tau|B|/\beta_*}\|Y\|\sum_{q\in B^+}\sum_{A\ni q} \ee^{\mu_*|A|}\|V_A\|\leq 2\Gamma \ee^{2\tau|B|/\beta_*}\|Y\| w^2|B| \|V\|_{\mu_*}\leq \frac{\Gamma}{\beta_*}|B|\ee^{2\tau|B|/\beta_*}\|Y\|,
\end{equation*}
where we used~\cref{eq:A-plus} and the hypothesis $w^2\|V\|_{\mu_*}\leq 1/2\beta_*$. Integrating from $0$ to $\tau$ gives $\|\Phi_\tau(Y)\|\leq[1+\frac{\Gamma}{2}(\ee^{2\tau|B|/\beta_*}-1)]\|Y\|$. Hence, multiplying by $\ee^{-2\tau|B|/\beta_*}/\|Y\|$, we obtain
\begin{equation*}
    \ee^{-2\tau|B|/\beta_*}\frac{\|\Phi_\tau(Y)\|}{\|Y\|}\leq\ee^{-2\tau|B|/\beta_*}+\frac{\Gamma}{2}(1-\ee^{-2\tau|B|/\beta_*})\leq\max\left\{1,\frac{\Gamma}{2}\right\},
\end{equation*}
where we used that the intermediate expression is a convex combination of $1$ and $\Gamma/2$. Taking the supremum over $\tau$ and $Y\neq0$ gives $\Gamma\leq\max\{1,\Gamma/2\}$, hence $\Gamma\leq1$ as claimed.

Finally, we apply the inequality~\cref{eq:Phi-bootstrap} to the single-qubit operator $O$. Since $\mathcal{I}_{\beta_*/2}(O)$ acts on at most $w^2$ qubits, and has norm at most $\ee^{w\beta_*}\|O\|$ by~\cref{eq:H0-conjugation}, it follows that
\begin{equation*}
    \big\|\ee^{\beta_*H/2}O\,\ee^{-\beta_*H/2}\big\|=\big\|\Phi_{\beta_*/2}\big(\mathcal{I}_{\beta_*/2}(O)\big)\big\|\leq \ee^{w^2}\big\|\mathcal{I}_{\beta_*/2}(O)\big\|\leq \ee^{w^2+w\beta_*}\|O\|=\ee^{\mu_*}\|O\|.\qedhere
\end{equation*}
\end{proof}

We now return to the occupation moment bound for time-evolved local excitations.

\begin{proof}[Proof of~\cref{thm:inserted-moments}]
Since $\mu_*\geq\mu_0$ and $w\geq2$, we have $\|V\|_{\mu_0}\leq\|V\|_{\mu_*}\leq\epsilon_*\leq 1/(4w\beta_*)$. The proof now mirrors that of~\cref{lem:secant}. For finite $\beta\geq\beta_*$, H\"older's inequality with exponents $2\beta/\beta_*$, $\infty$ and $2\beta/(\beta-\beta_*)$, together with the unitary invariance of the operator norm, gives
\begin{equation*}
\big\|\ee^{u_*N_K/2}\,O(t)\,\rho_\beta^{1/2}\big\|_2 \leq \big\|\ee^{u_*N_K/2}\ee^{-\beta_* H/2}\big\|_{2\beta/\beta_*} \big\|\ee^{\beta_* H/2}O\ee^{-\beta_* H/2}\big\|\big\|\ee^{\beta_* H/2}\rho_\beta^{1/2}\big\|_{2\beta/(\beta-\beta_*)}.
\end{equation*}
The first and last factors are bounded, as in the proof of~\cref{lem:secant}, by $\ee^{|K|/4-\beta_* F_\beta(\kappa)/2}$ and $\ee^{\beta_* F_\beta(0)/2}$, respectively, while the middle factor is at most $\ee^{\mu_*}\|O\|$ by~\cref{lem:imaginary-conjugation}. Hence
\begin{equation*}
\Tr\big(\ee^{u_*N_K}O(t)\rho_\beta O(t)^\dagger\big)=\big\|\ee^{u_*N_K/2}O(t)\rho_\beta^{1/2}\big\|_2^2\leq \|O\|^2\,\ee^{2\mu_*+|K|/2+\beta_*\Delta F_\beta(\kappa)}.
\end{equation*}
Since $\|V\|_{\mu_0}\leq 1/(4w\beta_*)$ and $n\geq n_1$, \cref{lem:response} gives $\beta_*\Delta F_\beta(\kappa)\leq\log 2+|K|/2$, which proves~\cref{eq:inserted-moments} for finite $\beta\geq\beta_*$. Finally, this bound extends to $\beta=\infty$ by continuity.
\end{proof}

\subsection{Proof of \texorpdfstring{\cref{thm:main}}{the main theorem}}\label{sec:uniform}

It remains to combine~\cref{thm:uniform-occupation-moments,thm:inserted-moments} with the witness bound of~\cref{sec:witness}.

\begin{theorem}[Equilibrium bounds from the hypotheses]\label{thm:uniform}
Consider a family of codes with a decoder and a set of bad syndromes satisfying properties~\crefrange{H1}{H4} with constants independent of $n$ and $\beta$, and suppose that $R\geq C_R\log n$ for all sufficiently large $n$. Assume $C_Rr>1$, and let $u_*,b$, and $c$ be as in~\cref{eq:witness-constants}. Then there are positive constants $\mu_*,\beta_*, \epsilon_*,C<\infty$, all independent of $n$, $\beta$ and $V$, such that the following holds. If $\|V\|_{\mu_*}\leq\epsilon_*$ and $\beta\in[\beta_*,\infty]$, then
\begin{enumerate}[label=(\alph*)]
\item\label{eq:uniform} $\Tr(\pbad\,\rho_\beta)\leq C\ee^{-cR}$.
\item\label{eq:uniform-decoding} $\Tr(\Pi_{\leq j}\,\rho_\beta)\leq C\ee^{bj-cR}$ for every integer $j\geq 0$. In particular, $\Tr(\Pi_A \,\rho_\beta)\leq C\ee^{b|A|-cR}$ for every set $A$ of qubits.
\item\label{eq:inserted-weights} $\Tr\big(\Pi_{\leq j}O(t)\rho_\beta O(t)^\dagger\big)\leq C\|O\|^2\ee^{bj-cR}$ for every integer $j\geq 0$, every single-qubit operator $O$, and every $t\in\R$, where $O(t)=\ee^{\ii tH}O\ee^{-\ii tH}$. In particular, $\Tr\big(\Pi_AO(t)\rho_\beta O(t)^\dagger\big)\leq C\|O\|^2\ee^{b|A|-cR}$ for every set $A$ of qubits.
\end{enumerate}
Thus, the bounds of~\cref{thm:main} hold under the stated conditions.
\end{theorem}

\begin{proof}
Let $\beta_*$ and $n_1$ be as in~\cref{sec:secant}, with the moment parameter $u_*$ specified in~\cref{eq:witness-constants}, and set $\mu_*=w^2+w\beta_*$ and $\epsilon_*=1/(2w^2\beta_*)$, as in~\cref{thm:inserted-moments}. Since $\beta_*\geq\mu_0$ and $w\geq2$, the condition $\|V\|_{\mu_*}\leq\epsilon_*$ implies $\|V\|_{\mu_0}\leq1/(4w\beta_*)$. Let $n_2\geq n_1$ be such that $R\geq C_R\log n$ for all $n\geq n_2$.

\emph{Large codes.} For $n\geq n_2$, the witness argument of~\cref{prop:decoding-errors} allows us to bound the decoding errors in terms of occupation moments. More precisely, if a positive operator $\sigma$ satisfies $\Tr\big(\ee^{u_*N_K}\sigma\big)\leq 2D\ee^{|K|}$ for every set $K$ of checks, where $D>0$, then applying the proposition to $\sigma/D$ gives
\begin{equation*}
    \Tr(\pbad\,\sigma)\leq 4D\ee^{-cR}\qquad\text{and}\qquad \Tr(\Pi_{\leq j}\sigma)\leq 4D\ee^{bj-cR}
\end{equation*}
for every integer $j\geq0$.

For every $\beta\in[\beta_*,\infty]$, the occupation moment bounds of~\cref{thm:uniform-occupation-moments,thm:inserted-moments} give, respectively,
\begin{align*}
    \Tr\big(\ee^{u_*N_K}\rho_\beta\big)\leq 2\ee^{|K|} \qquad\text{and}\qquad
    \Tr\big(\ee^{u_*N_K}O(t)\rho_\beta O(t)^\dagger\big)\leq 2\|O\|^2\ee^{2\mu_*+|K|}.
\end{align*}
Applying the preceding estimates with $\sigma=\rho_\beta$ and $D=1$ gives parts~\cref{eq:uniform} and~\cref{eq:uniform-decoding}, while taking $\sigma=O(t)\rho_\beta O(t)^\dagger$ and $D=\|O\|^2\ee^{2\mu_*}$ gives part~\cref{eq:inserted-weights}. The bounds involving $\Pi_A$ follow from $\Pi_A\leq\Pi_{\leq|A|}$. Thus all three conclusions hold with $C=4\ee^{2\mu_*}$.

\emph{Small codes.} For the finitely many codes with $n<n_2$, the equilibrium weights are bounded by one, while the weights of the locally excited states are bounded by $\Tr\big(O(t)\rho_\beta O(t)^\dagger\big)\leq\|O\|^2$. Increasing $C$ if necessary so that $C\geq\ee^{cR}$ for each of these codes makes the bounds valid for the entire family.
\end{proof}

We now summarise the choice of constants in~\cref{thm:main}. First, the witness argument of~\cref{prop:decoding-errors} fixes the moment parameter $u_*$, together with the decay rates $b=wu_*$ and $c=r-1/C_R$, as specified in~\cref{eq:witness-constants}. Applying the contour expansion with moment parameter $2u_*$ then gives the thresholds $\beta_0$, $\mu_0$, and $\epsilon_0$ of~\cref{thm:moments}. Without affecting the validity of the moment bound, we may increase $\mu_0$ and decrease $\epsilon_0$ so that $\mu_0\geq\max\{\beta_0,wu_*/2\}$ and $\epsilon_0\leq1$. Via~\cref{eq:secant-parameters}, these thresholds determine the chemical potential $\kappa$ and the inverse-temperature threshold $\beta_*$ used in the secant argument of~\cref{sec:secant}. Finally, the control of local excitations in~\cref{thm:inserted-moments} gives the more restrictive perturbation thresholds $\mu_*=w^2+w\beta_*$ and $\epsilon_*=1/(2w^2\beta_*)$. The prefactor $C$ is determined by the witness bound, and increased if necessary to accommodate the finitely many small codes, as in the proof of~\cref{thm:uniform}.

\begin{remark}[Thresholds]\label{rem:insertion-thresholds}
The common thresholds in~\cref{thm:main} are determined by the requirements of part~\cref{thm:main-c}. Parts~\cref{thm:main-a} and~\cref{thm:main-b}, and hence the memory bound of~\cref{thm:memory}, hold under the weaker conditions $\beta\geq\beta_0$ and $\|V\|_{\mu_0}\leq1/(4w\beta_*)$. Since $\beta_*\geq\mu_0\geq\max\{\beta_0,wu_*/2\}$ and $\beta_0\geq1$, our choice of thresholds ensures that $\beta_*\geq1$, $\mu_*\geq\max\{b/2,\log4+w^2\}$ and $\epsilon_*\leq1$, as used in~\cref{sec:ckg}.

For the application to Gibbs-sampler dynamics, we additionally require the spectral stability of the perturbed Hamiltonian. Let $\epsilon_{\mathrm{G}}$ be the corresponding perturbation threshold of~\cref{prop:ckg-gap}, proved in~\cref{app:gap}. By decreasing $\epsilon_0$ before fixing the secant parameters, we may assume that $\epsilon_0\leq\epsilon_{\mathrm{G}}$. Since $\epsilon_*=\epsilon_0\ee^{-\mu_0w}/(4w^3u_*)\leq\epsilon_0$, this ensures that $\epsilon_*\leq\epsilon_{\mathrm{G}}$, as required for the low-temperature analysis of~\cref{sec:ckg}.
\end{remark}

It remains to verify the hypotheses of~\cref{thm:uniform} for each code family. This is done in the following two sections.

\section{The four-dimensional toric code}\label{sec:toric}

In this section we verify properties~\crefrange{H1}{H4} for the four-dimensional toric code, thereby completing the proof of~\cref{thm:main} for this code via~\cref{thm:uniform}. The check soundness estimate established in~\cref{lem:toric-soundness} is also used to prove the spectral stability result of~\cref{prop:ckg-gap}, which is required for the low-temperature analysis of the CKG Gibbs sampler.

The mechanism underlying self-correction in the four-dimensional toric code can be understood from the geometry of its excitations. While the two- and three-dimensional toric codes admit deconfined pointlike excitations, in the four-dimensional code both electric and magnetic excitations take the form of closed loops that arise as the boundaries of membranes of errors. In two dimensions, anyons appear at the endpoints of strings of errors, and the energy of such an excitation is independent of the length of the string. An anyon can therefore be transported around a non-trivial cycle of the torus at a constant energy cost. In four dimensions, by contrast, implementing a non-trivial logical operator by a sequence of single-qubit errors requires creating a syndrome with a large connected component, of size proportional to the lattice size, $L$. The code thus has an energy barrier that grows linearly with $L$. At sufficiently low temperatures, the energetic cost of growing a loop outweighs the entropic gain associated with the increasing number of possible loop configurations, making large loops---and hence logical errors---exponentially rare~\cite{DKLP02,AHHH10,Has11}. 

A perturbation $V$ modifies the energetic picture described above, since the energy is no longer determined by the syndrome, and the Gibbs state need not be diagonal in the syndrome basis. The geometrical structure of the syndromes obtained by measuring the original checks, however, is preserved. Indeed, their loop structure follows from algebraic relations among the checks themselves and is therefore independent of the perturbation. In what follows, we exploit this structure to construct connected witnesses for syndromes containing large loops, to establish the stability of the decoder on syndromes consisting of short loops, and to obtain the local syndrome corrections required for the contour expansion. Together with check soundness, these features allow us to apply our general equilibrium bounds to the toric code.

\subsection{Syndromes and homology}\label{sec:toric-homology}

In the four-dimensional toric code, qubits sit on the plaquettes of the periodic hypercubic lattice $\mathbb{Z}_L^4$. Each edge of the lattice carries an $X$-type check acting on the plaquettes containing that edge, while each cube carries a $Z$-type check acting on the plaquettes in its boundary~\cite{DKLP02}. The code has $n=6L^4$ physical qubits, encodes six logical qubits, and has distance $d=L^2$. Each check acts on six qubits, while each qubit is acted on by eight checks, so we may take $w=8$.

A useful property of the four-dimensional toric code is its self-duality under the exchange of the electric and magnetic sectors: on the dual lattice, obtained by a shift by $(1/2,1/2,1/2,1/2)$, the code has the same structure with the roles of the $X$- and $Z$-type checks interchanged. To exploit this duality, we write every Pauli operator, up to a phase, as a product $E=E_XE_Z$ of an $X$-type and a $Z$-type operator, and decompose the syndrome accordingly as $s=(s_X,s_Z)$. Since the decoder constructed below treats the two types of errors separately, it suffices to consider the action of $Z$-type operators on $X$-type syndromes, with the corresponding arguments for the other sector following by duality. In this setting, we write $\sigma(E_Z)$ for the set of edges whose checks anticommute with $E_Z$, so that $s_X$ is valid if and only if $s_X=\sigma(E_Z)$ for some $Z$-type operator $E_Z$.

The qubit graph $\gQ$ has a natural geometric description: two qubits are adjacent if their plaquettes share an edge or belong to the boundary of a common cube. We use this adjacency relation to decompose the support of a $Z$-type operator into connected components. For $X$-type syndromes, we instead use the natural connectivity of edges in the lattice, calling two edges adjacent if they share a vertex. This notion of adjacency is distinct from adjacency in the check graph $\gC$, where two $X$-type checks are adjacent if their corresponding edges belong to a common plaquette.

The properties of these syndromes are naturally expressed using the homological description of the toric code, in which sets of vertices, edges, plaquettes, and cubes are identified with chains over $\F_2$. The boundary $\partial c$ of a chain $c$ consists of the cells of one lower dimension that occur in the boundary of an odd number of cells in $c$. A chain $c$ is called a \emph{cycle} if it is closed, that is, if $\partial c=0$. Since $\partial^2=0$, every boundary is a cycle, but on the torus the converse need not hold. Identifying $Z$-type operators with the $2$-chains corresponding to their supports, we have $\sigma(E_Z)=\partial E_Z$. Consequently, valid $X$-type syndromes are precisely the boundaries of $2$-chains on the primal lattice. Every connected component of such a syndrome is a $1$-cycle, but need not itself be a boundary, since the torus contains non-contractible loops. Similarly, the support of a $Z$-type operator with zero syndrome is a $2$-cycle, and the operator has trivial logical action if and only if this cycle is the boundary of a $3$-chain.

\subsection{Boxes and soundness}

To establish the properties of small syndromes and operators that we require below, we use that cycles contained in sufficiently small boxes are boundaries of errors supported within those boxes.

\begin{definition}[Box]
    Label the vertices of the lattice by their coordinates $x=(x_1,\dots,x_4)\in\mathbb{Z}_L^4$. A \emph{box} is a set of vertices of the form
    \begin{equation*}
        B=I_1\times I_2\times I_3\times I_4,\qquad\text{where}\qquad I_i=\{a_i,a_i+1,\dots,a_i+r_i\}\subset\mathbb{Z}_L,
    \end{equation*}
    and $0\leq r_i<L$. Its \emph{side length} is $\max_ir_i$. An edge, plaquette or cube belongs to the box if all its vertices do, and a $Z$-type operator is supported in the box if all plaquettes on which it acts belong to it. For a connected set $c$ of edges or plaquettes, we denote by $B(c)$ the smallest box containing $c$.
\end{definition}

\begin{figure}
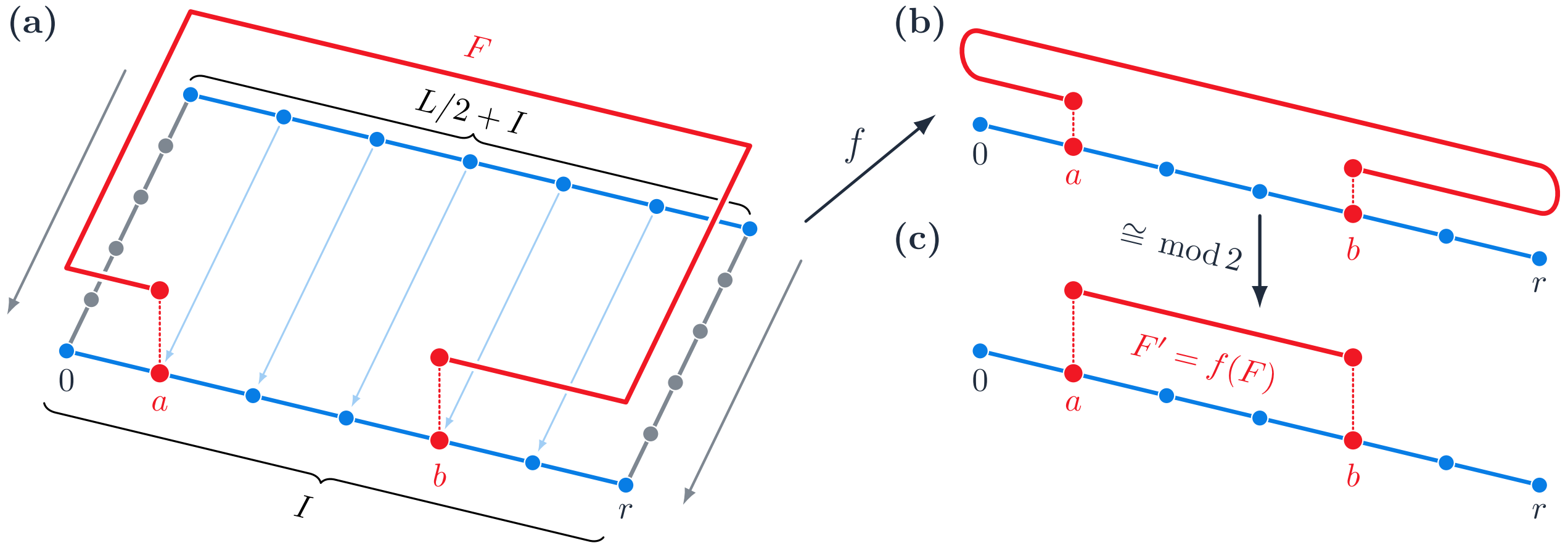

\centering
\figurefile{Figures/folding-map.tikz}{The folding map for the toric code}
\caption{\textbf{Folding.} The folding map $f$ used in the proof of~\cref{lem:toric-boxes}\cref{toric-boxes-d}. \textbf{(a)} In each coordinate direction, $f$ fixes the interval $I$ defining the box, reflects the opposite interval $L/2+I$ onto it, and collapses the intervening arcs onto its endpoints. \textbf{(b,\,c)} Under the resulting map on chains, cells that decrease in dimension are discarded, while cells with coincident images cancel in pairs modulo two. If the boundary of a chain $c$ is supported in the box, then this holds also for $f(c)$, and moreover $|f(c)|\leq|c|$.}\label{fig:toric-folding}
\end{figure}

\begin{lemma}[Local fillings in contractible boxes]\label{lem:toric-boxes}
    Let $B$ be a box of side less than $L/2$, and let $c$ be a set of edges or plaquettes.
    \begin{enumerate}[label=(\alph*)]
    \item\label{toric-boxes-a} Every closed set of edges in $B$ (that is, every collection of loops in $B$) is the boundary of a set of plaquettes in $B$ and thus a valid syndrome. 
    \item\label{toric-boxes-b} Every closed set of plaquettes in $B$ is the boundary of a set of cubes in $B$.
    \item\label{toric-boxes-c} If $c$ is a nonempty connected set of $a<L/2$ edges or plaquettes, then $B(c)$ has side length at most $a$. If, in addition,  $c$ is a closed set of edges, this bound improves to $a/2$.
    \item\label{toric-boxes-d} If $c$ is a connected closed set of edges contained in a box of side length less than $L/2$, then there is a minimum-weight filling of $c$ supported in $B(c)$.
    \end{enumerate}
\end{lemma}

\begin{proof}
Parts~\cref{toric-boxes-a,toric-boxes-b} follow immediately by observing that $B$ is contractible, so has trivial homology~\cite{Hat02}. For~\cref{toric-boxes-c}, recall that adjacent edges share a vertex, while adjacent plaquettes share an edge or belong to the boundary of a common cube. Adding an edge or plaquette to a connected set therefore increases its extent in each coordinate direction by at most one, so $c$ lies in a box of side length at most $a$. If $c$ contains only edges, then it is a closed loop and must double back on itself, so its extent is at most $a/2$.

For~\cref{toric-boxes-d}, we construct a map $f$ that folds the lattice $\mathbb{Z}_L^4$ into $B(c)$. This map takes any filling of $c$ to a filling contained in $B(c)$, without increasing its size. Shifting the coordinates, we may assume that $B(c)=I_1\times\dots\times I_4$, where $I_i=\{0,\dots,r_i\}$ and $r_i<L/2$. Let $m=\lfloor L/2\rfloor$, and for each coordinate direction $i$, define a map $f_i\colon\mathbb{Z}_L\to I_i$ by leaving $I_i$ fixed, reflecting the opposite interval $m+I_i$ onto $I_i$ via $f_i(m+x)=r_i-x$ for $x\in I_i$, and collapsing the two intervening arcs onto the respective endpoints of $I_i$ (see~\cref{fig:toric-folding}(a)). Since neighbouring vertices are mapped to equal or neighbouring vertices, the coordinatewise map $f(x)\coloneqq(f_1(x_1),\dots,f_4(x_4))$ maps every cell of the lattice onto a cell in $B(c)$ of equal or lower dimension.

Regarding sets of cells as chains over $\F_2$, we extend $f$ linearly to chains by sending cells whose dimension decreases to zero. To see that $f$ is a chain map, consider its action on the boundary of a single cell. If the dimension of the cell is preserved, its boundary faces are mapped bijectively onto those of its image. If the cell collapses in some coordinate direction, the two opposite faces perpendicular to this direction have identical images and hence cancel modulo two, while all other faces collapse. Thus $f(\partial F)=\partial f(F)$ for every chain $F$. Moreover, $|f(F)|\leq|F|$, since cells may collapse or their images may cancel modulo two, as illustrated in~\cref{fig:toric-folding}(b,c).

Now let $F$ be a set of plaquettes of minimal size with $\partial F=c$, which exists by~\cref{toric-boxes-a}. Since $f$ fixes every cell in $B(c)$, the chain $F'\coloneqq f(F)$ satisfies
\begin{equation*}
    \partial F'=f(\partial F)=f(c)=c,\qquad \text{and}\qquad |F'|\leq|F|.
\end{equation*}
Thus $F'$ is a filling of $c$ supported in $B(c)$, and by the minimality of $F$ it is also of minimum weight.
\end{proof}

We first use~\cref{lem:toric-boxes} to establish check soundness. Although this property follows from the local topological order of the toric code~\cite{BHM10,Bravyi2011,MZ13} via~\cite[Proposition~17]{YL25}, the proof using boxes is short, and we include it here for completeness.

\begin{lemma}[Check soundness of the toric code]\label{lem:toric-soundness}
The toric code has check soundness with $d_c=L/2$ and $f(m)= 16m^4$, that is, every stabiliser of weight $m<L/2$ is a product of at most $16m^4$ checks.
\end{lemma}

\begin{proof}
We follow the argument of~\cite[Proposition~17]{YL25}, using boxes in place of balls. Since the toric code is a CSS code, every stabiliser $S\in\cS$ can be written as the product $S_XS_Z$ of an $X$-type and a $Z$-type stabiliser. If $S$ has weight $m$, then both $S_X$ and $S_Z$ have weight at most $m$. Let $c_1,c_2,\dots$ be the connected components of the support of $S_Z$, with $a_i$ plaquettes each. Since distinct components do not share an edge and $\partial S_Z=0$, every component $c_i$ is itself closed. By~\cref{lem:toric-boxes}\cref{toric-boxes-c}, the box $B(c_i)$ has side length at most $a_i<L/2$, so the corresponding $Z$-type operator is a product of checks within $B(c_i)$ by~\cref{lem:toric-boxes}\cref{toric-boxes-b}. This box contains at most $4a_i^3(a_i+1)\leq 8a_i^4$ cubes. Since $\sum_i a_i\leq m$, the operator $S_Z$ is a product of at most $8m^4$ checks, and the same holds for $S_X$ by duality.
\end{proof}

\subsection{Decoder and bad syndromes}\label{sec:toric-decoder}

Following~\cite{AHHH10}, we construct a decoder that corrects each connected component of the syndrome independently, using membranes of minimum weight. For small components $c$, \cref{lem:toric-boxes} ensures that these correction operators can be chosen to lie entirely within $B(c)$.

\begin{figure}
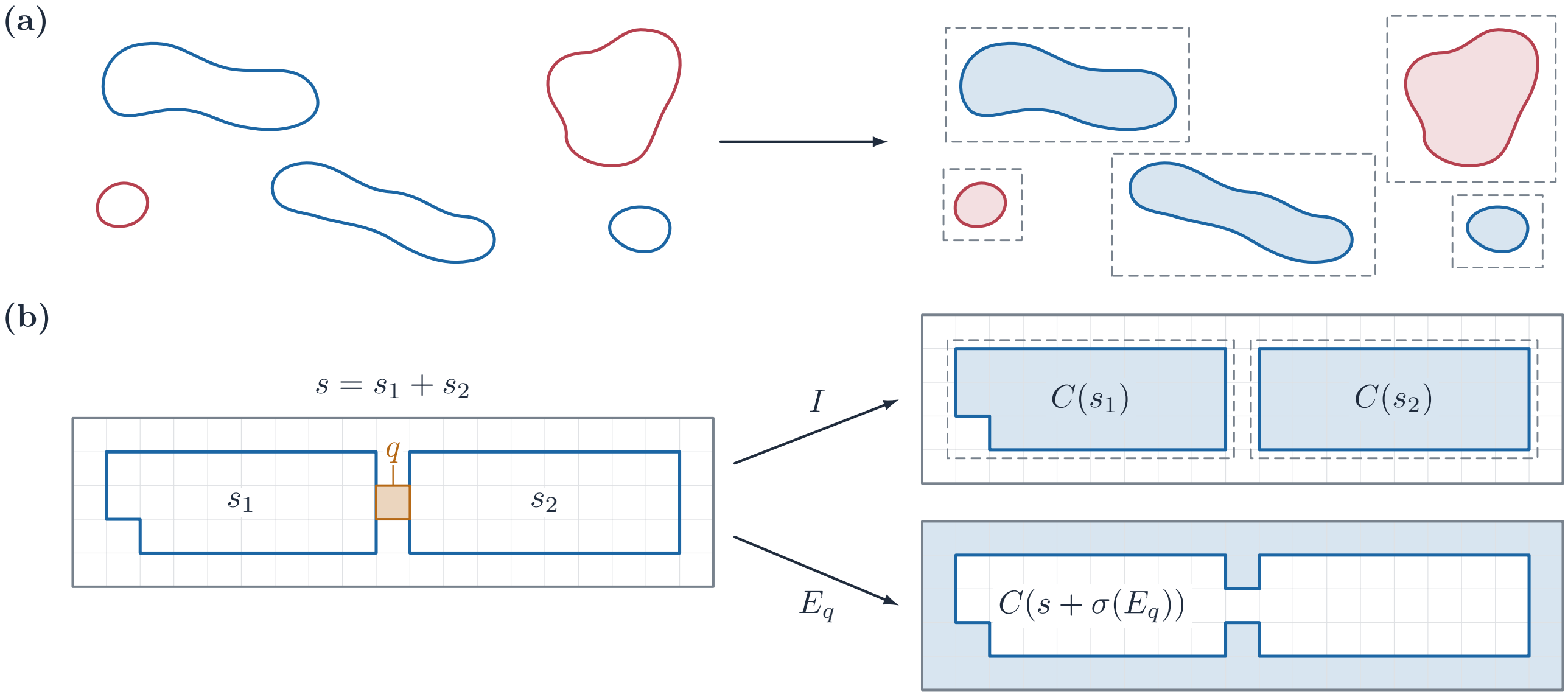

\centering
\figurefile{Figures/toric-decoder-merge.tikz}{The decoder for the toric code}
\caption{\textbf{Box decoder.} The decoder of~\cref{def:toric-decoder}. \textbf{(a)} For a syndrome composed only of small loops, each connected component is corrected independently by a membrane operator supported within its surrounding box of side length less than $L/2$. \textbf{(b)} For a syndrome containing one or more loops of size $\geq\lambda L$, where $\lambda=1/4$, a single-qubit error $E_q$ can merge two connected components, causing the new decoder correction to differ from $E_qC(s)$ by a non-trivial logical operator.}\label{fig:toric-decoder}
\end{figure}

\begin{definition}[Decoder for the toric code]\label{def:toric-decoder}
For each valid set $c$ of edges, fix a $Z$-type operator $F_Z(c)$ of minimum weight with syndrome $c$, which we call its \emph{filling}. If $c$ is connected and lies in a box of side length less than $L/2$, we choose $F_Z(c)$ to be supported in $B(c)$, as is possible by~\cref{lem:toric-boxes}\cref{toric-boxes-d}.

For a valid $X$-type syndrome $s_X$, let $c_1,\dots,c_l$ be its connected components that are contained in boxes of side length less than $L/2$. Each $c_i$ is valid by itself, so the remaining syndrome $\bar{s}_X\coloneqq s_X+\sum_i c_i$ is also valid. We define the decoder correction to be $C_Z(s_X)\coloneqq F_Z(\bar{s}_X)\prod_{i=1}^l F_Z(c_i)$. The $X$-type correction $C_X(s_Z)$ is defined analogously on the dual lattice, and the correction for a valid syndrome $s=(s_X,s_Z)$ is $C(s)\coloneqq C_X(s_Z)C_Z(s_X)$.
\end{definition}

For each small component $c_i$, the filling $F_Z(c_i)$ is contained within the box $B(c_i)$ and is thus insensitive to the global topology of the lattice. Moreover, any two such fillings can differ only by stabilisers. When $\bar{s}_X\neq0$, such locality is no longer guaranteed, and small changes in the syndrome may change the logical correction implemented by the decoder. In fact, since a single-qubit error may merge several nearby components, we require a more conservative size threshold to ensure that their fillings before and after the error fit within a common contractible box. This motivates the following definition of bad syndromes.

\begin{definition}[Bad syndromes for the toric code]\label{def:toric-bad}
For the four-dimensional toric code, a valid syndrome $s$ is \emph{bad} if $s_X$ has a connected component with at least $\lambda L$ edges, where $\lambda=1/4$, or if $s_Z$ has such a component on the dual lattice. Otherwise $s$ is called \emph{good}.
\end{definition}

For good syndromes, $\bar{s}_X=\bar{s}_Z=0$, so the decoder reduces to independent fillings of the connected components in their respective boxes.

\subsection{Witnesses and stability}\label{sec:toric-witnesses}

We now verify properties~\cref{H1,H2} of~\cref{prop:decoding-errors} for the four-dimensional toric code.

By~\cref{def:toric-bad}, every bad syndrome contains a connected component of violated checks of size at least $\lambda L$. This almost provides the connected witness required by~\cref{H1}, except that connectivity of syndrome components is defined using adjacent edges in the lattice, rather than adjacency in the check graph $\gC$. The following lemma shows how to convert such a component into a witness by adding checks.

\begin{lemma}[Witnesses for bad syndromes in the toric code]\label{lem:toric-witnesses}
    Under the definition of bad syndromes given in~\cref{def:toric-bad}, property~\cref{H1} holds for the 4D toric code with $R=L$, $r=\lambda$, and $\eta=1/2$.
\end{lemma}

\begin{proof}
Let $s_{\mathrm{b}}$ be a bad syndrome. By duality, we may assume that $s_X$ has a connected component $Y_0$ consisting of at least $\lambda L$ violated edges. If $Y_0$ were connected in the check graph $\gC$, it would already serve as a witness in the sense of~\cref{H1}. However, since the connectivity of $Y_0$ is defined via the vertices of $\mathbb{Z}_L^4$, rather than by the connectivity of $\gC$, this need not be the case. In particular, two collinear edges of $Y_0$ meeting at a common vertex $v$ need not be connected in $\gC$. At each such vertex, we add one edge in another coordinate direction, whose check is adjacent in $\gC$ to both original checks. The resulting set $Y$ is connected in $\gC$. At most one check is added per vertex of $Y_0$, and $Y_0$ has at most $|Y_0|$ vertices. Hence $|Y_0|\leq|Y|\leq 2|Y_0|$, so that $|Y|\geq\lambda L=rR$ and $N_Y(s_{\mathrm{b}})\geq|Y_0|\geq|Y|/2=\eta|Y|$, as required. 
\end{proof}

A single-qubit error can modify a syndrome by merging or splitting its connected components. We now show that, for any good syndrome, the fillings of these new components remain confined to a common contractible box, ensuring that they can be corrected by the decoder without a logical error. 

\begin{lemma}[Single-qubit stability for the toric code]\label{lem:toric-robust}
    Under~\cref{def:toric-bad}, all 1-unstable syndromes are bad.
\end{lemma}

\begin{proof}
    We show the contrapositive by establishing that every good syndrome is stable under single-qubit errors. Let $s=(s_X,s_Z)$ be a good syndrome and $E=E_XE_Z$ a single-qubit Pauli operator, up to a phase. Since the decoder treats the two CSS sectors separately, it suffices by duality to consider $s_X$ and a $Z$-type error $E_Z$ acting on a plaquette $q$. Since $s$ is good, each connected component $c_i$ of $s_X$ has a filling $F_Z(c_i)$ supported in a box $B(c_i)$ of side length at most $\lambda L/2$, and the decoder correction is given by $C_Z(s_X)=\prod_i F_Z(c_i)$. The error $E_Z$ can merge or split the components that share a vertex with $q$, while all other components are unchanged. The affected components, together with $q$, lie in a common box $B'$ of side length at most $1+\lambda L<L/2$. Hence the operator $C_Z(s_X+\sigma(E_Z))^\dagger E_ZC_Z(s_X)$ is supported in $B'$, since the corrections of all unaffected components cancel. Moreover, it has zero syndrome, so by~\cref{lem:toric-boxes}\cref{toric-boxes-b} it belongs to $\CS$, as required.
\end{proof}

\subsection{Contour hypotheses}\label{sec:toric-contours}

We next verify properties~\cref{H3,H4}, which are required for the contour expansion of~\cref{sec:contour}.

Property~\cref{H3} informally says that small stabilisers are products of few checks, and that balls in the cell graph of the contour expansion (\cref{sec:contours}) do not grow too quickly. Having established check soundness, it remains to define an appropriate cell graph such that the second condition holds. To this end, we use the following partition of the Tanner graph.

\begin{definition}[Cells for the toric code]\label{def:toric-cells}
For each vertex $v$ of the lattice, define the cell $C_v$ at $v$ to consist of the four edges, six plaquettes and four cubes whose lowest corner is $v$. Two distinct cells $C_v$ and $C_{v'}$ are adjacent if their vertices differ by at most one in every coordinate, modulo $L$. 
\end{definition}

Equivalently, an edge, plaquette or cube with centre $x$ belongs to the cell of the vertex $\lfloor x\rfloor$, where the integer part is taken in each coordinate. Two distinct cells $C_v$ and $C_{v'}$ are adjacent if the unit hypercubes based at $v$ and $v'$ share a vertex, and the distance between two cells is the largest coordinate difference of their vertices.

\begin{lemma}[Cell graph and check soundness~\cref{H3}]\label{lem:toric-contours}
With the cells of~\cref{def:toric-cells}, property~\cref{H3} holds for the 4D toric code whenever $q_*m_*<L/2$, with $q_*=14$, $\widehat{D}=80$, $d_c=L/2$, and
\begin{equation}\label{eq:toric-contour-constants}
f(m)=  16m^4,\qquad p(m)=2f(q_*m).
\end{equation}
\end{lemma}

\begin{proof}
We first check that these are cells in the sense of~\cref{sec:contours}. Each cell contains $q_*=14$ vertices of the Tanner graph $\gT$ and is connected in it, since every pair of its four edges belongs to a common plaquette, and each of its cubes contains plaquettes of the cell. By construction, each check acts only on qubits in its own cell or in adjacent cells. Every cell has $\widehat{D}=3^4-1=80$ neighbours.

In~\cref{lem:toric-soundness} we showed that the 4D toric code has check soundness with $d_c=L/2$ and $f(m)=16m^4$, and the function $p(m)=2f(q_*m)$ is nondecreasing and at least one. A ball of radius $p(m)$ in the cell graph contains at most $(2p(m)+1)^4$ cells. This is a polynomial in $m$, and hence at most $\ee^{c_bm}$ for a constant $c_b$ that does not depend on $L$. Finally, $d=L^2$, so $q_*m_*<L/2=\min\{d,d_c\}$ as required.
\end{proof}

We verify property~\cref{H4} in the form of alternative~\cref{H4ii}, which concerns the initial syndrome $s_0^\gamma$ of a small contour $\gamma$, that is, the checks in the cells of $\gamma$ that are violated at imaginary time $\tau=0$ (\cref{sec:contours}). Informally, this condition requires that this syndrome can be removed by an operator acting close to the contour. For the toric code, the decoder of~\cref{def:toric-decoder} provides such an operator: the syndrome consists of short loops, and each such loop can be removed by an operator inside its surrounding box.

\begin{lemma}[Local representability of small contours]\label{lem:toric-labels}
Let $q_*m_*<L/2$, and let $\gamma\in\cK$ be a small contour for the cells of~\cref{def:toric-cells}. Then its initial syndrome $s_0^\gamma$ is valid, and the correction $C(s_0^\gamma)$ acts only on qubits in cells within distance $q_*m_\gamma\leq p(m_\gamma)$ of $\widehat{\gamma}$. In particular, alternative~\cref{H4ii} holds with $E_\gamma=C(s_0^\gamma)$, where $C$ is the decoder of~\cref{def:toric-decoder}.
\end{lemma}

\begin{proof}
Let $\gamma$ be a contour with $m_\gamma<m_*$ of a periodic history with valid initial syndrome $s_0$. By duality, it suffices to consider the violated $X$-type checks. Since edges sharing a vertex belong to equal or adjacent cells, $s_{0,X}^\gamma$ is a union of connected components of $s_{0,X}$, each of which is closed. Moreover, since $s_{0,X}^\gamma$ is supported in the spatial projection $\widehat{\gamma}$, it contains at most $q_*|\widehat{\gamma}|\leq q_*m_\gamma<L/2$ violated checks. Hence each of its connected components $c$ lies in a box $B(c)$ of side length at most $|c|/2<L/4$. Each such component is valid by itself, and the decoder corrects it by its filling $F(c)$ supported in $B(c)$, by~\cref{lem:toric-boxes}\cref{toric-boxes-a} and~\cref{def:toric-decoder}. Hence $s_0^\gamma$ is valid and $C(s_0^\gamma)$ is the product of these fillings and their dual counterparts. Every plaquette in $B(c)$ lies in a cell within distance $|c|\leq q_*m_\gamma\leq p(m_\gamma)$ of the cell of an edge of $c$, which belongs to $\widehat{\gamma}$.
\end{proof}

\subsection{Proof of \texorpdfstring{\cref{thm:main}}{the main theorem} for the toric code}\label{sec:toric-proof}

We now apply~\cref{thm:uniform} with $R=L$. Properties~\cref{H1,H2} follow from~\cref{lem:toric-witnesses,lem:toric-robust}, with witness constants $r=1/4$ and $\eta=1/2$, while properties~\cref{H3,H4} hold by~\cref{lem:toric-contours,lem:toric-labels}. Furthermore, $R=L\geq C_R\log n$ for any fixed $C_R$ and all sufficiently large $L$. We choose $C_R=\max\{4,12/r\}=48$, so that $C_Rr=12$ and hence $cR=(r-1/C_R)R\geq11\log n$ for all sufficiently large $L$, as required in the analysis of the CKG dynamics in~\cref{sec:ckg}. Thus~\cref{thm:uniform} proves~\cref{thm:main} for the four-dimensional toric code.

\section{Linearly confined qLDPC codes with linear check soundness}\label{sec:ldpc}

In this section, we verify properties~\crefrange{H1}{H4} for linearly confined qLDPC codes with linear check soundness, thereby completing the proof of~\cref{thm:main} for this class via~\cref{thm:uniform}.

The mechanism underlying self-correction in linearly confined qLDPC codes is conceptually similar to that of the 4D toric code. Recall that the loop excitations of the toric code carry a string tension, so that the energy cost of a membrane error is proportional to the size of its boundary. On an expander graph, however, the boundary of a sufficiently small region is comparable in size to its volume. Linear confinement can be understood as a quantum analogue of this property, with the volume of an error measured by its weight modulo stabilisers. Recall from~\cref{sec:main} that the reduced weight of a Pauli error $E$ is defined as $|E|_\red=\min_{S\in\cS}|ES|$. A qLDPC code is said to have linear confinement if there exists a constant $\alpha>0$, independent of the system size, such that every Pauli operator $E$ with $|E|_\red\leq\ell$ satisfies $|\sigma(E)|\geq\alpha|E|_\red$, where $\ell$ is the confinement radius. In the unperturbed Hamiltonian, the energy cost of an error is thus at least proportional to its reduced weight, up to the confinement radius $\ell$. 

Consequently, although thermal fluctuations in linearly confined codes can create many small, disconnected errors, the formation of large connected error clusters is energetically unfavourable. By adapting the argument of~\cite{Zhao26} to general stabiliser codes, we show that implementing a non-trivial logical operator through a sequence of local errors requires the accumulation of $\Omega(\ell)$ violated checks within a connected region of size $O(\ell)$. At sufficiently low temperatures, the energetic cost of forming such configurations outweighs the associated entropic gain, thereby protecting the encoded information.

Throughout this section, we assume that conditions~\crefrange{ldpc-i}{ldpc-iii} from~\cref{sec:main} are satisfied. In particular, the confinement radius $\ell$ grows at least logarithmically with $n$, i.e. $\ell\geq C_R\log n$, where $C_R=\max\{4,48/\alpha\}$. We further assume that $n$ is sufficiently large that $\ell>4w/\alpha$, where $w$ is the maximum degree of the Tanner graph. Since~\cref{thm:uniform} deals separately with the finitely many codes not satisfying this condition, this is sufficient to prove~\cref{thm:main}.

\subsection{Clusters and the local energy barrier}\label{sec:ldpc-barrier}

To quantify the clustering of local errors discussed above, we use the closeness weight~\cite{QVRC21,Zhao26}. Recall from~\cref{sec:stabiliser} that we conventionally identify a syndrome $s$ with the set of checks that it violates, so the number of checks of $s$ violated in a set $K$ is given by $N_K(s)=|s\cap K|$.

\begin{definition}[Closeness weight~\protect\cite{Zhao26}]\label{def:closeness}
The \emph{closeness weight} of a syndrome $s$ is
\begin{equation}\label{eq:closeness}
    \cl(s)\coloneqq\max_{K\,:\,|K|\leq 2w\ell}N_K(s),
\end{equation}
where the maximum runs over sets $K$ connected in the check graph $\gC$.
\end{definition}

\begin{figure}
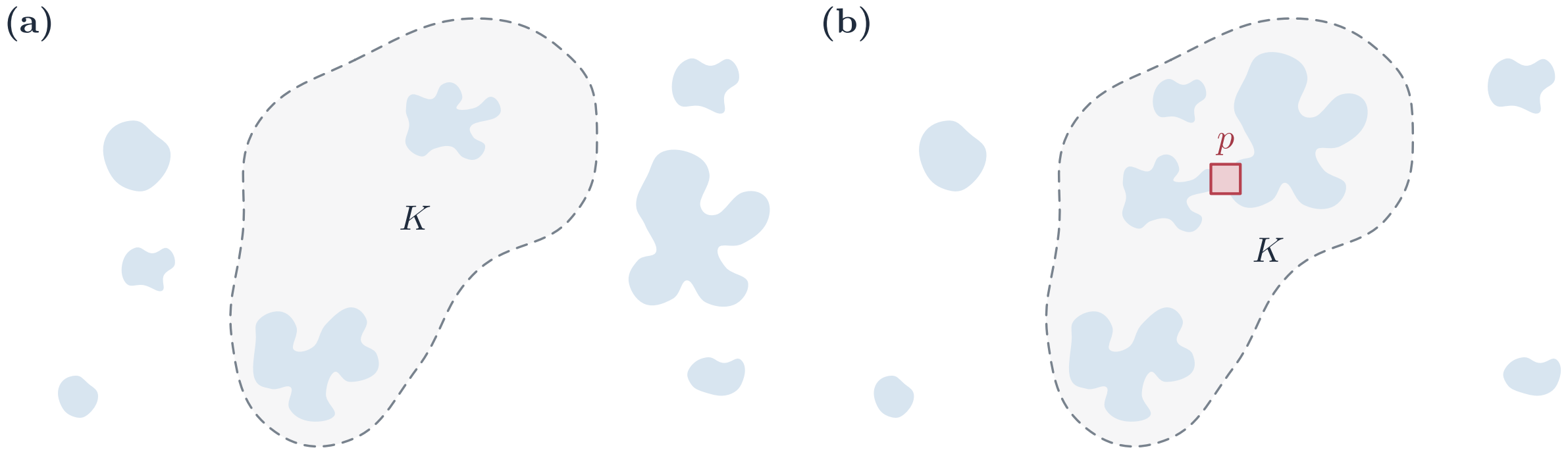

\centering
\figurefile{Figures/qldpc-closeness-weight.tikz}{The qLDPC decoder}
\caption{\textbf{Clusters of errors.} The closeness weight of a syndrome $s$ measures the maximal number of violated checks of $s$ that can be contained in a connected set $K$ of size at most $2w\ell$. $s$ is unstable to single-qubit errors $p$ only if it exhibits a sufficiently large concentration of violated checks within such a region.}
\label{fig:ldpc-closeness}
\end{figure}

The closeness weight was introduced in~\cite{QVRC21} as a counterpart of the quantity $\mathrm{MaxConn}_\alpha$ of~\cite{FGL18}. Whereas the latter maximises the size of a connected set subject to a lower bound on the fraction of its checks that are violated, the closeness weight maximises the number of such checks subject to an upper bound on the size of the set. We use the variant introduced in~\cite{Zhao26}, in which the maximisation is over connected sets of at most, rather than exactly, a given size.

A large closeness weight indicates the presence of a concentration of excitations of the kind required to implement a logical error. To establish self-correction, we will show that the decoder is stable under local errors acting on syndromes of small closeness weight, while syndromes of large closeness weight are exponentially suppressed at low temperatures. We accordingly distinguish between good and bad syndromes using a threshold on the closeness weight, chosen to ensure stability of the decoder.

\begin{definition}[Bad syndromes for qLDPC codes]\label{def:ldpc-bad}
A valid syndrome $s$ is \emph{bad} if $\cl(s)>\alpha\ell/4$, and \emph{good} otherwise.
\end{definition}

We record two elementary properties of the closeness weight that will be useful below. First, since $N_K(s+s')\leq N_K(s)+N_K(s')$ for every set $K$, the closeness weight is subadditive,
\begin{equation}\label{eq:closeness-subadditive}
    \cl(s+s')\leq\cl(s)+\cl(s').
\end{equation}
Secondly, since each qubit participates in at most $w$ checks, we have $\cl(\sigma(p))\leq|\sigma(p)|\leq w$ for every single-qubit Pauli operator $p$.

To relate the closeness weight of a syndrome to the structure of the underlying error, we introduce the notions of clusters and fragmented operators. We call a Pauli operator $F$ a \emph{cluster} if its support is nonempty and connected in the qubit graph $\gQ$, and it has weight $|F|=|F|_\red\leq\ell$. By linear confinement, every cluster satisfies
\begin{equation}\label{eq:cluster-syndrome}
    |\sigma(F)|\geq\alpha|F|>0.
\end{equation}
We further call a Pauli operator \emph{fragmented} if every connected component of its support contains at most $\ell$ qubits. The following lemma shows that every fragmented operator is stabiliser-equivalent to a product of clusters with pairwise disjoint syndromes, and hence that no such operator can implement a non-trivial logical operation.

\begin{lemma}[Cluster decomposition]\label{lem:ldpc-clusters}
Let $\mathcal{A}$ be the set of Pauli operators that are stabiliser-equivalent to a fragmented operator.
Every $E\in\mathcal{A}$ satisfies
\begin{equation}\label{eq:cluster-decomposition}
    E\in\CS F_1\cdots F_k
\end{equation}
for some $k\geq 0$ and some clusters $F_1,\dots,F_k$ with pairwise disjoint syndromes, so that $\sigma(E)$ is the disjoint union of $\sigma(F_1),\dots,\sigma(F_k)$. In particular, every $E\in\mathcal{A}$ with $\sigma(E)=0$ lies in $\CS$.
\end{lemma}

\begin{proof}
Since $E\in\mathcal{A}$, there exists a fragmented operator $G\in\CS E$. Let $G_1,\dots,G_a$ be the restrictions of $G$ to the connected components of its support. By the definition of $\gQ$, no check acts on two distinct components, so the syndromes $\sigma(G_b)$ are pairwise disjoint, with union $\sigma(G)=\sigma(E)$. 

For each $G_b$, choose an operator $G_b'\in\CS G_b$ of minimum weight, so that $\sigma(G_b')=\sigma(G_b)$ and $|G_b'|=|G_b|_\red\leq\ell$. The support of $G_b'$ need not be connected, so let $F_1,\dots,F_k$ be the restrictions of the operators $G_1',\dots,G_a'$ to the connected components of their respective supports. Each $F_j$ is of minimum weight in its stabiliser coset, since otherwise replacing it by a lighter representative would contradict the minimality of the corresponding $G_b'$. Thus the $F_j$ are clusters.

The restrictions of each $G_b'$ to the connected components of its support have pairwise disjoint syndromes, with union $\sigma(G_b')=\sigma(G_b)$. Since the syndromes of the different $G_b$ are themselves disjoint, this proves~\cref{eq:cluster-decomposition} and the asserted disjointness of the cluster syndromes. Finally, since every cluster has a nonempty syndrome by~\cref{eq:cluster-syndrome}, we have $\sigma(E)=0$ only if $k=0$, in which case $E\in\CS$.
\end{proof}

While linear confinement immediately implies a lower bound on the ordinary energy barrier, our argument requires a stronger, local statement: the excitations must accumulate within a connected region of bounded size. To establish this, we exploit two consequences of~\cref{lem:ldpc-clusters}. First, although the cluster supports may overlap, their syndromes are pairwise disjoint, so the excitation energies associated with the individual clusters are additive. Second, no operator that is stabiliser-equivalent to a fragmented operator can implement a non-trivial logical operator. Thus, along any sequence of local errors implementing such an operator, the accumulated error must cease to be stabiliser-equivalent to a fragmented operator. By examining the first step at which this occurs, we establish the following local energy barrier, using an argument inspired by that of Bravyi and Haah~\cite{BH11} for the cubic code.

\begin{lemma}[Local energy barrier]\label{lem:ldpc-barrier}
Let $p_1,\dots,p_m$ be single-qubit Pauli operators, and let $E_0=I$ and $E_i=p_iE_{i-1}$ for $1\leq i\leq m$. If $E_m$ is a non-trivial logical operator, then $\cl(\sigma(E_i))\geq\alpha\ell$ for some $0\leq i<m$.
\end{lemma}

\begin{proof}
We follow the accumulated error $E_i$ for as long as it lies in the set $\mathcal{A}$ of Pauli operators that are stabiliser-equivalent to a fragmented operator, and examine the first step at which this fails. Since $E_0\in\mathcal{A}$ and $E_m\notin\mathcal{A}$ by~\cref{lem:ldpc-clusters}, there is a smallest index $i<m$ such that $E_{i+1}\notin\mathcal{A}$. Write $E=E_i$ and $p=p_{i+1}$, so that $E\in\mathcal{A}$ but $pE\notin\mathcal{A}$, and let $q$ be the qubit on which $p$ acts.

By~\cref{lem:ldpc-clusters}, we have $pE\in\CS pF_1\cdots F_k$ for some clusters $F_1,\dots,F_k$ with pairwise disjoint syndromes. Since $pE\notin\mathcal{A}$, the union $Q=\{q\}\cup\bigcup_{j=1}^k\supp F_j$ has a connected component containing more than $\ell$ qubits. Within this component, we construct a connected union $A$ by adding pieces from $\{q\},\supp F_1,\dots,\supp F_k$ one at a time, stopping as soon as $|A|>\ell$. Since each piece contains at most $\ell$ qubits, we have $\ell<|A|\leq2\ell$. Let $J$ index the selected clusters $F_j$ whose supports are included in this union, and let $K$ be the set of checks acting on qubits of $A$. Since $A$ is connected in the qubit graph, $K$ is connected in the check graph and $|K|\leq w|A|\leq2w\ell$.

It remains to show that $\cl(\sigma(E))\geq\alpha\ell$. Since the selected clusters are supported on $A$, their syndromes are contained in $K$. Moreover, these syndromes are pairwise disjoint, and hence
\begin{equation*}
    \cl(\sigma(E))\geq N_K(\sigma(E)) \geq \sum_{j\in J} |\sigma(F_j)| \geq \alpha \sum_{j\in J} |F_j| \geq \alpha(|A|-1) \geq \alpha \ell,
\end{equation*}
where we used~\cref{eq:cluster-syndrome} and the fact that $A$ consists of the supports of the selected clusters and possibly the single qubit $q$.
\end{proof}

\subsection{Decoder}\label{sec:ldpc-decoder}

\begin{figure}
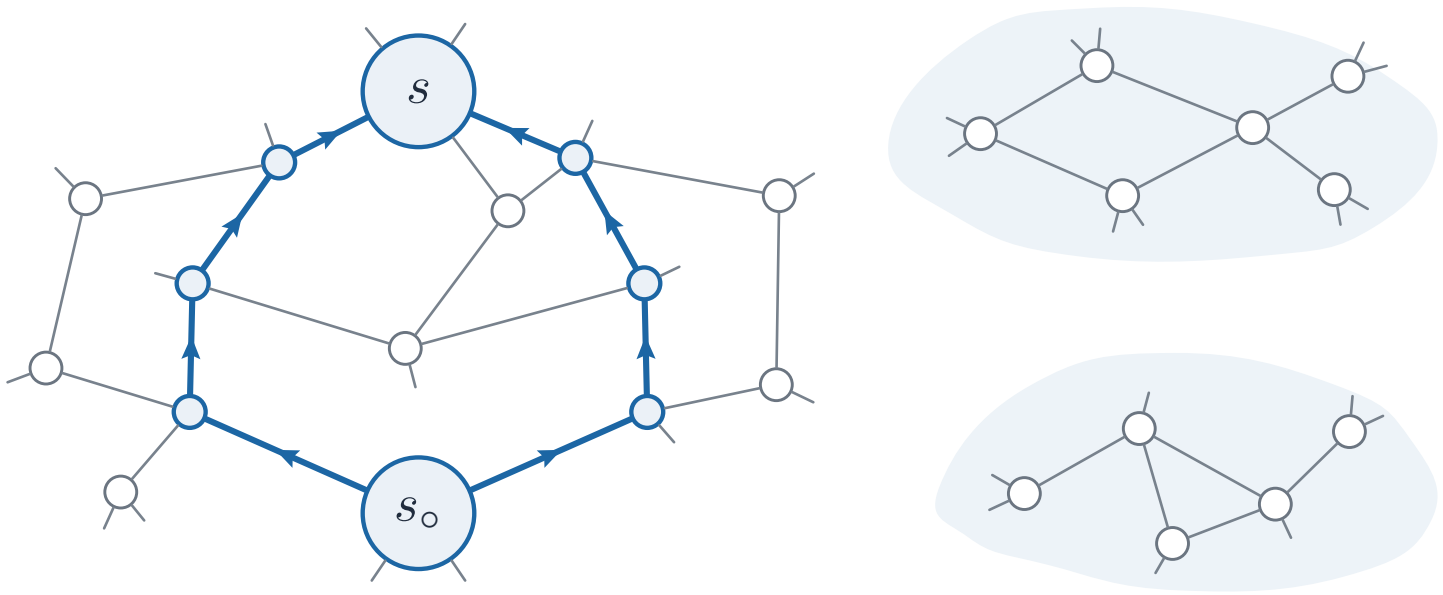

\centering
\figurefile{Figures/qldpc-syndrome-graph.tikz}{The qLDPC decoder}
\caption{\textbf{Decoding graph.} Schematic illustration of the syndrome graph $\mathsf{G}$, whose vertices are valid syndromes with $\cl(s)<\alpha\ell/2$. To define the decoder correction of a syndrome $s$, we choose a walk from the root $s_\circ$ of its connected component to $s$. By~\cref{lem:holonomy}, the correction is independent of the chosen walk, modulo stabilisers. The shaded regions represent other connected components of $\mathsf{G}$.}
\label{fig:ldpc-decoder}
\end{figure}

Following~\cite[Appendix~B.2]{Zhao26}, we now construct a decoder using a suitable graph of syndromes. The idea is to choose a correction for one syndrome in each connected component of this graph, and to extend this choice to the remaining syndromes along paths of single-qubit errors. The local energy barrier ensures that the resulting corrections are independent of the choice of path, modulo stabilisers. Note that we require only the existence of such a decoder and do not address its efficiency.

Let $\mathsf{G}$ be the graph whose vertices are the valid syndromes $s$ with $\cl(s)<\alpha\ell/2$, and in which, for every single-qubit Pauli operator $p$, the vertices $s$ and $s+\sigma(p)$ are joined by an edge labelled $p$. This graph may contain multi-edges and self-loops. The threshold $\alpha\ell/2$ is chosen so that the sum of two vertices has closeness weight below the barrier $\alpha\ell$ of~\cref{lem:ldpc-barrier}.
The following lemma shows that closed walks in $\mathsf{G}$ cannot give rise to logical errors, thereby ensuring that the decoder defined below is consistent.

\begin{lemma}[Trivial holonomy]\label{lem:holonomy}
For every closed walk in $\mathsf{G}$, the ordered product of its edge labels lies in $\CS$.
\end{lemma}

\begin{proof}
Let $s_0, s_1, \ldots, s_m=s_0$ be a closed walk of length $m$ with edge labels $p_1, \ldots, p_m$, and let $E_i$ be the accumulated Pauli error along this walk, so that $E_0=I$ and $E_i=p_i E_{i-1}$. By construction, $\sigma(E_i)=s_0+s_i$ is the sum of the syndromes of the first and of the $i^{\text{th}}$ vertices of the walk, and in particular $\sigma(E_m)=0$. Moreover, by subadditivity (\cref{eq:closeness-subadditive}), we have $\cl(\sigma(E_i))\leq\cl(s_0)+\cl(s_i)<\alpha\ell$ for every $i$, so by~\cref{lem:ldpc-barrier}, $E_m$ cannot be a non-trivial logical operator. Since $\sigma(E_m)=0$, it follows that $E_m\in\CS$.
\end{proof}

\begin{definition}[Decoder for qLDPC codes]\label{def:ldpc-decoder}
For every valid syndrome $s$, we define the correction $C(s)$ as follows.
\begin{enumerate}[leftmargin=2em]
    \item In each connected component of $\mathsf{G}$, choose a root $s_\circ$ and a Pauli operator $C(s_\circ)$ with syndrome $s_\circ$. For the component containing the zero syndrome, let $s_\circ=0$ and $C(0)=I$.
    \item For every vertex $s$ of $\mathsf{G}$, fix a walk from the root $s_\circ$ of its component to $s$, let $E_s$ be the ordered product of its edge labels, and set
    \begin{equation}\label{eq:ldpc-decoder}
    C(s) \coloneqq E_s C(s_\circ).
    \end{equation}
    \item If $s$ is not a vertex of $\mathsf{G}$, let $C(s)$ be an arbitrary fixed Pauli operator with syndrome $s$.\qedhere
\end{enumerate}
\end{definition}

In the second step, we have by construction that $\sigma(E_s)=s+s_\circ$, and hence $\sigma(C(s))=s$. Moreover, any two walks from $s_\circ$ to $s$ together form a closed walk, so it follows from~\cref{lem:holonomy} that the coset $\CS C(s)$ is independent of the chosen walk. The third step describes the failure of the decoder to correct errors on bad syndromes.

\subsection{Witnesses and stability}\label{sec:ldpc-witnesses}

We now use the decoder and the definition of bad syndromes to verify properties~\cref{H1,H2}. First, property~\cref{H1} requires the existence of a large connected set of checks of which a sufficiently large fraction are violated. For the present codes, this follows directly from the definition of bad syndromes in terms of the closeness weight.

\begin{lemma}[Witnesses for bad syndromes in qLDPC codes]\label{lem:ldpc-witnesses}
If we define bad syndromes according to~\cref{def:ldpc-bad}, property~\cref{H1} holds with $R=\ell$, $r=\alpha/4$, and $\eta=\alpha/(8w)$.
\end{lemma}

\begin{proof}
Let $s_{\mathrm{b}}$ be a bad syndrome. By the definition of the closeness weight (\cref{eq:closeness}), there is a set $K$ of checks, connected in the check graph $\gC$, with $|K|\leq 2w\ell$ and $N_K(s_{\mathrm{b}})>\alpha\ell/4$. Hence $|K|\geq N_K(s_{\mathrm{b}})>\alpha\ell/4=rR$, and $N_K(s_{\mathrm{b}})>\alpha\ell/4\geq\alpha|K|/(8w)=\eta|K|$.
\end{proof}

We now prove property~\cref{H2} for the decoder of~\cref{def:ldpc-decoder} and the bad syndromes defined according to~\cref{def:ldpc-bad}.

\begin{lemma}[Single-qubit stability for qLDPC codes]\label{lem:ldpc-robust}
Under~\cref{def:ldpc-bad}, a 1-unstable syndrome is bad.
\end{lemma}

\begin{proof}
We show the contrapositive, and establish that all good syndromes are stable to single-qubit errors. That is, for a good syndrome $s$ and a single-qubit Pauli operator $p$, we show that $C(s')^\dagger pC(s)\in\CS$, where $s'=s+\sigma(p)$. 

By~\cref{def:ldpc-bad}, $\cl(s)\leq\alpha\ell/4<\alpha\ell/2$, and by~\cref{eq:closeness-subadditive}, $\cl(s')\leq\alpha\ell/4+w<\alpha\ell/2$, where we used $\ell>4w/\alpha$. Both syndromes are therefore vertices of $\mathsf{G}$, joined by an edge labelled $p$. Let $s_\circ$ be the root of their common connected component, and let $E_s$ and $E_{s'}$ be as in~\cref{def:ldpc-decoder}. Then $C(s')^\dagger pC(s) = C(s_\circ)^\dagger E_{s'}^\dagger p E_s C(s_\circ)$, which is, up to conjugation by a Pauli operator, the product of the edge labels along a closed walk in $\mathsf{G}$, and thus lies in $\CS$ by~\cref{lem:holonomy}.
\end{proof}

\subsection{Check soundness and cells}\label{sec:ldpc-contours}

Property~\cref{H3} informally says that small stabilisers are products of few checks, and that the cell graph of the contour expansion (\cref{sec:contours}) does not grow too quickly.
The first part is linear check soundness, which holds by assumption~\cref{ldpc-ii} of~\cref{sec:main}. For the cells, we use the simplest choice allowed in~\cref{sec:contours}.

\begin{definition}[Cells for qLDPC codes]\label{def:ldpc-cells}
Each qubit and each check forms a cell of its own, and the cell graph is the Tanner graph $\gT$.
\end{definition}

\begin{lemma}[Cell graph and check soundness for qLDPC codes]\label{lem:ldpc-contours}
With the cells of~\cref{def:ldpc-cells}, property~\cref{H3} holds whenever $m_*<\min\{d,d_c\}$, with $q_*=1$, $\widehat{D}=w$, and
\begin{equation}\label{eq:ldpc-contour-constants}
f(m)=a_{\mathrm{s}} m,\qquad p(m)=2a_{\mathrm{s}} m,\qquad c_b=2a_{\mathrm{s}} \log(w+1).
\end{equation}
\end{lemma}

\begin{proof}
Every cell consists of a single vertex of $\gT$, so $q_*=1$, and the cell graph $\widehat{\cG}$ has maximal degree at most $\widehat{D}=w$. Linear check soundness gives $f(m)=a_{\mathrm{s}} m$, and $p(m)=2a_{\mathrm{s}} m$ satisfies $2f(q_* m)\leq p(m)$ and $p(m)\geq 1$ for $m\geq 1$, because $a_{\mathrm{s}}\geq 1$. A ball of radius $p(m)$ in a graph of maximal degree at most $w$ contains at most $\sum_{k=0}^{\lfloor p(m)\rfloor}w^k\leq(w+1)^{p(m)}=\ee^{c_bm}$ vertices. Since $q_*=1$, the last condition of~\cref{H3} is $m_*<\min\{d,d_c\}$.
\end{proof}

Property~\cref{H4} follows immediately from the linearity of $f(m)=a_{\mathrm{s}}m$, which establishes alternative~\cref{H4i}.

\subsection{Proof of \texorpdfstring{\cref{thm:main}}{the main theorem} for qLDPC codes}\label{sec:ldpc-proof}

Above, we have proven that all four hypotheses hold for sufficiently large $n$.
\cref{lem:ldpc-contours} requires that the small contour cutoff of~\cref{eq:mstar}, given by $m_*=\log((1+w)n^3)$, satisfies $m_*<\min\{d,d_c\}$; since $d>\ell$ and $C_R\geq 4$, assumption~\cref{ldpc-iii} gives $\min\{d,d_c\}\geq C_R\log n>m_*$, for all sufficiently large $n$, and the condition holds. Finally, we also need that $R\geq C_R\log n$, which for $R=\ell$ is again assumption~\cref{ldpc-iii}. Here $C_R=\max\{4,48/\alpha\}=\max\{4,12/r\}$, which gives $cR=(r-1/C_R)R\geq 11\log n$. Hence~\cref{thm:uniform} proves~\cref{thm:main} for qLDPC codes, with constants that depend only on $w$, $\alpha$ and $a_{\mathrm{s}}$.

\section*{Acknowledgements}
ASM acknowledges funding from a postdoctoral fellowship of the Danish Quantum Algorithm Academy (DQAA) under the Danish e-infrastructure Consortium (DeiC), with grant number 5260-00005B.

\paragraph{Use of generative AI.} The proofs presented in this work were developed from extensive discussions with ChatGPT 6.1 and 6.2 Astra. These models were also used to assist with the preparation of the figures and the editing of the manuscript. The authors take full responsibility for the content and correctness of the paper.

\begin{appendices}

\section{Properties of the CKG generator}\label{app:ckg}

In this appendix we prove~\cref{prop:ckg-properties}. 

\begingroup
\makeatletter
\let\c@theorem\c@thmt@dummyctr
\renewcommand{\thetheorem}{\theproposition}
\renewcommand{\theHtheorem}{\theHproposition}
\makeatother
\ckgproperties*
\endgroup

We briefly recall some relevant definitions for convenience. As in~\cref{def:ckg}, let $H\ket{i}=E_i\ket{i}$, $\beta\in(0,\infty)$, let $O$ be a Hermitian operator and let $O(t)=\ee^{\ii tH}O\ee^{-\ii tH}$ be its Heisenberg time-evolution. We write $\rho_\beta^{1/2}\ket{i}=r_i\ket{i}$, where $r_i=\ee^{-\beta E_i/2}/Z_\beta^{1/2}>0$, and $Z_\beta=\Tr\ee^{-\beta H}$. The Gaussian $f_\beta(t)=(2/\pi\beta^2)^{1/4}\ee^{-t^2/\beta^2}$ has Fourier transform $\widehat{f}_\beta(\omega)=(2\pi)^{-1/2}\int\dd t\, f_\beta(t)\ee^{-\ii\omega t}=(\beta^2/2\pi)^{1/4}\ee^{-\beta^2\omega^2/4}$, and the operator Fourier transform of $O(t)$ is $\widehat{O}(\omega)=(2\pi)^{-1/2}\int\dd t\, f_\beta(t)\,\ee^{-\ii\omega t}\,O(t)$. The corresponding jump operator is $J_\omega = \sqrt{\gamma_\beta(\omega)}\widehat{O}(\omega)$, and the CKG generator for $O$ is $\cM_O(\rho) = -\ii[B_O, \rho] + \cT_O(\rho) - \frac{1}{2}\{N_O, \rho\}$, where $N_O=\int\dd\omega\,J_\omega^\dagger J_\omega$, $\cT_O(\rho) \coloneqq \int\dd\omega\,J_\omega\rho J_\omega^\dagger$, and $\bra{i}B_O\ket{j}\coloneqq \frac{\ii}{2}\tanh(\beta \nu_{ij}/4)\bra{i}N_O\ket{j}$ with $\nu_{ij} = E_i - E_j$. Throughout this section we assume that the transition weights satisfy the detailed balance condition given in~\cref{eq:ckg-weight}, namely $\gamma_\beta(-\omega-1/\beta)=\ee^{\beta\omega+1/2}\gamma_\beta(\omega)$, and are such that the limit $\gamma_\infty(\nu)= \lim_{\beta\to\infty}\mathbb{E}_{g\sim\mathcal{N}(0, 1)}\gamma_\beta(\nu+g/\beta)$ of~\cref{eq:ckg-weight-limit} exists for every $\nu\in\R$. 
 
\paragraph{Jump operators.}  We first establish the properties of the jump operators that will be used throughout the proof.

\begin{lemma}[Jump operators]\label{lem:ckg-jumps}
\begin{enumerate}[label=(\roman*)]
\item\label{jumps-i} $\bra{i}\widehat{O}(\omega)\ket{j}=\widehat{f}_\beta(\omega-\nu_{ij})\bra{i}O\ket{j}$, and $\widehat{O}(\omega)^\dagger=\widehat{O}(-\omega)$.
\item\label{jumps-ii} \emph{Norm bounds.} $N_O\leq\|O\|^2 I$ and $\cT_O(I)=\int\dd\omega\,J_\omega J_\omega^\dagger\leq\|O\|^2 I$.
\item\label{jumps-iii} \emph{Pointwise detailed balance.} $J_\omega\,\rho_\beta^{1/2}=\rho_\beta^{1/2}\,J_{-\omega-1/\beta}^\dagger$ for every $\omega\in\R$.
\end{enumerate}
\end{lemma}

\begin{proof}
\cref{jumps-i} Since $\bra{i}O(t)\ket{j}=\ee^{\ii t\nu_{ij}}\bra{i}O\ket{j}$, this follows from the definition of the Fourier transform of $O$, \cref{eq:ckg-fourier}. The adjoint relation follows from the Hermiticity of $O(t)$ and the reality of $f_\beta$.

\cref{jumps-ii} Recall that Parseval's theorem for operator-valued functions states that the unweighted Fourier transform is unitary, that is $\int\dd\omega\,\|X(\omega)\|_2^2 = \int\dd t\,\|X(t)\|_2^2$, where $X(\omega) = (2\pi)^{-1/2}\int\dd t\,\ee^{-\ii\omega t}X(t)$. Hence, as $\gamma_\beta\leq1$ and $\int\dd t\,f_\beta(t)^2=1$, we have for every vector $\ket{\psi}$ that
\begin{equation*}
    \bra{\psi}N_O\ket{\psi} = \int\dd\omega\,\gamma_\beta(\omega) \|\widehat{O}(\omega)\psi\|^2
    \leq\int\dd\omega\,\|\widehat{O}(\omega)\psi\|^2
    =\int\dd t\,f_\beta(t)^2\|O(t)\psi\|^2
    \leq\|O\|^2\|\psi\|^2.
\end{equation*}
The same bound for $\int\dd\omega\, J_\omega J_\omega^\dagger$ follows from the adjoint relation in~\cref{jumps-i} after making the change of variable $\omega\mapsto-\omega$ in the integral.

\cref{jumps-iii}
Using $\gamma_\beta(-\omega-1/\beta) = \ee^{\beta\omega+1/2}\gamma_\beta(\omega)$, and $\widehat{O}(-\omega-1/\beta)^\dagger = \widehat{O}(\omega+1/\beta)$ by~\cref{jumps-i}, we have
\begin{align*}
\begin{split}
    \ee^{-\beta H/2} J_{-\omega-1/\beta}^\dagger ={}& \sqrt{\gamma_\beta(\omega)}\,\ee^{\beta\omega/2+1/4}\int\frac{\dd t}{\sqrt{2\pi}}\,f_\beta(t)\ee^{-\ii(\omega+1/\beta)t}\ee^{\ii H (t+\ii\beta/2)}O\ee^{-\ii H t}
\end{split}
\end{align*}
Shifting $t\mapsto t-\ii\beta/2$ and using $f_\beta(t-\ii\beta/2) = f_\beta(t)\ee^{\ii t/\beta+1/4}$, the right-hand side becomes $J_\omega\ee^{-\beta H/2}$, so after dividing both sides by $Z_\beta^{1/2}$ we arrive at the result.
\end{proof}

\paragraph{Detailed balance.} A linear map $\cN$ on operators satisfies \emph{KMS detailed balance} with respect to $\rho_\beta$~\cite{CKG23} (or $\rho_\beta$\emph{-detailed balance}) if $\cN\big(\rho_\beta^{1/2}X\rho_\beta^{1/2}\big)=\rho_\beta^{1/2}\cN^\dagger(X)\rho_\beta^{1/2}$ for every operator $X$, where $\cN^\dagger$ is the adjoint of $\cN$ with respect to the Hilbert-Schmidt inner product. If, in addition, $\Tr\cN(X)=0$ for every $X$, then $\cN^\dagger(I)=0$, and hence $\cN(\rho_\beta)=\rho_\beta^{1/2}\cN^\dagger(I)\rho_\beta^{1/2}=0$. The following proposition collects the detailed balance properties of the CKG construction.

\begin{proposition}[Detailed balance; cf.~{\cite[Lemma~II.1 and Proposition~II.1]{CKG23}} and~{\cite[Lemma~7.1]{RS24}}]\label{prop:ckg}
\leavevmode
\begin{enumerate}[label=(\roman*)]
\item\label{ckg-i} The transition part $\cT_O$ satisfies $\rho_\beta$-detailed balance.
\item\label{ckg-ii} Let $N$ and $B$ be Hermitian operators. The map $\cK(X)\coloneqq-\ii[B,X]-\frac{1}{2}\{N,X\}$ satisfies $\rho_\beta$-detailed balance if and only if there is $\lambda\in\R$ such that, for all $i,j$, $\bra{i} B\ket{j}=\frac{\ii}{2}\tanh(\beta\nu_{ij}/4)\bra{i}N\ket{j}+\lambda\delta_{ij}$.
\item\label{ckg-iii} $\cM_O$ is a Lindblad generator that satisfies $\rho_\beta$-detailed balance, and $\cM_O(\rho_\beta)=0$. In particular, $\cL_\beta(\rho_\beta)=0$.
\end{enumerate}
\end{proposition}

\begin{proof}
\cref{ckg-i} Taking adjoints in~\cref{lem:ckg-jumps}\cref{jumps-iii} gives $\rho_\beta^{1/2}J_\omega^\dagger=J_{-\omega-1/\beta}\,\rho_\beta^{1/2}$. Hence, by the change of variable $\omega\mapsto-\omega-1/\beta$,
\begin{equation*}
\cT_O\big(\rho_\beta^{1/2}X\rho_\beta^{1/2}\big)=\rho_\beta^{1/2}\left(\int\dd\omega\, J_{-\omega-1/\beta}^\dagger XJ_{-\omega-1/\beta}\right)\rho_\beta^{1/2}=\rho_\beta^{1/2}\,\cT_O^\dagger(X)\,\rho_\beta^{1/2},
\end{equation*}
since $\cT_O^\dagger(X)=\int\dd\omega\, J_\omega^\dagger XJ_\omega$.

\cref{ckg-ii} Let $A=\frac{1}{2}N+\ii B$, so that $\cK(X)=-AX-XA^\dagger$, with adjoint $\cK^\dagger(X)=-A^\dagger X-XA$. Writing $C=A\rho_\beta^{1/2}-\rho_\beta^{1/2}A^\dagger$, we have
\begin{equation*}
    \cK\big(\rho_\beta^{1/2}X\rho_\beta^{1/2}\big)-\rho_\beta^{1/2}\cK^\dagger(X)\rho_\beta^{1/2}=\rho_\beta^{1/2}XC-CX\rho_\beta^{1/2}.
\end{equation*}
Since $\rho_\beta$ is invertible, $\cK$ satisfies KMS detailed balance if and only if $X C\rho_\beta^{-1/2}=\rho_\beta^{-1/2}CX$ for every $X$. Taking $X=I$ shows that $C$ commutes with $\rho_\beta^{-1/2}$, so this condition is equivalent to $[X,\rho_\beta^{-1/2}C]=0$ for every $X$. By Schur's lemma, this holds if and only if $C=c\rho_\beta^{1/2}$ for some $c\in\mathbb{C}$. Since $N$ and $B$ are Hermitian, the matrix elements of $C$ are given by 
\begin{equation*}
\bra{i}C\ket{j} = c\,r_i\delta_{ij} = \frac{1}{2}\bra{i}N\ket{j}(r_j-r_i)+\ii\bra{i}B\ket{j}(r_i+r_j).
\end{equation*}
As $(r_j-r_i)/(r_i+r_j)=\tanh(\beta\nu_{ij}/4)$, the off-diagonal elements yield the claimed identities for $i\neq j$, and those with $i=j$ state that $\bra{i}B\ket{i}=-\ii c/2$ for all $i$. Since $B$ is Hermitian, this is the claim with $\lambda=-\ii c/2\in\R$.

\cref{ckg-iii} Since $N_O$ is Hermitian and $\tanh(\beta\nu_{ji}/4)=-\tanh(\beta\nu_{ij}/4)$ is odd, it follows that $B_O$ is Hermitian, and $\cM_O(X)=-\ii[B_O,X]+\int\dd\omega\, \big(J_\omega XJ_\omega^\dagger-\frac{1}{2}\{J_\omega^\dagger J_\omega,X\}\big)$ is of Lindblad form. Moreover, $B_O$ is the operator $B$ of~\cref{ckg-ii} for $N=N_O$ and $\lambda=0$, so that $\cM_O$ satisfies detailed balance by~\cref{ckg-i} and~\cref{ckg-ii}. Since $\Tr\cT_O(X)=\Tr(N_OX)=\frac{1}{2}\Tr\{N_O,X\}$ and commutators are traceless, $\Tr\cM_O(X)=0$ for every $X$, so that $\cM_O(\rho_\beta)=0$. Finally, as $[H,\rho_\beta]=0$, we also have $\cL_\beta(\rho_\beta)=0$.
\end{proof}

\paragraph{The coherent term.} Existing bounds on $\|B_O\|$ grow with the inverse temperature, either logarithmically in $\beta\|H\|$~\cite{CKG23} or linearly in $\beta$~\cite{CR25}. To establish a memory time bound that is uniform in temperature, our argument requires a bound on $\|B_O\|$ that is independent of $\beta$. We obtain a bound that is independent of both $H$ and $\beta$ by following~\cite{GCDK24} in expressing the multiplier $\tanh(\beta\nu_{ij}/4)$ in~\cref{eq:ckg-B} as an integral against the kernel $1/\sinh(2\pi t/\beta)$.

\begin{lemma}[Uniform bounds on the coherent term]\label{lem:ckg-coherent}
Let $N_O(t)=\ee^{\ii tH}N_O\ee^{-\ii tH}$ for $t\in\R$.
\begin{enumerate}[label=(\roman*)]
\item\label{coh-i} $\|N_O(t)-N_O(t')\|\leq 2\|O\|^2|t-t'|/\beta$ for all $t,t'\in\R$.
\item\label{coh-ii} The coherent term has the absolutely convergent representation
\begin{equation}\label{eq:ckg-B-time}
B_O=\frac{1}{\beta}\int_0^\infty\dd t\, \frac{N_O(t)-N_O(-t)}{\sinh(2\pi t/\beta)}.
\end{equation}
\item\label{coh-iii} $\|B_O\|\leq\|O\|^2/4$ and $\|\cM_O\|_\diamond\leq 3\|O\|^2$.
\item\label{coh-iv} Let $\mathcal{J}$ be a linear map from operators to a normed space with $\|\mathcal{J}(X)\|\leq\|X\|$ for every operator $X$, and suppose that there is $\delta\geq 0$ such that $\|\mathcal{J}(N_O(t))\|\leq \delta\,(1+|t|/\beta)$ for all $t\in\R$. Then $\|\mathcal{J}(B_O)\|\leq \|O\|\sqrt{\delta}$.
\end{enumerate}
\end{lemma}

\begin{proof}
\cref{coh-i} Changing the integration variable in the weighted Fourier transform gives $\ee^{\ii tH}\widehat{O}(\omega)\ee^{-\ii tH} =\ee^{\ii\omega t}\widehat{O}_t(\omega)$, where $\widehat{O}_t(\omega)= (2\pi)^{-1/2}\int\dd s\, f_\beta(s-t)\ee^{-\ii\omega s}O(s)$, so $N_O(t)=\int\dd\omega\, \gamma_\beta(\omega) \widehat{O}_t(\omega)^\dagger\widehat{O}_t(\omega)$. Writing $D_\omega=\widehat{O}_t(\omega)-\widehat{O}_{t'}(\omega)$,
we have for every unit vector $\ket{\psi}$,
\begin{align*}
|\bra{\psi}(N_O(t)-N_O(t'))\ket{\psi}| ={}&\left|\int\dd\omega\,\gamma_\beta(\omega)
    \bra{\psi}\big(\widehat{O}_t(\omega)^\dagger D_\omega +D_\omega^\dagger\widehat{O}_{t'}(\omega)\big) \ket{\psi}\right|\\
    \leq{}& \big(\|N_O(t)\|^{1/2}+\|N_O(t')\|^{1/2}\big) \left(\int\dd\omega\,\gamma_\beta(\omega) \|D_\omega\ket{\psi}\|^2\right)^{1/2}\\
    \leq{}& 2\|O\| \left(\int\dd s\,|f_\beta(s-t)-f_\beta(s-t')|^2 \|O(s)\ket{\psi}\|^2\right)^{1/2}\\
    \leq{}& 2\|O\|^2 \left(\int\dd s\,|f_\beta(s-t)-f_\beta(s-t')|^2 \right)^{1/2},
\end{align*}
where the first inequality follows from the Cauchy-Schwarz
inequality, and the second from $N_O(t)\leq\|O\|^2 I$,
$\gamma_\beta\leq 1$ and Parseval's theorem.
Completing the square in the Gaussian integral gives
\begin{equation*}
    \int\dd s\,|f_\beta(s-t)-f_\beta(s-t')|^2
    =2\left(1-\ee^{-(t-t')^2/2\beta^2}\right)
    \leq\frac{(t-t')^2}{\beta^2}.
\end{equation*}
Taking the supremum over unit vectors $\ket{\psi}$
proves~\cref{coh-i}.

\cref{coh-ii} In the eigenbasis of $H$, $\bra{i}N_O(t)-N_O(-t)\ket{j}=2\ii\sin(t\nu_{ij})\bra{i}N_O\ket{j}$. The integral
\begin{equation}\label{eq:ckg-sinh}
\int_0^\infty\dd t\, \frac{\sin(\nu t)}{\sinh(2\pi t/\beta)}=\frac{\beta}{4}\tanh\left(\frac{\beta\nu}{4}\right)
\end{equation}
shows that the matrix elements of the right-hand side of~\cref{eq:ckg-B-time} are those of $B_O$, as defined in~\cref{eq:ckg-B}. The integral converges absolutely, since $\|N_O(t)-N_O(-t)\|\leq 4\|O\|^2t/\beta$ by~\cref{coh-i}, while $\sinh(2\pi t/\beta)$ vanishes linearly at zero and grows exponentially as $t\to\infty$.

\cref{coh-iii} By~\cref{coh-i} and~\cref{coh-ii}, and substituting $t=\beta x$,
\begin{equation*}
\|B_O\|\leq 4\|O\|^2\int_0^\infty\dd x\, \frac{x}{\sinh(2\pi x)}=\frac{\|O\|^2}{4},
\end{equation*}
where the value $1/16$ of the integral follows by differentiating~\cref{eq:ckg-sinh} at $\nu=0$, for $\beta=1$. For the diamond norm, let $X$ be an operator on the Hilbert space $\cH\otimes\HR$, where $\HR$ is a reference system of arbitrary finite dimension, write $\widetilde{J}_\omega=J_\omega\otimes I_{\mathrm{R}}$ and $\widetilde{N}_O=N_O\otimes I_{\mathrm{R}}$, and let $X=U|X|$ be a polar decomposition. Factorising $X=YZ$ with $Y=U|X|^{1/2}$ and $Z=|X|^{1/2}$, H\"older's inequality and the Cauchy--Schwarz inequality give
\begin{equation*}
\big\|(\cT_O\otimes\id)(X)\big\|_1\leq\int\dd\omega\, \|\widetilde{J}_\omega Y\|_2\,\|Z\widetilde{J}_\omega^\dagger\|_2\leq\Tr\big(Y^\dagger\widetilde{N}_OY\big)^{1/2}\Tr\big(Z\widetilde{N}_OZ\big)^{1/2}\leq\|N_O\|\,\|X\|_1,
\end{equation*}
since $\Tr\big(Y^\dagger Y\big)=\Tr Z^2=\|X\|_1$. Hence $\|\cT_O\|_\diamond\leq\|N_O\|\leq\|O\|^2$. Since $\|X\mapsto AXB\|_\diamond=\|A\| \|B\|$, the maps $X\mapsto\frac{1}{2}\{N_O,X\}$ and $X\mapsto-\ii[B_O,X]$ have diamond norms at most $\|N_O\|\leq\|O\|^2$ and $2\|B_O\|\leq\|O\|^2/2$. Hence $\|\cM_O\|_\diamond\leq\frac{5}{2}\|O\|^2$.

\cref{coh-iv} Let $x=t/\beta\geq 0$. By hypothesis and by~\cref{coh-i}, $\|\mathcal{J}(N_O(t)-N_O(-t))\|\leq\min\{2\delta(1+x),4\|O\|^2x\}\leq\sqrt{8\delta}\,\|O\|\,(\sqrt{x}+x)$, where we used $\min\{y,z\}\leq\sqrt{yz}$ and $\sqrt{x(1+x)}\leq\sqrt{x}+x$. Applying $\mathcal{J}$ to~\cref{eq:ckg-B-time},
\begin{equation*}
\|\mathcal{J}(B_O)\|\leq\sqrt{8\delta}\,\|O\|\int_0^\infty\dd x\, \frac{\sqrt{x}+x}{\sinh(2\pi x)}\leq \|O\|\sqrt{\delta},
\end{equation*}
where we used $\sqrt{8}\int_0^\infty\dd x\,(x+\sqrt{x})/\sinh(2\pi x)= (1-2^{-3/2})\zeta(3/2)/\pi+\sqrt{2}/8\approx 0.7143<1$.
\end{proof}

\begin{lemma}[Invariance under shifts]\label{lem:ckg-centre}
$\cM_{O-cI}=\cM_O$ for every $c\in\R$.
\end{lemma}

\begin{proof}
Let $O'=O-cI$. The operator Fourier transform of $I$ is $\widehat{f}_\beta(\omega)I$, so the jump operators of $O'$ are $J'_\omega=J_\omega-c\,j_\omega I$, with $j_\omega=\gamma_\beta(\omega)^{1/2}\widehat{f}_\beta(\omega)\in\R$. Expanding the products, we find
\begin{equation*}
\cT_{O'}(X)-\frac{1}{2}\{N_{O'},X\}=\cT_O(X)-\frac{1}{2}\{N_O,X\}-\ii[G,X],\qquad G=\frac{\ii c}{2}\int\dd\omega\, j_\omega\big(J_\omega^\dagger-J_\omega\big),
\end{equation*}
where $G$ is Hermitian. Hence $\cM_{O'}-\cT_O$ is the map $X\mapsto-\ii[G+B_{O'},X]-\frac{1}{2}\{N_O,X\}$. By~\cref{prop:ckg}\cref{ckg-i} and~\cref{ckg-iii}, both $\cM_{O'}$ and $\cT_O$ satisfy $\rho_\beta$-detailed balance, and so does their difference. By~\cref{prop:ckg}\cref{ckg-ii}, with $N=N_O$, we have $G+B_{O'}=B_O+\lambda I$ for some $\lambda\in\R$. Therefore $\cM_{O'}=\cM_O$ as the term $\lambda I$ vanishes in the commutator.
\end{proof}

Finally, we show that the zero-temperature limit of the CKG generator is of Davies form, with transitions that preserve or lower the energy.

\begin{lemma}[Zero-temperature limit]\label{lem:ckg-limit}
Suppose that the transition weights satisfy~\cref{eq:ckg-weight-limit} so that $\gamma_\infty(\nu)= \lim_{\beta\to\infty}\mathbb{E}_{g\sim\mathcal{N}(0, 1)}\gamma_\beta(\nu+g/\beta)$ exists. Then $\gamma_\infty(\nu)=0$ for $\nu>0$. For each Bohr frequency $\nu$ of $H$, let $O_\nu \coloneqq \sum_{E-E'=\nu}P_E O P_{E'}$, where $P_E$ are the spectral projections of $H$, and define $J_\infty(\nu) \coloneqq \sqrt{\gamma_\infty(\nu)}O_\nu$. As $\beta\to\infty$, the generator $\cM_{\beta, O}$ converges in diamond norm to
\begin{equation}
    \cM_{\infty, O}(X) = \sum_\nu \Big(J_\infty X J_\infty^\dagger - \frac{1}{2}\{J_\infty^\dagger J_\infty, X\}\Big).
\end{equation}
Moreover, the full CKG generator $\cL_\beta=-\ii[H, \cdot\,]+\sum_x \cM_{\beta, O_x}$ converges to $\cL_\infty=-\ii[H, \cdot\,]+\sum_x \cM_{\infty, O_x}$, which satisfies $\cL_\infty(\rho_\infty)=0$ and, for every $t\geq 0$,
\begin{equation*}
\lim_{\beta\to\infty}\big\|\ee^{t\cL_\beta}-\ee^{t\cL_\infty}\big\|_\diamond=0.
\end{equation*} 
For the Metropolis, Gaussian, and Glauber weights of~\cref{eq:ckg-weight-examples}, respectively,
\begin{align*}
    \gamma_\infty^{\mathrm{M}}(\nu)=\begin{cases}
1&\nu<0,\\
\Gamma_0^{\mathrm{M}}&\nu=0,\\
0&\nu>0,
\end{cases}
\qquad
\gamma_\infty^{\mathrm{G}}(\nu)=\begin{cases}
\frac{\ee^{-1/4}}{\sqrt{2}}&\nu=0,\\
0&\nu\neq 0,
\end{cases}\qquad
\gamma_\infty^{\mathrm{Gl}}(\nu)=\begin{cases}
1&\nu<0,\\
\Gamma_0^{\mathrm{Gl}}&\nu=0,\\
0&\nu>0,
\end{cases}
\end{align*}
where $\Gamma_0^{\mathrm{M}} \coloneqq \mathbb{E}\min\{1,\ee^{-g-1/2}\}\approx 0.617$, $\Gamma_0^{\mathrm{Gl}} \coloneqq \mathbb{E}(1+\ee^{g+1/2})^{-1}\approx 0.398$, and the expectation values are taken over the standard normal random variable $g$. 
\end{lemma}

\begin{proof}
In this proof, we write $N_{\beta, O}\equiv N_O$, $\cT_{\beta, O}\equiv\cT_O$, and $B_{\beta, O}\equiv B_O$ to indicate the explicit temperature dependence of these objects. 

By~\cref{lem:ckg-jumps}\cref{jumps-i}, $\widehat{O}(\omega)=\sum_\nu\widehat{f}_\beta(\omega-\nu)O_\nu$, so that $\cT_{\beta, O}(X)=\sum_{\nu,\nu'}c_\beta(\nu,\nu')\,O_\nu XO_{\nu'}^\dagger$ and $ N_{\beta,O}=\sum_{\nu,\nu'}c_\beta(\nu,\nu')\,O_{\nu'}^\dagger O_\nu$, where
\begin{equation*}
c_\beta(\nu,\nu')\coloneqq \int\dd\omega\, \gamma_\beta(\omega)\widehat{f}_\beta(\omega-\nu)\widehat{f}_\beta(\omega-\nu').
\end{equation*}
Since $0\leq\gamma_\beta\leq 1$, we have $|c_\beta(\nu,\nu')|\leq\int\dd\omega\, \widehat{f}_\beta(\omega-\nu)\widehat{f}_\beta(\omega-\nu')=\ee^{-\beta^2(\nu-\nu')^2/8}$, which tends to zero for $\nu\neq\nu'$. Since $\widehat{f}_\beta^2(\omega)=(\beta^2/2\pi)^{1/2}\ee^{-\beta^2\omega^2/2}$ is the normal density with variance $1/\beta^2$, we have $c_\beta(\nu,\nu)=\mathbb{E}\gamma_\beta(\nu+g/\beta)$, which tends to $\gamma_\infty(\nu)$ by definition. Now, by changing variables $\omega\mapsto-\omega-1/\beta$, using the shifted detailed balance of $\gamma_\beta(\omega)$, and that $\widehat{f}_\beta(x+1/\beta)=\ee^{-\beta x/2-1/4}\widehat{f}_\beta(x)$, we have
\begin{equation*}
    c_\beta(-\nu, -\nu) = \int\dd\omega\,\gamma_\beta(-\omega-1/\beta)\widehat{f}_\beta(\nu-\omega-1/\beta)^2 = \int\dd\omega\,\ee^{\beta\omega+1/2}\gamma_\beta(\omega)\ee^{-\beta(\omega-\nu)-1/2}\widehat{f}_\beta(\omega-\nu)^2, 
\end{equation*}
so $c_\beta(\nu, \nu) = \ee^{-\beta\nu}c_\beta(-\nu, -\nu)\leq \ee^{-\beta\nu}$ for $\nu>0$, and $\gamma_\infty(\nu)=0$ for $\nu>0$.

Since there are finitely many Bohr frequencies and $\|X\mapsto AXB\|_\diamond=\|A\|\|B\|$, the convergence of the coefficients $c_\beta(\nu,\nu')$ implies that $\cT_{\beta,O}$ converges in diamond norm to $\cT_{\infty,O}(X)=\sum_\nu\gamma_\infty(\nu)O_\nu XO_\nu^\dagger$. Moreover, $N_{\beta, O}$ converges in operator norm to $N_{\infty, O}=\sum_\nu\gamma_\infty(\nu)O_\nu^\dagger O_\nu$, so $\frac{1}{2}\{N_{\beta, O}, \cdot\}$ converges to $\frac{1}{2}\{N_{\infty, O}, \cdot\}$ in diamond norm. 

To see that the coherent term $B_{\beta,O}$ vanishes as $\beta\to\infty$, we consider its matrix elements in the eigenbasis of $H$. For $E_i=E_j$, the multiplier $\tanh(\beta\nu_{ij}/4)$ in~\cref{eq:ckg-B} vanishes identically, so $\bra{i}B_{\beta,O}\ket{j}=0$. For $E_i\neq E_j$, note that since $[H,O_\nu]=\nu O_\nu$, each $O_\nu^\dagger O_\nu$ commutes with $H$, and hence so does $N_{\infty,O}$. Therefore, we have $\bra{i}N_{\beta,O}\ket{j}\to\bra{i}N_{\infty,O}\ket{j}=0$, and as $\tanh(\beta\nu_{ij}/4)$ is bounded uniformly in $\beta$, it follows that $\bra{i}B_{\beta,O}\ket{j}\to0$ also in this case. Hence, by the same diamond norm estimates as in the proof of~\cref{lem:ckg-coherent}\cref{coh-iii},
\begin{equation*}
    \|\cM_{\beta,O}-\cM_{\infty,O}\|_\diamond
    \leq\|\cT_{\beta,O}-\cT_{\infty,O}\|_\diamond+\|N_{\beta,O}-N_{\infty,O}\|+2\|B_{\beta,O}\|\to0.
\end{equation*}

Since the Hamiltonian evolution is independent of temperature, it cancels in the difference $\cL_\beta-\cL_\infty$, so $\|\cL_\beta-\cL_\infty\|_\diamond\leq \sum_x\|\cM_{\beta, O_x}-\cM_{\infty, O_x}\|_\diamond\to 0$. Moreover, because $\rho_\beta\to\rho_\infty$ and $\cL_\beta(\rho_\beta)=0$, we have
\begin{align*}
\|\cL_\infty(\rho_\infty)\|_1\leq \|\cL_\infty(\rho_\infty-\rho_\beta)\|_1
+\|(\cL_\infty-\cL_\beta)(\rho_\beta)\|_1 \leq \|\cL_\infty\|_\diamond
\|\rho_\infty-\rho_\beta\|_1
+\|\cL_\infty-\cL_\beta\|_\diamond \rightarrow 0,
\end{align*}
hence $\cL_\infty(\rho_\infty)=0$. Finally, integrating the derivative of $s\mapsto\ee^{(t-s)\cL_\beta}\ee^{s\cL_\infty}$ gives $\ee^{t\cL_\beta}-\ee^{t\cL_\infty}=\int_0^t\dd s\, \ee^{(t-s)\cL_\beta}(\cL_\beta-\cL_\infty)\ee^{s\cL_\infty}$, so that $\|\ee^{t\cL_\beta}-\ee^{t\cL_\infty}\|_\diamond\leq t\|\cL_\beta-\cL_\infty\|_\diamond\to 0$.

It remains to establish the existence and values of the limiting transition weights for the examples in~\cref{eq:ckg-weight-examples}. For the Metropolis and Glauber weights, respectively,
\begin{equation*}
    c_\beta(\nu,\nu)=\mathbb{E}\min\{1,\ee^{-\beta\nu-g-1/2}\},\qquad
    c_\beta(\nu,\nu)=\mathbb{E}(1+\ee^{\beta\nu+g+1/2})^{-1}.
\end{equation*}
Since both functions $F(x)=\min\{1,\ee^{-x}\}$ and $F(x)=(1+\ee^x)^{-1}$ satisfy $0\leq 1-F(x)\leq\ee^x$, and since $\mathbb{E}\ee^g=\ee^{1/2}$, we have
\begin{equation*}
    0\leq 1-c_\beta(\nu,\nu)\leq\mathbb{E}\ee^{\beta\nu+g+1/2}=\ee^{\beta\nu+1}.
\end{equation*}
Hence $c_\beta(\nu,\nu)\to1$ for $\nu<0$, while $c_\beta(0,0)$ is independent of $\beta$ and takes the values $\Gamma_0^{\mathrm{M}}$ and $\Gamma_0^{\mathrm{Gl}}$, respectively. Together with the bound for $\nu>0$ established above, this gives the stated limits. Finally, for the Gaussian weight, integration against the standard normal density gives
\begin{equation*}
    c_\beta(\nu,\nu)=\mathbb{E}\ee^{-(\beta\nu+g+1)^2/2}=\frac{1}{\sqrt{2}}\ee^{-(\beta\nu+1)^2/4},
\end{equation*}
which tends to zero for $\nu\neq0$ and equals $\ee^{-1/4}/\sqrt{2}$ for $\nu=0$.
\end{proof}

\begin{proof}[Proof of~\cref{prop:ckg-properties}]
Part~\cref{ckg-prop-stationary} is~\cref{prop:ckg}\cref{ckg-iii}. Parts~\cref{ckg-prop-jumps} and~\cref{ckg-prop-balance} are~\cref{lem:ckg-jumps}\cref{jumps-ii} and~\cref{jumps-iii}, respectively. Part~\cref{ckg-prop-centre} is~\cref{lem:ckg-centre}, part~\cref{ckg-prop-coherent} follows from~\cref{lem:ckg-coherent}\cref{coh-iii} and~\cref{coh-iv}, and part~\cref{ckg-prop-limit} follows from~\cref{lem:ckg-limit}.
\end{proof}

\section{Spectral stability}\label{app:gap}

To prove~\cref{prop:ckg-gap}, we use the theorem of Yin and Lucas~\cite{YL25}, which extends the stability of the spectral gap of topologically ordered stabiliser Hamiltonians~\cite{BHM10,Bravyi2011,MZ13} to codes without geometric locality.

\paragraph{Strong support norm.} The theorem of~\cite{YL25} measures the strength of a perturbation using a norm adapted to the syndrome structure of the code, which we define below.

\begin{definition}[Strong support norm~\cite{YL25}]
For a set of qubits $A\subseteq[n]$ and a string $s\in\F_2^M$, an operator $V_{A,s}$ is said to be \emph{strongly supported} on $A$ with respect to $s$ if both $V_{A,s}$ and every check $S_a$ with $s_a=1$ are supported on $A$, and $V_{A, s}$ has syndrome $s$ (that is, $S_aV_{A,s}=(-1)^{s_a}V_{A,s}S_a$). For a decomposition $V=\sum_{A,s}V_{A,s}$ into strongly supported terms, we define the \emph{strong support norm} as
\begin{equation*}
    \|V\|_\kappa^{\mathrm{YL}}\coloneqq\sup_q\sum_{A\ni q}\sum_s\ee^{\kappa|A|}\|V_{A,s}\|,
\end{equation*}
where $\kappa>0$.
\end{definition}

Unlike the norm $\|V\|_\mu$ introduced in~\cref{sec:perturbations}, the strong support norm also accounts for the supports of the checks that anticommute with each perturbation term. Nevertheless, since the Tanner graph has bounded degree, the size of the strong support of a Pauli operator is at most a constant multiple of the size of its support. As we show below, the two families of norms are therefore equivalent up to an adjustment of the decay parameters and a constant factor. Since both norms depend on the choice of decomposition of $V$, in the following lemma we take their infima over all admissible decompositions.

\begin{lemma}[Comparison of norms]\label{lem:norm-comparison}
For any $\kappa>0$, we have $\|V\|_\kappa\leq\|V\|_\kappa^{\mathrm{YL}}\leq w^2\|V\|_{\mu_\kappa}$, where $\mu_\kappa \coloneqq \log 2+w^2\kappa$.
\end{lemma}

\begin{proof}
Let $V=\sum_{A,s}V_{A,s}$ be a decomposition into strongly supported terms, and define $V_A=\sum_sV_{A,s}$. Since each $V_A$ is supported on $A$, we have
\begin{equation*}
    \|V\|_\kappa\leq\sup_q\sum_{A\ni q}\ee^{\kappa|A|}\|V_A\|\leq\sup_q\sum_{A\ni q}\sum_s\ee^{\kappa|A|}\|V_{A,s}\|,
\end{equation*}
and taking the infimum over strong support decompositions gives the first inequality.

For the second inequality, let $V=\sum_AV_A$ be a decomposition with $\supp V_A\subseteq A$ (see~\cref{eq:norm}), and expand each term in Pauli operators as $V_A=\sum_E v_{A,E}E$. Since at most $4^{|A|}$ coefficients are nonzero, it follows from the Cauchy--Schwarz inequality and the orthogonality of the Pauli basis that
\begin{equation*}
    \sum_E|v_{A,E}|\leq 2^{|A|}\left(\sum_E|v_{A,E}|^2\right)^{1/2}=2^{|A|}\left(2^{-n}\Tr(V_A^2)\right)^{1/2}\leq 2^{|A|}\|V_A\|.
\end{equation*}
Recall that for a set $A$ of qubits, $A^+$ consists of the qubits of $A$ and those that share a check with one of them. Each Pauli operator appearing in the expansion of $V_A$ is strongly supported on $A^+$, since all checks that anticommute with it are supported on $A^+$. This yields a decomposition of $V$ into terms $V_{B,s} \coloneqq \sum_{A\,:\,A^+=B}\sum_{E\,:\,\sigma(E)=s} v_{A,E}E$, each of which satisfies $\|V_{B,s}\|\leq \sum_{A\,:\,A^+=B}\sum_{E\,:\,\sigma(E)=s} |v_{A,E}|$. We thus obtain
\begin{align*}
    \|V\|_\kappa^{\mathrm{YL}}&\leq\sup_q\sum_{A:\,q\in A^+}\ee^{\kappa|A^+|}\sum_E|v_{A,E}|\leq\sup_q\sum_{q'\in\{q\}^+}\sum_{A\ni q'}\ee^{\mu_\kappa|A|}\|V_A\|\leq w^2\sup_{q'}\sum_{A\ni q'}\ee^{\mu_\kappa|A|}\|V_A\|,
\end{align*}
where we used $|A^+|\leq w^2|A|$ and the symmetry of the neighbourhood relation from~\cref{eq:A-plus}. Taking the infimum over decompositions $V=\sum_AV_A$ gives the second inequality.
\end{proof}

\paragraph{Check soundness and spectral stability.} Let $d_c>0$, and let $f$ be an increasing function. A code has \emph{$(d_c,f)$-check soundness} if every element of its stabiliser group of weight $m<d_c$ is a product of at most $f(m)$ checks. The following theorem of~\cite{YL25} shows that the spectral gap of codes with this property is stable under weak perturbations, provided $f$ does not grow too quickly.

\begin{proposition}[Stable gap; Theorem~2 and Lemma~24 of~\cite{YL25}]\label{prop:ckg-YL}
Consider a family of stabiliser codes with parameters $[\![n,k,d]\!]$ whose Tanner graphs have degree at most $w$, and let $H_0$ be the code Hamiltonian as in~\cref{eq:H}. Let $c_d>0$ be a constant, $d_c=d_c(n)$, and $f$ an increasing function, and suppose that
\begin{enumerate}[label=(\alph*)]
\item\label{YL-a} every code has $(d_c,f)$-check soundness, and $d_{\mathrm{s}}\coloneqq\min\{d,d_c\}\geq c_d\log n$;
\item\label{YL-b} for some positive constants $c_f$, $b$, $p$, $c_D$, and $D$, either
\begin{enumerate}[label=(b\arabic*),ref=(b\arabic*)]
\item\label{YL-bi} $f(m)\leq c_fm^{2-b}$ for all $m$, or
\item\label{YL-bii} $f(m)\leq c_fm^{p}$ for all $m$, and every ball of radius $r\geq 1$ in the qubit graph $\gQ$ contains at most $c_Dr^D$ qubits.
\end{enumerate}
\end{enumerate}
Let $\kappa>2/c_d$.
Then there are constants $\epsilon_{\mathrm{YL}}>0$ and $n_{\mathrm{YL}}$, depending only on $w$, $\kappa$ and the constants in~\cref{YL-b}, such that, for every code with $n\geq n_{\mathrm{YL}}$ and every  perturbation with $\|V\|^{\mathrm{YL}}_{\kappa}\leq\epsilon_{\mathrm{YL}}$, the eigenvalues $E_1\leq E_2\leq\cdots$ of $H_0+V$, counted with multiplicity, satisfy $E_{2^k+1}-E_{2^k}\geq1$.
\end{proposition}

The statement given above follows by applying Theorem~2 of~\cite{YL25} to the Hamiltonian $(H_0+V)/2$, which has a gap of at least $1/2$ for sufficiently small $\|V/2\|_\kappa^{\mathrm{YL}}$. Note that we have absorbed the resulting factor of two into the perturbation threshold $\epsilon_{\mathrm{YL}}$.

We now use~\cref{prop:ckg-YL} to prove the following proposition from the main text.

\ckggap*

\begin{proof}
We first verify the hypotheses of~\cref{prop:ckg-YL} for each code family. The toric code has $(L/2,f)$-check soundness with $f(m)=16m^4$ (\cref{lem:toric-soundness}), and $d=L^2$~\cite{DKLP02}, so that $d_{\mathrm{s}}=L/2$. Since $n=6L^4$, we have $d_{\mathrm{s}}\geq4\log n$ for all sufficiently large $n$. Two adjacent qubits in $\gQ$ correspond to plaquettes that share an edge or belong to the boundary of a common cube, so the periodic $\ell^\infty$-distance between their centres is at most one. A ball of radius $r\geq1$ in $\gQ$ therefore contains only plaquettes whose centres lie within $\ell^\infty$-distance $r$ of its centre. Since there are six plaquette orientations, the number of such plaquettes is at most $6(2r+1)^4\leq486r^4$.  Thus~\cref{YL-a,YL-bii} hold.

For the linearly confined qLDPC codes, linear check soundness gives~\cref{YL-bi} with $f(m)=a_{\mathrm{s}}m$ and $b=1$. Moreover, since $d>\ell$, assumption~\cref{ldpc-iii} gives $d_{\mathrm{s}}\geq C_R\log n\geq4\log n$, so~\cref{YL-a} also holds.

For both code families, we may therefore apply~\cref{prop:ckg-YL} with $c_d=4$ and $\kappa=1$. By~\cref{lem:norm-comparison}, for $\mu\geq\log 2+w^2$ we have $\|V\|_\kappa^{\mathrm{YL}}\leq w^2\|V\|_\mu$. Taking $\epsilon_{\mathrm{G}}=\epsilon_{\mathrm{YL}}/w^2$ and $n_{\mathrm{G}}$ sufficiently large that $n_{\mathrm{G}}\geq n_{\mathrm{YL}}$ and $d_{\mathrm{s}}\geq4\log n$ for all $n\geq n_{\mathrm{G}}$, the result follows from~\cref{prop:ckg-YL}.
\end{proof}

\end{appendices}

\printbibliography[title={References}]

\end{document}